\documentclass[12pt,a4paper]{article}

\usepackage[margin=1in]{geometry}
\usepackage{setspace}
\usepackage[utf8]{inputenc}
\usepackage[T1]{fontenc}
\usepackage{newtxtext}

\usepackage{lineno}

\usepackage{amsmath,amssymb}

\usepackage{booktabs}
\usepackage{longtable}
\usepackage{array}
\usepackage{tabularx}
\usepackage{siunitx}
\usepackage{placeins}
\usepackage{multirow}
\usepackage{bm}

\usepackage{siunitx}

\usepackage{graphicx}
\graphicspath{{./figures/}}

\usepackage{caption}
\usepackage{natbib}
\usepackage{url}
\usepackage{hyperref}

\hypersetup{
    colorlinks=true,
    linkcolor=blue,
    citecolor=blue,
    urlcolor=blue
}

\begin{document}



\title{
Academic Inbreeding: Does it boost or hinder performance in the Austrian Research System?
}

\author{
Christoph Schlager$^{1,3}$ \qquad
Lutz Bornmann$^{2}$ \\[4pt]
John~P.~A.~Ioannidis$^{4,5}$ \qquad
Gerald Schweiger$^{1,3}$
}

\date{}

\maketitle


\begin{center}
\begin{spacing}{1.0}
\small
$^{1}$Metascience, TU Wien, Vienna, Austria\\
$^{2}$Max Planck Society, Munich, Germany\\
$^{3}$Complexity Science Hub, Vienna, Austria\\
$^{4}$Departments of Medicine, of Epidemiology and Population Health,
and of Biomedical Data Science, and
$^{5}$Meta-Research Innovation Center at Stanford (METRICS),
Stanford University, Palo Alto, CA, USA\\[4pt]
Corresponding author: \texttt{christoph.schlager@tuwien.ac.at},
ORCID: 0009-0008-6532-0239
\end{spacing}
\end{center}


\begin{abstract}
\noindent
Academic inbreeding has long raised concerns about its potential negative association with research performance. However, empirical evidence remains mixed, with studies reporting negative, positive, or no associations across different research systems. Here, we examine the association between academic inbreeding and research performance in the Austrian higher education system. We combine official staff records from Austrian universities and universities of applied sciences (UASs) with publication and affiliation data from Scopus to identify academically inbred professors based on their early-career and most recent publication affiliations. For 7,569 professors matched to Scopus records, we assess research performance using field- and year-normalized citation-impact indicators and publication output measures, while accounting for academic mobility and other career characteristics.

Academically inbred professors generally exhibit lower research performance than their non-inbred counterparts, with larger differences for highly cited research. Inbred professors also exhibit substantially less international mobility. The observed differences in research performance are largely explained statistically by international mobility and, to a lesser extent, by domestic mobility. These findings suggest that international mobility may represent an important pathway linking academic inbreeding to research performance.
\end{abstract}


\clearpage


\section{Introduction}

Research mobility facilitates knowledge diffusion and the development of scientific networks across academic institutions \citep{Azoulay2012,Slavova2016,Petersen2018}. In contrast, academic inbreeding, most commonly defined as the practice of universities employing academics who obtained their PhD from the same institution, has long raised concerns about limited exposure to different research environments and its potential consequences for research performance \citep{Berelson1960,Horta2010,Horta2013}. Yet empirical evidence remains mixed, with studies reporting negative associations \citep{Horta2010,KaradagCiftci2022}, no statistically significant differences \citep{SmythMishra2014}, and positive associations \citep{Borenstein2022} between academic inbreeding and research productivity and impact.

This study investigates the relationship between academic inbreeding and research performance in the Austrian research system. The Austrian higher education system includes both universities and universities of applied sciences (UAS; in German: Fachhochschulen), which differ in their institutional roles and career structures. Examining this relationship at scale requires information on researchers' institutional careers, publication output, and citation impact. However, detailed academic career data are not consistently available across higher education systems. Bibliometric affiliation histories offer a scalable but indirect means of reconstructing institutional mobility \citep{Machacek2022}, but provide limited information on academic positions, making it difficult to identify professors and distinguish between professorial titles.

The availability of academic career data varies across countries, with centralized academic databases providing detailed information in some countries \citep{Borenstein2022}, while such information is fragmented across institutions or not systematically collected in others. In Austria, comprehensive academic career data are not available from a single source, and the relationship between academic inbreeding and research performance has not previously been systematically investigated.

To obtain information on academic positions and institutional careers, we combine official staff records from Austrian universities and UAS with longitudinal Scopus publication histories. The staff records identify professors and their academic titles, while linking these records to Scopus author profiles provides longitudinal information on publications and institutional affiliations. We combine these data to reconstruct publication-based career histories and examine the association between academic inbreeding and research performance. We assess research performance using field- and year-normalized citation-impact indicators and absolute publication output. 
The associations are estimated using multivariate regression and complementary matching and weighting approaches. We consider in the analyses how institutional mobility and other career characteristics are associated with differences in research performance.

The remainder of the paper reviews the relevant literature, describes the data and methods, presents the empirical findings and robustness analyses, and discusses their implications. All code used for data processing and statistical modeling is publicly available (see Section~Data and Code Availability).

\section{Literature review}
\label{sec:literature}

Academic inbreeding has long been discussed as a feature of academic systems that may limit researchers' exposure to different institutional environments, ideas, and research practices \citep{Berelson1960,PelzAndrews1966,Horta2010}. The concept broadly refers to the recruitment and retention of academics by the institutions in which they were trained, although its definition and operationalization vary across studies \citep{GorelovaYudkevich2015,GokturkHorta2026}. Most commonly, academics are classified as inbred when they are employed by the institution from which they obtained their PhD \citep{Horta2010,GorelovaYudkevich2015}. This classification, however, encompasses distinct mobility trajectories. Some academics remain continuously at their doctoral institution, whereas others spend periods at other institutions before returning. Previous studies have therefore distinguished between pure inbreds, who obtained all their degrees at their current institution; mobile inbreds, who spent part of their doctoral or postdoctoral training at another institution; and silver-corded academics, who were employed at another institution before returning to the institution where they obtained their PhD \citep{Horta2013,Borenstein2022}.

Mobility provides one potential mechanism through which these career trajectories may be related to research performance. International mobility is associated with broader international research networks \citep{Scellato2015}, while a systematic review reports predominantly positive associations between international mobility and research productivity and citation impact, although findings vary across studies \citep{Netz2020}. Large-scale bibliometric analyses have likewise found positive associations between international researcher mobility and citation impact \citep{Sugimoto2017}. In an international sample of more than 26,000 physicists, researchers who moved across national borders had 9--17\% higher citation impact than matched non-mobile researchers, alongside greater diversity in coauthors, research topics, and geographical coordination \citep{Petersen2018}. However, mobility is not consistently associated with improved research performance. A longitudinal study of UK academics found no evidence that mobility per se increased academic performance and reported short-term performance declines following job changes, with longer-term outcomes depending on the relative ranking of the destination institution \citep{FernandezZubieta2016}. Similarly, a study of 568 academics who transferred between Italian universities during 2009--2014 found that 71\% had below-average research productivity before moving and 55\% experienced a decline in productivity when comparing the five years before and after their transfer \citep{Abramo2022}. Researchers who move internationally may also differ systematically from those who remain in characteristics related to research performance, making it difficult to distinguish the effects of mobility from pre-existing differences between researchers \citep{Netz2020,Holding2024}.

Empirical studies of academic inbreeding have likewise produced mixed results. 
Early evidence from the United States found small but consistently negative associations between institutional inbreeding and scholarly productivity \citep{HargensFarr1973}.
A subsequent study of U.S. professors found no statistically significant differences in publication productivity between inbred and non-inbred faculty, but higher productivity among inbred faculty when accounting for self-reported time spent on research  \citep{WyerConrad1984}. 
Several subsequent studies have reported lower research performance among academically inbred researchers. 
In Mexico, academically inbred researchers published fewer papers and were more likely than non-inbred researchers to exchange research-related information with colleagues at their own university rather than at other institutions \citep{Horta2010}. A subsequent study in Portugal similarly linked limited mobility early in academic careers to lower publication productivity and a stronger preference for exchanging information with colleagues at the same university \citep{Horta2013}.
In Turkey, a study of academics in mechanical and aeronautical engineering found lower research performance among inbred faculty \citep{InancTuncer2011}. 
A subsequent study of more than 88,000 academics across 203 universities found that inbred researchers published fewer papers, received fewer citations, and led fewer research projects than their non-inbred colleagues \citep{KaradagCiftci2022}.
A study of Australian law academics, however, found no statistically significant differences in research productivity or citation impact between inbred and non-inbred researchers \citep{SmythMishra2014}. 
In Brazil, a large-scale study across disciplines found higher publication productivity among inbred researchers, particularly those who had spent time at another institution during their doctoral or postdoctoral training \citep{Borenstein2022}.

Studies also vary considerably in their data sources and how they measure academic inbreeding and research performance. Researcher career histories have been reconstructed from surveys and career-history data \citep{Horta2010,Horta2013}, curricula vitae (CVs) \citep{Borenstein2022}, and bibliometric records of institutional affiliations \citep{Machacek2022}. These sources provide different information about researchers' education, employment, institutional mobility, and publication histories, resulting in different operationalizations of academic inbreeding and mobility. Research performance has been assessed using publication counts, citation counts, h-indices, and measures of research activity and information exchange \citep{Horta2010,Horta2013,InancTuncer2011,SmythMishra2014,Borenstein2022,KaradagCiftci2022}. Studies of academic mobility have additionally employed field- and year-normalized citation indicators, including citation scores, citation percentiles, and shares of highly cited publications \citep{Abramo2022,Holding2024,Zheng2024}.

In Austria, a survey of early-career researchers at one university found that greater willingness to relocate was associated with lower perceived academic career insecurity \citep{OrtliebWeiss2018}. Using administrative employment records, a study of 24,610 Austrian PhD graduates examined career trajectories within and outside the research sector and found that nearly one-third worked consistently outside the research sector \citep{GeppertEtAl2025}. Although these studies provide insights into academic careers in Austria, neither directly investigates academic inbreeding or its association with research performance. Moreover, previous empirical research on academic inbreeding has predominantly focused on universities, with limited attention to UASs. This distinction is particularly relevant in Austria, where UASs constitute a separate higher education sector with a stronger emphasis on applied research and professional practice. By including professors from both universities and UASs, our study extends the investigation of academic inbreeding to different institutional settings within the same national research system.

\section{Methods}
\label{sec:methods}

\begin{figure}[htbp]
\centering
\includegraphics[width=\textwidth]{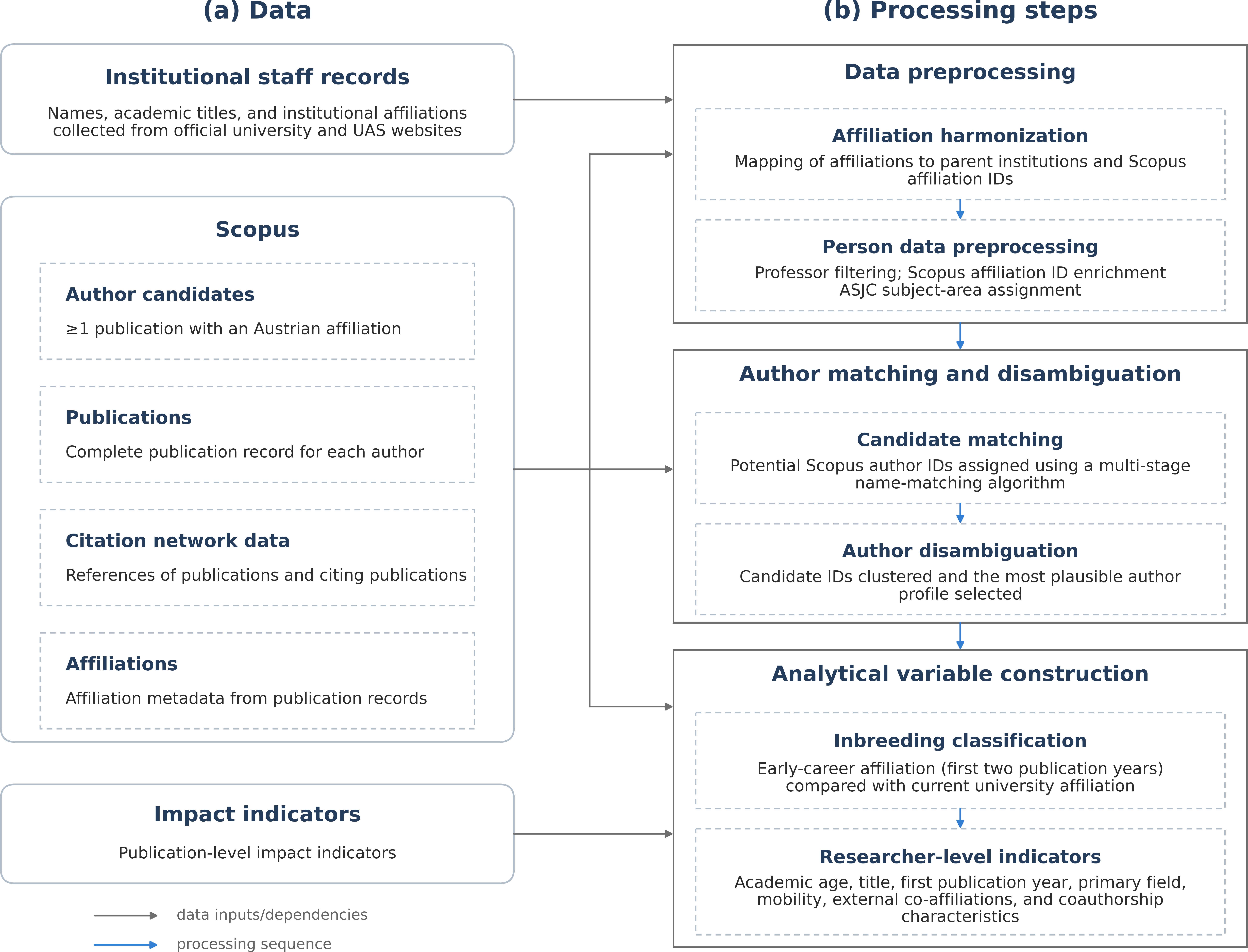}
\caption{Overview of the data sources (a) and processing workflow (b) used to classify academic inbreeding and construct researcher-level indicators.}
\label{fig:processing_workflow}
\end{figure}

Figure~\ref{fig:processing_workflow} provides an overview of the data sources (a) and processing steps (b), described in Sections~\ref{sec:data} and~\ref{sec:data_processing}.

\subsection{Data}
\label{sec:data}

We collected institutional staff records from the official websites of Austrian universities and UASs (Figure~\ref{fig:processing_workflow}a, Institutional staff records). These records provided names, academic titles, and, where available, organizational affiliations and institutional roles. The resulting dataset comprised staff listings across five professorial title categories: (i) Full Professor (Full Prof.); (ii) Associate/außerordentlicher Professor (Ao. Prof.); (iii) Assistant Professor (Ass. Prof.); (iv) University of Applied Sciences Professor (FH-Prof.); and (v) University of Applied Sciences Assistant Professor (FH-Ass. Prof.). In Austria, the former academic title of außerordentlicher Universitätsprofessor and the more recent title of Associate Professor represent distinct but broadly comparable academic ranks and were therefore combined into a single group for this analysis. The selection procedure is described in Section~\ref{sec:data_processing}. We also included 423 emeritus professors, since emeritus status does not preclude continued research activity, and classified them according to their professorial titles (e.g., Em.\ Univ.-Prof.\ as Full Prof.). Some professors held co-affiliations with multiple institutions, either within the same institution type or across universities and UASs. For example, some Full Prof.\ at universities were also listed by UASs as external lecturers. Each institutional affiliation was retained as a separate staff listing while preserving the professor's title category. Table~\ref{tab:prof_titles} summarizes the resulting dataset, comprising 10,500 university listings and 1,253 UAS listings. These counts represent institutional staff listings rather than unique individuals. Full Prof.\ was the most frequent title among university listings, whereas FH-Prof.\ was the most frequent among UAS listings.

\begin{table}[htbp]
\caption{Professorial title categories in staff listings collected from the official websites of 23 Austrian universities and 22 universities of applied sciences ($n=11{,}753$)}
\label{tab:prof_titles}

\footnotesize
\renewcommand{\arraystretch}{1.15}
\setlength{\tabcolsep}{6pt}

\begin{tabularx}{\textwidth}{
    @{}
    l
    >{\raggedright\arraybackslash}X
    r r r r
    @{}
}
\toprule
{} & {}
& \multicolumn{2}{c}{\shortstack{\textbf{Staff}\\\textbf{listings}}}
& \multicolumn{2}{c}{\shortstack{\textbf{Institutions}\\\textbf{with $\geq 1$ listing}}} \\
\cmidrule(lr){3-4}
\cmidrule(lr){5-6}

\textbf{Title category}
& \textbf{Description}
& \textbf{University}
& \textbf{UAS}
& \textbf{University}
& \textbf{UAS} \\
\midrule

Full Prof.
& Full professor.
& 6,044 & 42 & 23 & 7 \\

Ao.\ Prof.
& Associate/außerordentlicher Professor.
& 3,476 & 42 & 21 & 8 \\

Ass.\ Prof.
& Assistant professor.
& 968 & 0 & 22 & 0 \\

FH-Prof.
& Professor at a university of applied sciences.
& 12 & 1,114 & 8 & 22 \\

FH-Ass.\ Prof.
& Assistant professor at a university of applied sciences.
& 0 & 55 & 0 & 6 \\

\midrule

\textbf{Total}
&
& \textbf{10,500}
& \textbf{1,253}
& \textbf{23}
& \textbf{22} \\

\bottomrule
\end{tabularx}

\vspace{2pt}
\begin{minipage}{\textwidth}
\scriptsize
\textit{Notes:} UAS, university of applied sciences (German: Fachhochschule). Staff listings were classified by institution type (university or UAS) and professorial title category (Full Prof., Ao.\ Prof., Ass.\ Prof., FH-Prof., or FH-Ass.\ Prof.). Individuals listed by multiple institutions contribute one listing per institution and may therefore appear in both institution-type columns. Each listing is classified separately using the reported title and institution, so the same person may appear under different title categories across listings. Institution counts indicate the number of distinct institutions with at least one listing in a title category and are not additive across categories.
\end{minipage}
\end{table}

We retrieved all Scopus authors with at least one publication affiliated with an Austrian institution, together with their complete publication histories, from Scopus. For these publications, we collected bibliographic and affiliation metadata, cited references, and citing publications. We also retrieved the references of both the citing and cited publications to construct the citation network (Fig.~\ref{fig:processing_workflow}a, Scopus).

Publication-level citation impact was measured with field- and publication-year-normalized indicators \citep{BornmannWilliams2020}. 
Fields followed the 27 major subject areas of the Scopus All Science Journal Classification (ASJC) \citep{ElsevierASJC}. 
We used weighted Hazen percentile ranks (wPR) and indicators for the top 10\%, 5\%, and 1\% most-cited publications within each ASJC major subject area and publication year (Figure~\ref{fig:processing_workflow}a, Impact indicators). 
These citation-impact indicators were available for publications from 1996 to 2023.

\subsection{Data processing pipeline}
\label{sec:data_processing}

As described in \citet{Schlager2026}, Scopus affiliation records often contain duplicate entries under different institutional names, inconsistent or incomplete addresses, and varying representations of organizational subunits. To address these issues, we harmonized affiliations at the parent-organization level, linking departments, institutes, and other subunits to their respective parent institutions. Whereas \citet{Schlager2026} focused on Austrian co-affiliations, the present study required harmonization of Austrian and international affiliations across professors' complete publication histories. Accurate identification of Austrian institutions was particularly important for classifying academic inbreeding, which requires identifying the same institution at different stages of a professor's career. For international affiliations, harmonization helped prevent multiple Scopus records referring to the same institution from being counted as distinct co-affiliations when constructing the co-affiliation indicator used in the regression analyses. Given the scale and heterogeneity of the data, we adopted a semi-automated approach with separate procedures for Austrian and international affiliations.

For Austrian affiliations, we used the institutional mapping developed by \citet{Schlager2026} as a predefined set of parent organizations. Scopus affiliations were processed in batches using GPT-6 with high reasoning effort. For each batch, the model was provided with the affiliation records, the complete parent-organization mapping, and detailed instructions for identifying institutional relationships. Assignments considered institutional names, German and English name variants, abbreviations, addresses, geographic information, historical names, and organizational structures. The model was instructed to assign affiliations only when sufficient evidence supported a match with a predefined parent organization and to leave uncertain cases unmatched. This procedure was used to harmonize Austrian institutional affiliations across professors' publication histories.

For affiliations outside Austria, where no comparable parent-organization mapping was available, we developed a four-stage semi-automated procedure. First, we normalized affiliation records and identified high-confidence matches using conservative rules based on institutional names and locations. These matches were used to train a probabilistic record-linkage model implemented in Splink \citep{Linacre2022}, which identified additional candidate matches. Second, we grouped matched affiliations into organizational clusters and iteratively reviewed these clusters using GPT-6 to identify incorrect matches and overlooked institutional relationships. Third, we selected a representative parent organization for each cluster and used GPT-6 to evaluate the remaining unmatched affiliations. Assignments were restricted to the identified parent organizations, while uncertain cases remained unmatched. Finally, we constructed a mapping between Scopus affiliation IDs and parent-organization IDs, retaining the original Scopus IDs for affiliations that could not be matched (Figure~\ref{fig:processing_workflow}b).

We combined both procedures into a single affiliation mapping, which was applied consistently across professors' publication histories. We evaluated the Austrian harmonization against the manually curated reference mapping from \citet{Schlager2026}. Further details on matching, clustering, parent assignment, and validation are provided in Section~S1 of the Supplementary Information.

Person-level data were restricted to individuals holding one or more of the titles in Table~\ref{tab:prof_titles}; individuals without a title corresponding to one of these professorial categories were excluded from all subsequent analyses. Each retained record was linked to the Scopus affiliation ID(s) of the university or UAS listed in the website data. To provide auxiliary subject-area evidence for author disambiguation, we inferred ASJC codes from the organizational information in each record (Fig.~\ref{fig:processing_workflow}b, Person data preprocessing). Organization, faculty and institute names were extracted from the organizational hierarchy, normalized for case, diacritics, punctuation and spacing, and matched against a manually curated set of keyword rules linked to ASJC codes. Rules contained either a single keyword or a combination of keywords, with all specified terms required for multi-keyword rules. Each matched rule assigned a predefined set of one or more ASJC codes. For example, the organizational name \textit{Department Design and Green Engineering} matched a rule requiring the simultaneous presence of the terms \textit{design}, \textit{green} and \textit{engineering}, thereby assigning the predefined set of ASJC codes associated with that rule. Single-word keywords could additionally match close typographical variants, defined by a string-similarity threshold of at least 0.86 and a length difference of at most two characters. Codes from all matched rules and organizational fields were combined to characterize each professor's organizational research context. These inferred codes were used as auxiliary subject-area evidence during author disambiguation and describe organizational context rather than directly measuring an individual's research output. The complete keyword rule set is available in the source code for the processing pipeline described in the Data and Code Availability section.

Professor records were matched to candidate Scopus Author IDs through a multi-stage name-matching procedure. Names were first standardized into comparable surname and given-name forms. Before candidate filtering, publication-level affiliation IDs were mapped to parent IDs where available, with the original ID kept as a fallback. For each professor, the candidate pool was restricted to Scopus authors whose affiliation history included at least one ID linked to the professor's institution. Within this pool, candidates were identified through a sequence of increasingly permissive rules: exact normalized name matches, then shared surnames with overlapping given names, fuzzy matches, and specific rules for compound and hyphenated names and initials. Where a professor listed their Scopus Author ID on their institutional website, that ID was used directly, skipping name matching. The resulting candidates passed to the disambiguation step (Figure~\ref{fig:processing_workflow}b, Candidate matching).

Scopus may assign multiple Author IDs to the same individual owing to name variants, the use of initials, changes in institutional affiliations or incomplete metadata. To identify and consolidate profiles belonging to the same individual, we adapted and extended the rule-based scoring and clustering approach proposed by \citet{Caron2014}, which performed well in a comparative evaluation of author name disambiguation methods by \citet{TeklesBornmann2020}. Caron and van Eck constructed name blocks based on identical combinations of normalized surnames and first given-name initials. In contrast, we constructed separate candidate blocks for each staff record using the Scopus Author IDs identified through the preceding institution-restricted name-matching procedure. A total of 8,456 staff records with professorial titles had at least one candidate profile. Of these, 1,664 (19.7\%) had multiple candidate profiles (median number of candidates, 2; maximum, 12), resulting in 3,792 pairwise comparisons. Candidate pairs were scored, and author clusters were formed based on the pairwise classifications. Final author selection was applied to all staff records with candidate profiles, including those with only a single candidate, which were subject to the same plausibility checks (Figure~\ref{fig:processing_workflow}b, Author disambiguation).

We retained the scoring weights of Caron and van Eck for matching email addresses, shared coauthors, grant identifiers, direct citation links, bibliographic coupling and co-citation. We modified the scoring rules for given names, initials, publication-linked addresses, journals and subject areas, and introduced additional scoring components for matching and conflicting ORCID identifiers, shared current institutional affiliations, shortened surnames, conflicts between full given names, gender conflicts inferred from given names and transposed name fields. Geographical addresses directly linked to authors were not used as scoring evidence. In addition to modifying the scoring of shared ASJC fields, we introduced a weighted measure of subject-area overlap based on the fractional distributions of specific ASJC fields across the publications associated with each candidate profile. We further introduced temporal constraints and safeguards for pairwise classification and cluster formation. The scoring and classification rules are presented in Table~\ref{tab:author_disambiguation_scoring}.

The minimum score required to classify two candidate profiles as belonging to the same author depended on the approach used to quantify subject-area overlap. If either profile had fewer than eight distinct indexed publications, subject-area overlap was assessed using shared specific or parent ASJC fields derived from profile and publication metadata, and a minimum score of 6 was required. If both profiles had at least eight distinct indexed publications, the weighted measure of subject-area overlap was used, and a minimum score of 8 was required, irrespective of the degree of subject-area overlap. Matches involving initials corresponding only to later given names and conflicts between full given names with overlapping initials required additional evidence for automatic classification as the same author. This evidence comprised a matching ORCID, a shared grant identifier, a direct citation link between the profiles or at least two shared coauthors. Conflicting ORCID identifiers and opposing reliable gender inferences precluded classification as the same author regardless of the accumulated score. A combined profile publication span exceeding 70 years also precluded such classification unless supported by a matching ORCID, a shared grant identifier or a direct citation link between the profiles.

Author clusters were formed using a constrained single-linkage approach. Only candidate pairs automatically classified as the same author were eligible to initiate cluster merges. These pairs were processed in descending order of their scores, with ties resolved deterministically based on Scopus Author IDs. To prevent erroneous merges through indirect connections, hard conflicts involving ORCID identifiers, inferred gender or publication spans between any members of two clusters precluded their merger. Merges were also prevented if they introduced a gap of more than 26 years between consecutive observed publication years that was not fully contained within an existing long gap in either cluster. Where publication-year information was incomplete, temporal compatibility was assessed using pairwise profile publication periods.

Automatic author selection required ASJC information inferred from the staff member's organizational affiliations. An author cluster was considered plausible if at least one ASJC parent field derived from its profile or publication metadata matched the inferred staff ASJC parent fields and no conflict in reliable gender inferences was present. If exactly one plausible cluster was identified, it was selected.

If multiple plausible clusters remained, selection was based on a hierarchical sequence of criteria: current affiliation with the staff member's institution, the number of matching full given-name tokens, the number of publications matching specific staff ASJC fields, the number of publications matching staff ASJC parent fields and, finally, overlap with profile-level ASJC fields. The latter was assessed sequentially based on hierarchical ASJC agreement, exact agreement in specific ASJC fields and agreement in ASJC parent fields. At each step, only the best-matching clusters were retained if at least one cluster showed a positive match. Subsequent criteria were applied to resolve ties. Cases for which no unique cluster could be identified remained unresolved.

If staff ASJC information was available but no cluster satisfied the initial plausibility criteria, predefined cross-field ASJC mappings were considered under more stringent identity requirements. These mappings are documented in the accompanying code repository. In addition to subject-area compatibility and the absence of conflicting reliable gender inferences, at least one Scopus author profile within a cluster had to match the staff member's first full given name, have a current affiliation with the staff member's institution and include at least one publication in which that institution was explicitly listed as an affiliation of the author. All three identity requirements had to be satisfied by the same profile. A cluster was selected only if it was the unique cluster satisfying these criteria.

Regardless of the selection pathway, automatic assignments were rejected if the combined publication span of the selected cluster exceeded 70 years. Only automatically resolved author assignments were retained for subsequent analyses; unresolved cases were excluded without manual adjudication.

To inform the selection of disambiguation parameters, we constructed a reference dataset of Scopus Author ID assignments using an OpenCode research agent based on OpenAI's GPT-6.2 Sol (December 2026). Candidate profiles were assessed using the available bibliometric data, supplemented by queries to Scopus, OpenAlex and ORCID, comparisons of publication content, and information from institutional websites and publicly available curricula vitae. The reference dataset included systematically sampled cases and cases selected to investigate potential disambiguation errors. Only cases for which sufficient and consistent evidence was available to assess the complete set of candidate profiles were eligible for the parameter comparison. We initially examined 20 alternative disambiguation configurations and subsequently compared the shortlisted configurations against reference assignments for a subset of staff records. Configuration selection prioritized exact agreement with the complete reference sets of Scopus Author IDs, with preference given to configurations with fewer incorrectly assigned IDs in the event of a tie. As the reference dataset informed parameter selection, it did not constitute an independent validation dataset.

\begin{table}[htbp]
\centering
\caption{Scoring and classification rules for identifying Scopus Author IDs belonging to the same author}
\label{tab:author_disambiguation_scoring}

\footnotesize
\renewcommand{\arraystretch}{1.15}
\setlength{\tabcolsep}{6pt}

\begin{tabularx}{\textwidth}{
    @{}
    l
    X
    r
    @{}
}
\toprule
\textbf{Evidence} & \textbf{Criterion} & \textbf{Score / rule} \\
\midrule

ORCID
& Exact match / different identifiers
& 100 / $-100$ \\

Surname
& Shortened primary surname, subject to exceptions
& $-3$ \\

Given names
& Shared frequent / infrequent full given-name token / shared frequent single given name with exactly one additional initial on one side
& 3 / 6 / 2 \\

Given-name initials
& Matching single given name and its initial with identical primary surnames / two / more than two shared initials / conflicting initials
& 1 / 5 / 10 / $-10$ \\

Given-name conflicts
& Conflicting full given names with overlapping initials / without overlapping initials / conflicting preferred full given names
& $-3$ / $-15$ / $-15$ \\

Gender
& Opposing reliable gender inferences from given names
& $-100$ \\

Transposed name fields
& Exact transposition of full surname and given-name fields
& 3 \\

Email
& Exact match of normalized email addresses
& 100 \\

Current affiliation
& Shared current Scopus affiliation ID
& 3 \\

Coauthors
& One / two / three or more shared coauthors
& 4 / 7 / 10 \\

Grant
& At least one shared grant identifier
& 10 \\

Publication address
& At least one shared city--country pair derived from publication-linked coauthor affiliations, excluding the two focal authors and shared author-linked addresses
& 1 \\

Subject area (regular)
& Shared specific ASJC field / shared ASJC parent field without a shared specific field
& 3 / 2 \\

Subject area (weighted)
& Overlap between fractional publication-based distributions of specific ASJC fields
& $[0,3]$ \\

Journal
& At least one shared journal or publication source
& 5 \\

Direct citation
& At least one publication assigned to one candidate profile cites a publication assigned to the other
& 10 \\

Bibliographic coupling
& One / two / three / four / five or more shared cited publications
& 2 / 4 / 6 / 8 / 10 \\

Co-citation
& One / two / three / four / five or more shared third-party citing publications
& 2 / 3 / 4 / 5 / 6 \\

Publication span
& Combined profile publication span exceeding 70 years
& Conditional veto \\

\bottomrule
\end{tabularx}

\vspace{2pt}

\begin{minipage}{\textwidth}
\scriptsize
\textit{Notes:}
Criteria and scores separated by slashes correspond in the same order.
The scoring approach was inspired by \citep{Caron2014}.
Frequent given names were defined as those in the upper 5\% of distinct normalized first given-name tokens ranked by frequency, subject to a minimum frequency of ten and including ties at the cutoff.
Evidence scores were summed subject to component-specific restrictions to avoid redundant scoring of name evidence.

Two mutually exclusive approaches were used to assess subject-area overlap.
If either candidate profile had fewer than eight distinct indexed publications, ASJC codes from both profiles and their publications were considered.
A shared specific ASJC field received 3 points; otherwise, a shared parent field received 2 points.
If both profiles had at least eight distinct indexed publications, the score was calculated as
$3 \times \min\left(1,\sum_c \min(p_{1c},p_{2c})\right)$,
where $p_{ic}$ denotes the fractional publication share of specific ASJC field $c$ for candidate profile $i$.
Publications assigned to multiple specific fields contributed fractionally, and all distinct indexed publications were included in the denominator.
No fallback to profile-level or parent-level ASJC codes was applied in the weighted approach.

Subject to the applicable safeguards, candidate pairs were classified as distinct (score below 3), possible same author (score of at least 3 but below the applicable same-author threshold), or same author (score of at least 6 under regular subject-area scoring or at least 8 under weighted subject-area scoring).
The threshold of 8 applied even when the weighted subject-area overlap was zero.

Matches between initials and later full given names, as well as general full given-name conflicts with overlapping initials, could at most be classified as possible same author unless supported by an ORCID match, a shared grant identifier, a direct citation between the candidate profiles, or at least two shared coauthors.
Ordinary initial-to-full-name matches did not require such additional evidence.
Different ORCID identifiers and opposing reliable gender inferences resulted in a distinct classification regardless of the accumulated score.
Pairs with a combined profile publication span exceeding 70 years were classified as distinct unless supported by an ORCID match, a shared grant identifier, or a direct citation between the profiles.

Only pairs classified as the same author were eligible to initiate cluster merges.
Additional safeguards prevented merges involving hard conflicts between cluster members or introducing previously uncovered gaps of more than 26 years between observed publication years.
Where publication-year information was incomplete, temporal compatibility was assessed using pairwise profile publication periods.
\end{minipage}

\end{table}

To account for professors holding appointments at multiple Austrian institutions, co-affiliated professor records were consolidated before estimating academic inbreeding and mobility. Records were merged only when they referred to the same selected Scopus author profile, ensuring that multiple institutional appointments of the same professor were treated as one publication career rather than as separate researchers. This procedure prevents double-counting professors with concurrent or sequential Austrian professorial appointments and allows mobility, co-affiliation, and academic inbreeding to be measured consistently at the professor-career level. When consolidated records differed in their academic title categories, the category with the highest priority was retained, using the following descending order: Full Prof., Ao. Prof., Ass. Prof., FH-Prof., and FH-Ass. Prof.

Academic inbreeding was classified from publication-affiliation histories after author disambiguation and consolidation of professor records. Each professor's historical and disambiguated Scopus IDs were combined to reconstruct their publication history, with affiliation IDs represented using the parent-organization mapping described above. The target institutions were the universities or UAS associated with the professor in the website data and linked to their corresponding Scopus affiliation ID(s). Affiliation at the end of the observed publication history was determined from the professor's most recent publication, considering all affiliations recorded there, including co-affiliations. Following the bibliometric approach of \citet{Machacek2022}, the early-career period comprised the first publication year and the following calendar year, with all affiliations recorded during this period considered.

A professor was classified as academically inbred if at least one target institution appeared among both the early-career affiliations and the affiliations on the most recent publication, and as non-inbred otherwise. We refer to this approach as the early--late affiliation-based classification, which was used in all main analyses. For example, for a professor whose first publication appeared in 2005, the early-career period spans 2005--2006. If affiliation A is a target institution, early-career affiliations (A, B) plus a most recent affiliation of A indicate inbreeding; early-career affiliations (B, C) plus a most recent affiliation of A indicate non-inbreeding. Unlike \citet{Machacek2022}, who restricted their analysis to researchers with publication histories longer than six years, we applied no minimum threshold in the main analysis because the study population was restricted to professorial titleholders (Table~\ref{tab:prof_titles}). As a sensitivity analysis, we repeated the analysis after applying the six-year minimum publication-history threshold used by \citet{Machacek2022}.

This classification identifies professors affiliated with at least one of their target institutions during the first two years of their publication career and again on their most recent publication. It differs from the conventional, PhD-based definition of academic inbreeding and does not distinguish professors who remained continuously affiliated from those who left and later returned (Figure~\ref{fig:processing_workflow}b, Academic inbreeding classification).

We also assessed an alternative classification of academic inbreeding, adapting the country-based approach of \citet{IoannidisBaas2026} to institutions. For each professor, we calculated the share of publications associated with each harmonized parent institution over their publication career. Publications without an identifiable institution or with more than two distinct institutions after affiliation harmonization were excluded from this calculation. We examined three configurations, varying the publication-share threshold (5\%, 10\%, and 20\%) while retaining the requirement of at least two qualifying institutions. For example, with a 10\% threshold, professors were classified as non-inbred if at least two distinct institutions each accounted for more than 10\% of their eligible publications, and as inbred otherwise. Results for all three configurations are reported in Section~S7 of the Supplementary Information.

The primary early--late affiliation-based classification of academic inbreeding was evaluated against a manually coded reference based on the conventional PhD-based definition. Publicly available CVs were retrieved from institutional websites and reviewed to determine the doctoral institution and academic career history of 256 professors. The primary classification and manually coded classifications agreed for 231 professors (90.2\%). Full validation procedures and results, including classification-performance metrics, the confusion matrix, and an analysis of discordant cases, are reported in Section~S2 of the Supplementary Information. A comparison of the three publication-share-based configurations with the manually coded classifications for the overlapping sample of 256 professors is also provided in Section~S7 of the Supplementary Information.

In the final step, publication-level and researcher-level data were combined to build the variables used in the statistical analyses. Citation-impact indicators were aggregated at the professor level, and researcher characteristics were derived from publication, affiliation, and coauthorship histories. The resulting professor-level dataset formed the basis for the statistical analyses (Figure~\ref{fig:processing_workflow}b, Researcher-level indicators).

\subsection{Analytical framework}

The research-performance outcomes and the alternative operationalizations of academic inbreeding are defined in Table~\ref{tab:main_variables}, and the additional covariates in Table~\ref{tab:covariates}. Publication-level citation-impact indicators were normalized by field and publication year and subsequently aggregated to the professor level. Fractional counting was used to account for publications with identical citation counts at the thresholds defining the top 10\%, 5\%, and 1\% \citep{WaltmanSchreiber2013}. Relative citation impact was measured using the mean weighted Hazen percentile rank (mwPR) and the proportions of publications among the top 10\%, 5\%, and 1\% most highly cited publications (PP(top 10\%), PP(top 5\%), and PP(top 1\%)). Absolute research performance was measured by the total number of publications and the corresponding fractional counts of highly cited publications (P(top 10\%), P(top 5\%), and P(top 1\%)). Unlike the citation-impact indicators, the total number of publications was calculated across the complete observed publication history using full counting. Academic inbreeding was the main explanatory variable and was operationalized using either the standard or the publication-share-based classification. Additional covariates captured academic age, academic title, disciplinary composition, first publication year, domestic and international mobility, co-affiliation share, median number of coauthors, coauthor core size, and coauthor majority coverage.

\begin{table}[htbp]
\centering
\caption{Research-performance indicators and operationalization of academic inbreeding}
\label{tab:main_variables}

\footnotesize
\renewcommand{\arraystretch}{1.15}
\setlength{\tabcolsep}{5pt}

\begingroup
\renewcommand{\tabularxcolumn}[1]{m{#1}}

\begin{tabularx}{\textwidth}{
    @{}
    >{\raggedright\arraybackslash}m{0.16\textwidth}
    >{\raggedright\arraybackslash}m{0.30\textwidth}
    >{\raggedright\arraybackslash}X
    @{}
}
\toprule
\textbf{Variable} & \textbf{Calculation} & \textbf{Definition} \\
\midrule

\multicolumn{3}{@{}l}{\textbf{Dependent variables}} \\[3pt]

mwPR
&
\(\displaystyle
mwPR_i =
\frac{1}{P_i}
\sum_{p=1}^{P_i} wPR_{ip}
\)
&
Mean publication-level weighted Hazen percentile rank across a professor's publications.
\\[3pt]

PP(top \(q\%\))
&
\(\displaystyle
PPq_i =
\frac{1}{P_i}
\sum_{p=1}^{P_i} PPq_{ip}
\)
&
Proportion of publications among the field- and year-specific top \(q\%\).
\\[3pt]

Publications
&
\(
N_i^{\mathrm{pub}} = P_i^{\mathrm{all}}
\)
&
Number of publications in the complete observed publication history.
\\[3pt]

P(top \(q\%\))
&
\(\displaystyle
Pq_i =
\sum_{p=1}^{P_i} PPq_{ip}
\)
&
Fractional count of publications among the field- and year-specific top \(q\%\).
\\

\addlinespace[18pt]

\multicolumn{3}{@{}l}{
    \textbf{Main explanatory variable: academic inbreeding}
} \\[3pt]

Standard classification
&
\mbox{\(\displaystyle
IB_i =
\begin{cases}
1, & T_i \cap E_i \neq \emptyset \ \land\\[-1pt]
   & T_i \cap L_i \neq \emptyset,\\
0, & \text{otherwise}
\end{cases}
\)}
&
Equal to one if a target affiliation is observed during the early-career period and on the most recent publication; zero otherwise.
\\

\addlinespace[5pt]

\multicolumn{3}{@{}l}{
    \textit{Share-based classification}
} \\[3pt]

(1) Institutional publication share
&
\(\displaystyle
R_{ij}^{\mathrm{inst}} =
\frac{P_{ij}^{\mathrm{inst}}}{P_i^{\mathrm{elig}}}
\)
&
Proportion of eligible publications of professor \(i\) listing institution \(j\).
\\[3pt]

(2) Institution count
&
\(\displaystyle
M_i(s) =
\left|\left\{
j : R_{ij}^{\mathrm{inst}}>s/100
\right\}\right|
\)
&
Number of distinct institutions accounting for more than \(s\%\) of eligible publications.
\\[3pt]

(3) Inbreeding indicator
&
\mbox{\(\displaystyle
IB_i^{(s,2)} =
\begin{cases}
1, & M_i(s)<2,\\
0, & M_i(s)\geq 2
\end{cases}
\)}
&
Equal to one if fewer than two institutions exceed the specified publication-share threshold; zero otherwise.
\\

\bottomrule
\end{tabularx}

\endgroup

\vspace{2mm}

\begin{minipage}{\textwidth}
\scriptsize
\textit{Notes.}
\(i\) indexes professors, \(p\) publications, and \(j\) institutions.
\(P_i^{\mathrm{all}}\) denotes the total number of observed publications and \(P_i\) the number with available citation-impact indicators.
\(q\in\{10,5,1\}\) specifies the top citation percentile threshold.
\(wPR_{ip}\) denotes the weighted Hazen percentile rank of publication \(p\), and \(PPq_{ip}\) its fractional top-\(q\%\) indicator.
Citation-impact indicators are field- and publication-year normalized, calculated for publications from 1996 to 2023, and follow \citet{BornmannWilliams2020}.
mwPR and PP(top \(q\%\)) measure relative citation impact; Publications and P(top \(q\%\)) measure absolute publication output.

For the standard classification, \(T_i\) denotes the Scopus affiliation IDs associated with the professor's university or UAS in the staff data, \(E_i\) the affiliations observed in the first publication year and the following calendar year, and \(L_i\) the affiliations observed on the most recent publication.

For the share-based classification, \(P_i^{\mathrm{elig}}\) denotes the number of distinct publications with one or two of the professor's institutional affiliations after harmonization to parent organizations; \(P_{ij}^{\mathrm{inst}}\) counts those listing institution \(j\).
Each eligible publication contributes once to the denominator and once to each associated institution's numerator; institutional publication shares may therefore sum to more than one.
\(s\in\{5,10,20\}\) corresponds to Share$_{5,2}$, Share$_{10,2}$, and Share$_{20,2}$, respectively.
If \(P_i^{\mathrm{elig}}=0\), institutional publication shares are undefined and \(M_i(s)=0\).
The first two steps are intermediate calculations; only the resulting binary indicator is included in the regression models.
The standard and share-based classifications are used alternatively.
\end{minipage}

\end{table}
\begin{table}[htbp]
\centering
\caption{Covariates used in the regression analyses}
\label{tab:covariates}

\footnotesize
\renewcommand{\arraystretch}{1.15}
\setlength{\tabcolsep}{5pt}

\begingroup
\renewcommand{\tabularxcolumn}[1]{m{#1}}

\begin{tabularx}{\textwidth}{
    @{}
    >{\raggedright\arraybackslash}m{0.16\textwidth}
    >{\raggedright\arraybackslash}m{0.30\textwidth}
    >{\raggedright\arraybackslash}X
    @{}
}
\toprule
\textbf{Variable} & \textbf{Calculation} & \textbf{Definition} \\
\midrule

Academic age
&
\(
A_i =
Y_i^{\mathrm{last}} -
Y_i^{\mathrm{first}}
\)
&
Number of years between the first and last observed publication.
\\[3pt]

Academic title
&
Categorical
&
Full Prof., Ao.\ Prof., Ass.\ Prof., FH-Prof., or FH-Ass.\ Prof.
\\[3pt]

Co-affiliation share
&
\(\displaystyle
R_i^{\mathrm{coaff}} =
\frac{1}{P_i^{\mathrm{all}}}
\sum_{p=1}^{P_i^{\mathrm{all}}} C_{ip}
\)
&
Proportion of publications on which the professor lists more than one institutional affiliation.
\\[3pt]

Median coauthors
&
\(\displaystyle
\widetilde{C}_i =
\operatorname{median}_{p}
\left(C_{ip}^{\mathrm{auth}}\right)
\)
&
Median number of coauthors per publication across the complete observed publication history.
\\[3pt]

Coauthor core size (\(>50\%\))
&
\(\displaystyle
\begin{aligned}
N_i^{\mathrm{core}} &=
\min\left\{k:
U_i(k)>\frac{P_i^{\mathrm{all}}}{2}
\right\}
\\
&\text{if attainable; otherwise }0.
\end{aligned}
\)
&
Number of the most frequent coauthors required to collectively cover more than half of the professor's publications, following a fixed ranking by publication frequency.
\\[3pt]

Coauthor majority coverage
&
\mbox{\(\displaystyle
D_i^{\mathrm{core}} =
\begin{cases}
1, & N_i^{\mathrm{core}}>0,\\
0, & N_i^{\mathrm{core}}=0
\end{cases}
\)}
&
Equal to one if the professor's coauthors collectively cover more than half of all publications; zero otherwise.
\\[3pt]

ASJC field share
&
\(\displaystyle
S_{if} =
\frac{1}{P_i^F}
\sum_{p=1}^{P_i^F}
\frac{I_{ipf}}{K_{ip}}
\)
&
Fractional share of classified publications assigned to ASJC major field \(f\).
\\[3pt]

Domestic mobility share
&
\(\displaystyle
R_i^{\mathrm{dom}} =
\frac{N_i^{\mathrm{away,dom}}}{A_i+1}
\)
&
Proportion of calendar years in the observed publication history with at least one away publication listing an Austrian affiliation and no known foreign affiliation.
\\[3pt]

International mobility share
&
\(\displaystyle
R_i^{\mathrm{int}} =
\frac{N_i^{\mathrm{away,int}}}{A_i+1}
\)
&
Proportion of calendar years in the observed publication history with at least one away publication listing a non-Austrian affiliation.
\\[3pt]

First publication year
&
\(
Y_i^{\mathrm{first}}
\)
&
Year of the first observed research publication.
\\

\bottomrule
\end{tabularx}

\endgroup

\vspace{2mm}

\begin{minipage}{\textwidth}
\scriptsize
\textit{Notes.}
\(i\) indexes professors, \(p\) publications, and \(f\) the 27 ASJC major fields.
\(P_i^{\mathrm{all}}\) denotes the total number of publications in the complete observed publication history.
\(Y_i^{\mathrm{first}}\) and \(Y_i^{\mathrm{last}}\) denote the first and last observed publication years, respectively.

For the co-affiliation measure, \(C_{ip}\) equals one if professor \(i\) lists at least two distinct institutional affiliations on publication \(p\), and zero otherwise.
Affiliations are evaluated at the author level after harmonization to parent organizations and removal of duplicates.
\(C_{ip}^{\mathrm{auth}}\) denotes the number of coauthors of professor \(i\) on publication \(p\).
The median is calculated across all \(P_i^{\mathrm{all}}\) publications.

For the coauthor core measures, coauthors are ranked in descending order of the number of publications shared with the professor, with ties resolved deterministically based on Scopus Author IDs.
\(U_i(k)\) denotes the number of distinct publications involving at least one of the first \(k\) coauthors in this fixed ranking.
Publications involving multiple selected coauthors are counted only once.
Both measures include single-authored publications and publications without available citation-impact indicators in the publication base.
A core size of zero indicates that majority coverage is unattainable.

For field composition, \(P_i^F\) denotes the number of publications with at least one ASJC field assignment,
\(I_{ipf}\) equals one if publication \(p\) is assigned to major field \(f\), and zero otherwise,
and \(K_{ip}\) denotes the number of distinct ASJC major fields assigned to publication \(p\).
Multiple subcategories within the same major field are collapsed before fractional allocation, such that field shares sum to one for each professor with classified publications.

For the mobility measures, home institutions are defined as the institutions associated with the professor in the staff data.
An away publication is one on which none of the professor's own affiliations corresponds to a home institution.
Away publications without known country information contribute to neither measure.
\(N_i^{\mathrm{away,dom}}\) and \(N_i^{\mathrm{away,int}}\) denote the numbers of distinct calendar years with publication-based evidence of domestic and international mobility, respectively.
Domestic and international mobility years are counted separately, allowing a calendar year to contribute to both measures, irrespective of other publications listing a home affiliation in that year.
The denominator \(A_i+1\) represents the total number of calendar years between the first and last observed publication years, inclusive.
Years without publications are included in the denominator, but mobility status is not interpolated for these years.
Both mobility shares range from zero to one and capture publication-based evidence of mobility rather than the actual duration of employment or research stays at other institutions.
\end{minipage}

\end{table}

\begin{figure}[htbp]
\centering
\includegraphics[width=\textwidth]{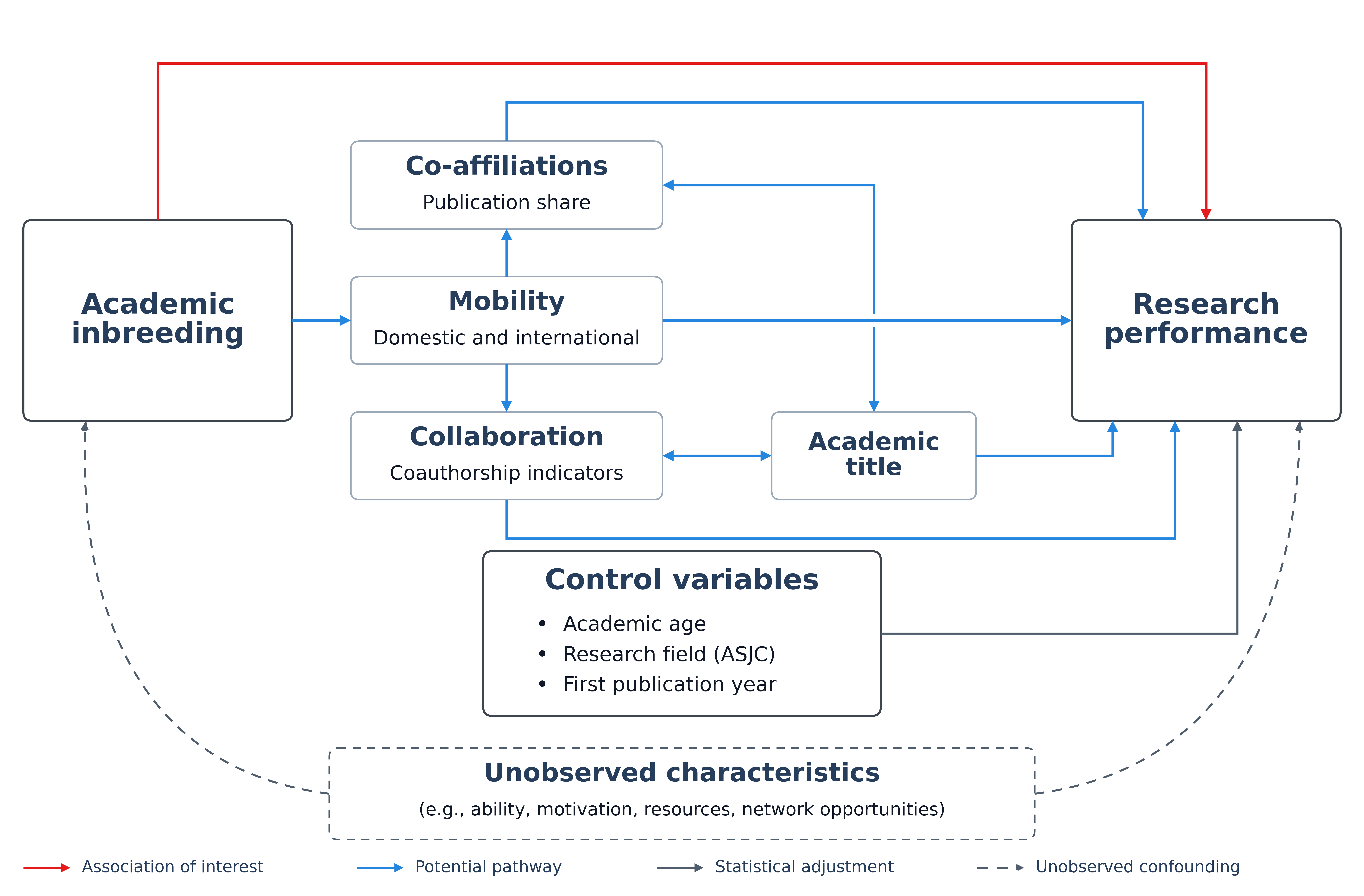}
\caption{Conceptual framework for the association between academic inbreeding and research performance. The red arrow denotes the association of interest, and blue arrows indicate hypothesized pathways involving mobility, co-affiliations, collaboration, and academic title. Double-headed arrows indicate potentially reciprocal relationships. Academic age, research field, and first publication year are included as adjustment variables. Solid grey arrows denote statistical adjustment, and dashed grey arrows indicate potential confounding by unobserved characteristics.}
\label{fig:dag}
\end{figure}

The statistical analyses examined the associations of academic inbreeding with research performance. Figure~\ref{fig:dag} presents the conceptual framework underlying the analyses. Academic age, research field, and first publication year were included as adjustment variables to account for differences in career stage, disciplinary context, and academic cohort. Mobility, co-affiliations, collaboration, and academic title were considered potential pathways linking academic inbreeding to research performance. Academic inbreeding may influence mobility, which may, in turn, shape opportunities for co-affiliations and collaboration. Both co-affiliations and collaboration may influence academic advancement and may themselves be influenced by academic title. Each of these characteristics may also be independently associated with research performance. The framework further acknowledges the potential role of unobserved characteristics that may influence both academic inbreeding and research performance. These relationships are hypothesized rather than empirically established, and the statistical analyses were not intended to identify causal effects.

\subsection{Regression analysis}

We examined the association between academic inbreeding and research performance using multivariable regression models for eight professor-level outcomes defined in Table~\ref{tab:main_variables}. These comprised four relative citation-impact indicators (mwPR, PP(top 10\%), PP(top 5\%), and PP(top 1\%)), three fractional counts of highly cited publications (P(top 10\%), P(top 5\%), and P(top 1\%)), and total publication output. The explanatory variables comprised academic inbreeding and the covariates defined in Table~\ref{tab:covariates}. The relative citation-impact indicators and fractional counts of highly cited publications were analyzed using ordinary least squares (OLS) regression with HC3 heteroskedasticity-robust standard errors. For professor \(i\), the linear regression model was specified as

\begin{equation}
Y_i = \alpha + \beta_{\mathrm{IB}} IB_i + \sum_{k=1}^{K} \beta_k X_{ik} + \varepsilon_i ,
\label{eq:regression_model}
\end{equation}

where \(Y_i\) denotes the respective citation-impact indicator, \(IB_i\) is a binary indicator of academic inbreeding, and \(X_{ik}\) represents explanatory variable \(k\) for professor \(i\). The coefficient \(\beta_{\mathrm{IB}}\) represents the adjusted difference in the expected outcome between inbred and non-inbred professors, conditional on the included explanatory variables. The intercept is denoted by \(\alpha\), and \(\varepsilon_i\) represents the error term. The explanatory variables and their number (\(K\)) vary across model specifications.

Total publication output was analyzed using negative binomial regression with a logarithmic link function to account for overdispersion in publication counts. The model included the same explanatory variables as the corresponding OLS specifications. To facilitate interpretation, we report average marginal effects (AMEs), expressing the association between academic inbreeding and expected publication output as the average difference in predicted publication counts between inbred and non-inbred professors. Standard errors for the AMEs were calculated using the delta method based on the heteroskedasticity-robust sandwich covariance (HC0-type) matrix.

Several research-performance indicators and covariates exhibited skewed distributions, as suggested by the asymmetry of the quartiles around the median (Table~\ref{tab:descriptive_statistics}). To compress the upper range of these distributions, we applied a base-10 logarithmic transformation, $\log_{10}(1+x)$, to six of the eight outcomes: the three PP indicators and the three P indicators. The PP indicators were expressed as proportions between zero and one and the P indicators as fractional counts before transformation. The mwPR and total publication count were not transformed. Among the covariates, the same transformation was applied to co-affiliation share, median number of coauthors per publication, and coauthor core size. Co-affiliation share was expressed as a proportion before transformation, whereas domestic and international mobility shares were included without logarithmic transformation. The addition of one allowed observations with zero values to be retained.

We estimated ten model specifications to examine how the association between academic inbreeding and research performance varied with the inclusion of additional explanatory variables. The most comprehensive specification included academic inbreeding, academic age, academic title, domestic and international mobility shares, co-affiliation share, median number of coauthors per publication, coauthor core size, coauthor majority coverage, first publication year, and research-field composition. Research-field composition was represented by fractional publication shares across 27 ASJC major fields. Because these shares sum to one for each professor, Medicine, the field with the largest overall publication share, was omitted as the reference category. Model fit was assessed using the Akaike information criterion (AIC) and Bayesian information criterion (BIC), with lower values indicating better relative fit among models estimated for the same outcome using comparable likelihood specifications. Complete regression results for all ten specifications, including AIC and BIC values, are provided in Section~S3 of the Supplementary Information.

Given the multiplicity of the analyses, we used a more stringent threshold for statistical significance. Following \citet{Benjamin2018}, we considered results with $p < 0.005$ statistically significant and those with $0.005 \leq p < 0.05$ suggestive. These thresholds were applied consistently throughout the study and do not constitute a formal adjustment for multiple testing.

We conducted two sensitivity analyses to assess whether differences in publication-history coverage influenced the results. First, following \citet{Machacek2022}, we restricted the sample to professors with at least six years of observed publication history, reducing the influence of researchers whose performance indicators were based on relatively short publication records. Second, we restricted the sample to professors whose first publication with an available citation-impact indicator appeared in 1996 or later, thereby examining the sensitivity of the results to the temporal coverage of citation-impact data. The corresponding results are reported in Sections~S4 and~S5 of the Supplementary Information.

We further assessed the robustness of the results using alternative estimation methods suited to the distributional characteristics of the research-performance indicators, including bounded outcomes, right-skewed publication counts, and potentially influential observations. Huber robust regression \citep{Huber1964} was applied to the four relative citation-impact indicators (mwPR, PP(top 10\%), PP(top 5\%), and PP(top 1\%)) to reduce the influence of observations with large residuals. Because Huber regression downweights large residuals, its estimates may differ from the conditional mean associations estimated by OLS, particularly for outcomes with a high proportion of zeros. For the relative citation-impact indicators, we additionally estimated fractional logit models \citep{PapkeWooldridge1996} to account for their bounded outcome scales. The mwPR indicator was rescaled from 0--100 to 0--1, whereas the PP indicators were already expressed as proportions between zero and one. Poisson pseudo-maximum likelihood (PPML) regression \citep{SantosSilvaTenreyro2006} was applied to all four absolute research-performance indicators (Publications, P(top 10\%), P(top 5\%), and P(top 1\%)). PPML accommodates nonnegative outcomes, including fractionally counted highly cited publications, without requiring integer values. For total publication output, PPML provided an alternative to the primary negative binomial model. For the fractional logit and PPML models, we report AMEs in the original reporting units: percentile points for mwPR, percentage points for the PP indicators, and publication-count units for the absolute indicators. Standard errors for the AMEs were calculated using the delta method based on the heteroskedasticity-robust sandwich covariance (HC0-type) matrix. All alternative models used the same explanatory variables and analytical samples as their corresponding primary models. Detailed results, including differences between estimators, are provided in Section~S6 of the Supplementary Information.

\subsection{Statistical matching}

As a robustness check, the regression analysis was complemented with statistical matching and weighting. These methods balance observed characteristics between comparison groups before comparing outcomes, providing an alternative approach to statistical adjustment \citep{BittmannTeklesBornmann2021}. Here, they were used to examine whether the association between academic inbreeding and citation impact persisted when inbred professors were compared with non-inbred professors with similar observed characteristics.

Consistent with the control variables specified in Figure~\ref{fig:dag}, matching balanced academic age, academic title, first publication year, and research-field composition. Field composition was measured, as in the regression analyses, using fractional publication shares, but here across five broad ASJC areas: Physical Sciences, Life Sciences, Health Sciences, Social Sciences and Humanities, and Multidisciplinary. We used these broad areas rather than the 27 ASJC major fields included in the regression models to reduce the dimensionality of the balancing problem and preserve common support. Because the five shares sum to one for each professor, Physical Sciences was omitted from the matching covariate set to avoid perfect collinearity and served as the reference category in the propensity-score models. Balance diagnostics nevertheless included all five areas.

We applied four matching and weighting approaches: propensity-score matching (PSM), inverse-probability-of-treatment weighting (IPTW), coarsened exact matching (CEM), and entropy balancing (EB). All analyses targeted the average treatment effect on the treated (ATT), defined here as the adjusted difference in citation impact between academically inbred and comparable non-inbred professors for the population of academically inbred professors.

For PSM and IPTW, propensity scores were estimated using logistic regression with the balancing variables \citep{RosenbaumRubin1983,AustinStuart2015}. PSM used greedy 1:1 nearest-neighbor matching without replacement. IPTW used ATT weights, assigning a weight of one to inbred professors and \(p/(1-p)\) to non-inbred professors, where \(p\) denotes the estimated propensity score. CEM matched professors exactly on categorical covariates and within predefined intervals for continuous covariates \citep{IacusKingPorro2012}. The coarsening cutpoints and matching implementation are provided in the accompanying analysis code. EB reweighted the non-inbred group so that covariate means matched those of the inbred group \citep{Hainmueller2012}.

Covariate balance was assessed using absolute standardized mean differences (SMDs), with values below 0.10 considered to indicate adequate balance \citep{AustinStuart2015}. After matching or weighting, the ATT for each citation-impact outcome was estimated using weighted linear regression with academic inbreeding as the sole predictor and heteroskedasticity-robust HC3 standard errors. PSM used the matched sample with unit weights, whereas IPTW, CEM, and EB used their method-specific weights.

\section{Results}
\label{sec:results}

\subsection{Academic inbreeding and research performance}

Of the 11,753 staff records classified as professorial based on their title information, 3,297 had no candidate Scopus author profile, while 8,456 had at least one. Of the records with candidates, 7,991 received an automatic profile assignment, while 465 could not be automatically disambiguated and were excluded from subsequent analyses. For some individuals, the institutional websites provided limited information on their academic role or organizational unit, preventing the assignment of ASJC fields and limiting the evidence available for author disambiguation. Consolidation of multiple staff records referring to the same professor, primarily due to institutional co-affiliations, reduced the sample to 7,858 distinct profiles. Of these, 85 were excluded because Scopus Author IDs had been assigned to more than one professor, and one was excluded because the publication history exceeded the 70-year limit. A further 203 had no eligible publications with available citation-impact data within the observation period. The final regression sample comprised 7,569 professors.

Within this sample, 3,688 (48.7\%) were classified as non-inbred and 3,881 (51.3\%) as academically inbred (Table~\ref{tab:descriptive_statistics}). All descriptive statistics are reported on the original, untransformed scales. Non-inbred professors had higher median values across all four relative citation-impact indicators. The median mean weighted Hazen percentile rank (mwPR) was 59.2 among non-inbred professors and 55.1 among inbred professors. The median proportions of publications among the top 10\%, 5\%, and 1\% most highly cited publications were 13.4\%, 6.0\%, and 0.1\% among non-inbred professors, compared with 9.1\%, 3.3\%, and 0.0\% among inbred professors, respectively. Maximum values of 100\% for PP(top 10\%) and PP(top 5\%) were observed for professors represented by a single eligible publication that belonged to the respective highly cited class.

Non-inbred professors also had higher median values for three of the four absolute publication-output indicators. They had a median of 57 publications compared with 39 among inbred professors. The corresponding median fractional counts of publications among the top 10\% and 5\% most highly cited publications were 6.4 and 2.9 among non-inbred professors, compared with 3.0 and 1.0 among inbred professors, respectively. For P(top 1\%), the median was 0.0 in both groups, whereas the 75th percentile was higher among non-inbred professors (1.7 versus 1.0).

Non-inbred professors had a higher median academic age (23 versus 21 years), and a larger proportion held the title of full professor (55.7\% versus 36.9\%). They also had a higher median co-affiliation share (4.2\% versus 0.0\%). The median of the professor-level median number of coauthors was 3.0 in both groups, although the 25th and 75th percentiles were higher among non-inbred professors (2.0 and 5.5 versus 1.0 and 5.0, respectively). Non-inbred professors had a larger median coauthor core size (3 versus 2). Coauthor majority coverage was attainable for 91.2\% of non-inbred professors and 84.9\% of inbred professors.

Non-inbred professors had higher levels of both domestic and international mobility. The median numbers of years of domestic and international mobility were 2 and 4 among non-inbred professors, respectively, compared with 0 for both indicators among inbred professors. These differences persisted when mobility was expressed relative to the length of the observed publication history. Median domestic and international mobility shares were 7.3\% and 19.4\% among non-inbred professors, respectively, compared with 0.0\% for both indicators among inbred professors. The difference was particularly pronounced for international mobility: the 25th and 75th percentiles of the international mobility share were 4.2\% and 44.7\% among non-inbred professors, compared with 0.0\% and 5.7\% among inbred professors, respectively. Median first publication years differed by only one year (2002 versus 2003). The earliest first publication years, 1957 among non-inbred professors and 1955 among inbred professors, correspond to emeritus professors with long publication histories.

\begin{table}[htbp]
\centering
\caption{Descriptive statistics of the professor-level analytical sample by academic inbreeding status (\(n=7{,}569\))}
\label{tab:descriptive_statistics}

\footnotesize
\renewcommand{\arraystretch}{1.15}
\setlength{\tabcolsep}{2.6pt}

\begin{tabularx}{\textwidth}{
    @{}
    >{\raggedright\arraybackslash}X
    *{5}{l}
    @{\hspace{13pt}}
    *{5}{l}
    @{}
}
\toprule
\textbf{Variable}
& \multicolumn{5}{c@{\hspace{12pt}}}{\textbf{Non-inbred}}
& \multicolumn{5}{c}{\textbf{Inbred}} \\

\cmidrule(lr){2-6}
\cmidrule(lr){7-11}

& \textbf{P25} & \textbf{P50} & \textbf{P75} & \textbf{Min} & \textbf{Max}
& \textbf{P25} & \textbf{P50} & \textbf{P75} & \textbf{Min} & \textbf{Max} \\

\midrule

Professors, \(n\)
& \multicolumn{5}{l@{\hspace{12pt}}}{3,688}
& \multicolumn{5}{l}{3,881} \\

\addlinespace[4pt]
\multicolumn{11}{@{}l}{\textbf{Relative citation-impact indicators}} \\[2pt]

mwPR
& 51.4 & 59.2 & 65.9 & 3.2 & 97.3
& 45.1 & 55.1 & 62.8 & 2.6 & 98.4 \\[3pt]

PP(top 10\%) (\%)
& 6.7 & 13.4 & 21.7 & 0.0 & 100.0
& 0.1 & 9.1 & 17.5 & 0.0 & 100.0 \\[3pt]

PP(top 5\%) (\%)
& 1.7 & 6.0 & 11.6 & 0.0 & 100.0
& 0.0 & 3.3 & 8.4 & 0.0 & 100.0 \\[3pt]

PP(top 1\%) (\%)
& 0.0 & 0.1 & 2.4 & 0.0 & 50.0
& 0.0 & 0.0 & 1.3 & 0.0 & 31.2 \\

\addlinespace[4pt]
\multicolumn{11}{@{}l}{\textbf{Absolute publication-output indicators}} \\[2pt]

Publications
& 25 & 57 & 115 & 1 & 2122
& 10 & 39 & 91 & 1 & 982 \\[3pt]

P(top 10\%)
& 1.7 & 6.4 & 16.6 & 0.0 & 485.6
& 0.0 & 3.0 & 10.0 & 0.0 & 285.4 \\[3pt]

P(top 5\%)
& 0.5 & 2.9 & 8.5 & 0.0 & 290.8
& 0.0 & 1.0 & 5.0 & 0.0 & 182.7 \\[3pt]

P(top 1\%)
& 0.0 & 0.0 & 1.7 & 0.0 & 81.5
& 0.0 & 0.0 & 1.0 & 0.0 & 80.9 \\

\addlinespace[4pt]
\multicolumn{11}{@{}l}{\textbf{Covariates}} \\[2pt]

Academic age (years)
& 16 & 23 & 31 & 0 & 63
& 12 & 21 & 31 & 0 & 67 \\[3pt]

Co-affiliation share (\%)
& 0.0 & 4.2 & 14.3 & 0.0 & 92.6
& 0.0 & 0.0 & 4.4 & 0.0 & 100.0 \\[3pt]

Median coauthors
& 2.0 & 3.0 & 5.5 & 0.0 & 99.0
& 1.0 & 3.0 & 5.0 & 0.0 & 99.0 \\[3pt]

Coauthor core size ($>50\%$)
& 1 & 3 & 5 & 0 & 93
& 1 & 2 & 4 & 0 & 87 \\[3pt]

Domestic mobility (years)
& 0 & 2 & 7 & 0 & 52
& 0 & 0 & 2 & 0 & 42 \\[3pt]

International mobility (years)
& 1 & 4 & 10 & 0 & 53
& 0 & 0 & 1 & 0 & 36 \\[3pt]

Domestic mobility share (\%)
& 0.0 & 7.3 & 27.8 & 0.0 & 100.0
& 0.0 & 0.0 & 9.1 & 0.0 & 100.0 \\[3pt]

International mobility share (\%)
& 4.2 & 19.4 & 44.7 & 0.0 & 100.0
& 0.0 & 0.0 & 5.7 & 0.0 & 88.0 \\[3pt]

First publication year
& 1993 & 2002 & 2009 & 1957 & 2025
& 1993 & 2003 & 2011 & 1955 & 2026 \\

\addlinespace[4pt]

Coauthor majority coverage, \(n\) (\%)
& \multicolumn{5}{l@{\hspace{12pt}}}{3,365 (91.2)}
& \multicolumn{5}{l}{3,294 (84.9)} \\

\addlinespace[4pt]

Academic title, \(n\) (\%)
& \multicolumn{5}{l@{\hspace{12pt}}}{}
& \multicolumn{5}{l}{} \\[2pt]

\quad Full Prof.
& \multicolumn{5}{l@{\hspace{12pt}}}{2,055 (55.7)}
& \multicolumn{5}{l}{1,434 (36.9)} \\

\quad Ao.\ Prof.
& \multicolumn{5}{l@{\hspace{12pt}}}{993 (26.9)}
& \multicolumn{5}{l}{1,781 (45.9)} \\

\quad Ass.\ Prof.
& \multicolumn{5}{l@{\hspace{12pt}}}{338 (9.2)}
& \multicolumn{5}{l}{384 (9.9)} \\

\quad FH-Prof.
& \multicolumn{5}{l@{\hspace{12pt}}}{292 (7.9)}
& \multicolumn{5}{l}{259 (6.7)} \\

\quad FH-Ass.\ Prof.
& \multicolumn{5}{l@{\hspace{12pt}}}{10 (0.3)}
& \multicolumn{5}{l}{23 (0.6)} \\

\bottomrule
\end{tabularx}

\vspace{2mm}

\begin{minipage}{\textwidth}
\footnotesize
\textit{Notes.}
Numerical variables are summarized by the 25th percentile (P25), 50th percentile (P50; median), 75th percentile (P75), minimum, and maximum; categorical variables are summarized by counts and percentages.
The mean weighted Hazen percentile rank (mwPR) is reported in percentile points.
PP(top 10\%), PP(top 5\%), PP(top 1\%), the co-affiliation share, and the domestic and international mobility shares are reported as percentages.
Publications denotes the total number of publications in the complete observed publication history.
All citation-impact indicators are based on publications with available citation-impact data (1996--2023).
P(top 10\%), P(top 5\%), and P(top 1\%) are fractional counts obtained by summing the corresponding publication-level fractional indicators.
A coauthor core size of zero indicates that majority coverage is unattainable.
Coauthor majority coverage is reported as the count and percentage of professors for whom majority coverage is attainable, among those with a nonmissing indicator in each group.
Full Prof. is the reference category for academic title; academic-title abbreviations are defined in Table~1.
Definitions and calculations of the dependent variables and academic inbreeding are provided in Table~3, and those of the additional covariates in Table~4.
\end{minipage}

\end{table}

\begin{figure}[htbp]
\centering
\includegraphics[width=\textwidth]{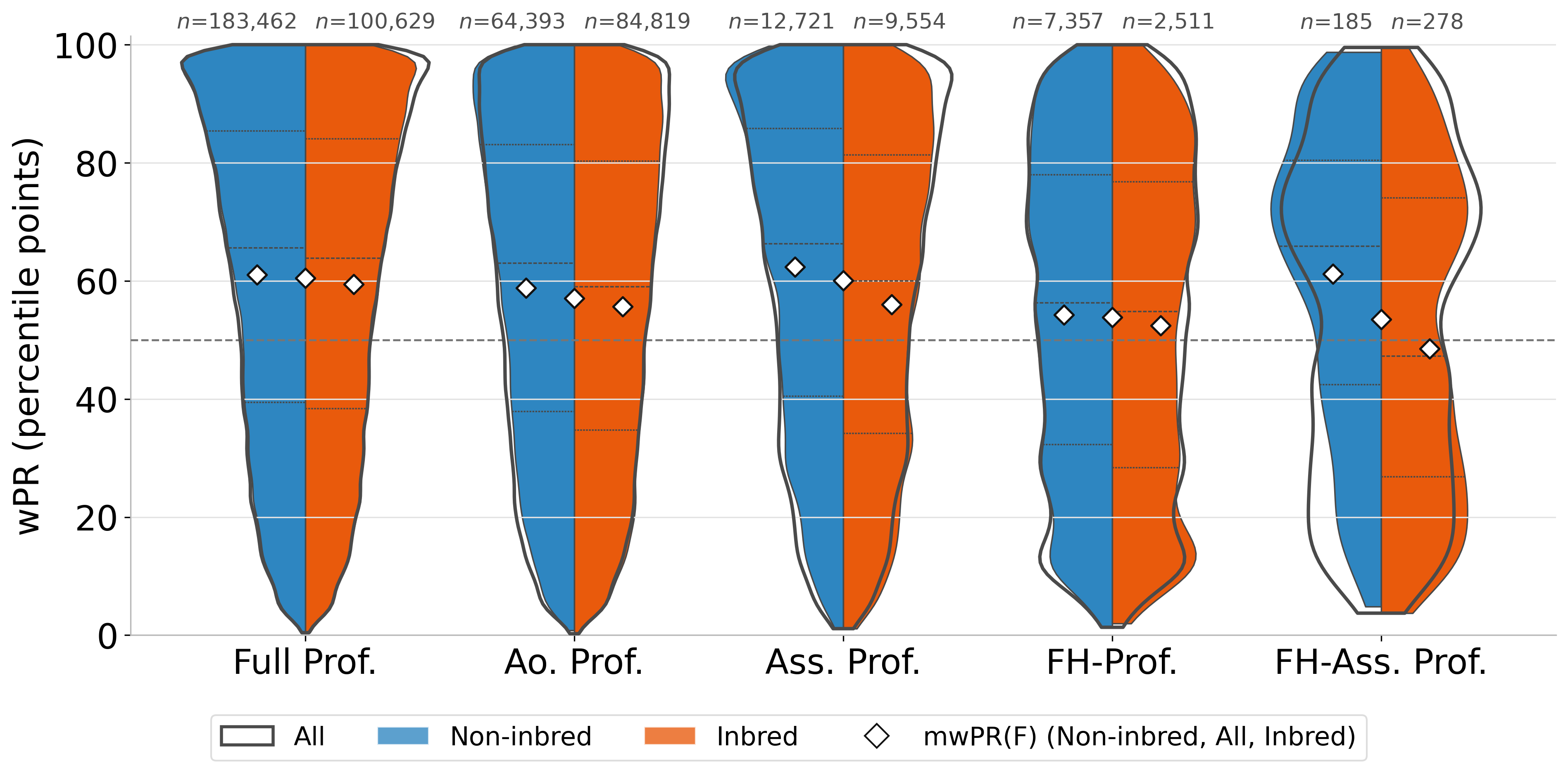}
\caption{Publication-level distributions of weighted percentile ranks (wPR) by academic title and inbreeding status, 1996--2023. The blue and orange halves show the distributions of publications linked to non-inbred and academically inbred professors, respectively, and the outlines show the combined distributions. A publication linked to more than one professor is counted once for each professor and may therefore contribute to more than one academic-title category. Dotted lines indicate the 25th, 50th, and 75th percentiles. Diamonds indicate the mean weighted percentile rank (\(\mathrm{mwPR}(F)\)) for each academic-title and inbreeding group, calculated following \citet{BornmannWilliams2020}. When a publication is linked to professors in more than one academic-title category, its wPR is fractionally allocated across the corresponding categories when calculating \(\mathrm{mwPR}(F)\). Unlike the professor-level mwPR used in the regression analyses, \(\mathrm{mwPR}(F)\) is calculated at the publication level for each academic-title and inbreeding group. The dashed horizontal line marks the reference value of 50, and \(n\) denotes the number of professor--publication pairs. Academic-title abbreviations are defined in Table~\ref{tab:prof_titles}.}
\label{fig:professor_title_inbreeding_violin}
\end{figure}

Figure~\ref{fig:professor_title_inbreeding_violin} presents the distribution of publication-level wPR by professorial title and academic-inbreeding status. Diamonds in the figure indicate the corresponding mean weighted percentile rank, \(\mathrm{mwPR}(F)\), calculated following \citet{BornmannWilliams2020}. The distributions are broad and overlap substantially across professorial titles and inbreeding groups. Full Prof., Ao.\ Prof., and Ass.\ Prof.\ show greater density at higher wPR values than FH-Prof., whose distribution extends more strongly toward lower values. Within each professorial title, the distributions of inbred and non-inbred professors also overlap substantially, but \(\mathrm{mwPR}(F)\) is consistently lower for inbred professors. The difference is relatively small for Full Prof., Ao.\ Prof., and FH-Prof., whereas it is more pronounced for Ass.\ Prof. For Ass.\ Prof., the inbred distribution also shows less density at the highest wPR values. The difference in \(\mathrm{mwPR}(F)\) is also pronounced for FH-Ass.\ Prof.; however, results for this title should be interpreted cautiously because of the small number of professor--publication pairs.

Table~\ref{tab:research_performance_m9} presents the associations between academic inbreeding and the four relative citation-impact outcomes in the fully adjusted regression models. After adjustment for academic age, academic title, domestic and international mobility shares, log-transformed co-affiliation share, median number of coauthors and coauthor core size, coauthor majority coverage, ASJC field composition, and first publication year, academic inbreeding was associated with a 0.48 percentile point lower mwPR ($p=0.1321$). The estimated association with log-transformed PP(top 10\%) was close to zero ($\beta=-0.0001$, $p=0.9523$), whereas the estimated coefficients for log-transformed PP(top 5\%) and PP(top 1\%) were positive ($\beta=0.0011$, $p=0.1921$ and $\beta=0.0008$, $p=0.0166$, respectively). None of the four associations was statistically significant, although there was suggestive evidence of a positive association between academic inbreeding and PP(top 1\%).

Several other variables were positively associated with relative citation impact. International mobility share showed statistically significant positive associations across all four outcomes, with coefficients of 9.29 for mwPR and 0.0360, 0.0239, and 0.0091 for the log-transformed PP(top 10\%), PP(top 5\%), and PP(top 1\%), respectively (all $p<0.0001$). The corresponding coefficients for domestic mobility share were consistently smaller (4.02, 0.0132, 0.0088, and 0.0032, respectively), although all four associations were also statistically significant (all $p<0.0001$).

The log-transformed co-affiliation share was positively associated with all four relative citation-impact outcomes, with coefficients of 13.57 for mwPR and 0.0519, 0.0422, and 0.0109 for the log-transformed PP(top 10\%), PP(top 5\%), and PP(top 1\%), respectively (all $p<0.005$). The log-transformed median number of coauthors was also positively associated with all four outcomes, with corresponding coefficients of 15.62, 0.0479, 0.0334, and 0.0094 (all $p<0.0001$).

Coauthor core size was coded as zero when majority coverage was unattainable, and a binary indicator was included to distinguish these professors from those with attainable majority coverage. Among professors with attainable majority coverage, there was suggestive evidence of positive associations between log-transformed coauthor core size and all four relative citation-impact outcomes, with coefficients of 1.19 for mwPR and 0.0052, 0.0042, and 0.0015 for the log-transformed PP(top 10\%), PP(top 5\%), and PP(top 1\%), respectively ($p=0.0497$, $p=0.0126$, $p=0.0067$, and $p=0.0131$, respectively). The majority-coverage indicator had a positive coefficient for mwPR and negative coefficients for all three PP indicators, with suggestive evidence of a negative association only for PP(top 1\%) ($\beta=-0.0019$, $p=0.0191$). Because coauthor core size is zero by definition when majority coverage is unattainable and positive otherwise, the coefficient of the majority-coverage indicator should not be interpreted as a comparison between professors with the same observed coauthor core size.

Relative citation impact also varied by academic title. Compared with Full Prof., Ao.\ Prof.\ had lower estimated values across all four outcomes, with statistically significant negative associations for the log-transformed PP(top 5\%) and PP(top 1\%) ($p=0.0003$ and $p=0.0020$, respectively) and suggestive evidence of a negative association for PP(top 10\%) ($p=0.0183$). FH-Prof.\ showed larger negative coefficients, with mwPR 4.81 percentile points lower and coefficients of $-0.0161$, $-0.0111$, and $-0.0024$ for the log-transformed PP(top 10\%), PP(top 5\%), and PP(top 1\%), respectively (all $p<0.0001$). The estimated differences between Ass.\ Prof.\ and Full Prof.\ were negative across all four outcomes but reached neither the statistical significance threshold nor the threshold for suggestive evidence. The same pattern was observed for FH-Ass.\ Prof. However, the findings for FH-Ass.\ Prof.\ should be interpreted cautiously given their small number in the analytical sample ($n=33$).

\begin{table}[htbp]
\centering
\caption{Association between academic inbreeding and relative citation impact (\(n=7{,}569\))}
\label{tab:research_performance_m9}

\renewcommand{\arraystretch}{1.15}
\setlength{\tabcolsep}{5.5pt}

\resizebox{\textwidth}{!}{%
\begin{tabular}{
@{}
l
S[table-format=-1.2]
S[table-format=1.2]
S[table-format=1.4,table-space-text-post={\textsuperscript{**}}]
S[table-format=-1.4]
S[table-format=1.4]
S[table-format=1.4,table-space-text-post={\textsuperscript{**}}]
S[table-format=-1.4]
S[table-format=1.4]
S[table-format=1.4,table-space-text-post={\textsuperscript{**}}]
S[table-format=-1.4]
S[table-format=1.4]
S[table-format=1.4,table-space-text-post={\textsuperscript{**}}]
@{}
}

\toprule
{}
& \multicolumn{3}{c}{\textbf{mwPR}}
& \multicolumn{3}{c}{\textbf{log\textsubscript{10}[1 + PP(top 10\%)]}}
& \multicolumn{3}{c}{\textbf{log\textsubscript{10}[1 + PP(top 5\%)]}}
& \multicolumn{3}{c}{\textbf{log\textsubscript{10}[1 + PP(top 1\%)]}} \\

\cmidrule(lr){2-4}
\cmidrule(lr){5-7}
\cmidrule(lr){8-10}
\cmidrule(lr){11-13}

\textbf{Variable}
& \multicolumn{1}{c}{\textbf{Coef.}}
& \multicolumn{1}{c}{\shortstack{\textbf{Robust}\\\textbf{SE}}}
& \multicolumn{1}{c}{\textbf{\textit{P}}}
& \multicolumn{1}{c}{\textbf{Coef.}}
& \multicolumn{1}{c}{\shortstack{\textbf{Robust}\\\textbf{SE}}}
& \multicolumn{1}{c}{\textbf{\textit{P}}}
& \multicolumn{1}{c}{\textbf{Coef.}}
& \multicolumn{1}{c}{\shortstack{\textbf{Robust}\\\textbf{SE}}}
& \multicolumn{1}{c}{\textbf{\textit{P}}}
& \multicolumn{1}{c}{\textbf{Coef.}}
& \multicolumn{1}{c}{\shortstack{\textbf{Robust}\\\textbf{SE}}}
& \multicolumn{1}{c}{\textbf{\textit{P}}} \\

\midrule

Academic inbreeding
& -0.48
& 0.32
& 0.1321
& -0.0001
& 0.0011
& 0.9523
& 0.0011
& 0.0008
& 0.1921
& 0.0008
& 0.0003
& 0.0166\textsuperscript{*} \\

Academic age
& 0.55
& 0.05
& 0.0000\textsuperscript{**}
& 0.0011
& 0.0001
& 0.0000\textsuperscript{**}
& 0.0006
& 0.0001
& 0.0000\textsuperscript{**}
& 0.0001
& 0.0000
& 0.0000\textsuperscript{**} \\

\addlinespace[3pt]

\multicolumn{13}{@{}l}{\textit{Academic title (ref.: Full Prof.)}} \\[2pt]

\quad Ao.\ Prof.
& -0.39
& 0.32
& 0.2200
& -0.0025
& 0.0011
& 0.0183\textsuperscript{*}
& -0.0028
& 0.0008
& 0.0003\textsuperscript{**}
& -0.0009
& 0.0003
& 0.0020\textsuperscript{**} \\

\quad Ass.\ Prof.
& -0.45
& 0.58
& 0.4397
& -0.0014
& 0.0020
& 0.4710
& -0.0010
& 0.0015
& 0.5281
& -0.0008
& 0.0005
& 0.1644 \\

\quad FH-Ass.\ Prof.
& -1.43
& 2.76
& 0.6040
& -0.0105
& 0.0098
& 0.2871
& -0.0095
& 0.0058
& 0.1038
& -0.0034
& 0.0018
& 0.0549 \\

\quad FH-Prof.
& -4.81
& 0.73
& 0.0000\textsuperscript{**}
& -0.0161
& 0.0023
& 0.0000\textsuperscript{**}
& -0.0111
& 0.0016
& 0.0000\textsuperscript{**}
& -0.0024
& 0.0006
& 0.0000\textsuperscript{**} \\

$\log_{10}[1+\text{Co-affiliation share}]$
& 13.57
& 3.13
& 0.0000\textsuperscript{**}
& 0.0519
& 0.0112
& 0.0000\textsuperscript{**}
& 0.0422
& 0.0084
& 0.0000\textsuperscript{**}
& 0.0109
& 0.0034
& 0.0015\textsuperscript{**} \\

$\log_{10}[1+\text{Median coauthors}]$
& 15.62
& 1.31
& 0.0000\textsuperscript{**}
& 0.0479
& 0.0045
& 0.0000\textsuperscript{**}
& 0.0334
& 0.0032
& 0.0000\textsuperscript{**}
& 0.0094
& 0.0010
& 0.0000\textsuperscript{**} \\

$\log_{10}[1+\text{Coauthor core size ($>50\%$)}]$
& 1.19
& 0.61
& 0.0497\textsuperscript{*}
& 0.0052
& 0.0021
& 0.0126\textsuperscript{*}
& 0.0042
& 0.0015
& 0.0067\textsuperscript{*}
& 0.0015
& 0.0006
& 0.0131\textsuperscript{*} \\

Coauthor majority coverage
& 1.75
& 1.09
& 0.1102
& -0.0036
& 0.0033
& 0.2710
& -0.0030
& 0.0022
& 0.1810
& -0.0019
& 0.0008
& 0.0191\textsuperscript{*} \\

Domestic mobility share
& 4.02
& 0.77
& 0.0000\textsuperscript{**}
& 0.0132
& 0.0027
& 0.0000\textsuperscript{**}
& 0.0088
& 0.0019
& 0.0000\textsuperscript{**}
& 0.0032
& 0.0008
& 0.0000\textsuperscript{**} \\

International mobility share
& 9.29
& 0.72
& 0.0000\textsuperscript{**}
& 0.0360
& 0.0028
& 0.0000\textsuperscript{**}
& 0.0239
& 0.0021
& 0.0000\textsuperscript{**}
& 0.0091
& 0.0009
& 0.0000\textsuperscript{**} \\

First publication year
& 0.52
& 0.05
& 0.0000\textsuperscript{**}
& 0.0010
& 0.0001
& 0.0000\textsuperscript{**}
& 0.0005
& 0.0001
& 0.0000\textsuperscript{**}
& 0.0001
& 0.0000
& 0.0000\textsuperscript{**} \\

\addlinespace[3pt]

ASJC field shares
& \multicolumn{12}{c}{27 major fields; Medicine as reference} \\

\midrule

Adjusted $R^2$
& \multicolumn{3}{c}{0.27}
& \multicolumn{3}{c}{0.21}
& \multicolumn{3}{c}{0.18}
& \multicolumn{3}{c}{0.12} \\

\bottomrule
\end{tabular}%
}

\vspace{2mm}

\begin{minipage}{\textwidth}
\footnotesize
\textit{Notes.} Reported are regression coefficients (Coef.) from ordinary least squares (OLS). P denotes p-value. The dependent variables are the mean weighted percentile rank (mwPR) and the proportions of publications in the respective citation-impact percentiles (PP(top 10\%), PP(top 5\%), and PP(top 1\%)). mwPR effects are expressed in percentile points. Reported effects for log-transformed outcomes are in transformed outcome units (not percentage points or publication counts). HC3 heteroskedasticity-robust standard errors (Robust SE); p-values are from two-sided tests based on the standard normal distribution ($z$-tests). Full Prof. (Full Professor) is the reference category for academic title; all academic-title abbreviations are defined in Table~1. Research-field composition is represented by fractional publication shares across 27 major fields of the All Science Journal Classification (ASJC), with Medicine as the reference field because it has the largest overall publication share. Variables marked $\log_{10}[1+x]$ use the base-10 logarithm of one plus their original values, without rescaling. Significance levels: $^{*}0.005 \leq p < 0.05$ (suggestive evidence), $^{**}p < 0.005$ (statistically significant). Definitions and calculations of the dependent variables and academic inbreeding are provided in Table~3, and those of the additional covariates in Table~4.
\end{minipage}

\end{table}

Academic inbreeding was positively associated with all four absolute research-performance outcomes in the fully adjusted regression models (Table~\ref{tab:absolute_performance_m9}). The negative binomial model indicated that academically inbred professors had, on average, 15.99 more predicted publications than non-inbred professors (AME = 15.99, $p<0.0001$), after adjustment for the other explanatory variables. Positive associations were also observed for the log-transformed fractional counts of highly cited publications, with coefficients of 0.0995 for P(top 10\%), 0.1086 for P(top 5\%), and 0.0843 for P(top 1\%) (all $p<0.0001$). All four associations were statistically significant.

\begin{table}[htbp]
\centering
\caption{Association between academic inbreeding and absolute research performance (\(n=7{,}569\))}
\label{tab:absolute_performance_m9}

\renewcommand{\arraystretch}{1.15}
\setlength{\tabcolsep}{5.5pt}

\resizebox{\textwidth}{!}{%
\begin{tabular}{
@{}
l
S[table-format=-2.2]
S[table-format=2.2]
S[table-format=1.4,table-space-text-post={\textsuperscript{**}}]
S[table-format=-2.4]
S[table-format=2.4]
S[table-format=1.4,table-space-text-post={\textsuperscript{**}}]
S[table-format=-2.4]
S[table-format=2.4]
S[table-format=1.4,table-space-text-post={\textsuperscript{**}}]
S[table-format=-2.4]
S[table-format=2.4]
S[table-format=1.4,table-space-text-post={\textsuperscript{**}}]
@{}
}

\toprule
{}
& \multicolumn{3}{c}{\textbf{Publications}}
& \multicolumn{3}{c}{\textbf{log\textsubscript{10}[1 + P(top 10\%)]}}
& \multicolumn{3}{c}{\textbf{log\textsubscript{10}[1 + P(top 5\%)]}}
& \multicolumn{3}{c}{\textbf{log\textsubscript{10}[1 + P(top 1\%)]}} \\

\cmidrule(lr){2-4}
\cmidrule(lr){5-7}
\cmidrule(lr){8-10}
\cmidrule(lr){11-13}

\textbf{Variable}
& \multicolumn{1}{c}{\textbf{AME}}
& \multicolumn{1}{c}{\shortstack{\textbf{Robust}\\\textbf{SE}}}
& \multicolumn{1}{c}{\textbf{\textit{P}}}
& \multicolumn{1}{c}{\textbf{Coef.}}
& \multicolumn{1}{c}{\shortstack{\textbf{Robust}\\\textbf{SE}}}
& \multicolumn{1}{c}{\textbf{\textit{P}}}
& \multicolumn{1}{c}{\textbf{Coef.}}
& \multicolumn{1}{c}{\shortstack{\textbf{Robust}\\\textbf{SE}}}
& \multicolumn{1}{c}{\textbf{\textit{P}}}
& \multicolumn{1}{c}{\textbf{Coef.}}
& \multicolumn{1}{c}{\shortstack{\textbf{Robust}\\\textbf{SE}}}
& \multicolumn{1}{c}{\textbf{\textit{P}}} \\

\midrule

Academic inbreeding
& 15.99
& 1.65
& 0.0000\textsuperscript{**}
& 0.0995
& 0.0101
& 0.0000\textsuperscript{**}
& 0.1086
& 0.0098
& 0.0000\textsuperscript{**}
& 0.0843
& 0.0078
& 0.0000\textsuperscript{**} \\

Academic age
& 8.89
& 0.24
& 0.0000\textsuperscript{**}
& 0.0335
& 0.0010
& 0.0000\textsuperscript{**}
& 0.0246
& 0.0008
& 0.0000\textsuperscript{**}
& 0.0089
& 0.0005
& 0.0000\textsuperscript{**} \\

\addlinespace[3pt]

\multicolumn{13}{@{}l}{\textit{Academic title (ref.: Full Prof.)}} \\[2pt]

\quad Ao.\ Prof.
& -16.73
& 1.49
& 0.0000\textsuperscript{**}
& -0.0950
& 0.0094
& 0.0000\textsuperscript{**}
& -0.1004
& 0.0091
& 0.0000\textsuperscript{**}
& -0.0650
& 0.0070
& 0.0000\textsuperscript{**} \\

\quad Ass.\ Prof.
& -36.77
& 2.00
& 0.0000\textsuperscript{**}
& -0.2467
& 0.0144
& 0.0000\textsuperscript{**}
& -0.2192
& 0.0138
& 0.0000\textsuperscript{**}
& -0.1179
& 0.0099
& 0.0000\textsuperscript{**} \\

\quad FH-Ass.\ Prof.
& -50.78
& 5.64
& 0.0000\textsuperscript{**}
& -0.4019
& 0.0501
& 0.0000\textsuperscript{**}
& -0.3367
& 0.0395
& 0.0000\textsuperscript{**}
& -0.1468
& 0.0244
& 0.0000\textsuperscript{**} \\

\quad FH-Prof.
& -50.53
& 1.94
& 0.0000\textsuperscript{**}
& -0.3473
& 0.0170
& 0.0000\textsuperscript{**}
& -0.2839
& 0.0154
& 0.0000\textsuperscript{**}
& -0.1150
& 0.0101
& 0.0000\textsuperscript{**} \\

$\log_{10}[1+\text{Co-affiliation share}]$
& 40.15
& 15.98
& 0.0120\textsuperscript{*}
& 0.3539
& 0.0972
& 0.0003\textsuperscript{**}
& 0.3786
& 0.0971
& 0.0001\textsuperscript{**}
& 0.2267
& 0.0792
& 0.0042\textsuperscript{**} \\

$\log_{10}[1+\text{Median coauthors}]$
& 93.84
& 5.95
& 0.0000\textsuperscript{**}
& 0.7809
& 0.0374
& 0.0000\textsuperscript{**}
& 0.7328
& 0.0357
& 0.0000\textsuperscript{**}
& 0.4576
& 0.0273
& 0.0000\textsuperscript{**} \\

$\log_{10}[1+\text{Coauthor core size ($>50\%$)}]$
& 25.75
& 2.97
& 0.0000\textsuperscript{**}
& 0.1953
& 0.0199
& 0.0000\textsuperscript{**}
& 0.1973
& 0.0192
& 0.0000\textsuperscript{**}
& 0.1372
& 0.0143
& 0.0000\textsuperscript{**} \\

Coauthor majority coverage
& -22.98
& 4.70
& 0.0000\textsuperscript{**}
& -0.2600
& 0.0254
& 0.0000\textsuperscript{**}
& -0.2874
& 0.0230
& 0.0000\textsuperscript{**}
& -0.2232
& 0.0161
& 0.0000\textsuperscript{**} \\

Domestic mobility share
& 86.15
& 4.15
& 0.0000\textsuperscript{**}
& 0.5016
& 0.0266
& 0.0000\textsuperscript{**}
& 0.4547
& 0.0269
& 0.0000\textsuperscript{**}
& 0.2969
& 0.0231
& 0.0000\textsuperscript{**} \\

International mobility share
& 88.32
& 4.17
& 0.0000\textsuperscript{**}
& 0.6173
& 0.0258
& 0.0000\textsuperscript{**}
& 0.5722
& 0.0259
& 0.0000\textsuperscript{**}
& 0.3903
& 0.0221
& 0.0000\textsuperscript{**} \\

First publication year
& 5.22
& 0.21
& 0.0000\textsuperscript{**}
& 0.0231
& 0.0009
& 0.0000\textsuperscript{**}
& 0.0164
& 0.0008
& 0.0000\textsuperscript{**}
& 0.0049
& 0.0005
& 0.0000\textsuperscript{**} \\

\addlinespace[3pt]

ASJC field shares
& \multicolumn{12}{c}{27 major fields; Medicine as reference} \\

\midrule

Adjusted $R^2$
& \multicolumn{3}{c}{---}
& \multicolumn{3}{c}{0.61}
& \multicolumn{3}{c}{0.54}
& \multicolumn{3}{c}{0.36} \\
Deviance-based pseudo-$R^2$
& \multicolumn{3}{c}{0.74}
& \multicolumn{3}{c}{---}
& \multicolumn{3}{c}{---}
& \multicolumn{3}{c}{---} \\

\bottomrule
\end{tabular}%
}

\vspace{2mm}

\begin{minipage}{\textwidth}
\footnotesize
\textit{Notes.} Reported are regression coefficients (Coef.) or average marginal effects (AMEs); estimators are negative binomial regression (NB) and ordinary least squares (OLS). AME denotes average marginal effect; P denotes p-value. The dependent variables are the number of publications (Publications) and fractionally counted numbers of highly cited publications (P(top 10\%), P(top 5\%), and P(top 1\%)). Estimator by outcome: Publications uses negative binomial regression (NB) (AMEs); P(top 10\%) uses ordinary least squares (OLS) (coefficients); P(top 5\%) uses ordinary least squares (OLS) (coefficients); P(top 1\%) uses ordinary least squares (OLS) (coefficients). Publications AMEs are expressed in publication-count units. Reported effects for log-transformed outcomes are in transformed outcome units (not percentage points or publication counts). OLS coefficients use HC3 heteroskedasticity-robust standard errors. AME standard errors are calculated using the delta method based on the heteroskedasticity-robust sandwich covariance (HC0-type) matrix. P-values are from two-sided tests based on the standard normal distribution ($z$-tests). AMEs are average derivatives for continuous predictors and average discrete differences for categorical predictors. Full Prof. (Full Professor) is the reference category for academic title; all academic-title abbreviations are defined in Table~1. Research-field composition is represented by fractional publication shares across 27 major fields of the All Science Journal Classification (ASJC), with Medicine as the reference field because it has the largest overall publication share. Variables marked $\log_{10}[1+x]$ use the base-10 logarithm of one plus their original values, without rescaling. Derivatives for log-transformed predictors use the transformed scale. Significance levels: $^{*}0.005 \leq p < 0.05$ (suggestive evidence), $^{**}p < 0.005$ (statistically significant). Definitions and calculations of the dependent variables and academic inbreeding are provided in Table~3, and those of the additional covariates in Table~4. Deviance-based pseudo-$R^2$ is one minus the fitted-to-null deviance ratio. The null model contains only an intercept and uses the same estimation sample. For Publications, both deviances use the fitted negative binomial dispersion.
\end{minipage}

\end{table}

To examine how adjustment for individual explanatory variables altered the associations between academic inbreeding and research performance, we first estimated unadjusted models with academic inbreeding as the sole explanatory variable. We then added each explanatory variable or block of variables separately to the unadjusted models. Academic-title indicators, ASJC field shares, and the two measures of coauthor core size and majority coverage were included as respective blocks. For each model, we calculated the signed percentage attenuation of the estimated association with academic inbreeding relative to the unadjusted estimate (Table~\ref{tab:single_covariate_attenuation}). All models were estimated using the same analytical sample. In the unadjusted models, academic inbreeding was negatively associated with all eight research-performance outcomes (all $p<0.005$).

Among the individual adjustments, adjustment for international mobility share resulted in the largest attenuation across all eight outcomes. For the relative citation-impact indicators, attenuation increased from 68.4\% for mwPR to 80.1\%, 89.5\%, and 102.1\% for the log-transformed PP(top 10\%), PP(top 5\%), and PP(top 1\%), respectively. For the absolute research-performance outcomes, the corresponding attenuation was 109.8\% for total publication output and 89.3\%, 100.3\%, and 123.5\% for the log-transformed P(top 10\%), P(top 5\%), and P(top 1\%), respectively. Attenuation exceeding 100\% indicated a reversal of the initially negative associations. After adjustment for international mobility share alone, only the negative association with mwPR remained statistically significant, whereas there was suggestive evidence of a negative association with PP(top 10\%) and a positive association with P(top 1\%).

Adjustment for domestic mobility share resulted in considerably smaller attenuation for the relative citation-impact outcomes (7.1--9.1\%), but more substantial attenuation for the absolute research-performance outcomes (30.1--40.5\%). Adjustment for co-affiliation share also attenuated the estimated associations across all eight outcomes (20.7--29.4\%). Similarly, joint adjustment for coauthor core size and majority coverage resulted in greater attenuation for the absolute research-performance outcomes (30.3--32.4\%) than for the relative citation-impact outcomes (14.2--16.2\%).

After adjustment for all explanatory variables, attenuation ranged from 90.6\% to 129.6\% for the relative citation-impact outcomes and from 145.6\% to 198.8\% for the absolute research-performance outcomes. The initially negative associations were reversed for two of the four relative citation-impact outcomes and all four absolute research-performance outcomes.

\begin{table}[htbp]
\centering
\caption{Associations between academic inbreeding and research performance after single-covariate and full adjustment, with attenuation relative to the unadjusted estimates (\(n=7{,}569\))}
\label{tab:single_covariate_attenuation}
\renewcommand{\arraystretch}{1.00}
\setlength{\tabcolsep}{3.5pt}

\resizebox{\textwidth}{!}{%
\begin{tabular}{
    @{}
    >{\raggedright\arraybackslash}p{3.8cm}
    *{4}{r@{.}l}
    @{}p{1.05cm}@{}
    *{4}{r@{.}l}
    @{}
}
\toprule
& \multicolumn{8}{c}{\textbf{Relative citation impact}}
&
& \multicolumn{8}{c}{\textbf{Absolute research performance}} \\
\cmidrule(lr){2-9}\cmidrule(lr){11-18}

\textbf{Adjustment}
& \multicolumn{2}{c}{\textbf{mwPR}}
& \multicolumn{2}{c}{\shortstack[c]{\textbf{log\textsubscript{10}[1 +}\\\textbf{PP(top 10\%)]}}}
& \multicolumn{2}{c}{\shortstack[c]{\textbf{log\textsubscript{10}[1 +}\\\textbf{PP(top 5\%)]}}}
& \multicolumn{2}{c}{\shortstack[c]{\textbf{log\textsubscript{10}[1 +}\\\textbf{PP(top 1\%)]}}}
&
& \multicolumn{2}{c}{\textbf{Publications}}
& \multicolumn{2}{c}{\shortstack[c]{\textbf{log\textsubscript{10}[1 +}\\\textbf{P(top 10\%)]}}}
& \multicolumn{2}{c}{\shortstack[c]{\textbf{log\textsubscript{10}[1 +}\\\textbf{P(top 5\%)]}}}
& \multicolumn{2}{c}{\shortstack[c]{\textbf{log\textsubscript{10}[1 +}\\\textbf{P(top 1\%)]}}} \\
\midrule

\multirow{3}{3.8cm}{Unadjusted}
& \ensuremath{-}5 & 09\textsuperscript{**}
& \ensuremath{-}0 & 0148\textsuperscript{**}
& \ensuremath{-}0 & 0090\textsuperscript{**}
& \ensuremath{-}0 & 0026\textsuperscript{**}
&
& \ensuremath{-}23 & 58\textsuperscript{**}
& \ensuremath{-}0 & 2182\textsuperscript{**}
& \ensuremath{-}0 & 1740\textsuperscript{**}
& \ensuremath{-}0 & 0853\textsuperscript{**} \\
& (0 & 31)
& (0 & 0010)
& (0 & 0007)
& (0 & 0003)
&
& (2 & 48)
& (0 & 0124)
& (0 & 0111)
& (0 & 0073) \\
& \multicolumn{2}{c}{\textemdash}
& \multicolumn{2}{c}{\textemdash}
& \multicolumn{2}{c}{\textemdash}
& \multicolumn{2}{c}{\textemdash}
&
& \multicolumn{2}{c}{\textemdash}
& \multicolumn{2}{c}{\textemdash}
& \multicolumn{2}{c}{\textemdash}
& \multicolumn{2}{c}{\textemdash} \\
\addlinespace[8pt]

\multirow{3}{3.8cm}{Academic age}
& \ensuremath{-}4 & 79\textsuperscript{**}
& \ensuremath{-}0 & 0142\textsuperscript{**}
& \ensuremath{-}0 & 0086\textsuperscript{**}
& \ensuremath{-}0 & 0025\textsuperscript{**}
&
& \ensuremath{-}20 & 22\textsuperscript{**}
& \ensuremath{-}0 & 1606\textsuperscript{**}
& \ensuremath{-}0 & 1287\textsuperscript{**}
& \ensuremath{-}0 & 0645\textsuperscript{**} \\
& (0 & 31)
& (0 & 0010)
& (0 & 0007)
& (0 & 0003)
&
& (2 & 33)
& (0 & 0113)
& (0 & 0103)
& (0 & 0071) \\
& 5 & 9\%
& 4 & 2\%
& 4 & 3\%
& 5 & 2\%
&
& 14 & 3\%
& 26 & 4\%
& 26 & 0\%
& 24 & 4\% \\
\addlinespace[4pt]

\multirow{3}{3.8cm}{Academic title}
& \ensuremath{-}4 & 96\textsuperscript{**}
& \ensuremath{-}0 & 0138\textsuperscript{**}
& \ensuremath{-}0 & 0081\textsuperscript{**}
& \ensuremath{-}0 & 0023\textsuperscript{**}
&
& \ensuremath{-}21 & 90\textsuperscript{**}
& \ensuremath{-}0 & 1990\textsuperscript{**}
& \ensuremath{-}0 & 1521\textsuperscript{**}
& \ensuremath{-}0 & 0688\textsuperscript{**} \\
& (0 & 32)
& (0 & 0011)
& (0 & 0008)
& (0 & 0003)
&
& (2 & 39)
& (0 & 0123)
& (0 & 0110)
& (0 & 0073) \\
& 2 & 6\%
& 6 & 4\%
& 9 & 6\%
& 11 & 6\%
&
& 7 & 1\%
& 8 & 8\%
& 12 & 6\%
& 19 & 3\% \\
\addlinespace[4pt]

\multirow{3}{3.8cm}{$\log_{10}[1+{}$ Co-affiliation share$]$}
& \ensuremath{-}4 & 04\textsuperscript{**}
& \ensuremath{-}0 & 0114\textsuperscript{**}
& \ensuremath{-}0 & 0066\textsuperscript{**}
& \ensuremath{-}0 & 0019\textsuperscript{**}
&
& \ensuremath{-}18 & 45\textsuperscript{**}
& \ensuremath{-}0 & 1692\textsuperscript{**}
& \ensuremath{-}0 & 1298\textsuperscript{**}
& \ensuremath{-}0 & 0602\textsuperscript{**} \\
& (0 & 32)
& (0 & 0010)
& (0 & 0007)
& (0 & 0003)
&
& (2 & 39)
& (0 & 0125)
& (0 & 0112)
& (0 & 0073) \\
& 20 & 7\%
& 22 & 8\%
& 26 & 7\%
& 27 & 1\%
&
& 21 & 7\%
& 22 & 4\%
& 25 & 4\%
& 29 & 4\% \\
\addlinespace[4pt]

\multirow{3}{3.8cm}{$\log_{10}[1+{}$ Median coauthors$]$}
& \ensuremath{-}4 & 46\textsuperscript{**}
& \ensuremath{-}0 & 0131\textsuperscript{**}
& \ensuremath{-}0 & 0079\textsuperscript{**}
& \ensuremath{-}0 & 0023\textsuperscript{**}
&
& \ensuremath{-}24 & 69\textsuperscript{**}
& \ensuremath{-}0 & 1785\textsuperscript{**}
& \ensuremath{-}0 & 1414\textsuperscript{**}
& \ensuremath{-}0 & 0693\textsuperscript{**} \\
& (0 & 30)
& (0 & 0010)
& (0 & 0007)
& (0 & 0003)
&
& (2 & 42)
& (0 & 0106)
& (0 & 0097)
& (0 & 0068) \\
& 12 & 5\%
& 11 & 3\%
& 12 & 3\%
& 12 & 0\%
&
& \ensuremath{-}4 & 7\%
& 18 & 2\%
& 18 & 8\%
& 18 & 8\% \\
\addlinespace[4pt]

\multirow{3}{3.8cm}{$\log_{10}[1+{}$ Coauthor core size ($>50\%$)$]$ and majority coverage}
& \ensuremath{-}4 & 28\textsuperscript{**}
& \ensuremath{-}0 & 0127\textsuperscript{**}
& \ensuremath{-}0 & 0076\textsuperscript{**}
& \ensuremath{-}0 & 0022\textsuperscript{**}
&
& \ensuremath{-}16 & 44\textsuperscript{**}
& \ensuremath{-}0 & 1507\textsuperscript{**}
& \ensuremath{-}0 & 1189\textsuperscript{**}
& \ensuremath{-}0 & 0577\textsuperscript{**} \\
& (0 & 30)
& (0 & 0010)
& (0 & 0007)
& (0 & 0003)
&
& (2 & 24)
& (0 & 0115)
& (0 & 0105)
& (0 & 0071) \\
& 15 & 8\%
& 14 & 2\%
& 15 & 7\%
& 16 & 2\%
&
& 30 & 3\%
& 30 & 9\%
& 31 & 7\%
& 32 & 4\% \\
\addlinespace[4pt]

\multirow{3}{3.8cm}{Domestic mobility share}
& \ensuremath{-}4 & 66\textsuperscript{**}
& \ensuremath{-}0 & 0137\textsuperscript{**}
& \ensuremath{-}0 & 0082\textsuperscript{**}
& \ensuremath{-}0 & 0024\textsuperscript{**}
&
& \ensuremath{-}16 & 48\textsuperscript{**}
& \ensuremath{-}0 & 1447\textsuperscript{**}
& \ensuremath{-}0 & 1117\textsuperscript{**}
& \ensuremath{-}0 & 0508\textsuperscript{**} \\
& (0 & 32)
& (0 & 0011)
& (0 & 0008)
& (0 & 0003)
&
& (2 & 44)
& (0 & 0124)
& (0 & 0112)
& (0 & 0075) \\
& 8 & 4\%
& 7 & 1\%
& 8 & 2\%
& 9 & 1\%
&
& 30 & 1\%
& 33 & 7\%
& 35 & 8\%
& 40 & 5\% \\
\addlinespace[4pt]

\multirow{3}{3.8cm}{International mobility share}
& \ensuremath{-}1 & 61\textsuperscript{**}
& \ensuremath{-}0 & 0029\textsuperscript{*}
& \ensuremath{-}0 & 0009
& 0 & 0001
&
& 2 & 31
& \ensuremath{-}0 & 0234
& 0 & 0005
& 0 & 0200\textsuperscript{*} \\
& (0 & 34)
& (0 & 0011)
& (0 & 0008)
& (0 & 0003)
&
& (2 & 42)
& (0 & 0137)
& (0 & 0122)
& (0 & 0081) \\
& 68 & 4\%
& 80 & 1\%
& 89 & 5\%
& 102 & 1\%
&
& 109 & 8\%
& 89 & 3\%
& 100 & 3\%
& 123 & 5\% \\
\addlinespace[4pt]

\multirow{3}{3.8cm}{First publication year}
& \ensuremath{-}5 & 13\textsuperscript{**}
& \ensuremath{-}0 & 0149\textsuperscript{**}
& \ensuremath{-}0 & 0091\textsuperscript{**}
& \ensuremath{-}0 & 0026\textsuperscript{**}
&
& \ensuremath{-}22 & 90\textsuperscript{**}
& \ensuremath{-}0 & 2005\textsuperscript{**}
& \ensuremath{-}0 & 1602\textsuperscript{**}
& \ensuremath{-}0 & 0788\textsuperscript{**} \\
& (0 & 31)
& (0 & 0010)
& (0 & 0007)
& (0 & 0003)
&
& (2 & 31)
& (0 & 0119)
& (0 & 0108)
& (0 & 0072) \\
& \ensuremath{-}0 & 8\%
& \ensuremath{-}1 & 0\%
& \ensuremath{-}0 & 9\%
& \ensuremath{-}0 & 3\%
&
& 2 & 9\%
& 8 & 1\%
& 8 & 0\%
& 7 & 6\% \\
\addlinespace[4pt]

\multirow{3}{3.8cm}{ASJC field shares}
& \ensuremath{-}3 & 96\textsuperscript{**}
& \ensuremath{-}0 & 0120\textsuperscript{**}
& \ensuremath{-}0 & 0072\textsuperscript{**}
& \ensuremath{-}0 & 0021\textsuperscript{**}
&
& \ensuremath{-}24 & 55\textsuperscript{**}
& \ensuremath{-}0 & 1645\textsuperscript{**}
& \ensuremath{-}0 & 1301\textsuperscript{**}
& \ensuremath{-}0 & 0652\textsuperscript{**} \\
& (0 & 30)
& (0 & 0010)
& (0 & 0007)
& (0 & 0003)
&
& (2 & 09)
& (0 & 0110)
& (0 & 0101)
& (0 & 0069) \\
& 22 & 3\%
& 18 & 7\%
& 20 & 3\%
& 18 & 6\%
&
& \ensuremath{-}4 & 1\%
& 24 & 6\%
& 25 & 2\%
& 23 & 6\% \\
\midrule

\multirow{3}{3.8cm}{Fully adjusted}
& \ensuremath{-}0 & 48
& \ensuremath{-}0 & 0001
& 0 & 0011
& 0 & 0008\textsuperscript{*}
&
& 15 & 99\textsuperscript{**}
& 0 & 0995\textsuperscript{**}
& 0 & 1086\textsuperscript{**}
& 0 & 0843\textsuperscript{**} \\
& (0 & 32)
& (0 & 0011)
& (0 & 0008)
& (0 & 0003)
&
& (1 & 65)
& (0 & 0101)
& (0 & 0098)
& (0 & 0078) \\
& 90 & 6\%
& 99 & 5\%
& 111 & 7\%
& 129 & 6\%
&
& 167 & 8\%
& 145 & 6\%
& 162 & 4\%
& 198 & 8\% \\
\midrule

Estimator
& \multicolumn{2}{c}{OLS}
& \multicolumn{2}{c}{OLS}
& \multicolumn{2}{c}{OLS}
& \multicolumn{2}{c}{OLS}
&
& \multicolumn{2}{c}{NB}
& \multicolumn{2}{c}{OLS}
& \multicolumn{2}{c}{OLS}
& \multicolumn{2}{c}{OLS} \\

Effect
& \multicolumn{2}{c}{Coef.}
& \multicolumn{2}{c}{Coef.}
& \multicolumn{2}{c}{Coef.}
& \multicolumn{2}{c}{Coef.}
&
& \multicolumn{2}{c}{AME}
& \multicolumn{2}{c}{Coef.}
& \multicolumn{2}{c}{Coef.}
& \multicolumn{2}{c}{Coef.} \\

\bottomrule
\end{tabular}%
}

\par\vspace{2mm}
\noindent\begin{minipage}{\textwidth}
\footnotesize
\textit{Notes.} For each model and outcome, reported are, from top to bottom, the regression coefficient (Coef.) or average marginal effect (AME) for academic inbreeding, its standard error in parentheses, and the signed attenuation (\%) relative to the unadjusted estimate. OLS coefficients use HC3 heteroskedasticity-robust standard errors. AME standard errors are calculated using the delta method based on the heteroskedasticity-robust sandwich covariance (HC0-type) matrix. Estimators are ordinary least squares (OLS) and negative binomial regression (NB). Each single-covariate model includes academic inbreeding and the indicated covariate or covariate block; the fully adjusted model includes all covariates. Attenuation is calculated as $100(1-\hat{\beta}_j/\hat{\beta}_0)$, where $\hat{\beta}_0$ and $\hat{\beta}_j$ denote the unadjusted and adjusted estimates, respectively. Negative values indicate a strengthening of the original association; values above 100\% indicate a reversal of its direction. Attenuation is neither additive nor interpretable as a causally explained proportion and is not reported for the unadjusted model (---). All models use the same analytical sample. The outcomes are the mean weighted percentile rank (mwPR), the proportions of publications in the top 10\%, 5\%, and 1\% of citation impact (PP indicators), the number of publications (Publications), and the corresponding fractional counts of highly cited publications (P indicators). mwPR coefficients are expressed in percentile points, Publications AMEs in publication-count units, and coefficients for log-transformed outcomes in transformed outcome units. Variables marked $\log_{10}[1+x]$ use the base-10 logarithm of one plus their original values, without rescaling. Standard errors and significance symbols refer to the regression estimates, not to attenuation. Significance levels: $^{*}0.005 \leq p < 0.05$ (suggestive evidence), $^{**}p < 0.005$ (statistically significant). Definitions and calculations of the dependent variables and academic inbreeding are provided in Table~3, and those of the additional covariates in Table~4.
\end{minipage}

\end{table}

To further examine the role of international mobility, we compared the fully adjusted models with an otherwise identical specification excluding international mobility share (Table~\ref{tab:without_international_mobility}). In this specification, academic inbreeding was negatively associated with all four relative citation-impact outcomes, and all four associations were statistically significant. Compared with the fully adjusted models, the coefficient for mwPR changed from $-0.48$ to $-2.38$ percentile points ($p<0.0001$). The corresponding coefficients for the log-transformed PP(top 10\%), PP(top 5\%), and PP(top 1\%) changed from $-0.0001$, $0.0011$, and $0.0008$ to $-0.0074$, $-0.0038$, and $-0.0011$, respectively ($p<0.0001$, $p<0.0001$, and $p=0.0004$, respectively).

For the absolute research-performance outcomes, excluding international mobility share reversed the direction of the estimated associations with total publication output, P(top 10\%), and P(top 5\%). The AME for total publication output changed from $15.99$ to $-4.02$ ($p=0.0048$), indicating that academically inbred professors had, on average, 4.02 fewer predicted publications than non-inbred professors in this specification. The coefficients for the log-transformed P(top 10\%) and P(top 5\%) changed from $0.0995$ and $0.1086$ to $-0.0267$ ($p=0.0040$) and $-0.0083$ ($p=0.3526$), respectively. The coefficient for the log-transformed P(top 1\%) remained positive but decreased from $0.0843$ to $0.0046$ ($p=0.5107$). Thus, only the negative associations with total publication output and P(top 10\%) were statistically significant among the absolute outcomes. Similar patterns were observed across the alternative regression specifications presented in Section~S3 of the Supplementary Information. Together with the results of the individual adjustments, these findings highlight the sensitivity of the estimated associations between academic inbreeding and research performance to adjustment for international mobility.

\begin{table}[htbp]
\centering
\caption{Association between academic inbreeding and research performance excluding international mobility (\(n=7{,}569\))}
\label{tab:without_international_mobility}

\renewcommand{\arraystretch}{1.15}
\setlength{\tabcolsep}{3.5pt}

\resizebox{\textwidth}{!}{%
\begin{tabular}{
@{}
l
*{4}{S[
    table-format=-1.4,
    table-space-text-post={\textsuperscript{**}}
]}
@{}p{1.05cm}@{}
*{4}{S[
    table-format=-1.4,
    table-space-text-post={\textsuperscript{**}}
]}
@{}
}

\toprule
{}
& \multicolumn{4}{c}{\textbf{Relative citation impact}}
&
& \multicolumn{4}{c}{\textbf{Absolute research performance}} \\

\cmidrule(lr){2-5}
\cmidrule(lr){7-10}

{}
& \multicolumn{1}{c}{\textbf{mwPR}}
& \multicolumn{1}{c}{\shortstack[c]{
    \textbf{log\textsubscript{10}[1 +}\\
    \textbf{PP(top 10\%)]}
}}
& \multicolumn{1}{c}{\shortstack[c]{
    \textbf{log\textsubscript{10}[1 +}\\
    \textbf{PP(top 5\%)]}
}}
& \multicolumn{1}{c}{\shortstack[c]{
    \textbf{log\textsubscript{10}[1 +}\\
    \textbf{PP(top 1\%)]}
}}
&
& \multicolumn{1}{c}{\textbf{Publications}}
& \multicolumn{1}{c}{\shortstack[c]{
    \textbf{log\textsubscript{10}[1 +}\\
    \textbf{P(top 10\%)]}
}}
& \multicolumn{1}{c}{\shortstack[c]{
    \textbf{log\textsubscript{10}[1 +}\\
    \textbf{P(top 5\%)]}
}}
& \multicolumn{1}{c}{\shortstack[c]{
    \textbf{log\textsubscript{10}[1 +}\\
    \textbf{P(top 1\%)]}
}} \\

\midrule

Academic inbreeding
& -2.38
& -0.0074
& -0.0038
& -0.0011
&
& -4.02
& -0.0267
& -0.0083
& 0.0046 \\

Robust SE
& 0.29
& 0.0010
& 0.0008
& 0.0003
&
& 1.43
& 0.0093
& 0.0090
& 0.0069 \\

\textit{P}
& 0.0000\textsuperscript{**}
& 0.0000\textsuperscript{**}
& 0.0000\textsuperscript{**}
& 0.0004\textsuperscript{**}
&
& 0.0048\textsuperscript{**}
& 0.0040\textsuperscript{**}
& 0.3526
& 0.5107 \\

\midrule

Estimator
& \multicolumn{1}{c}{OLS}
& \multicolumn{1}{c}{OLS}
& \multicolumn{1}{c}{OLS}
& \multicolumn{1}{c}{OLS}
&
& \multicolumn{1}{c}{NB}
& \multicolumn{1}{c}{OLS}
& \multicolumn{1}{c}{OLS}
& \multicolumn{1}{c}{OLS} \\

Effect
& \multicolumn{1}{c}{Coef.}
& \multicolumn{1}{c}{Coef.}
& \multicolumn{1}{c}{Coef.}
& \multicolumn{1}{c}{Coef.}
&
& \multicolumn{1}{c}{AME}
& \multicolumn{1}{c}{Coef.}
& \multicolumn{1}{c}{Coef.}
& \multicolumn{1}{c}{Coef.} \\

\bottomrule
\end{tabular}%
}

\vspace{2mm}

\begin{minipage}{\textwidth}
\footnotesize
\textit{Notes.} Reported are regression coefficients (Coef.) or average marginal effects (AMEs); estimators are ordinary least squares (OLS) and negative binomial regression (NB). AME denotes average marginal effect; P denotes p-value. The dependent variables are the mean weighted percentile rank (mwPR) and the proportions of publications in the respective citation-impact percentiles (PP(top 10\%), PP(top 5\%), and PP(top 1\%)) and the number of publications (Publications) and fractionally counted numbers of highly cited publications (P(top 10\%), P(top 5\%), and P(top 1\%)). mwPR effects are expressed in percentile points. Publications AMEs are expressed in publication-count units. Reported effects for log-transformed outcomes are in transformed outcome units (not percentage points or publication counts). OLS coefficients use HC3 heteroskedasticity-robust standard errors. AME standard errors are calculated using the delta method based on the heteroskedasticity-robust sandwich covariance (HC0-type) matrix. P-values are from two-sided tests based on the standard normal distribution ($z$-tests). AMEs are average derivatives for continuous predictors and average discrete differences for categorical predictors. Full Prof. (Full Professor) is the reference category for academic title; all academic-title abbreviations are defined in Table~1. Research-field composition is represented by fractional publication shares across 27 major fields of the All Science Journal Classification (ASJC), with Medicine as the reference field because it has the largest overall publication share. Variables marked $\log_{10}[1+x]$ use the base-10 logarithm of one plus their original values, without rescaling. Derivatives for log-transformed predictors use the transformed scale. All models include the explanatory variables of the full specification except international mobility. Significance levels: $^{*}0.005 \leq p < 0.05$ (suggestive evidence), $^{**}p < 0.005$ (statistically significant). Definitions and calculations of the dependent variables and academic inbreeding are provided in Table~3, and those of the additional covariates in Table~4.
\end{minipage}

\end{table}

Table~\ref{tab:correlation} presents the Pearson correlations among selected explanatory variables. International mobility share showed the strongest correlation with academic inbreeding ($r=-0.50$), followed by domestic mobility share ($r=-0.25$) and log-transformed co-affiliation share ($r=-0.20$). International mobility share was positively correlated with log-transformed co-affiliation share ($r=0.36$), log-transformed coauthor core size ($r=0.21$), log-transformed median number of coauthors ($r=0.14$), and coauthor majority coverage ($r=0.13$). Domestic and international mobility shares were only weakly negatively correlated ($r=-0.08$). These correlations suggest that international mobility and the measures of scientific collaboration may capture partly overlapping dimensions of academic careers. Academic age and first publication year were strongly negatively correlated ($r=-0.92$), reflecting their partly overlapping temporal information. Both variables were included in the fully adjusted regression models to account for the duration and timing of observed publication careers.

\begin{table}[htbp]
\centering
\caption{Pearson correlations among selected explanatory variables used in the regression analyses (\(n=7{,}569\))}
\label{tab:correlation}
\scriptsize
\resizebox{\linewidth}{!}{%
\begin{tabular}{@{}l*{9}{r}@{}}
\toprule
Variable
& 1
& 2
& 3
& 4
& 5
& 6
& 7
& 8
& 9 \\
\midrule
1. Academic inbreeding
& 1.00
& 
& 
& 
& 
& 
& 
& 
&  \\
2. Academic age
& -0.12
& 1.00
& 
& 
& 
& 
& 
& 
&  \\
3. $\log_{10}[1+\text{Co-affiliation share}]$
& -0.20
& -0.01
& 1.00
& 
& 
& 
& 
& 
&  \\
4. $\log_{10}[1+\text{Median coauthors}]$
& -0.07
& 0.23
& 0.22
& 1.00
& 
& 
& 
& 
&  \\
5. $\log_{10}[1+\text{Coauthor core size ($>50\%$)}]$
& -0.17
& 0.43
& 0.10
& 0.29
& 1.00
& 
& 
& 
&  \\
6. Coauthor majority coverage
& -0.10
& 0.27
& 0.12
& 0.69
& 0.62
& 1.00
& 
& 
&  \\
7. Domestic mobility share
& -0.25
& 0.25
& 0.09
& 0.29
& 0.17
& 0.19
& 1.00
& 
&  \\
8. International mobility share
& -0.50
& 0.04
& 0.36
& 0.14
& 0.21
& 0.13
& -0.08
& 1.00
&  \\
9. First publication year
& 0.06
& -0.92
& 0.07
& -0.12
& -0.35
& -0.18
& -0.23
& 0.04
& 1.00 \\
\bottomrule
\end{tabular}}
\par\smallskip
\begin{minipage}{\linewidth}
\footnotesize
\textit{Notes.} Reported are unweighted, bivariate Pearson correlation coefficients \citep{Schober2018}, calculated using the same analytical sample and variable definitions as in the fully adjusted regression models. Co-affiliation share, median coauthors, and coauthor core size are transformed using $\log_{10}[1+x]$, without rescaling. All other variables are untransformed. Academic inbreeding and coauthor majority coverage are binary indicators coded as 0 or 1. Academic-title indicators and ASJC field shares are omitted from this table.
\end{minipage}
\end{table}

The broader comparison of regression specifications supported the main findings, showing that the estimated associations between academic inbreeding and both relative citation impact and absolute research performance were sensitive to the inclusion of mobility-related variables, particularly international mobility. Although the direction, magnitude, and statistical significance of individual estimates varied across specifications, international mobility was consistently positively associated with all eight research-performance outcomes whenever included. The full specification (Model~9), including all explanatory variables, yielded the lowest AIC and BIC for all eight outcomes. Complete regression results and model comparisons are reported in Section~S3 of the Supplementary Information.

The two sensitivity analyses restricting publication-history coverage produced broadly similar findings. Restricting the sample to professors with at least six years of observed publication history (\(n=7{,}014\)) shifted the estimated associations between academic inbreeding and relative citation impact in a positive direction. In the full specification, academic inbreeding was positively and statistically significantly associated with PP(top 1\%), with suggestive evidence of a positive association with PP(top 5\%). The associations with mwPR and PP(top 10\%) were not statistically significant. The positive associations with all four absolute research-performance outcomes remained statistically significant. Excluding international mobility share again produced more negative estimates across all eight outcomes. Complete results are reported in Section~S4 of the Supplementary Information.

Restricting the sample to professors whose first impact-observed publication year was 1996 or later (\(n=5{,}216\)) yielded results broadly consistent with the main analysis. In the full specification, none of the four associations between academic inbreeding and relative citation impact was statistically significant or reached the threshold for suggestive evidence. The positive associations with all four absolute research-performance outcomes remained statistically significant. Excluding international mobility share again yielded negative and statistically significant associations with all four relative citation-impact outcomes and reversed the direction of the estimated associations with total publication output, P(top 10\%), and P(top 5\%). None of the four associations with absolute research performance was statistically significant after excluding international mobility share. Complete results are reported in Section~S5 of the Supplementary Information.

We further examined the robustness of the results using alternative regression estimators (Section~S6 of the Supplementary Information). Fractional logit models yielded estimates consistent in direction with the primary OLS estimates, with none of the four associations reaching statistical significance or the threshold for suggestive evidence. Huber robust regression yielded positive and statistically significant associations with PP(top 5\%) and PP(top 1\%), whereas the associations with mwPR and PP(top 10\%) were not statistically significant. For absolute research performance, PPML models confirmed the positive and statistically significant associations with academic inbreeding across all four outcomes in the full specification. Excluding international mobility share again produced more negative estimates across all eight outcomes under fractional logit and PPML. Overall, the sensitivity and robustness analyses supported the main findings, particularly the pronounced sensitivity of the estimated associations between academic inbreeding and research performance to adjustment for international mobility, although the direction, magnitude, and statistical significance of individual estimates varied across samples and estimators.

We also assessed the robustness of our findings to alternative publication-share-based classifications of academic inbreeding (Section~S7 of the Supplementary Information). Three configurations, applying publication-share thresholds of 5\%, 10\%, and 20\%, were evaluated against the manually coded CV-based classification and used to re-estimate the full regression specification. The estimated associations with relative citation impact generally shifted in a positive direction as the publication-share threshold increased, whereas the positive associations with all four absolute research-performance outcomes remained statistically significant across all three configurations. Agreement with the CV-based classification was sensitive to the chosen threshold, with higher publication-share thresholds increasing sensitivity but reducing specificity. The configuration using a 10\% threshold achieved the highest F1 score.

Restricting publication attribution to publications on which professors were listed as sole, first, or last authors yielded results broadly consistent with the main analysis (Section~S8 of the Supplementary Information). None of the four associations between academic inbreeding and relative citation impact was statistically significant or reached the threshold for suggestive evidence. The positive associations with all four absolute research-performance outcomes remained statistically significant, although the estimated magnitudes were smaller than in the main analysis.

Restricting the analytical sample to university professors by excluding professors at UASs (\(n=6{,}975\)) yielded results broadly consistent with the main analysis (Section~S9 of the Supplementary Information). In the full specification, academic inbreeding was positively and statistically significantly associated with PP(top 1\%), whereas the associations with the other three relative citation-impact indicators were not statistically significant. The positive associations with all four absolute research-performance outcomes remained statistically significant. Excluding international mobility share again produced more negative estimates across all eight outcomes, with statistically significant negative associations for all four relative citation-impact indicators. These findings indicate that the main results were not driven by the inclusion of professors at UASs.

\subsection{Statistical matching and weighting}

\begin{figure}[htbp]
\centering
\includegraphics[width=\textwidth]{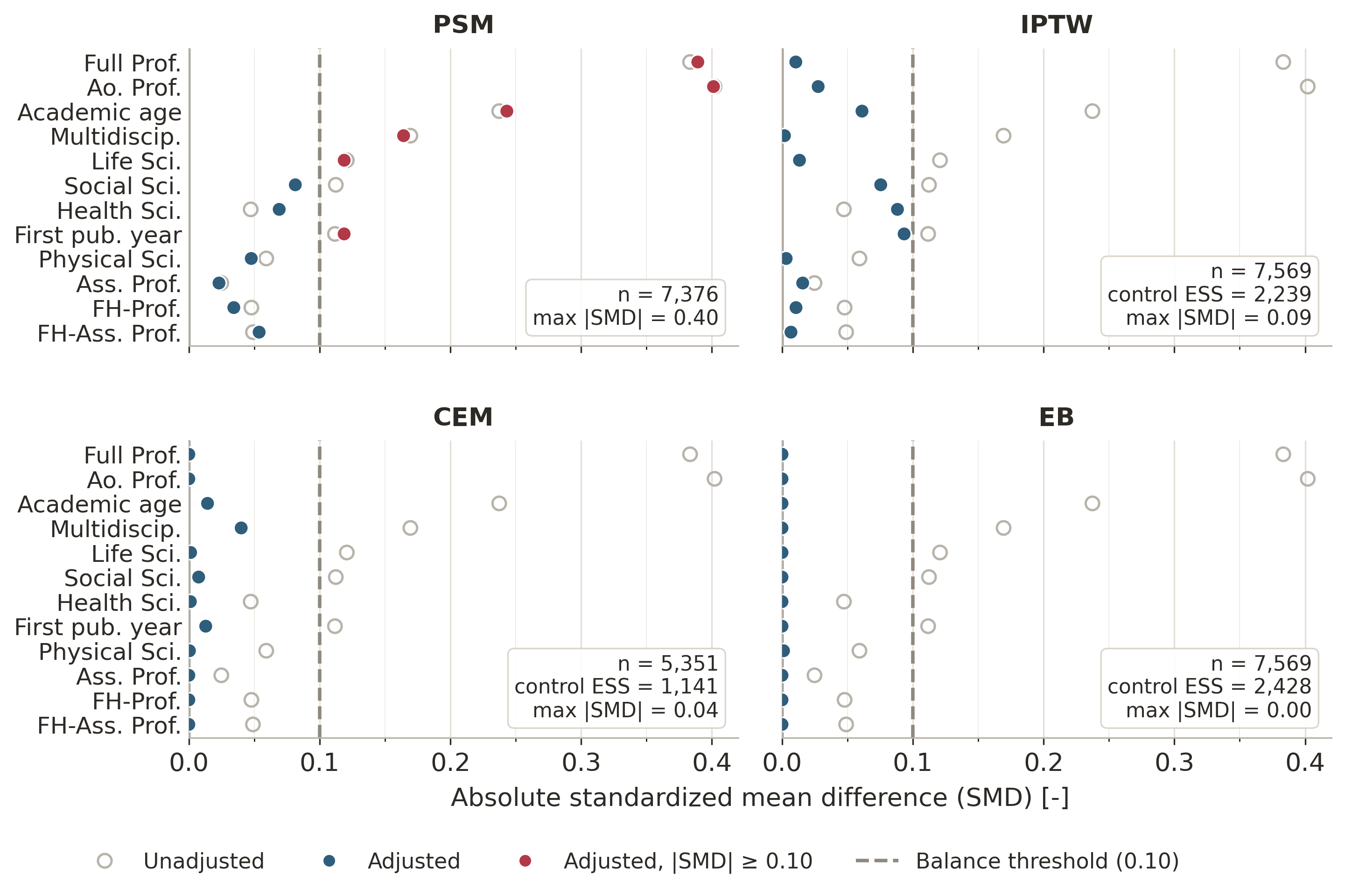}
\caption{Covariate balance before and after matching or weighting. Points show absolute standardized mean differences (SMDs) between academically inbred and non-inbred professors for academic age, first publication year, academic title (Full Prof., Ao.\ Prof., Ass.\ Prof., FH-Prof., and FH-Ass.\ Prof.), and fractional publication shares across the five broad ASJC areas (Physical Sciences, Life Sciences, Health Sciences, Social Sciences and Humanities, and Multidisciplinary). Open points show unadjusted SMDs and filled points show adjusted SMDs for propensity score matching (PSM), inverse probability of treatment weighting (IPTW), coarsened exact matching (CEM), and entropy balancing (EB). Red points indicate adjusted SMDs of at least 0.10. The vertical dashed line marks the prespecified balance threshold of 0.10.}
\label{fig:covariate_balance}
\end{figure}

Figure~\ref{fig:covariate_balance} shows covariate balance before and after matching or weighting. Balance after adjustment differed substantially across methods. PSM retained considerable residual imbalance, with a maximum adjusted absolute SMD of 0.40 despite retaining 7,376 professors. IPTW substantially improved covariate balance, reducing the maximum adjusted absolute SMD to 0.09 while retaining 7,569 professors and a control-group effective sample size (ESS) of 2,239. CEM reduced the maximum adjusted absolute SMD to 0.04 while retaining 5,351 professors and a control-group ESS of 1,141. EB achieved near-exact balance, with a maximum adjusted absolute SMD below 0.01, retaining 7,569 professors and a control-group ESS of 2,428. Thus, IPTW, CEM, and EB met the prespecified balance criterion across all assessed variables, whereas PSM retained substantial residual imbalance. Among the three methods that met the balance criterion, EB achieved the largest control-group ESS.

The matching and weighting analyses yielded consistently negative associations between academic inbreeding and relative citation impact. Table~\ref{tab:matching_results_relative} reports the average treatment effects on the treated (ATTs) for the four relative citation-impact outcomes. All 16 estimates were negative, of which 15 were statistically significant and one provided suggestive evidence of a negative association.

PSM produced the largest negative estimates: $-5.02$ percentile points for mwPR and $-3.78$, $-2.20$, and $-0.63$ percentage points for PP(top 10\%), PP(top 5\%), and PP(top 1\%), respectively (all $p<0.0001$). However, PSM retained substantial residual covariate imbalance, warranting caution in interpreting these estimates. IPTW yielded corresponding estimates of $-3.79$, $-2.68$, $-1.38$, and $-0.38$ (all $p<0.0001$). CEM produced the smallest negative estimates, at $-2.46$, $-1.77$, $-1.04$, and $-0.30$, respectively. The associations were statistically significant for mwPR ($p<0.0001$), PP(top 10\%) ($p=0.0002$), and PP(top 5\%) ($p=0.0020$), with suggestive evidence of a negative association with PP(top 1\%) ($p=0.0078$). EB yielded estimates of $-3.96$, $-2.84$, $-1.48$, and $-0.40$, respectively (all $p<0.0001$). Thus, the negative associations between academic inbreeding and all four relative citation-impact outcomes were consistent across the three methods that met the prespecified covariate balance criterion (IPTW, CEM, and EB).

\begin{table}[htbp]
\centering
\caption{Association between academic inbreeding and relative citation impact after statistical matching and weighting}
\label{tab:matching_results_relative}

\footnotesize
\renewcommand{\arraystretch}{1.15}
\setlength{\tabcolsep}{8pt}

\begin{tabular*}{0.84\textwidth}{
@{\extracolsep{\fill}}
l
S[table-format=-2.4,table-space-text-post={\textsuperscript{**}}]
S[table-format=-2.4,table-space-text-post={\textsuperscript{**}}]
S[table-format=-2.4,table-space-text-post={\textsuperscript{**}}]
S[table-format=-2.4,table-space-text-post={\textsuperscript{**}}]
@{}
}

\toprule
 &
\multicolumn{1}{c}{\textbf{PSM}} &
\multicolumn{1}{c}{\textbf{IPTW}} &
\multicolumn{1}{c}{\textbf{CEM}} &
\multicolumn{1}{c}{\textbf{EB}} \\

\midrule

\multicolumn{5}{@{}l}{\textbf{mwPR}} \\[1pt]
\quad ATT
& -5.02
& -3.79
& -2.46
& -3.96 \\
\quad Robust SE
& 0.32
& 0.41
& 0.53
& 0.39 \\
\quad \(P{>}|t|\)
& 0.0000\textsuperscript{**}
& 0.0000\textsuperscript{**}
& 0.0000\textsuperscript{**}
& 0.0000\textsuperscript{**} \\
\quad 95\% CI
& \multicolumn{1}{c}{[-5.64, -4.39]}
& \multicolumn{1}{c}{[-4.60, -2.99]}
& \multicolumn{1}{c}{[-3.50, -1.43]}
& \multicolumn{1}{c}{[-4.73, -3.18]} \\
\addlinespace[5pt]

\multicolumn{5}{@{}l}{\textbf{PP(top 10\%)}} \\[1pt]
\quad ATT
& -3.78
& -2.68
& -1.77
& -2.84 \\
\quad Robust SE
& 0.29
& 0.35
& 0.48
& 0.35 \\
\quad \(P{>}|t|\)
& 0.0000\textsuperscript{**}
& 0.0000\textsuperscript{**}
& 0.0002\textsuperscript{**}
& 0.0000\textsuperscript{**} \\
\quad 95\% CI
& \multicolumn{1}{c}{[-4.35, -3.20]}
& \multicolumn{1}{c}{[-3.38, -1.99]}
& \multicolumn{1}{c}{[-2.71, -0.84]}
& \multicolumn{1}{c}{[-3.53, -2.16]} \\
\addlinespace[5pt]

\multicolumn{5}{@{}l}{\textbf{PP(top 5\%)}} \\[1pt]
\quad ATT
& -2.20
& -1.38
& -1.04
& -1.48 \\
\quad Robust SE
& 0.20
& 0.23
& 0.34
& 0.23 \\
\quad \(P{>}|t|\)
& 0.0000\textsuperscript{**}
& 0.0000\textsuperscript{**}
& 0.0020\textsuperscript{**}
& 0.0000\textsuperscript{**} \\
\quad 95\% CI
& \multicolumn{1}{c}{[-2.59, -1.81]}
& \multicolumn{1}{c}{[-1.84, -0.93]}
& \multicolumn{1}{c}{[-1.71, -0.38]}
& \multicolumn{1}{c}{[-1.93, -1.03]} \\
\addlinespace[5pt]

\multicolumn{5}{@{}l}{\textbf{PP(top 1\%)}} \\[1pt]
\quad ATT
& -0.63
& -0.38
& -0.30
& -0.40 \\
\quad Robust SE
& 0.07
& 0.07
& 0.11
& 0.08 \\
\quad \(P{>}|t|\)
& 0.0000\textsuperscript{**}
& 0.0000\textsuperscript{**}
& 0.0078\textsuperscript{*}
& 0.0000\textsuperscript{**} \\
\quad 95\% CI
& \multicolumn{1}{c}{[-0.77, -0.50]}
& \multicolumn{1}{c}{[-0.52, -0.23]}
& \multicolumn{1}{c}{[-0.52, -0.08]}
& \multicolumn{1}{c}{[-0.54, -0.25]} \\

\bottomrule
\end{tabular*}

\vspace{2mm}

\begin{minipage}{\textwidth}
\footnotesize
\textit{Notes.} Reported are average treatment effects on the treated (ATTs), HC3 heteroskedasticity-robust standard errors (Robust SE), \(p\)-values (\(P\)) based on \(t\)-tests, and 95\% confidence intervals (CIs). Negative ATT estimates indicate lower research performance among academically inbred professors than among non-inbred professors. PP(top \(x\%\)) outcomes are reported in percentage points. Professors were balanced on academic age, academic title, first publication year, and fractional publication shares across the five broad ASJC areas (Physical Sciences, Life Sciences, Health Sciences, Social Sciences and Humanities, and Multidisciplinary). Physical Sciences was omitted as the reference area from the propensity-score specification but was included in the balance diagnostics. PSM = propensity score matching; IPTW = inverse probability of treatment weighting; CEM = coarsened exact matching; EB = entropy balancing. Significance levels: $^{*}0.005 \leq p < 0.05$ (suggestive evidence), $^{**}p < 0.005$ (statistically significant).
\end{minipage}

\end{table}

The matching and weighting analyses also yielded consistently negative associations between academic inbreeding and absolute research performance (Table~\ref{tab:matching_results_absolute}). All 16 ATT estimates were negative, although their magnitude and statistical significance varied across methods. PSM produced substantially larger negative estimates than the other approaches, with academically inbred professors having an estimated 22.61 fewer publications and 5.08, 2.86, and 0.71 fewer fractionally counted publications in the top 10\%, top 5\%, and top 1\%, respectively (all $p<0.0001$). These comparatively large PSM estimates should be interpreted cautiously given the substantial residual covariate imbalance.

\begin{table}[htbp]
\centering
\caption{Association between academic inbreeding and absolute publication output after statistical matching and weighting}
\label{tab:matching_results_absolute}

\footnotesize
\renewcommand{\arraystretch}{1.15}
\setlength{\tabcolsep}{8pt}

\begin{tabular*}{0.84\textwidth}{
@{\extracolsep{\fill}}
l
S[table-format=-2.4,table-space-text-post={\textsuperscript{**}}]
S[table-format=-2.4,table-space-text-post={\textsuperscript{**}}]
S[table-format=-2.4,table-space-text-post={\textsuperscript{**}}]
S[table-format=-2.4,table-space-text-post={\textsuperscript{**}}]
@{}
}

\toprule
 &
\multicolumn{1}{c}{\textbf{PSM}} &
\multicolumn{1}{c}{\textbf{IPTW}} &
\multicolumn{1}{c}{\textbf{CEM}} &
\multicolumn{1}{c}{\textbf{EB}} \\

\midrule

\multicolumn{5}{@{}l}{\textbf{Publications}} \\[1pt]
\quad ATT
& -22.61
& -3.82
& -3.18
& -0.94 \\
\quad Robust SE
& 2.51
& 2.16
& 3.29
& 2.09 \\
\quad \(P{>}|t|\)
& 0.0000\textsuperscript{**}
& 0.0766
& 0.3339
& 0.6505 \\
\quad 95\% CI
& \multicolumn{1}{c}{[-27.54, -17.69]}
& \multicolumn{1}{c}{[-8.06, 0.41]}
& \multicolumn{1}{c}{[-9.62, 3.27]}
& \multicolumn{1}{c}{[-5.03, 3.14]} \\
\addlinespace[5pt]

\multicolumn{5}{@{}l}{\textbf{P(top 10\%)}} \\[1pt]
\quad ATT
& -5.08
& -1.50
& -1.33
& -1.21 \\
\quad Robust SE
& 0.52
& 0.43
& 0.64
& 0.42 \\
\quad \(P{>}|t|\)
& 0.0000\textsuperscript{**}
& 0.0005\textsuperscript{**}
& 0.0374\textsuperscript{*}
& 0.0040\textsuperscript{**} \\
\quad 95\% CI
& \multicolumn{1}{c}{[-6.10, -4.06]}
& \multicolumn{1}{c}{[-2.36, -0.65]}
& \multicolumn{1}{c}{[-2.59, -0.08]}
& \multicolumn{1}{c}{[-2.04, -0.39]} \\
\addlinespace[5pt]

\multicolumn{5}{@{}l}{\textbf{P(top 5\%)}} \\[1pt]
\quad ATT
& -2.86
& -0.82
& -0.76
& -0.67 \\
\quad Robust SE
& 0.32
& 0.26
& 0.38
& 0.25 \\
\quad \(P{>}|t|\)
& 0.0000\textsuperscript{**}
& 0.0014\textsuperscript{**}
& 0.0473\textsuperscript{*}
& 0.0076\textsuperscript{*} \\
\quad 95\% CI
& \multicolumn{1}{c}{[-3.48, -2.24]}
& \multicolumn{1}{c}{[-1.33, -0.32]}
& \multicolumn{1}{c}{[-1.51, -0.01]}
& \multicolumn{1}{c}{[-1.16, -0.18]} \\
\addlinespace[5pt]

\multicolumn{5}{@{}l}{\textbf{P(top 1\%)}} \\[1pt]
\quad ATT
& -0.71
& -0.20
& -0.22
& -0.16 \\
\quad Robust SE
& 0.10
& 0.08
& 0.12
& 0.08 \\
\quad \(P{>}|t|\)
& 0.0000\textsuperscript{**}
& 0.0115\textsuperscript{*}
& 0.0783
& 0.0347\textsuperscript{*} \\
\quad 95\% CI
& \multicolumn{1}{c}{[-0.90, -0.52]}
& \multicolumn{1}{c}{[-0.36, -0.04]}
& \multicolumn{1}{c}{[-0.45, 0.02]}
& \multicolumn{1}{c}{[-0.31, -0.01]} \\

\bottomrule
\end{tabular*}

\vspace{2mm}

\begin{minipage}{\textwidth}
\footnotesize
\textit{Notes.} Reported are average treatment effects on the treated (ATTs), HC3 heteroskedasticity-robust standard errors (Robust SE), \(p\)-values (\(P\)) based on \(t\)-tests, and 95\% confidence intervals (CIs). Negative ATT estimates indicate lower absolute publication output among academically inbred professors than among non-inbred professors. Publications is the number of publications per professor. P(top 10\%), P(top 5\%), and P(top 1\%) are professor-level sums of publication-level fractional indicators for their respective top citation-impact groups. Professors were balanced on academic age, academic title, first publication year, and fractional publication shares across the five broad ASJC areas (Physical Sciences, Life Sciences, Health Sciences, Social Sciences and Humanities, and Multidisciplinary). Physical Sciences was omitted as the reference area from the propensity-score specification but was included in the balance diagnostics. PSM = propensity score matching; IPTW = inverse probability of treatment weighting; CEM = coarsened exact matching; EB = entropy balancing. Significance levels: $^{*}0.005 \leq p < 0.05$ (suggestive evidence), $^{**}p < 0.005$ (statistically significant).
\end{minipage}

\end{table}

For total publication output, the estimates were considerably smaller under the other three approaches. The ATT was $-3.82$ under IPTW ($p=0.0766$), $-3.18$ under CEM ($p=0.3339$), and $-0.94$ under EB ($p=0.6505$). None of these estimates reached the threshold for suggestive evidence.

For P(top 10\%), the estimated ATTs were $-1.50$ under IPTW ($p=0.0005$), $-1.33$ under CEM ($p=0.0374$), and $-1.21$ under EB ($p=0.0040$). The negative associations were statistically significant under IPTW and EB, with suggestive evidence under CEM. For P(top 5\%), the corresponding estimates were $-0.82$ ($p=0.0014$), $-0.76$ ($p=0.0473$), and $-0.67$ ($p=0.0076$), with a statistically significant negative association under IPTW and suggestive evidence under CEM and EB. For P(top 1\%), the estimated ATTs were $-0.20$ ($p=0.0115$), $-0.22$ ($p=0.0783$), and $-0.16$ ($p=0.0347$), respectively. None of these associations was statistically significant, although there was suggestive evidence of negative associations under IPTW and EB.

Overall, the three methods that met the prespecified covariate balance criterion yielded consistently negative associations between academic inbreeding and both relative citation impact and absolute research performance. Statistical evidence was stronger and more consistent for relative citation impact than for absolute research performance, particularly total publication output. Unlike the full regression specification, the matching and weighting analyses did not adjust for mobility, co-affiliations, or coauthorship. The negative associations observed in these analyses are therefore consistent with the regression results obtained before adjustment for these variables. However, differences in the adjustment sets, analytical samples, outcome scales, and estimands preclude direct comparisons of the estimated magnitudes.

\section{Discussion}
\label{sec:discussion}

\subsection{Academic inbreeding and research performance}

Academically inbred professors in the Austrian higher education system performed worse than their non-inbred counterparts across all eight indicators of research performance. These differences were largely accounted for statistically by international mobility and, to a lesser extent, domestic mobility. Inbred professors published fewer papers, had lower relative citation impact, and contributed fewer highly cited publications, with proportionally larger descriptive differences at more selective citation-impact thresholds. The negative associations were also consistently observed in the matching and weighting analyses, which accounted for differences in academic age, academic title, research field, and first publication year but not for mobility, co-affiliations, or collaboration. However, the negative associations with relative citation impact were substantially attenuated in the fully adjusted regression models, and none remained statistically significant. For absolute research performance, the associations reversed direction and became positive and statistically significant across all four indicators. These findings highlight the importance of accounting for differences in academic career characteristics when examining the association between academic inbreeding and research performance.

Our findings add to a literature reporting negative, null, and positive associations between academic inbreeding and research performance \citep{Horta2010,SmythMishra2014,Borenstein2022,KaradagCiftci2022}. Some of this heterogeneity may reflect differences not only in the performance indicators examined but also in the extent to which academic mobility and other career characteristics are accounted for. Differences in the definition of academic inbreeding may also contribute: whereas academic inbreeding is commonly defined by whether researchers obtained their doctorate at their employing institution, our classification relies on early and recent publication affiliations. Comparisons across studies should therefore consider differences in the definition of academic inbreeding, the measurement of research performance, and the explanatory variables included in the analyses.

\subsection{The role of international mobility}

International mobility emerged as the principal factor accounting statistically for the lower research performance observed among academically inbred professors. Inbred professors exhibited substantially less international mobility than their non-inbred counterparts, while international mobility was consistently positively associated with all eight research-performance indicators. The single-variable adjustment analyses showed that international mobility accounted for most of the negative associations with relative citation impact, with progressively greater attenuation at more selective citation-impact thresholds. Adjustment for international mobility alone also substantially attenuated or reversed the negative associations with absolute research performance. Domestic mobility contributed to the attenuation of these associations, particularly for absolute research performance, although to a considerably lesser extent than international mobility.

Other characteristics that may account for differences in research performance between inbred and non-inbred professors may themselves be shaped by international mobility. Internationally mobile researchers may have greater opportunities to establish co-affiliations, expand their coauthorship networks, and develop a larger core of coauthors accounting for more than half of their publications. Consistent with this interpretation, international mobility was positively correlated with co-affiliation share, median number of coauthors, and coauthor core size. Thus, the contributions of these characteristics to the attenuation of the observed performance differences may partly reflect their relationship with international mobility rather than independent explanatory mechanisms. International mobility may therefore play a more central role than suggested by considering each explanatory variable in isolation. These potential interrelationships are reflected in our conceptual framework (Figure~\ref{fig:dag}).

International mobility may provide access to different research environments, collaborative networks, and institutional resources, facilitating knowledge exchange and exposure to new research practices \citep{Scellato2015,Petersen2018}. Such opportunities may contribute to research performance, including citation impact \citep{Sugimoto2017}. However, internationally mobile researchers may also differ from less-mobile researchers in characteristics that are not fully captured by our analyses, such as prior research performance and career opportunities. Moreover, academic inbreeding and international mobility were reconstructed from related publication affiliation histories, and mobility and research performance were measured over potentially overlapping periods. Consequently, the observed associations may partly reflect differences in career trajectories and selection into international mobility, rather than solely the effects of mobility itself. Neither the attenuation of the estimated associations nor the correlations among explanatory variables establish causal pathways.

\subsection{Methodological implications}

Beyond the empirical findings, this study illustrates how publication and affiliation histories can be used to investigate academic inbreeding at scale when comprehensive educational and employment records are unavailable. By linking institutional staff data with bibliographic records, we reconstructed early-career institutional affiliations, academic mobility, and research performance, enabling systematic comparisons across professors and academic positions. This approach offers an alternative to conventional doctoral-institution-based classifications, which can be difficult to apply across entire higher education systems without detailed individual career records. However, the resulting measure captures institutional ties observed in publication histories rather than doctoral training directly, and its reliability depends on the completeness of Scopus records and the accuracy of author disambiguation and institutional harmonization.

\subsection{Limitations}
\label{sec:limitations}

Several limitations should be considered when interpreting our findings. First, our bibliometric classification of academic inbreeding relies on publication affiliations rather than complete educational and employment histories. Early-career affiliations may reflect doctoral training, employment, or other institutional relationships, while researchers may have obtained their PhD at an institution without publishing under its affiliation. Our classification therefore identifies a match between early and recent institutional affiliations rather than doctoral inbreeding directly. A manual comparison with doctoral-degree-based classifications showed agreement for 231 of 256 professors (90.2\%), indicating substantial correspondence but also differences arising from the underlying definitions and available career information.

Second, the reconstruction of publication and affiliation histories depends on the coverage and accuracy of Scopus data. Missing publications, incomplete affiliation information, and errors in author disambiguation or institutional mapping may affect both the classification of academic inbreeding and the derived performance indicators. Sensitivity analyses restricting publication histories retained some of the principal associations, although their statistical significance varied across indicators.

Third, given the observational design, any causal inferences must remain tentative and be interpreted with great caution. Although regression, matching, and weighting approaches account for observed differences between inbred and non-inbred professors, unobserved characteristics may influence both academic careers and research performance. Moreover, our analysis is restricted to researchers who attained professorships, and selection into these positions may differ between inbred and non-inbred researchers, potentially affecting the estimated associations. Academic inbreeding and international mobility are also reconstructed from related publication affiliation histories, while mobility and research performance are measured over potentially overlapping periods. Nevertheless, changes in the estimated associations after adjustment for international mobility are consistent with a mediating effect (Figure~\ref{fig:dag}).

Finally, bibliometric indicators capture only selected dimensions of research performance and may not fully reflect applied research, knowledge transfer, and other contributions, particularly at UASs. Furthermore, the analysis is restricted to professors at Austrian universities and UASs with identifiable Scopus publication records. The findings may therefore not generalize to other academic career stages or research systems with different institutional structures and mobility patterns.

Our analyses did not exclude self-citations in assessing research performance. Future work should examine whether self-citations based on different definitions (e.g. from same author or from any author in the same paper) may also be different in inbred versus non-inbred faculty \citep{ioannidis2015generalized}.

\subsection{Future research}

Future research could address several of these limitations by combining bibliometric data with more complete educational and employment histories, allowing academic inbreeding and mobility trajectories to be identified more precisely. Further validation against doctoral and employment records across larger and more diverse samples could also help assess the reliability of affiliation-based classifications. Longitudinal studies following researchers from early career stages could examine selection into professorships and distinguish mobility experiences from subsequent research performance. Quasi-experimental designs exploiting institutional or policy changes could provide stronger evidence on the role of international mobility and its potential mediating effect on the association between academic inbreeding and research performance.

Extending the framework to other European research systems could enable systematic cross-country comparisons, revealing whether the prevalence of academic inbreeding and its association with research performance vary across institutional structures, recruitment practices, and patterns of academic mobility.

Future research could also examine the institutional and social mechanisms underlying academic inbreeding. \citet{GokturkHorta2026} argue that academic inbreeding is embedded in institutional cultures, recruitment practices, and academic networks that may shape researchers' career trajectories and scientific activities. Combining bibliometric data with interviews or surveys of professors and members of appointment committees could help explain the differences in international mobility observed in our study and how institutional networks and recruitment practices relate to research performance. Co-authorship network analyses could further investigate how differences in research collaboration networks relate to academic inbreeding, international mobility, and research performance.

Finally, future work should evaluate whether inbreeding also has other negative consequences in the scientific literature besides diminished research performance. For example, it has been suggested that some types of inbreeding lead to tightly knit communities/cliques of scholars that are closely aligned in their views and do not allow truly independent replication and falsification of scientific work \citep{ioannidis2012scientific}. Moreover, it would be worth clarifying the associations of inbreeding with self-citation practices, but also with broader aspects of research integrity \citep{ioannidis2026science}.

\section{Conclusion}
\label{sec:conclusion}

This study developed a bibliometric framework to classify academic inbreeding using publication affiliation histories.
Academically inbred professors in Austria perform worse than non-inbred professors, with larger differences for highly cited research.
These differences are largely explained statistically by international mobility and, to a lesser extent, by domestic mobility.

These findings have potential policy implications for faculty recruitment and promotion. 
Current practices are often idiosyncratic and subjective, highlighting the need for better empirical evidence.
Randomized, experimental studies that would assess causal effects directly would be ideal and have been recommended \citep{moher2016academic,moher2018assessing}, but they are difficult to do. 
Some trials have already been done on features such as gender \citep{carnes2015effect}. 
In the absence of experimental evidence, the insights obtained from our study may be considered acceptable to inform the discussion of how to optimize institutional recruitment and promotion practices \citep{ioannidis2018all}. Institutional policies that limit internal appointments and/or promotions of candidates without substantial external, particularly international, experience (e.g., tenure-track positions for researchers who never left their doctoral institution) may help improve research impact. One strategy may be that internal candidates could remain eligible after acquiring substantial academic experience elsewhere. Continuous auditing of research performance indicators for inbred and non-inbred faculty may also help understand whether the patterns that we observed may change over time.


\section*{Author Contributions}

Christoph Schlager: Conceptualization, Data curation, Formal analysis, Investigation, Methodology, Software, Supervision, Visualization, Writing---original draft.
Lutz Bornmann: Data curation, Formal analysis, Methodology, Supervision, Writing---review \& editing.
John P. A. Ioannidis: Methodology, Supervision, Writing---review \& editing.
Gerald Schweiger: Conceptualization, Data curation, Formal analysis, Methodology, Supervision, Writing---review \& editing.

\section*{Competing Interests}
The authors declare no competing interests.

\section*{Funding Information}

This research received no external funding.

\section*{Data and Code Availability}
\label{sec:data_code}

Bibliometric data were derived from Scopus data (Elsevier) accessed via the Scopus APIs. Scopus is a registered trademark of Elsevier B.V. Further bibliometric data were derived from a bibliometric in-house database of the Max Planck Society (MPG). This database was developed and is maintained in cooperation with the Information Retrieval Service of the CPT Section (IVS-CPT) at the Max Planck Institute for Solid State Research. The database is derived from the Scopus database via the German Kompetenznetzwerk Bibliometrie (\url{https://bibliometrie.info/en/about-kb/}), funded by the German Federal Ministry of Research, Technology and Space (grant 16WIK2101A).

The institutional staff records and researcher-level analytical data are not publicly available due to data protection considerations.

The source code for the complete data processing and analysis pipeline, including data preprocessing, author matching and disambiguation, construction of researcher-level indicators, regression analyses, and statistical matching, is publicly available in the GitHub repository (version v0.12.0; \url{https://github.com/Metascience-TU-Wien/academic-inbreeding}). To facilitate computational reproducibility, a prebuilt Docker container image (version 0.12.0) containing the software environment and command-line tools required to execute the pipeline is available through the GitHub Container Registry (\url{https://github.com/Metascience-TU-Wien/academic-inbreeding/pkgs/container/academic-inbreeding}).

\section*{Declaration of Generative AI Use}

We used generative AI tools (ChatGPT by OpenAI and Claude by Anthropic) to assist with language editing, refining the wording and structure of selected passages, and supporting the literature review. We also used OpenCode as an AI-assisted coding tool for code refactoring, maintenance, and documentation of the data processing and analysis pipeline. In addition, we used ChatGPT for institutional affiliation harmonization and an OpenCode research agent to construct the author disambiguation reference dataset, as described in the Methods section. We critically reviewed and verified AI-assisted text and literature references against the original sources and reviewed and tested AI-assisted code. The study design, methodological decisions, statistical analyses, and interpretation of the results remained the responsibility of the authors.


\bibliography{references}

\end{document}




\title{
    \textbf{Supplementary Information}\\[1em]
    \large Academic Inbreeding: Does it boost or hinder performance in the Austrian Research System?
}

\author{
Christoph Schlager$^{1,3}$ \qquad
Lutz Bornmann$^{2}$ \\[4pt]
John~P.~A.~Ioannidis$^{4,5}$ \qquad
Gerald Schweiger$^{1,3}$
}

\date{}

\maketitle


\begin{center}
\begin{spacing}{1.0}
\small
$^{1}$Metascience, TU Wien, Vienna, Austria\\
$^{2}$Max Planck Society, Munich, Germany\\
$^{3}$Complexity Science Hub, Vienna, Austria\\
$^{4}$Departments of Medicine, of Epidemiology and Population Health,
and of Biomedical Data Science, and
$^{5}$Meta-Research Innovation Center at Stanford (METRICS),
Stanford University, Palo Alto, CA, USA\\[4pt]
Corresponding author: \texttt{christoph.schlager@tuwien.ac.at},
ORCID: 0009-0008-6532-0239
\end{spacing}
\end{center}

\clearpage

\renewcommand{\thesection}{S\arabic{section}}

\section{Validation of the affiliation harmonization}
\label{sec:supp_affiliation_harmonization}

We evaluated the Austrian affiliation harmonization against the manually curated parent-organization mapping from \citet{Schlager2026}. Of the 6,756 affiliation records in the reference dataset, 2,666 had an existing parent-organization assignment and were included in the evaluation. We applied the semi-automated harmonization procedure without providing the manually curated parent assignments as input and compared the resulting assignments with the reference.

Of the 2,666 affiliations with a known reference parent, 2,399 (90.0\%) received a parent assignment, leaving 267 unresolved. An assignment was considered correct if the assigned organization was either the reference parent itself or an organization recorded under that parent in the reference mapping. Of the 2,365 assignments that could be evaluated, 2,277 were correct and 88 differed, corresponding to a parent-identity agreement of 96.3\%. The remaining 34 assignments could not be evaluated because the assigned organization differed from the reference parent and had no parent assignment in the reference mapping. Overall, 2,277 of the 2,666 affiliations (85.4\%) received a parent assignment that agreed with the reference.

We additionally assessed whether affiliations belonging to the same parent organization were consistently grouped. Pairwise evaluation among the 2,399 assigned affiliations yielded a precision of 90.3\%, recall of 84.3\%, and F1-score of 87.2\%. These results indicate high agreement in parent identification, although some affiliations remained unresolved or were assigned to different institutional groups. As the reference mapping was also used to examine discrepancies during method development, these results represent internal validation rather than an independent out-of-sample assessment.

As affiliation matching was performed using GPT-6 with high reasoning effort, individual assignments may vary across repeated executions because the model is not fully deterministic.
\section{Validation of the academic inbreeding classification}
\label{sec:supp_inbreeding_classification}

We validated the automated affiliation-based classification of academic inbreeding against a manually coded reference based primarily on the conventional PhD-based definition. In selecting researchers for manual validation, we aimed to achieve a balance between academically inbred and non-inbred professors and between technical and other universities, while also including professors from UASs. The validation sample comprised 256 researchers whose academic careers were reconstructed using publicly available CVs and information from institutional and other websites. Researchers were classified as academically inbred if their current institution was the institution that awarded their doctoral degree, and as non-inbred otherwise. This definition concerns current institutional affiliation rather than previous academic appointments. Thus, researchers who obtained a professorship at their PhD-awarding institution but subsequently moved to another institution were classified as non-inbred.

Academic careers at UASs required particular consideration because Austrian UASs do not have independent doctoral degree-awarding authority. Doctoral research can, however, be conducted at a UAS while the degree is formally awarded by a university in Austria or abroad. The degree-awarding institution may therefore differ from the institution where the doctoral research was conducted. For researchers employed at UASs, we used CVs to determine whether they held a research position at their current UAS during their doctoral studies. Where available, information on doctoral cooperation between the UAS and the degree-awarding university provided additional evidence. Researchers were classified as academically inbred if the available evidence indicated that their doctoral research had been conducted at their current UAS in cooperation with the degree-awarding university.

We compared the manually coded reference with the automated classification derived from early-career and most recent publication affiliations, as described in Section~3.2.

The automated classification agreed with the manual reference for 231 of 256 researchers (90.2\%; Table~\ref{tab:inbreeding_validation}), yielding 95 true positives, 136 true negatives, 14 false positives and 11 false negatives. Precision, sensitivity and specificity were 87.2\%, 89.6\% and 90.7\%, respectively, with an $F_1$ score of 0.884.

Agreement with the manual reference was 91.8\% (90 of 98 researchers) at technical universities, 89.8\% (97 of 108) at other universities and 88.0\% (44 of 50) at UASs. Despite similar levels of overall agreement, precision was lower at UASs (61.5\%) than at technical universities (93.9\%) and other universities (87.2\%). Only nine of the 50 researchers at UASs were classified as academically inbred in the manual reference. Classifying all researchers in this subsample as non-inbred would have yielded an agreement of 82.0\%. The relatively high overall agreement at UASs should therefore be interpreted in light of this class imbalance and the limited number of positive cases. Moreover, uncertainty in establishing the institution where doctoral research was conducted may affect the reliability of the manual reference itself.

\begin{table}[htbp]
\centering
\caption{\textbf{Validation of the automated affiliation-based classification of academic inbreeding by institution type.}}
\label{tab:inbreeding_validation}

\small
\renewcommand{\arraystretch}{1.2}
\setlength{\tabcolsep}{6pt}

\begin{tabular*}{\textwidth}{@{\extracolsep{\fill}}lrrrrrr@{}}
\toprule
& & \multicolumn{2}{c}{CV-based: inbred}
  & \multicolumn{2}{c}{CV-based: non-inbred}
  & \\
\cmidrule(lr){3-4}
\cmidrule(lr){5-6}
Institution type
    & $N$
    & Inbred
    & Non-inbred
    & Inbred
    & Non-inbred
    & Agreement (\%) \\
\midrule
Technical universities
    & 98  & 46 & 5  & 3  & 44  & 91.8 \\
Other universities
    & 108 & 41 & 5  & 6  & 56  & 89.8 \\
Universities of applied sciences
    & 50  & 8  & 1  & 5  & 36  & 88.0 \\
\midrule
\textbf{Total}
    & \textbf{256}
    & \textbf{95}
    & \textbf{11}
    & \textbf{14}
    & \textbf{136}
    & \textbf{90.2} \\
\bottomrule
\end{tabular*}

\vspace{0.5em}

\begin{minipage}{\textwidth}
\footnotesize
The manually coded CV-based classification served as the reference.
Within each reference category, counts indicate the outcomes of the
automated affiliation-based classification.
Agreement is the proportion of researchers classified identically
by both approaches.
Overall precision, sensitivity and specificity were
87.2\%, 89.6\% and 90.7\%, respectively, with an $F_1$ score of 0.884.
\end{minipage}

\end{table}

We investigated all 25 discordant cases to identify the sources of disagreement between the manual and automatic classifications. For each case, we reviewed the available CV information alongside the researcher's Scopus author profile, including publication dates, institutional affiliations, and affiliation histories. This allowed us to assess whether the disagreement reflected incomplete publication coverage, differences between publication affiliations and doctoral training, or other bibliographic and institutional circumstances. The review revealed several recurring patterns.

First, the Scopus-observed publication histories did not always capture the period of doctoral training. Researchers may not have published during their doctorate, or their publications from this period may not be indexed in Scopus. Consequently, the earliest available publications may represent a later career stage rather than the institution where doctoral training took place. This could produce false positives when the first observed publications were affiliated with the current institution despite doctoral training elsewhere, or false negatives when the relevant early affiliation with the doctoral institution was missing.

Second, publication affiliations did not always correspond to the institution of doctoral training. Some researchers published while affiliated with their current institution before completing a doctorate elsewhere. Such affiliations may reflect earlier employment, continued collaborations, or retained institutional ties during periods of mobility. Researchers who subsequently returned to their original institution could therefore be classified as inbred despite obtaining their PhD elsewhere. Conversely, some researchers published at other institutions before beginning doctoral training at their current institution, resulting in false negatives. Other false positives occurred when researchers joined their current institution shortly after completing their doctorate, causing the institutional transition to fall within the early-publication window used for classification.

Finally, a small number of disagreements reflected specific bibliographic or institutional circumstances. In one case, a Scopus author profile contained publications with affiliations predating the researcher's documented academic career, suggesting possible author misattribution. Institutional restructuring also affected the classification. This was particularly relevant for the Medical University of Innsbruck, which became an independent university in 2004 after previously forming the Medical Faculty of the University of Innsbruck. Treating predecessor and successor organizations as distinct institutions can therefore produce an apparent institutional change despite continuity in the researcher's academic environment.

Overall, the manual validation indicates that the affiliation-based approach closely approximates the manually coded reference, with agreement exceeding 90\%, although the two measures are not conceptually identical. The review showed that disagreements mainly arose from incomplete temporal coverage of publication histories, differences between publication affiliations and doctoral training, institutional mobility, and specific bibliographic or institutional circumstances. The affiliation-based measure should therefore be interpreted as an indicator of early institutional embeddedness and subsequent institutional continuity rather than as a direct reconstruction of doctoral training.

\section{Comparison of regression model specifications}
\label{sec:supp_model_comparison}

In this section, we compare ten regression specifications with different sets of explanatory variables. The research-performance indicators, operationalization of academic inbreeding, and additional explanatory variables are defined in Tables~3 and~4 of the main text. The operationalization of mobility varies across specifications. Total mobility is defined as the sum of domestic and international mobility years and enters Models~2 and~4 untransformed. When included separately, domestic and international mobility years are transformed using $\log_{10}(1+x)$. Model~9 includes both mobility shares, whereas Model~10 includes only the domestic mobility share. Each specification was estimated separately for the four relative citation-impact and four absolute research-performance outcomes, using the same analytical sample of 7,569 professors.

Across the ten specifications for the relative citation-impact outcomes (Tables~\ref{tab:supp_hazenpercmed_models}--\ref{tab:supp_pptop1_models}), the direction and magnitude of the estimated associations with academic inbreeding varied with the inclusion of additional explanatory variables. In Model~1, academic inbreeding was negatively and statistically significantly associated with all four outcomes. The inclusion of total mobility in Model~2 attenuated all four associations, with the negative association with PP(top 1\%) no longer reaching the threshold for suggestive evidence. In Models~3--5, which distinguished international mobility from domestic or total mobility, the estimated coefficients for academic inbreeding were positive across all four outcomes. The positive associations with PP(top 5\%) and PP(top 1\%) were statistically significant in all three specifications.

The inclusion of the log-transformed median number of coauthors in Model~6 yielded more negative or less positive estimates across all four relative citation-impact outcomes compared with Model~5. Allowing for a nonlinear association with academic age in Model~7 shifted all four estimates in a positive direction relative to Model~6. In the comprehensive specification (Model~9), the estimated coefficients for academic inbreeding were substantially smaller in absolute magnitude than in Model~1. None of the four associations was statistically significant, although there was suggestive evidence of a positive association with PP(top 1\%).

Several additional associations were consistent across specifications. International mobility was positively and statistically significantly associated with all four relative citation-impact outcomes whenever included. The coefficients for log-transformed domestic mobility were negative across the intermediate specifications, whereas domestic mobility share was positively and statistically significantly associated with all four outcomes in Model~9. The log-transformed co-affiliation share and median number of coauthors were positively and statistically significantly associated with all four outcomes across the specifications in which they were included. The log-transformed coauthor core size was positively associated with all four outcomes in Models~9 and~10, with suggestive evidence in Model~9 and statistically significant associations in Model~10. For coauthor majority coverage, there was suggestive evidence of a negative association with PP(top 1\%) in Model~9. In Model~10, the corresponding association was statistically significant, and there was suggestive evidence of a negative association with PP(top 5\%). Relative to Full Prof., FH-Prof.\ showed consistently lower relative citation impact across outcomes and specifications, whereas estimates for the other academic titles were less uniform.

Model~9, the comprehensive specification, yielded the lowest AIC and BIC for all four relative citation-impact outcomes. Model~10 was identical to Model~9 except that international mobility share was excluded. Under this specification, the estimated associations between academic inbreeding and relative citation impact became more negative and were statistically significant across all four outcomes. The estimated coefficient for mwPR was $-2.38$ percentile points, and the coefficients for the log-transformed PP(top 10\%), PP(top 5\%), and PP(top 1\%) were $-0.0074$, $-0.0038$, and $-0.0011$, respectively (all $p<0.005$).

\providecommand{\coef}[3]{#1 & .#2\textsuperscript{#3}}
\providecommand{\coefn}[2]{#1 & .#2}
\providecommand{\se}[2]{(#1 & .#2)}
\providecommand{\na}{\multicolumn{2}{c}{--}}
\providecommand{\txt}[1]{\multicolumn{2}{c}{#1}}
\providecommand{\fit}[1]{\multicolumn{2}{c}{\scriptsize #1}}

\begin{table}[htbp]
\centering
\caption{Association between academic inbreeding and mwPR across regression model specifications (\(n=7{,}569\))}
\label{tab:supp_hazenpercmed_models}
\scriptsize
\renewcommand{\arraystretch}{1.12}
\setlength{\tabcolsep}{3pt}
\resizebox{\textwidth}{!}{%
\begin{tabular}{@{}p{5.2cm}*{10}{r@{}l}@{}}
\toprule
{} & \multicolumn{2}{c}{\textbf{M1}} & \multicolumn{2}{c}{\textbf{M2}} & \multicolumn{2}{c}{\textbf{M3}} & \multicolumn{2}{c}{\textbf{M4}} & \multicolumn{2}{c}{\textbf{M5}} & \multicolumn{2}{c}{\textbf{M6}} & \multicolumn{2}{c}{\textbf{M7}} & \multicolumn{2}{c}{\textbf{M8}} & \multicolumn{2}{c}{\textbf{M9}} & \multicolumn{2}{c}{\textbf{M10}} \\
\midrule
Academic inbreeding & \coef{-4}{68}{**} & \coef{-2}{62}{**} & \coefn{0}{65} & \coef{0}{75}{*} & \coefn{0}{59} & \coef{-0}{97}{**} & \coefn{-0}{41} & \coefn{-0}{28} & \coefn{-0}{48} & \coef{-2}{38}{**} \\
{} & \se{0}{31} & \se{0}{35} & \se{0}{35} & \se{0}{35} & \se{0}{35} & \se{0}{34} & \se{0}{34} & \se{0}{33} & \se{0}{32} & \se{0}{29} \\[2pt]
Academic age & \coef{0}{10}{**} & \coefn{-0}{01} & \coefn{-0}{03} & \coefn{0}{00} & \coefn{-0}{01} & \coefn{-0}{03} & \coef{0}{39}{**} & \coefn{0}{03} & \coef{0}{55}{**} & \coef{0}{57}{**} \\
{} & \se{0}{02} & \se{0}{02} & \se{0}{02} & \se{0}{02} & \se{0}{02} & \se{0}{02} & \se{0}{06} & \se{0}{02} & \se{0}{05} & \se{0}{05} \\[2pt]
Academic age$^2$ & \na & \na & \na & \na & \na & \na & \coef{-0}{01}{**} & \na & \na & \na \\
{} & \na & \na & \na & \na & \na & \na & \se{0}{00} & \na & \na & \na \\[2pt]
\addlinespace[4pt]
\multicolumn{21}{@{}l}{\textit{Academic title (ref.: Full Prof.)}} \\[1pt]
\quad Ao.\ Prof. & \coef{-1}{10}{**} & \coefn{-0}{31} & \coefn{0}{45} & \coefn{0}{23} & \coefn{0}{49} & \coef{-0}{80}{*} & \coef{-1}{05}{**} & \coefn{-0}{17} & \coefn{-0}{39} & \coef{-1}{06}{**} \\
{} & \se{0}{34} & \se{0}{35} & \se{0}{34} & \se{0}{34} & \se{0}{34} & \se{0}{33} & \se{0}{33} & \se{0}{33} & \se{0}{32} & \se{0}{31} \\[2pt]
\quad Ass.\ Prof. & \coefn{1}{05} & \coef{1}{49}{*} & \coef{1}{82}{**} & \coef{1}{68}{*} & \coef{1}{75}{**} & \coefn{-0}{17} & \coefn{0}{07} & \coefn{0}{52} & \coefn{-0}{45} & \coefn{-0}{55} \\
{} & \se{0}{63} & \se{0}{63} & \se{0}{61} & \se{0}{61} & \se{0}{60} & \se{0}{60} & \se{0}{60} & \se{0}{59} & \se{0}{58} & \se{0}{59} \\[2pt]
\quad FH-Ass.\ Prof. & \coefn{1}{84} & \coefn{2}{19} & \coefn{4}{17} & \coefn{4}{59} & \coefn{3}{84} & \coefn{0}{68} & \coefn{1}{87} & \coefn{-0}{74} & \coefn{-1}{43} & \coefn{-2}{88} \\
{} & \se{3}{00} & \se{3}{03} & \se{3}{05} & \se{3}{05} & \se{3}{03} & \se{2}{95} & \se{2}{99} & \se{2}{74} & \se{2}{76} & \se{2}{73} \\[2pt]
\quad FH-Prof. & \coef{-4}{25}{**} & \coef{-3}{65}{**} & \coef{-1}{69}{*} & \coef{-1}{50}{*} & \coef{-1}{61}{*} & \coef{-3}{31}{**} & \coef{-2}{74}{**} & \coef{-4}{31}{**} & \coef{-4}{81}{**} & \coef{-6}{01}{**} \\
{} & \se{0}{74} & \se{0}{74} & \se{0}{74} & \se{0}{74} & \se{0}{74} & \se{0}{73} & \se{0}{73} & \se{0}{73} & \se{0}{73} & \se{0}{72} \\[2pt]
Total mobility & \na & \coef{0}{33}{**} & \na & \coef{-0}{31}{**} & \na & \na & \na & \na & \na & \na \\
{} & \na & \se{0}{02} & \na & \se{0}{03} & \na & \na & \na & \na & \na & \na \\[2pt]
$\log_{10}[1+\text{Domestic mobility}]$ & \na & \na & \coefn{-0}{76} & \na & \coefn{-0}{65} & \coef{-2}{84}{**} & \coef{-2}{58}{**} & \coefn{-0}{72} & \na & \na \\
{} & \na & \na & \se{0}{41} & \na & \se{0}{40} & \se{0}{40} & \se{0}{40} & \se{0}{44} & \na & \na \\[2pt]
$\log_{10}[1+\text{International mobility}]$ & \na & \na & \coef{11}{27}{**} & \coef{15}{30}{**} & \coef{9}{94}{**} & \coef{6}{62}{**} & \coef{6}{75}{**} & \coef{6}{78}{**} & \na & \na \\
{} & \na & \na & \se{0}{41} & \se{0}{65} & \se{0}{43} & \se{0}{43} & \se{0}{43} & \se{0}{43} & \na & \na \\[2pt]
Domestic mobility share & \na & \na & \na & \na & \na & \na & \na & \na & \coef{4}{02}{**} & \coefn{1}{06} \\
{} & \na & \na & \na & \na & \na & \na & \na & \na & \se{0}{77} & \se{0}{73} \\[2pt]
International mobility share & \na & \na & \na & \na & \na & \na & \na & \na & \coef{9}{29}{**} & \na \\
{} & \na & \na & \na & \na & \na & \na & \na & \na & \se{0}{72} & \na \\[2pt]
$\log_{10}[1+\text{Co-affiliation share}]$ & \na & \na & \na & \na & \coef{29}{47}{**} & \coef{18}{27}{**} & \coef{16}{93}{**} & \coef{16}{79}{**} & \coef{13}{57}{**} & \coef{22}{78}{**} \\
{} & \na & \na & \na & \na & \se{3}{12} & \se{3}{11} & \se{3}{07} & \se{3}{15} & \se{3}{13} & \se{3}{04} \\[2pt]
$\log_{10}[1+\text{Median coauthors}]$ & \na & \na & \na & \na & \na & \coef{13}{16}{**} & \coef{12}{02}{**} & \coef{20}{18}{**} & \coef{15}{62}{**} & \coef{16}{27}{**} \\
{} & \na & \na & \na & \na & \na & \se{0}{60} & \se{0}{62} & \se{1}{17} & \se{1}{31} & \se{1}{32} \\[2pt]
$\log_{10}[1+\text{Coauthor core size ($>50\%$)}]$ & \na & \na & \na & \na & \na & \na & \na & \na & \coef{1}{19}{*} & \coef{2}{26}{**} \\
{} & \na & \na & \na & \na & \na & \na & \na & \na & \se{0}{61} & \se{0}{61} \\[2pt]
Coauthor majority coverage & \na & \na & \na & \na & \na & \na & \na & \na & \coefn{1}{75} & \coefn{1}{05} \\
{} & \na & \na & \na & \na & \na & \na & \na & \na & \se{1}{09} & \se{1}{10} \\[2pt]
First publication year & \na & \na & \na & \na & \na & \na & \na & \na & \coef{0}{52}{**} & \coef{0}{55}{**} \\
{} & \na & \na & \na & \na & \na & \na & \na & \na & \se{0}{05} & \se{0}{05} \\[2pt]
\addlinespace[4pt]
ASJC field shares & \txt{No} & \txt{No} & \txt{No} & \txt{No} & \txt{No} & \txt{No} & \txt{No} & \txt{Yes} & \txt{Yes} & \txt{Yes} \\
\midrule
Adjusted $R^2$ & \txt{0.05} & \txt{0.07} & \txt{0.12} & \txt{0.13} & \txt{0.13} & \txt{0.19} & \txt{0.20} & \txt{0.25} & \txt{0.27} & \txt{0.25} \\
AIC & \fit{61,038} & \fit{60,876} & \fit{60,417} & \fit{60,351} & \fit{60,337} & \fit{59,784} & \fit{59,682} & \fit{59,308} & \fit{59,090} & \fit{59,219} \\
BIC & \fit{61,093} & \fit{60,938} & \fit{60,487} & \fit{60,421} & \fit{60,413} & \fit{59,867} & \fit{59,772} & \fit{59,572} & \fit{59,374} & \fit{59,496} \\
\bottomrule
\end{tabular}%
}
\vspace{2mm}
\begin{minipage}{\textwidth}
\scriptsize
\textit{Notes.} $N=7{,}569$ in all models. Reported are regression coefficients (Coef.) from ordinary least squares (OLS). The dependent variable is the mean weighted percentile rank (mwPR). mwPR effects are expressed in percentile points. HC3 heteroskedasticity-robust standard errors (Robust SE); p-values are from two-sided tests based on the standard normal distribution ($z$-tests). Full Professor (Full Prof.) is the reference category for academic title; academic-title abbreviations are defined in Table~1. Research-field composition is represented by fractional publication shares across 27 major fields of the All Science Journal Classification (ASJC), with Medicine as the reference field because it has the largest overall publication share. Significance levels: $^{*}0.005 \leq p < 0.05$ (suggestive evidence), $^{**}p < 0.005$ (statistically significant). Variables marked $\log_{10}[1+x]$ use the base-10 logarithm of one plus their original values, without rescaling. Definitions and calculations of the dependent variables and academic inbreeding are provided in Table~3, and those of the additional covariates in Table~4. M1--M10 denote different regression specifications. Dashes indicate terms omitted from a specification. AIC denotes the Akaike information criterion; BIC denotes the Bayesian information criterion. Lower AIC and BIC indicate a preferable balance between model fit and complexity for comparable models fitted to the same outcome and sample.
\end{minipage}
\end{table}

\providecommand{\coef}[3]{#1 & .#2\textsuperscript{#3}}
\providecommand{\coefn}[2]{#1 & .#2}
\providecommand{\se}[2]{(#1 & .#2)}
\providecommand{\na}{\multicolumn{2}{c}{--}}
\providecommand{\txt}[1]{\multicolumn{2}{c}{#1}}
\providecommand{\fit}[1]{\multicolumn{2}{c}{\scriptsize #1}}

\begin{table}[htbp]
\centering
\caption{Association between academic inbreeding and $\log_{10}[1+\text{PP(top 10\%)}]$ across regression model specifications (\(n=7{,}569\))}
\label{tab:supp_pptop10_models}
\scriptsize
\renewcommand{\arraystretch}{1.12}
\setlength{\tabcolsep}{3pt}
\resizebox{\textwidth}{!}{%
\begin{tabular}{@{}p{5.2cm}*{10}{r@{}l}@{}}
\toprule
{} & \multicolumn{2}{c}{\textbf{M1}} & \multicolumn{2}{c}{\textbf{M2}} & \multicolumn{2}{c}{\textbf{M3}} & \multicolumn{2}{c}{\textbf{M4}} & \multicolumn{2}{c}{\textbf{M5}} & \multicolumn{2}{c}{\textbf{M6}} & \multicolumn{2}{c}{\textbf{M7}} & \multicolumn{2}{c}{\textbf{M8}} & \multicolumn{2}{c}{\textbf{M9}} & \multicolumn{2}{c}{\textbf{M10}} \\
\midrule
Academic inbreeding & \coef{-0}{0133}{**} & \coef{-0}{0060}{**} & \coef{0}{0030}{*} & \coef{0}{0035}{**} & \coef{0}{0028}{*} & \coefn{-0}{0012} & \coefn{0}{0001} & \coefn{0}{0003} & \coefn{-0}{0001} & \coef{-0}{0074}{**} \\
{} & \se{0}{0011} & \se{0}{0012} & \se{0}{0012} & \se{0}{0012} & \se{0}{0012} & \se{0}{0012} & \se{0}{0012} & \se{0}{0012} & \se{0}{0011} & \se{0}{0010} \\[2pt]
Academic age & \coef{0}{0002}{**} & \coef{-0}{0002}{**} & \coef{-0}{0002}{**} & \coef{-0}{0002}{**} & \coef{-0}{0001}{*} & \coef{-0}{0002}{**} & \coef{0}{0007}{**} & \coefn{0}{0000} & \coef{0}{0011}{**} & \coef{0}{0011}{**} \\
{} & \se{0}{0001} & \se{0}{0001} & \se{0}{0001} & \se{0}{0001} & \se{0}{0001} & \se{0}{0001} & \se{0}{0002} & \se{0}{0001} & \se{0}{0001} & \se{0}{0001} \\[2pt]
Academic age$^2$ & \na & \na & \na & \na & \na & \na & \coef{-0}{0000}{**} & \na & \na & \na \\
{} & \na & \na & \na & \na & \na & \na & \se{0}{0000} & \na & \na & \na \\[2pt]
\addlinespace[4pt]
\multicolumn{21}{@{}l}{\textit{Academic title (ref.: Full Prof.)}} \\[1pt]
\quad Ao.\ Prof. & \coef{-0}{0061}{**} & \coef{-0}{0034}{**} & \coefn{-0}{0013} & \coefn{-0}{0019} & \coefn{-0}{0012} & \coef{-0}{0045}{**} & \coef{-0}{0050}{**} & \coef{-0}{0021}{*} & \coef{-0}{0025}{*} & \coef{-0}{0051}{**} \\
{} & \se{0}{0011} & \se{0}{0011} & \se{0}{0011} & \se{0}{0011} & \se{0}{0011} & \se{0}{0011} & \se{0}{0011} & \se{0}{0011} & \se{0}{0011} & \se{0}{0011} \\[2pt]
\quad Ass.\ Prof. & \coefn{0}{0016} & \coefn{0}{0032} & \coef{0}{0040}{*} & \coefn{0}{0037} & \coefn{0}{0038} & \coefn{-0}{0011} & \coefn{-0}{0006} & \coefn{0}{0010} & \coefn{-0}{0014} & \coefn{-0}{0018} \\
{} & \se{0}{0021} & \se{0}{0021} & \se{0}{0020} & \se{0}{0020} & \se{0}{0020} & \se{0}{0020} & \se{0}{0020} & \se{0}{0020} & \se{0}{0020} & \se{0}{0020} \\[2pt]
\quad FH-Ass.\ Prof. & \coefn{-0}{0042} & \coefn{-0}{0030} & \coefn{0}{0032} & \coefn{0}{0038} & \coefn{0}{0021} & \coefn{-0}{0060} & \coefn{-0}{0034} & \coefn{-0}{0096} & \coefn{-0}{0105} & \coefn{-0}{0161} \\
{} & \se{0}{0102} & \se{0}{0103} & \se{0}{0103} & \se{0}{0104} & \se{0}{0105} & \se{0}{0102} & \se{0}{0103} & \se{0}{0098} & \se{0}{0098} & \se{0}{0099} \\[2pt]
\quad FH-Prof. & \coef{-0}{0164}{**} & \coef{-0}{0143}{**} & \coef{-0}{0083}{**} & \coef{-0}{0082}{**} & \coef{-0}{0080}{**} & \coef{-0}{0123}{**} & \coef{-0}{0111}{**} & \coef{-0}{0152}{**} & \coef{-0}{0161}{**} & \coef{-0}{0207}{**} \\
{} & \se{0}{0022} & \se{0}{0022} & \se{0}{0022} & \se{0}{0022} & \se{0}{0022} & \se{0}{0022} & \se{0}{0022} & \se{0}{0023} & \se{0}{0023} & \se{0}{0023} \\[2pt]
Total mobility & \na & \coef{0}{0012}{**} & \na & \coef{-0}{0006}{**} & \na & \na & \na & \na & \na & \na \\
{} & \na & \se{0}{0001} & \na & \se{0}{0001} & \na & \na & \na & \na & \na & \na \\[2pt]
$\log_{10}[1+\text{Domestic mobility}]$ & \na & \na & \coef{-0}{0039}{**} & \na & \coef{-0}{0035}{*} & \coef{-0}{0091}{**} & \coef{-0}{0086}{**} & \coef{-0}{0046}{**} & \na & \na \\
{} & \na & \na & \se{0}{0014} & \na & \se{0}{0014} & \se{0}{0014} & \se{0}{0014} & \se{0}{0015} & \na & \na \\[2pt]
$\log_{10}[1+\text{International mobility}]$ & \na & \na & \coef{0}{0349}{**} & \coef{0}{0432}{**} & \coef{0}{0307}{**} & \coef{0}{0221}{**} & \coef{0}{0224}{**} & \coef{0}{0229}{**} & \na & \na \\
{} & \na & \na & \se{0}{0014} & \se{0}{0022} & \se{0}{0015} & \se{0}{0015} & \se{0}{0015} & \se{0}{0015} & \na & \na \\[2pt]
Domestic mobility share & \na & \na & \na & \na & \na & \na & \na & \na & \coef{0}{0132}{**} & \coefn{0}{0018} \\
{} & \na & \na & \na & \na & \na & \na & \na & \na & \se{0}{0027} & \se{0}{0026} \\[2pt]
International mobility share & \na & \na & \na & \na & \na & \na & \na & \na & \coef{0}{0360}{**} & \na \\
{} & \na & \na & \na & \na & \na & \na & \na & \na & \se{0}{0028} & \na \\[2pt]
$\log_{10}[1+\text{Co-affiliation share}]$ & \na & \na & \na & \na & \coef{0}{0938}{**} & \coef{0}{0651}{**} & \coef{0}{0622}{**} & \coef{0}{0616}{**} & \coef{0}{0519}{**} & \coef{0}{0876}{**} \\
{} & \na & \na & \na & \na & \se{0}{0113} & \se{0}{0112} & \se{0}{0111} & \se{0}{0112} & \se{0}{0112} & \se{0}{0110} \\[2pt]
$\log_{10}[1+\text{Median coauthors}]$ & \na & \na & \na & \na & \na & \coef{0}{0337}{**} & \coef{0}{0312}{**} & \coef{0}{0508}{**} & \coef{0}{0479}{**} & \coef{0}{0504}{**} \\
{} & \na & \na & \na & \na & \na & \se{0}{0020} & \se{0}{0021} & \se{0}{0037} & \se{0}{0045} & \se{0}{0046} \\[2pt]
$\log_{10}[1+\text{Coauthor core size ($>50\%$)}]$ & \na & \na & \na & \na & \na & \na & \na & \na & \coef{0}{0052}{*} & \coef{0}{0093}{**} \\
{} & \na & \na & \na & \na & \na & \na & \na & \na & \se{0}{0021} & \se{0}{0021} \\[2pt]
Coauthor majority coverage & \na & \na & \na & \na & \na & \na & \na & \na & \coefn{-0}{0036} & \coefn{-0}{0063} \\
{} & \na & \na & \na & \na & \na & \na & \na & \na & \se{0}{0033} & \se{0}{0033} \\[2pt]
First publication year & \na & \na & \na & \na & \na & \na & \na & \na & \coef{0}{0010}{**} & \coef{0}{0011}{**} \\
{} & \na & \na & \na & \na & \na & \na & \na & \na & \se{0}{0001} & \se{0}{0001} \\[2pt]
\addlinespace[4pt]
ASJC field shares & \txt{No} & \txt{No} & \txt{No} & \txt{No} & \txt{No} & \txt{No} & \txt{No} & \txt{Yes} & \txt{Yes} & \txt{Yes} \\
\midrule
Adjusted $R^2$ & \txt{0.04} & \txt{0.06} & \txt{0.11} & \txt{0.11} & \txt{0.12} & \txt{0.15} & \txt{0.16} & \txt{0.20} & \txt{0.21} & \txt{0.19} \\
AIC & \fit{-25,577} & \fit{-25,766} & \fit{-26,133} & \fit{-26,154} & \fit{-26,208} & \fit{-26,538} & \fit{-26,580} & \fit{-26,932} & \fit{-26,990} & \fit{-26,820} \\
BIC & \fit{-25,521} & \fit{-25,704} & \fit{-26,064} & \fit{-26,084} & \fit{-26,132} & \fit{-26,455} & \fit{-26,490} & \fit{-26,669} & \fit{-26,705} & \fit{-26,543} \\
\bottomrule
\end{tabular}%
}
\vspace{2mm}
\begin{minipage}{\textwidth}
\scriptsize
\textit{Notes.} Reported are regression coefficients (Coef.) from ordinary least squares (OLS). The dependent variable is the proportion of publications in the indicated citation-impact percentile (PP(top 10\%)). Reported effects for log-transformed outcomes are in transformed outcome units (not percentage points or publication counts). HC3 heteroskedasticity-robust standard errors (Robust SE); p-values are from two-sided tests based on the standard normal distribution ($z$-tests). Full Prof. (Full Professor) is the reference category for academic title; all academic-title abbreviations are defined in Table~1. Research-field composition is represented by fractional publication shares across 27 major fields of the All Science Journal Classification (ASJC), with Medicine as the reference field because it has the largest overall publication share. Variables marked $\log_{10}[1+x]$ use the base-10 logarithm of one plus their original values, without rescaling. Significance levels: $^{*}0.005 \leq p < 0.05$ (suggestive evidence), $^{**}p < 0.005$ (statistically significant). Definitions and calculations of the dependent variables and academic inbreeding are provided in Table~3, and those of the additional covariates in Table~4. M1–M10 denote different regression specifications. Dashes indicate terms omitted from a specification. AIC denotes the Akaike information criterion; BIC denotes the Bayesian information criterion. Lower AIC and BIC indicate a preferable balance between model fit and complexity for comparable models fitted to the same outcome and sample.
\end{minipage}
\end{table}

\providecommand{\coef}[3]{#1 & .#2\textsuperscript{#3}}
\providecommand{\coefn}[2]{#1 & .#2}
\providecommand{\se}[2]{(#1 & .#2)}
\providecommand{\na}{\multicolumn{2}{c}{--}}
\providecommand{\txt}[1]{\multicolumn{2}{c}{#1}}
\providecommand{\fit}[1]{\multicolumn{2}{c}{\scriptsize #1}}

\begin{table}[htbp]
\centering
\caption{Association between academic inbreeding and $\log_{10}[1+\text{PP(top 5\%)}]$ across regression model specifications (\(n=7{,}569\))}
\label{tab:supp_pptop5_models}
\scriptsize
\renewcommand{\arraystretch}{1.12}
\setlength{\tabcolsep}{3pt}
\resizebox{\textwidth}{!}{%
\begin{tabular}{@{}p{5.2cm}*{10}{r@{}l}@{}}
\toprule
{} & \multicolumn{2}{c}{\textbf{M1}} & \multicolumn{2}{c}{\textbf{M2}} & \multicolumn{2}{c}{\textbf{M3}} & \multicolumn{2}{c}{\textbf{M4}} & \multicolumn{2}{c}{\textbf{M5}} & \multicolumn{2}{c}{\textbf{M6}} & \multicolumn{2}{c}{\textbf{M7}} & \multicolumn{2}{c}{\textbf{M8}} & \multicolumn{2}{c}{\textbf{M9}} & \multicolumn{2}{c}{\textbf{M10}} \\
\midrule
Academic inbreeding & \coef{-0}{0078}{**} & \coef{-0}{0028}{**} & \coef{0}{0029}{**} & \coef{0}{0032}{**} & \coef{0}{0028}{**} & \coefn{0}{0001} & \coefn{0}{0008} & \coefn{0}{0011} & \coefn{0}{0011} & \coef{-0}{0038}{**} \\
{} & \se{0}{0008} & \se{0}{0008} & \se{0}{0009} & \se{0}{0009} & \se{0}{0009} & \se{0}{0008} & \se{0}{0009} & \se{0}{0008} & \se{0}{0008} & \se{0}{0008} \\[2pt]
Academic age & \coef{0}{0001}{**} & \coef{-0}{0001}{**} & \coef{-0}{0001}{**} & \coef{-0}{0001}{**} & \coef{-0}{0001}{*} & \coef{-0}{0001}{**} & \coef{0}{0004}{**} & \coefn{0}{0000} & \coef{0}{0006}{**} & \coef{0}{0006}{**} \\
{} & \se{0}{0000} & \se{0}{0000} & \se{0}{0000} & \se{0}{0000} & \se{0}{0000} & \se{0}{0000} & \se{0}{0001} & \se{0}{0000} & \se{0}{0001} & \se{0}{0001} \\[2pt]
Academic age$^2$ & \na & \na & \na & \na & \na & \na & \coef{-0}{0000}{**} & \na & \na & \na \\
{} & \na & \na & \na & \na & \na & \na & \se{0}{0000} & \na & \na & \na \\[2pt]
\addlinespace[4pt]
\multicolumn{21}{@{}l}{\textit{Academic title (ref.: Full Prof.)}} \\[1pt]
\quad Ao.\ Prof. & \coef{-0}{0053}{**} & \coef{-0}{0034}{**} & \coef{-0}{0021}{*} & \coef{-0}{0025}{**} & \coef{-0}{0021}{*} & \coef{-0}{0042}{**} & \coef{-0}{0046}{**} & \coef{-0}{0026}{**} & \coef{-0}{0028}{**} & \coef{-0}{0045}{**} \\
{} & \se{0}{0008} & \se{0}{0008} & \se{0}{0008} & \se{0}{0008} & \se{0}{0008} & \se{0}{0008} & \se{0}{0008} & \se{0}{0008} & \se{0}{0008} & \se{0}{0008} \\[2pt]
\quad Ass.\ Prof. & \coefn{0}{0008} & \coefn{0}{0018} & \coefn{0}{0023} & \coefn{0}{0022} & \coefn{0}{0022} & \coefn{-0}{0011} & \coefn{-0}{0008} & \coefn{0}{0004} & \coefn{-0}{0010} & \coefn{-0}{0012} \\
{} & \se{0}{0016} & \se{0}{0016} & \se{0}{0015} & \se{0}{0016} & \se{0}{0015} & \se{0}{0015} & \se{0}{0015} & \se{0}{0015} & \se{0}{0015} & \se{0}{0015} \\[2pt]
\quad FH-Ass.\ Prof. & \coefn{-0}{0062} & \coefn{-0}{0053} & \coefn{-0}{0013} & \coefn{-0}{0011} & \coefn{-0}{0021} & \coefn{-0}{0075} & \coefn{-0}{0060} & \coefn{-0}{0093} & \coefn{-0}{0095} & \coef{-0}{0132}{*} \\
{} & \se{0}{0061} & \se{0}{0062} & \se{0}{0062} & \se{0}{0062} & \se{0}{0064} & \se{0}{0062} & \se{0}{0062} & \se{0}{0057} & \se{0}{0058} & \se{0}{0059} \\[2pt]
\quad FH-Prof. & \coef{-0}{0121}{**} & \coef{-0}{0107}{**} & \coef{-0}{0068}{**} & \coef{-0}{0069}{**} & \coef{-0}{0066}{**} & \coef{-0}{0095}{**} & \coef{-0}{0087}{**} & \coef{-0}{0107}{**} & \coef{-0}{0111}{**} & \coef{-0}{0142}{**} \\
{} & \se{0}{0015} & \se{0}{0015} & \se{0}{0015} & \se{0}{0015} & \se{0}{0015} & \se{0}{0015} & \se{0}{0015} & \se{0}{0016} & \se{0}{0016} & \se{0}{0016} \\[2pt]
Total mobility & \na & \coef{0}{0008}{**} & \na & \coef{-0}{0003}{**} & \na & \na & \na & \na & \na & \na \\
{} & \na & \se{0}{0001} & \na & \se{0}{0001} & \na & \na & \na & \na & \na & \na \\[2pt]
$\log_{10}[1+\text{Domestic mobility}]$ & \na & \na & \coef{-0}{0027}{*} & \na & \coef{-0}{0024}{*} & \coef{-0}{0061}{**} & \coef{-0}{0058}{**} & \coef{-0}{0035}{**} & \na & \na \\
{} & \na & \na & \se{0}{0010} & \na & \se{0}{0010} & \se{0}{0010} & \se{0}{0010} & \se{0}{0011} & \na & \na \\[2pt]
$\log_{10}[1+\text{International mobility}]$ & \na & \na & \coef{0}{0228}{**} & \coef{0}{0271}{**} & \coef{0}{0197}{**} & \coef{0}{0140}{**} & \coef{0}{0142}{**} & \coef{0}{0145}{**} & \na & \na \\
{} & \na & \na & \se{0}{0010} & \se{0}{0017} & \se{0}{0011} & \se{0}{0011} & \se{0}{0011} & \se{0}{0011} & \na & \na \\[2pt]
Domestic mobility share & \na & \na & \na & \na & \na & \na & \na & \na & \coef{0}{0088}{**} & \coefn{0}{0012} \\
{} & \na & \na & \na & \na & \na & \na & \na & \na & \se{0}{0019} & \se{0}{0019} \\[2pt]
International mobility share & \na & \na & \na & \na & \na & \na & \na & \na & \coef{0}{0239}{**} & \na \\
{} & \na & \na & \na & \na & \na & \na & \na & \na & \se{0}{0021} & \na \\[2pt]
$\log_{10}[1+\text{Co-affiliation share}]$ & \na & \na & \na & \na & \coef{0}{0706}{**} & \coef{0}{0516}{**} & \coef{0}{0499}{**} & \coef{0}{0489}{**} & \coef{0}{0422}{**} & \coef{0}{0659}{**} \\
{} & \na & \na & \na & \na & \se{0}{0086} & \se{0}{0085} & \se{0}{0084} & \se{0}{0084} & \se{0}{0084} & \se{0}{0081} \\[2pt]
$\log_{10}[1+\text{Median coauthors}]$ & \na & \na & \na & \na & \na & \coef{0}{0223}{**} & \coef{0}{0209}{**} & \coef{0}{0341}{**} & \coef{0}{0334}{**} & \coef{0}{0351}{**} \\
{} & \na & \na & \na & \na & \na & \se{0}{0014} & \se{0}{0015} & \se{0}{0025} & \se{0}{0032} & \se{0}{0032} \\[2pt]
$\log_{10}[1+\text{Coauthor core size ($>50\%$)}]$ & \na & \na & \na & \na & \na & \na & \na & \na & \coef{0}{0042}{*} & \coef{0}{0069}{**} \\
{} & \na & \na & \na & \na & \na & \na & \na & \na & \se{0}{0015} & \se{0}{0015} \\[2pt]
Coauthor majority coverage & \na & \na & \na & \na & \na & \na & \na & \na & \coefn{-0}{0030} & \coef{-0}{0048}{*} \\
{} & \na & \na & \na & \na & \na & \na & \na & \na & \se{0}{0022} & \se{0}{0023} \\[2pt]
First publication year & \na & \na & \na & \na & \na & \na & \na & \na & \coef{0}{0005}{**} & \coef{0}{0006}{**} \\
{} & \na & \na & \na & \na & \na & \na & \na & \na & \se{0}{0001} & \se{0}{0001} \\[2pt]
\addlinespace[4pt]
ASJC field shares & \txt{No} & \txt{No} & \txt{No} & \txt{No} & \txt{No} & \txt{No} & \txt{No} & \txt{Yes} & \txt{Yes} & \txt{Yes} \\
\midrule
Adjusted $R^2$ & \txt{0.03} & \txt{0.06} & \txt{0.09} & \txt{0.09} & \txt{0.10} & \txt{0.13} & \txt{0.14} & \txt{0.18} & \txt{0.18} & \txt{0.17} \\
AIC & \fit{-30,719} & \fit{-30,896} & \fit{-31,186} & \fit{-31,194} & \fit{-31,270} & \fit{-31,551} & \fit{-31,578} & \fit{-31,921} & \fit{-31,957} & \fit{-31,814} \\
BIC & \fit{-30,663} & \fit{-30,834} & \fit{-31,117} & \fit{-31,125} & \fit{-31,193} & \fit{-31,467} & \fit{-31,488} & \fit{-31,658} & \fit{-31,673} & \fit{-31,536} \\
\bottomrule
\end{tabular}%
}
\vspace{2mm}
\begin{minipage}{\textwidth}
\scriptsize
\textit{Notes.} Reported are regression coefficients (Coef.) from ordinary least squares (OLS). The dependent variable is the proportion of publications in the indicated citation-impact percentile (PP(top 5\%)). Reported effects for log-transformed outcomes are in transformed outcome units (not percentage points or publication counts). HC3 heteroskedasticity-robust standard errors (Robust SE); p-values are from two-sided tests based on the standard normal distribution ($z$-tests). Full Prof. (Full Professor) is the reference category for academic title; all academic-title abbreviations are defined in Table~1. Research-field composition is represented by fractional publication shares across 27 major fields of the All Science Journal Classification (ASJC), with Medicine as the reference field because it has the largest overall publication share. Variables marked $\log_{10}[1+x]$ use the base-10 logarithm of one plus their original values, without rescaling. Significance levels: $^{*}0.005 \leq p < 0.05$ (suggestive evidence), $^{**}p < 0.005$ (statistically significant). Definitions and calculations of the dependent variables and academic inbreeding are provided in Table~3, and those of the additional covariates in Table~4. M1–M10 denote different regression specifications. Dashes indicate terms omitted from a specification. AIC denotes the Akaike information criterion; BIC denotes the Bayesian information criterion. Lower AIC and BIC indicate a preferable balance between model fit and complexity for comparable models fitted to the same outcome and sample.
\end{minipage}
\end{table}

\providecommand{\coef}[3]{#1 & .#2\textsuperscript{#3}}
\providecommand{\coefn}[2]{#1 & .#2}
\providecommand{\se}[2]{(#1 & .#2)}
\providecommand{\na}{\multicolumn{2}{c}{--}}
\providecommand{\txt}[1]{\multicolumn{2}{c}{#1}}
\providecommand{\fit}[1]{\multicolumn{2}{c}{\scriptsize #1}}

\begin{table}[htbp]
\centering
\caption{Association between academic inbreeding and $\log_{10}[1+\text{PP(top 1\%)}]$ across regression model specifications (\(n=7{,}569\))}
\label{tab:supp_pptop1_models}
\scriptsize
\renewcommand{\arraystretch}{1.12}
\setlength{\tabcolsep}{3pt}
\resizebox{\textwidth}{!}{%
\begin{tabular}{@{}p{5.2cm}*{10}{r@{}l}@{}}
\toprule
{} & \multicolumn{2}{c}{\textbf{M1}} & \multicolumn{2}{c}{\textbf{M2}} & \multicolumn{2}{c}{\textbf{M3}} & \multicolumn{2}{c}{\textbf{M4}} & \multicolumn{2}{c}{\textbf{M5}} & \multicolumn{2}{c}{\textbf{M6}} & \multicolumn{2}{c}{\textbf{M7}} & \multicolumn{2}{c}{\textbf{M8}} & \multicolumn{2}{c}{\textbf{M9}} & \multicolumn{2}{c}{\textbf{M10}} \\
\midrule
Academic inbreeding & \coef{-0}{0022}{**} & \coefn{-0}{0005} & \coef{0}{0012}{**} & \coef{0}{0013}{**} & \coef{0}{0012}{**} & \coefn{0}{0004} & \coef{0}{0007}{*} & \coef{0}{0007}{*} & \coef{0}{0008}{*} & \coef{-0}{0011}{**} \\
{} & \se{0}{0003} & \se{0}{0003} & \se{0}{0003} & \se{0}{0003} & \se{0}{0003} & \se{0}{0003} & \se{0}{0003} & \se{0}{0003} & \se{0}{0003} & \se{0}{0003} \\[2pt]
Academic age & \coef{0}{0000}{**} & \coef{-0}{0000}{**} & \coef{-0}{0000}{**} & \coef{-0}{0000}{**} & \coef{-0}{0000}{*} & \coef{-0}{0000}{*} & \coef{0}{0001}{**} & \coefn{0}{0000} & \coef{0}{0001}{**} & \coef{0}{0002}{**} \\
{} & \se{0}{0000} & \se{0}{0000} & \se{0}{0000} & \se{0}{0000} & \se{0}{0000} & \se{0}{0000} & \se{0}{0000} & \se{0}{0000} & \se{0}{0000} & \se{0}{0000} \\[2pt]
Academic age$^2$ & \na & \na & \na & \na & \na & \na & \coef{-0}{0000}{**} & \na & \na & \na \\
{} & \na & \na & \na & \na & \na & \na & \se{0}{0000} & \na & \na & \na \\[2pt]
\addlinespace[4pt]
\multicolumn{21}{@{}l}{\textit{Academic title (ref.: Full Prof.)}} \\[1pt]
\quad Ao.\ Prof. & \coef{-0}{0018}{**} & \coef{-0}{0011}{**} & \coef{-0}{0008}{*} & \coef{-0}{0008}{**} & \coef{-0}{0007}{*} & \coef{-0}{0013}{**} & \coef{-0}{0014}{**} & \coef{-0}{0009}{**} & \coef{-0}{0009}{**} & \coef{-0}{0016}{**} \\
{} & \se{0}{0003} & \se{0}{0003} & \se{0}{0003} & \se{0}{0003} & \se{0}{0003} & \se{0}{0003} & \se{0}{0003} & \se{0}{0003} & \se{0}{0003} & \se{0}{0003} \\[2pt]
\quad Ass.\ Prof. & \coefn{-0}{0003} & \coefn{0}{0001} & \coefn{0}{0002} & \coefn{0}{0002} & \coefn{0}{0002} & \coefn{-0}{0007} & \coefn{-0}{0006} & \coefn{-0}{0003} & \coefn{-0}{0008} & \coefn{-0}{0009} \\
{} & \se{0}{0006} & \se{0}{0006} & \se{0}{0006} & \se{0}{0006} & \se{0}{0005} & \se{0}{0005} & \se{0}{0005} & \se{0}{0005} & \se{0}{0005} & \se{0}{0005} \\[2pt]
\quad FH-Ass.\ Prof. & \coefn{-0}{0034} & \coefn{-0}{0031} & \coefn{-0}{0018} & \coefn{-0}{0018} & \coefn{-0}{0021} & \coefn{-0}{0035} & \coefn{-0}{0031} & \coef{-0}{0035}{*} & \coefn{-0}{0034} & \coef{-0}{0048}{*} \\
{} & \se{0}{0018} & \se{0}{0018} & \se{0}{0018} & \se{0}{0018} & \se{0}{0018} & \se{0}{0018} & \se{0}{0018} & \se{0}{0018} & \se{0}{0018} & \se{0}{0018} \\[2pt]
\quad FH-Prof. & \coef{-0}{0035}{**} & \coef{-0}{0030}{**} & \coef{-0}{0017}{**} & \coef{-0}{0018}{**} & \coef{-0}{0017}{**} & \coef{-0}{0024}{**} & \coef{-0}{0022}{**} & \coef{-0}{0024}{**} & \coef{-0}{0024}{**} & \coef{-0}{0036}{**} \\
{} & \se{0}{0006} & \se{0}{0006} & \se{0}{0006} & \se{0}{0006} & \se{0}{0006} & \se{0}{0006} & \se{0}{0006} & \se{0}{0006} & \se{0}{0006} & \se{0}{0006} \\[2pt]
Total mobility & \na & \coef{0}{0003}{**} & \na & \coef{-0}{0001}{*} & \na & \na & \na & \na & \na & \na \\
{} & \na & \se{0}{0000} & \na & \se{0}{0000} & \na & \na & \na & \na & \na & \na \\[2pt]
$\log_{10}[1+\text{Domestic mobility}]$ & \na & \na & \coef{-0}{0011}{**} & \na & \coef{-0}{0010}{*} & \coef{-0}{0020}{**} & \coef{-0}{0019}{**} & \coef{-0}{0014}{**} & \na & \na \\
{} & \na & \na & \se{0}{0004} & \na & \se{0}{0004} & \se{0}{0004} & \se{0}{0004} & \se{0}{0004} & \na & \na \\[2pt]
$\log_{10}[1+\text{International mobility}]$ & \na & \na & \coef{0}{0073}{**} & \coef{0}{0083}{**} & \coef{0}{0064}{**} & \coef{0}{0049}{**} & \coef{0}{0050}{**} & \coef{0}{0052}{**} & \na & \na \\
{} & \na & \na & \se{0}{0004} & \se{0}{0006} & \se{0}{0004} & \se{0}{0004} & \se{0}{0004} & \se{0}{0004} & \na & \na \\[2pt]
Domestic mobility share & \na & \na & \na & \na & \na & \na & \na & \na & \coef{0}{0032}{**} & \coefn{0}{0003} \\
{} & \na & \na & \na & \na & \na & \na & \na & \na & \se{0}{0008} & \se{0}{0008} \\[2pt]
International mobility share & \na & \na & \na & \na & \na & \na & \na & \na & \coef{0}{0091}{**} & \na \\
{} & \na & \na & \na & \na & \na & \na & \na & \na & \se{0}{0009} & \na \\[2pt]
$\log_{10}[1+\text{Co-affiliation share}]$ & \na & \na & \na & \na & \coef{0}{0196}{**} & \coef{0}{0145}{**} & \coef{0}{0140}{**} & \coef{0}{0134}{**} & \coef{0}{0109}{**} & \coef{0}{0199}{**} \\
{} & \na & \na & \na & \na & \se{0}{0035} & \se{0}{0035} & \se{0}{0035} & \se{0}{0034} & \se{0}{0034} & \se{0}{0034} \\[2pt]
$\log_{10}[1+\text{Median coauthors}]$ & \na & \na & \na & \na & \na & \coef{0}{0060}{**} & \coef{0}{0056}{**} & \coef{0}{0086}{**} & \coef{0}{0094}{**} & \coef{0}{0100}{**} \\
{} & \na & \na & \na & \na & \na & \se{0}{0005} & \se{0}{0005} & \se{0}{0008} & \se{0}{0010} & \se{0}{0010} \\[2pt]
$\log_{10}[1+\text{Coauthor core size ($>50\%$)}]$ & \na & \na & \na & \na & \na & \na & \na & \na & \coef{0}{0015}{*} & \coef{0}{0026}{**} \\
{} & \na & \na & \na & \na & \na & \na & \na & \na & \se{0}{0006} & \se{0}{0006} \\[2pt]
Coauthor majority coverage & \na & \na & \na & \na & \na & \na & \na & \na & \coef{-0}{0019}{*} & \coef{-0}{0026}{**} \\
{} & \na & \na & \na & \na & \na & \na & \na & \na & \se{0}{0008} & \se{0}{0008} \\[2pt]
First publication year & \na & \na & \na & \na & \na & \na & \na & \na & \coef{0}{0001}{**} & \coef{0}{0002}{**} \\
{} & \na & \na & \na & \na & \na & \na & \na & \na & \se{0}{0000} & \se{0}{0000} \\[2pt]
\addlinespace[4pt]
ASJC field shares & \txt{No} & \txt{No} & \txt{No} & \txt{No} & \txt{No} & \txt{No} & \txt{No} & \txt{Yes} & \txt{Yes} & \txt{Yes} \\
\midrule
Adjusted $R^2$ & \txt{0.02} & \txt{0.04} & \txt{0.07} & \txt{0.07} & \txt{0.07} & \txt{0.09} & \txt{0.09} & \txt{0.12} & \txt{0.12} & \txt{0.10} \\
AIC & \fit{-45,685} & \fit{-45,831} & \fit{-46,030} & \fit{-46,029} & \fit{-46,075} & \fit{-46,216} & \fit{-46,231} & \fit{-46,416} & \fit{-46,442} & \fit{-46,300} \\
BIC & \fit{-45,630} & \fit{-45,769} & \fit{-45,961} & \fit{-45,960} & \fit{-45,999} & \fit{-46,133} & \fit{-46,141} & \fit{-46,153} & \fit{-46,157} & \fit{-46,023} \\
\bottomrule
\end{tabular}%
}
\vspace{2mm}
\begin{minipage}{\textwidth}
\scriptsize
\textit{Notes.} Reported are regression coefficients (Coef.) from ordinary least squares (OLS). The dependent variable is the proportion of publications in the indicated citation-impact percentile (PP(top 1\%)). Reported effects for log-transformed outcomes are in transformed outcome units (not percentage points or publication counts). HC3 heteroskedasticity-robust standard errors (Robust SE); p-values are from two-sided tests based on the standard normal distribution ($z$-tests). Full Prof. (Full Professor) is the reference category for academic title; all academic-title abbreviations are defined in Table~1. Research-field composition is represented by fractional publication shares across 27 major fields of the All Science Journal Classification (ASJC), with Medicine as the reference field because it has the largest overall publication share. Variables marked $\log_{10}[1+x]$ use the base-10 logarithm of one plus their original values, without rescaling. Significance levels: $^{*}0.005 \leq p < 0.05$ (suggestive evidence), $^{**}p < 0.005$ (statistically significant). Definitions and calculations of the dependent variables and academic inbreeding are provided in Table~3, and those of the additional covariates in Table~4. M1–M10 denote different regression specifications. Dashes indicate terms omitted from a specification. AIC denotes the Akaike information criterion; BIC denotes the Bayesian information criterion. Lower AIC and BIC indicate a preferable balance between model fit and complexity for comparable models fitted to the same outcome and sample.
\end{minipage}
\end{table}

Across the ten regression specifications for the absolute research-performance outcomes (Tables~\ref{tab:supp_npublic_models}--\ref{tab:supp_Ptop1_models}), the estimated associations with academic inbreeding were negative and statistically significant for all four outcomes in Model~1. The direction of all four associations was reversed after total mobility was introduced in Model~2, and the associations remained positive and statistically significant across Models~2--9. Although the estimated magnitudes varied across specifications, the inclusion of mobility was accompanied by a pronounced shift in the estimated associations between academic inbreeding and absolute research performance.

International mobility was positively and statistically significantly associated with all four absolute research-performance outcomes whenever included. Domestic mobility was also positively associated with total publication output across all specifications in which it was included separately, whereas its associations with the three highly cited publication counts were less consistent across the intermediate specifications. In Models~9 and~10, domestic mobility share was positively and statistically significantly associated with all four outcomes.

The log-transformed co-affiliation share was positively associated with all four absolute research-performance outcomes across the specifications in which it was included. These associations were statistically significant for all three highly cited publication counts, whereas the association with total publication output reached only the threshold for suggestive evidence in Models~6, 7, and~9. The log-transformed median number of coauthors was positively and statistically significantly associated with all four outcomes whenever included. The log-transformed coauthor core size also showed positive and statistically significant associations with all four outcomes in Models~9 and~10. The coefficients for coauthor majority coverage were negative and statistically significant across all four outcomes in both specifications.

In Model~10, excluding international mobility share reversed the direction of the estimated associations between academic inbreeding and total publication output, P(top 10\%), and P(top 5\%). The AME for total publication output changed from $15.99$ in Model~9 to $-4.02$ in Model~10 ($p=0.0048$). The coefficients for the log-transformed P(top 10\%) and P(top 5\%) changed from $0.0995$ and $0.1086$ to $-0.0267$ ($p=0.0040$) and $-0.0083$ ($p=0.3526$), respectively. The coefficient for the log-transformed P(top 1\%) remained positive but decreased from $0.0843$ to $0.0046$ ($p=0.5107$). Thus, only the negative associations with total publication output and P(top 10\%) were statistically significant among the absolute outcomes in Model~10. Model~9 yielded the lowest AIC and BIC for all four absolute research-performance outcomes.

Taken together, the estimated associations between academic inbreeding and research performance were sensitive to adjustment for mobility, particularly international mobility. Academically inbred professors exhibited lower international mobility, which was consistently positively associated with both relative citation impact and absolute research performance. Consistent with the individual adjustments reported in the main text, these findings suggest a potential mediating role of international mobility but do not establish causal mediation.

\providecommand{\coef}[3]{#1 & .#2\textsuperscript{#3}}
\providecommand{\coefn}[2]{#1 & .#2}
\providecommand{\se}[2]{(#1 & .#2)}
\providecommand{\na}{\multicolumn{2}{c}{--}}
\providecommand{\txt}[1]{\multicolumn{2}{c}{#1}}
\providecommand{\fit}[1]{\multicolumn{2}{c}{\scriptsize #1}}

\begin{table}[htbp]
\centering
\caption{Association between academic inbreeding and Publications across regression model specifications (\(n=7{,}569\))}
\label{tab:supp_npublic_models}
\scriptsize
\renewcommand{\arraystretch}{1.12}
\setlength{\tabcolsep}{3pt}
\resizebox{\textwidth}{!}{%
\begin{tabular}{@{}p{5.2cm}*{10}{r@{}l}@{}}
\toprule
{} & \multicolumn{2}{c}{\textbf{M1}} & \multicolumn{2}{c}{\textbf{M2}} & \multicolumn{2}{c}{\textbf{M3}} & \multicolumn{2}{c}{\textbf{M4}} & \multicolumn{2}{c}{\textbf{M5}} & \multicolumn{2}{c}{\textbf{M6}} & \multicolumn{2}{c}{\textbf{M7}} & \multicolumn{2}{c}{\textbf{M8}} & \multicolumn{2}{c}{\textbf{M9}} & \multicolumn{2}{c}{\textbf{M10}} \\
{} & \multicolumn{2}{c}{\textit{AME}} & \multicolumn{2}{c}{\textit{AME}} & \multicolumn{2}{c}{\textit{AME}} & \multicolumn{2}{c}{\textit{AME}} & \multicolumn{2}{c}{\textit{AME}} & \multicolumn{2}{c}{\textit{AME}} & \multicolumn{2}{c}{\textit{AME}} & \multicolumn{2}{c}{\textit{AME}} & \multicolumn{2}{c}{\textit{AME}} & \multicolumn{2}{c}{\textit{AME}} \\
\midrule
Academic inbreeding & \coef{-17}{16}{**} & \coef{18}{50}{**} & \coef{40}{38}{**} & \coef{35}{82}{**} & \coef{40}{23}{**} & \coef{21}{94}{**} & \coef{26}{53}{**} & \coef{20}{19}{**} & \coef{15}{99}{**} & \coef{-4}{02}{**} \\
{} & \se{2}{21} & \se{2}{70} & \se{2}{79} & \se{2}{71} & \se{2}{80} & \se{2}{27} & \se{2}{08} & \se{1}{85} & \se{1}{65} & \se{1}{43} \\[2pt]
Academic age & \coef{6}{08}{**} & \coef{4}{68}{**} & \coef{4}{27}{**} & \coef{4}{63}{**} & \coef{4}{39}{**} & \coef{4}{24}{**} & \coef{2}{88}{**} & \coef{3}{47}{**} & \coef{8}{89}{**} & \coef{8}{97}{**} \\
{} & \se{0}{21} & \se{0}{20} & \se{0}{17} & \se{0}{17} & \se{0}{17} & \se{0}{13} & \se{0}{09} & \se{0}{12} & \se{0}{24} & \se{0}{25} \\[2pt]
Academic age$^2$ & \na & \na & \na & \na & \na & \na & \na & \na & \na & \na \\
{} & \na & \na & \na & \na & \na & \na & \na & \na & \na & \na \\[2pt]
\addlinespace[4pt]
\multicolumn{21}{@{}l}{\textit{Academic title (ref.: Full Prof.)}} \\[1pt]
\quad Ao.\ Prof. & \coef{-25}{07}{**} & \coef{-12}{89}{**} & \coef{-9}{22}{**} & \coef{-8}{32}{**} & \coef{-9}{13}{**} & \coef{-18}{52}{**} & \coef{-18}{15}{**} & \coef{-16}{55}{**} & \coef{-16}{73}{**} & \coef{-23}{24}{**} \\
{} & \se{2}{45} & \se{2}{49} & \se{2}{30} & \se{2}{28} & \se{2}{29} & \se{1}{93} & \se{1}{69} & \se{1}{60} & \se{1}{49} & \se{1}{50} \\[2pt]
\quad Ass.\ Prof. & \coef{-26}{81}{**} & \coef{-23}{23}{**} & \coef{-17}{88}{**} & \coef{-18}{13}{**} & \coef{-18}{24}{**} & \coef{-31}{56}{**} & \coef{-21}{56}{**} & \coef{-32}{97}{**} & \coef{-36}{77}{**} & \coef{-37}{26}{**} \\
{} & \se{3}{86} & \se{3}{43} & \se{3}{27} & \se{3}{19} & \se{3}{16} & \se{2}{52} & \se{2}{60} & \se{2}{24} & \se{2}{00} & \se{2}{39} \\[2pt]
\quad FH-Ass.\ Prof. & \coef{-38}{23}{**} & \coef{-32}{63}{**} & \coefn{-14}{86} & \coefn{-13}{55} & \coefn{-16}{52} & \coef{-29}{38}{**} & \coefn{-7}{87} & \coef{-50}{22}{**} & \coef{-50}{78}{**} & \coef{-58}{49}{**} \\
{} & \se{9}{47} & \se{10}{51} & \se{11}{03} & \se{10}{98} & \se{10}{57} & \se{10}{23} & \se{11}{59} & \se{6}{24} & \se{5}{64} & \se{4}{95} \\[2pt]
\quad FH-Prof. & \coef{-55}{78}{**} & \coef{-49}{90}{**} & \coef{-37}{05}{**} & \coef{-33}{98}{**} & \coef{-36}{74}{**} & \coef{-39}{48}{**} & \coef{-30}{56}{**} & \coef{-49}{68}{**} & \coef{-50}{53}{**} & \coef{-57}{56}{**} \\
{} & \se{2}{60} & \se{2}{76} & \se{2}{99} & \se{3}{14} & \se{2}{95} & \se{2}{85} & \se{2}{70} & \se{2}{18} & \se{1}{94} & \se{1}{84} \\[2pt]
Total mobility & \na & \coef{5}{53}{**} & \na & \coefn{0}{32} & \na & \na & \na & \na & \na & \na \\
{} & \na & \se{0}{28} & \na & \se{0}{23} & \na & \na & \na & \na & \na & \na \\[2pt]
$\log_{10}[1+\text{Domestic mobility}]$ & \na & \na & \coef{29}{74}{**} & \na & \coef{30}{46}{**} & \coef{10}{42}{**} & \coef{10}{90}{**} & \coef{14}{46}{**} & \na & \na \\
{} & \na & \na & \se{2}{92} & \na & \se{2}{89} & \se{2}{57} & \se{2}{32} & \se{2}{47} & \na & \na \\[2pt]
$\log_{10}[1+\text{International mobility}]$ & \na & \na & \coef{109}{54}{**} & \coef{102}{67}{**} & \coef{102}{40}{**} & \coef{73}{93}{**} & \coef{72}{36}{**} & \coef{69}{53}{**} & \na & \na \\
{} & \na & \na & \se{3}{68} & \se{4}{49} & \se{3}{57} & \se{2}{98} & \se{2}{67} & \se{2}{45} & \na & \na \\[2pt]
Domestic mobility share & \na & \na & \na & \na & \na & \na & \na & \na & \coef{86}{15}{**} & \coef{55}{56}{**} \\
{} & \na & \na & \na & \na & \na & \na & \na & \na & \se{4}{15} & \se{4}{18} \\[2pt]
International mobility share & \na & \na & \na & \na & \na & \na & \na & \na & \coef{88}{32}{**} & \na \\
{} & \na & \na & \na & \na & \na & \na & \na & \na & \se{4}{17} & \na \\[2pt]
$\log_{10}[1+\text{Co-affiliation share}]$ & \na & \na & \na & \na & \coef{164}{37}{**} & \coef{46}{33}{*} & \coef{35}{34}{*} & \coef{75}{04}{**} & \coef{40}{15}{*} & \coef{135}{92}{**} \\
{} & \na & \na & \na & \na & \se{22}{04} & \se{18}{80} & \se{16}{60} & \se{17}{95} & \se{15}{98} & \se{19}{25} \\[2pt]
$\log_{10}[1+\text{Median coauthors}]$ & \na & \na & \na & \na & \na & \coef{144}{12}{**} & \coef{118}{92}{**} & \coef{121}{04}{**} & \coef{93}{84}{**} & \coef{100}{05}{**} \\
{} & \na & \na & \na & \na & \na & \se{3}{74} & \se{3}{37} & \se{5}{75} & \se{5}{95} & \se{6}{33} \\[2pt]
$\log_{10}[1+\text{Coauthor core size ($>50\%$)}]$ & \na & \na & \na & \na & \na & \na & \na & \na & \coef{25}{75}{**} & \coef{37}{73}{**} \\
{} & \na & \na & \na & \na & \na & \na & \na & \na & \se{2}{97} & \se{3}{22} \\[2pt]
Coauthor majority coverage & \na & \na & \na & \na & \na & \na & \na & \na & \coef{-22}{98}{**} & \coef{-31}{56}{**} \\
{} & \na & \na & \na & \na & \na & \na & \na & \na & \se{4}{70} & \se{5}{01} \\[2pt]
First publication year & \na & \na & \na & \na & \na & \na & \na & \na & \coef{5}{22}{**} & \coef{5}{43}{**} \\
{} & \na & \na & \na & \na & \na & \na & \na & \na & \se{0}{21} & \se{0}{21} \\[2pt]
\addlinespace[4pt]
ASJC field shares & \txt{No} & \txt{No} & \txt{No} & \txt{No} & \txt{No} & \txt{No} & \txt{No} & \txt{Yes} & \txt{Yes} & \txt{Yes} \\
\midrule
AIC & \fit{76,924} & \fit{75,885} & \fit{75,002} & \fit{75,123} & \fit{74,916} & \fit{72,686} & \fit{71,731} & \fit{71,336} & \fit{70,259} & \fit{70,957} \\
BIC & \fit{76,979} & \fit{75,947} & \fit{75,071} & \fit{75,193} & \fit{74,992} & \fit{72,770} & \fit{71,821} & \fit{71,599} & \fit{70,543} & \fit{71,234} \\
\bottomrule
\end{tabular}%
}
\vspace{2mm}
\begin{minipage}{\textwidth}
\scriptsize
\textit{Notes.} $N=7{,}569$ in all models. Reported are average marginal effects (AMEs) from negative binomial regression (NB). The dependent variable is the number of publications per professor (Publications). Publications AMEs are expressed in publication-count units and represent changes in the expected number of publications. AME standard errors are calculated using the delta method based on the heteroskedasticity-robust sandwich covariance (HC0-type) matrix. P-values are based on two-sided $z$-tests. Full Professor (Full Prof.) is the reference category for academic title; academic-title abbreviations are defined in Table~1. Research-field composition is represented by fractional publication shares across 27 major fields of the All Science Journal Classification (ASJC), with Medicine as the reference field because it has the largest overall publication share. Significance levels: $^{*}0.005 \leq p < 0.05$ (suggestive evidence), $^{**}p < 0.005$ (statistically significant). Variables marked $\log_{10}[1+x]$ use the base-10 logarithm of one plus their original values, without rescaling. Derivatives for log-transformed predictors use the transformed scale. Definitions and calculations of the dependent variables and academic inbreeding are provided in Table~3, and those of the additional covariates in Table~4. M1--M10 denote different regression specifications. Dashes indicate that no separate estimate is reported. In M7, the model includes both linear and quadratic academic age. The reported AME for academic age incorporates both terms; no separate AME is reported for the quadratic term. AIC denotes the Akaike information criterion; BIC denotes the Bayesian information criterion. Lower AIC and BIC indicate a preferable balance between model fit and complexity for comparable models fitted to the same outcome and sample.
\end{minipage}
\end{table}

\providecommand{\coef}[3]{#1 & .#2\textsuperscript{#3}}
\providecommand{\coefn}[2]{#1 & .#2}
\providecommand{\se}[2]{(#1 & .#2)}
\providecommand{\na}{\multicolumn{2}{c}{--}}
\providecommand{\txt}[1]{\multicolumn{2}{c}{#1}}
\providecommand{\fit}[1]{\multicolumn{2}{c}{\scriptsize #1}}

\begin{table}[htbp]
\centering
\caption{Association between academic inbreeding and $\log_{10}[1+\text{P(top 10\%)}]$ across regression model specifications (\(n=7{,}569\))}
\label{tab:supp_Ptop10_models}
\scriptsize
\renewcommand{\arraystretch}{1.12}
\setlength{\tabcolsep}{3pt}
\resizebox{\textwidth}{!}{%
\begin{tabular}{@{}p{5.2cm}*{10}{r@{}l}@{}}
\toprule
{} & \multicolumn{2}{c}{\textbf{M1}} & \multicolumn{2}{c}{\textbf{M2}} & \multicolumn{2}{c}{\textbf{M3}} & \multicolumn{2}{c}{\textbf{M4}} & \multicolumn{2}{c}{\textbf{M5}} & \multicolumn{2}{c}{\textbf{M6}} & \multicolumn{2}{c}{\textbf{M7}} & \multicolumn{2}{c}{\textbf{M8}} & \multicolumn{2}{c}{\textbf{M9}} & \multicolumn{2}{c}{\textbf{M10}} \\
\midrule
Academic inbreeding & \coef{-0}{1443}{**} & \coef{0}{0539}{**} & \coef{0}{2101}{**} & \coef{0}{1961}{**} & \coef{0}{2082}{**} & \coef{0}{1285}{**} & \coef{0}{1537}{**} & \coef{0}{1356}{**} & \coef{0}{0995}{**} & \coef{-0}{0267}{**} \\
{} & \se{0}{0114} & \se{0}{0114} & \se{0}{0120} & \se{0}{0120} & \se{0}{0120} & \se{0}{0109} & \se{0}{0110} & \se{0}{0108} & \se{0}{0101} & \se{0}{0093} \\[2pt]
Academic age & \coef{0}{0189}{**} & \coef{0}{0090}{**} & \coef{0}{0083}{**} & \coef{0}{0093}{**} & \coef{0}{0090}{**} & \coef{0}{0080}{**} & \coef{0}{0267}{**} & \coef{0}{0086}{**} & \coef{0}{0335}{**} & \coef{0}{0347}{**} \\
{} & \se{0}{0005} & \se{0}{0005} & \se{0}{0005} & \se{0}{0005} & \se{0}{0005} & \se{0}{0005} & \se{0}{0012} & \se{0}{0005} & \se{0}{0010} & \se{0}{0010} \\[2pt]
Academic age$^2$ & \na & \na & \na & \na & \na & \na & \coef{-0}{0004}{**} & \na & \na & \na \\
{} & \na & \na & \na & \na & \na & \na & \se{0}{0000} & \na & \na & \na \\[2pt]
\addlinespace[4pt]
\multicolumn{21}{@{}l}{\textit{Academic title (ref.: Full Prof.)}} \\[1pt]
\quad Ao.\ Prof. & \coef{-0}{1235}{**} & \coef{-0}{0481}{**} & \coef{-0}{0340}{**} & \coef{-0}{0254}{*} & \coef{-0}{0327}{**} & \coef{-0}{0983}{**} & \coef{-0}{1096}{**} & \coef{-0}{0831}{**} & \coef{-0}{0950}{**} & \coef{-0}{1396}{**} \\
{} & \se{0}{0127} & \se{0}{0120} & \se{0}{0111} & \se{0}{0112} & \se{0}{0110} & \se{0}{0100} & \se{0}{0098} & \se{0}{0098} & \se{0}{0094} & \se{0}{0095} \\[2pt]
\quad Ass.\ Prof. & \coef{-0}{1471}{**} & \coef{-0}{1046}{**} & \coef{-0}{1003}{**} & \coef{-0}{0968}{**} & \coef{-0}{1029}{**} & \coef{-0}{2007}{**} & \coef{-0}{1900}{**} & \coef{-0}{1985}{**} & \coef{-0}{2467}{**} & \coef{-0}{2537}{**} \\
{} & \se{0}{0178} & \se{0}{0160} & \se{0}{0152} & \se{0}{0152} & \se{0}{0151} & \se{0}{0143} & \se{0}{0142} & \se{0}{0144} & \se{0}{0144} & \se{0}{0151} \\[2pt]
\quad FH-Ass.\ Prof. & \coef{-0}{2246}{**} & \coef{-0}{1915}{**} & \coefn{-0}{0944} & \coefn{-0}{0900} & \coef{-0}{1061}{*} & \coef{-0}{2671}{**} & \coef{-0}{2140}{**} & \coef{-0}{3717}{**} & \coef{-0}{4019}{**} & \coef{-0}{4982}{**} \\
{} & \se{0}{0442} & \se{0}{0489} & \se{0}{0508} & \se{0}{0498} & \se{0}{0517} & \se{0}{0505} & \se{0}{0485} & \se{0}{0489} & \se{0}{0501} & \se{0}{0537} \\[2pt]
\quad FH-Prof. & \coef{-0}{3159}{**} & \coef{-0}{2575}{**} & \coef{-0}{1809}{**} & \coef{-0}{1668}{**} & \coef{-0}{1779}{**} & \coef{-0}{2646}{**} & \coef{-0}{2393}{**} & \coef{-0}{3203}{**} & \coef{-0}{3473}{**} & \coef{-0}{4267}{**} \\
{} & \se{0}{0165} & \se{0}{0151} & \se{0}{0153} & \se{0}{0152} & \se{0}{0153} & \se{0}{0158} & \se{0}{0153} & \se{0}{0171} & \se{0}{0170} & \se{0}{0175} \\[2pt]
Total mobility & \na & \coef{0}{0322}{**} & \na & \coef{0}{0050}{**} & \na & \na & \na & \na & \na & \na \\
{} & \na & \se{0}{0009} & \na & \se{0}{0013} & \na & \na & \na & \na & \na & \na \\[2pt]
$\log_{10}[1+\text{Domestic mobility}]$ & \na & \na & \coef{0}{1260}{**} & \na & \coef{0}{1297}{**} & \coefn{0}{0183} & \coef{0}{0296}{*} & \coef{0}{0579}{**} & \na & \na \\
{} & \na & \na & \se{0}{0159} & \na & \se{0}{0158} & \se{0}{0144} & \se{0}{0143} & \se{0}{0156} & \na & \na \\[2pt]
$\log_{10}[1+\text{International mobility}]$ & \na & \na & \coef{0}{7138}{**} & \coef{0}{6463}{**} & \coef{0}{6677}{**} & \coef{0}{4982}{**} & \coef{0}{5043}{**} & \coef{0}{4944}{**} & \na & \na \\
{} & \na & \na & \se{0}{0146} & \se{0}{0217} & \se{0}{0155} & \se{0}{0148} & \se{0}{0145} & \se{0}{0147} & \na & \na \\[2pt]
Domestic mobility share & \na & \na & \na & \na & \na & \na & \na & \na & \coef{0}{5016}{**} & \coef{0}{3054}{**} \\
{} & \na & \na & \na & \na & \na & \na & \na & \na & \se{0}{0266} & \se{0}{0270} \\[2pt]
International mobility share & \na & \na & \na & \na & \na & \na & \na & \na & \coef{0}{6173}{**} & \na \\
{} & \na & \na & \na & \na & \na & \na & \na & \na & \se{0}{0258} & \na \\[2pt]
$\log_{10}[1+\text{Co-affiliation share}]$ & \na & \na & \na & \na & \coef{1}{0232}{**} & \coef{0}{4525}{**} & \coef{0}{3922}{**} & \coef{0}{5249}{**} & \coef{0}{3539}{**} & \coef{0}{9657}{**} \\
{} & \na & \na & \na & \na & \se{0}{1042} & \se{0}{0964} & \se{0}{0943} & \se{0}{0987} & \se{0}{0972} & \se{0}{0987} \\[2pt]
$\log_{10}[1+\text{Median coauthors}]$ & \na & \na & \na & \na & \na & \coef{0}{6712}{**} & \coef{0}{6203}{**} & \coef{0}{7634}{**} & \coef{0}{7809}{**} & \coef{0}{8237}{**} \\
{} & \na & \na & \na & \na & \na & \se{0}{0163} & \se{0}{0161} & \se{0}{0312} & \se{0}{0374} & \se{0}{0394} \\[2pt]
$\log_{10}[1+\text{Coauthor core size ($>50\%$)}]$ & \na & \na & \na & \na & \na & \na & \na & \na & \coef{0}{1953}{**} & \coef{0}{2662}{**} \\
{} & \na & \na & \na & \na & \na & \na & \na & \na & \se{0}{0199} & \se{0}{0211} \\[2pt]
Coauthor majority coverage & \na & \na & \na & \na & \na & \na & \na & \na & \coef{-0}{2600}{**} & \coef{-0}{3065}{**} \\
{} & \na & \na & \na & \na & \na & \na & \na & \na & \se{0}{0254} & \se{0}{0272} \\[2pt]
First publication year & \na & \na & \na & \na & \na & \na & \na & \na & \coef{0}{0231}{**} & \coef{0}{0255}{**} \\
{} & \na & \na & \na & \na & \na & \na & \na & \na & \se{0}{0009} & \se{0}{0010} \\[2pt]
\addlinespace[4pt]
ASJC field shares & \txt{No} & \txt{No} & \txt{No} & \txt{No} & \txt{No} & \txt{No} & \txt{No} & \txt{Yes} & \txt{Yes} & \txt{Yes} \\
\midrule
Adjusted $R^2$ & \txt{0.26} & \txt{0.38} & \txt{0.46} & \txt{0.45} & \txt{0.46} & \txt{0.57} & \txt{0.58} & \txt{0.59} & \txt{0.61} & \txt{0.57} \\
AIC & \fit{10,213} & \fit{8,867} & \fit{7,887} & \fit{7,940} & \fit{7,787} & \fit{6,189} & \fit{5,942} & \fit{5,829} & \fit{5,395} & \fit{6,067} \\
BIC & \fit{10,268} & \fit{8,930} & \fit{7,957} & \fit{8,009} & \fit{7,863} & \fit{6,273} & \fit{6,033} & \fit{6,093} & \fit{5,679} & \fit{6,344} \\
\bottomrule
\end{tabular}%
}
\vspace{2mm}
\begin{minipage}{\textwidth}
\scriptsize
\textit{Notes.} Reported are regression coefficients (Coef.) from ordinary least squares (OLS). The dependent variable is the fractional count of highly cited publications (P(top 10\%)). Reported effects for log-transformed outcomes are in transformed outcome units (not percentage points or publication counts). HC3 heteroskedasticity-robust standard errors (Robust SE); p-values are from two-sided tests based on the standard normal distribution ($z$-tests). Full Prof. (Full Professor) is the reference category for academic title; all academic-title abbreviations are defined in Table~1. Research-field composition is represented by fractional publication shares across 27 major fields of the All Science Journal Classification (ASJC), with Medicine as the reference field because it has the largest overall publication share. Variables marked $\log_{10}[1+x]$ use the base-10 logarithm of one plus their original values, without rescaling. Significance levels: $^{*}0.005 \leq p < 0.05$ (suggestive evidence), $^{**}p < 0.005$ (statistically significant). Definitions and calculations of the dependent variables and academic inbreeding are provided in Table~3, and those of the additional covariates in Table~4. M1–M10 denote different regression specifications. Dashes indicate terms omitted from a specification. AIC denotes the Akaike information criterion; BIC denotes the Bayesian information criterion. Lower AIC and BIC indicate a preferable balance between model fit and complexity for comparable models fitted to the same outcome and sample.
\end{minipage}
\end{table}

\providecommand{\coef}[3]{#1 & .#2\textsuperscript{#3}}
\providecommand{\coefn}[2]{#1 & .#2}
\providecommand{\se}[2]{(#1 & .#2)}
\providecommand{\na}{\multicolumn{2}{c}{--}}
\providecommand{\txt}[1]{\multicolumn{2}{c}{#1}}
\providecommand{\fit}[1]{\multicolumn{2}{c}{\scriptsize #1}}

\begin{table}[htbp]
\centering
\caption{Association between academic inbreeding and $\log_{10}[1+\text{P(top 5\%)}]$ across regression model specifications (\(n=7{,}569\))}
\label{tab:supp_Ptop5_models}
\scriptsize
\renewcommand{\arraystretch}{1.12}
\setlength{\tabcolsep}{3pt}
\resizebox{\textwidth}{!}{%
\begin{tabular}{@{}p{5.2cm}*{10}{r@{}l}@{}}
\toprule
{} & \multicolumn{2}{c}{\textbf{M1}} & \multicolumn{2}{c}{\textbf{M2}} & \multicolumn{2}{c}{\textbf{M3}} & \multicolumn{2}{c}{\textbf{M4}} & \multicolumn{2}{c}{\textbf{M5}} & \multicolumn{2}{c}{\textbf{M6}} & \multicolumn{2}{c}{\textbf{M7}} & \multicolumn{2}{c}{\textbf{M8}} & \multicolumn{2}{c}{\textbf{M9}} & \multicolumn{2}{c}{\textbf{M10}} \\
\midrule
Academic inbreeding & \coef{-0}{1095}{**} & \coef{0}{0727}{**} & \coef{0}{1983}{**} & \coef{0}{1873}{**} & \coef{0}{1965}{**} & \coef{0}{1311}{**} & \coef{0}{1469}{**} & \coef{0}{1363}{**} & \coef{0}{1086}{**} & \coefn{-0}{0083} \\
{} & \se{0}{0104} & \se{0}{0104} & \se{0}{0112} & \se{0}{0111} & \se{0}{0112} & \se{0}{0105} & \se{0}{0106} & \se{0}{0105} & \se{0}{0098} & \se{0}{0090} \\[2pt]
Academic age & \coef{0}{0147}{**} & \coef{0}{0056}{**} & \coef{0}{0056}{**} & \coef{0}{0058}{**} & \coef{0}{0063}{**} & \coef{0}{0055}{**} & \coef{0}{0173}{**} & \coef{0}{0066}{**} & \coef{0}{0246}{**} & \coef{0}{0257}{**} \\
{} & \se{0}{0005} & \se{0}{0005} & \se{0}{0005} & \se{0}{0005} & \se{0}{0005} & \se{0}{0004} & \se{0}{0011} & \se{0}{0005} & \se{0}{0008} & \se{0}{0009} \\[2pt]
Academic age$^2$ & \na & \na & \na & \na & \na & \na & \coef{-0}{0002}{**} & \na & \na & \na \\
{} & \na & \na & \na & \na & \na & \na & \se{0}{0000} & \na & \na & \na \\[2pt]
\addlinespace[4pt]
\multicolumn{21}{@{}l}{\textit{Academic title (ref.: Full Prof.)}} \\[1pt]
\quad Ao.\ Prof. & \coef{-0}{1337}{**} & \coef{-0}{0643}{**} & \coef{-0}{0549}{**} & \coef{-0}{0460}{**} & \coef{-0}{0537}{**} & \coef{-0}{1075}{**} & \coef{-0}{1147}{**} & \coef{-0}{0927}{**} & \coef{-0}{1004}{**} & \coef{-0}{1418}{**} \\
{} & \se{0}{0116} & \se{0}{0109} & \se{0}{0103} & \se{0}{0104} & \se{0}{0102} & \se{0}{0095} & \se{0}{0094} & \se{0}{0093} & \se{0}{0091} & \se{0}{0092} \\[2pt]
\quad Ass.\ Prof. & \coef{-0}{1470}{**} & \coef{-0}{1079}{**} & \coef{-0}{1060}{**} & \coef{-0}{1016}{**} & \coef{-0}{1084}{**} & \coef{-0}{1887}{**} & \coef{-0}{1820}{**} & \coef{-0}{1825}{**} & \coef{-0}{2192}{**} & \coef{-0}{2257}{**} \\
{} & \se{0}{0160} & \se{0}{0145} & \se{0}{0140} & \se{0}{0139} & \se{0}{0139} & \se{0}{0135} & \se{0}{0134} & \se{0}{0137} & \se{0}{0138} & \se{0}{0144} \\[2pt]
\quad FH-Ass.\ Prof. & \coef{-0}{2226}{**} & \coef{-0}{1922}{**} & \coef{-0}{1077}{**} & \coef{-0}{1104}{**} & \coef{-0}{1185}{**} & \coef{-0}{2507}{**} & \coef{-0}{2172}{**} & \coef{-0}{3201}{**} & \coef{-0}{3367}{**} & \coef{-0}{4260}{**} \\
{} & \se{0}{0332} & \se{0}{0368} & \se{0}{0367} & \se{0}{0359} & \se{0}{0381} & \se{0}{0370} & \se{0}{0365} & \se{0}{0360} & \se{0}{0395} & \se{0}{0431} \\[2pt]
\quad FH-Prof. & \coef{-0}{2835}{**} & \coef{-0}{2298}{**} & \coef{-0}{1636}{**} & \coef{-0}{1568}{**} & \coef{-0}{1609}{**} & \coef{-0}{2320}{**} & \coef{-0}{2161}{**} & \coef{-0}{2645}{**} & \coef{-0}{2839}{**} & \coef{-0}{3575}{**} \\
{} & \se{0}{0141} & \se{0}{0129} & \se{0}{0133} & \se{0}{0131} & \se{0}{0134} & \se{0}{0138} & \se{0}{0136} & \se{0}{0153} & \se{0}{0154} & \se{0}{0157} \\[2pt]
Total mobility & \na & \coef{0}{0296}{**} & \na & \coef{0}{0077}{**} & \na & \na & \na & \na & \na & \na \\
{} & \na & \se{0}{0009} & \na & \se{0}{0012} & \na & \na & \na & \na & \na & \na \\[2pt]
$\log_{10}[1+\text{Domestic mobility}]$ & \na & \na & \coef{0}{0962}{**} & \na & \coef{0}{0995}{**} & \coefn{0}{0080} & \coefn{0}{0152} & \coef{0}{0343}{*} & \na & \na \\
{} & \na & \na & \se{0}{0152} & \na & \se{0}{0151} & \se{0}{0141} & \se{0}{0141} & \se{0}{0153} & \na & \na \\[2pt]
$\log_{10}[1+\text{International mobility}]$ & \na & \na & \coef{0}{6226}{**} & \coef{0}{5209}{**} & \coef{0}{5801}{**} & \coef{0}{4409}{**} & \coef{0}{4447}{**} & \coef{0}{4372}{**} & \na & \na \\
{} & \na & \na & \se{0}{0135} & \se{0}{0203} & \se{0}{0143} & \se{0}{0140} & \se{0}{0139} & \se{0}{0140} & \na & \na \\[2pt]
Domestic mobility share & \na & \na & \na & \na & \na & \na & \na & \na & \coef{0}{4547}{**} & \coef{0}{2728}{**} \\
{} & \na & \na & \na & \na & \na & \na & \na & \na & \se{0}{0269} & \se{0}{0274} \\[2pt]
International mobility share & \na & \na & \na & \na & \na & \na & \na & \na & \coef{0}{5722}{**} & \na \\
{} & \na & \na & \na & \na & \na & \na & \na & \na & \se{0}{0259} & \na \\[2pt]
$\log_{10}[1+\text{Co-affiliation share}]$ & \na & \na & \na & \na & \coef{0}{9441}{**} & \coef{0}{4754}{**} & \coef{0}{4373}{**} & \coef{0}{5332}{**} & \coef{0}{3786}{**} & \coef{0}{9456}{**} \\
{} & \na & \na & \na & \na & \se{0}{1022} & \se{0}{0963} & \se{0}{0955} & \se{0}{0979} & \se{0}{0971} & \se{0}{0978} \\[2pt]
$\log_{10}[1+\text{Median coauthors}]$ & \na & \na & \na & \na & \na & \coef{0}{5512}{**} & \coef{0}{5190}{**} & \coef{0}{6517}{**} & \coef{0}{7328}{**} & \coef{0}{7726}{**} \\
{} & \na & \na & \na & \na & \na & \se{0}{0153} & \se{0}{0153} & \se{0}{0283} & \se{0}{0357} & \se{0}{0375} \\[2pt]
$\log_{10}[1+\text{Coauthor core size ($>50\%$)}]$ & \na & \na & \na & \na & \na & \na & \na & \na & \coef{0}{1973}{**} & \coef{0}{2630}{**} \\
{} & \na & \na & \na & \na & \na & \na & \na & \na & \se{0}{0192} & \se{0}{0202} \\[2pt]
Coauthor majority coverage & \na & \na & \na & \na & \na & \na & \na & \na & \coef{-0}{2874}{**} & \coef{-0}{3305}{**} \\
{} & \na & \na & \na & \na & \na & \na & \na & \na & \se{0}{0230} & \se{0}{0246} \\[2pt]
First publication year & \na & \na & \na & \na & \na & \na & \na & \na & \coef{0}{0164}{**} & \coef{0}{0186}{**} \\
{} & \na & \na & \na & \na & \na & \na & \na & \na & \se{0}{0008} & \se{0}{0009} \\[2pt]
\addlinespace[4pt]
ASJC field shares & \txt{No} & \txt{No} & \txt{No} & \txt{No} & \txt{No} & \txt{No} & \txt{No} & \txt{Yes} & \txt{Yes} & \txt{Yes} \\
\midrule
Adjusted $R^2$ & \txt{0.21} & \txt{0.34} & \txt{0.40} & \txt{0.40} & \txt{0.41} & \txt{0.50} & \txt{0.50} & \txt{0.52} & \txt{0.54} & \txt{0.50} \\
AIC & \fit{8,863} & \fit{7,502} & \fit{6,793} & \fit{6,791} & \fit{6,694} & \fit{5,481} & \fit{5,375} & \fit{5,157} & \fit{4,857} & \fit{5,478} \\
BIC & \fit{8,919} & \fit{7,564} & \fit{6,863} & \fit{6,860} & \fit{6,770} & \fit{5,564} & \fit{5,465} & \fit{5,420} & \fit{5,141} & \fit{5,756} \\
\bottomrule
\end{tabular}%
}
\vspace{2mm}
\begin{minipage}{\textwidth}
\scriptsize
\textit{Notes.} Reported are regression coefficients (Coef.) from ordinary least squares (OLS). The dependent variable is the fractional count of highly cited publications (P(top 5\%)). Reported effects for log-transformed outcomes are in transformed outcome units (not percentage points or publication counts). HC3 heteroskedasticity-robust standard errors (Robust SE); p-values are from two-sided tests based on the standard normal distribution ($z$-tests). Full Prof. (Full Professor) is the reference category for academic title; all academic-title abbreviations are defined in Table~1. Research-field composition is represented by fractional publication shares across 27 major fields of the All Science Journal Classification (ASJC), with Medicine as the reference field because it has the largest overall publication share. Variables marked $\log_{10}[1+x]$ use the base-10 logarithm of one plus their original values, without rescaling. Significance levels: $^{*}0.005 \leq p < 0.05$ (suggestive evidence), $^{**}p < 0.005$ (statistically significant). Definitions and calculations of the dependent variables and academic inbreeding are provided in Table~3, and those of the additional covariates in Table~4. M1–M10 denote different regression specifications. Dashes indicate terms omitted from a specification. AIC denotes the Akaike information criterion; BIC denotes the Bayesian information criterion. Lower AIC and BIC indicate a preferable balance between model fit and complexity for comparable models fitted to the same outcome and sample.
\end{minipage}
\end{table}

\providecommand{\coef}[3]{#1 & .#2\textsuperscript{#3}}
\providecommand{\coefn}[2]{#1 & .#2}
\providecommand{\se}[2]{(#1 & .#2)}
\providecommand{\na}{\multicolumn{2}{c}{--}}
\providecommand{\txt}[1]{\multicolumn{2}{c}{#1}}
\providecommand{\fit}[1]{\multicolumn{2}{c}{\scriptsize #1}}

\begin{table}[htbp]
\centering
\caption{Association between academic inbreeding and $\log_{10}[1+\text{P(top 1\%)}]$ across regression model specifications (\(n=7{,}569\))}
\label{tab:supp_Ptop1_models}
\scriptsize
\renewcommand{\arraystretch}{1.12}
\setlength{\tabcolsep}{3pt}
\resizebox{\textwidth}{!}{%
\begin{tabular}{@{}p{5.2cm}*{10}{r@{}l}@{}}
\toprule
{} & \multicolumn{2}{c}{\textbf{M1}} & \multicolumn{2}{c}{\textbf{M2}} & \multicolumn{2}{c}{\textbf{M3}} & \multicolumn{2}{c}{\textbf{M4}} & \multicolumn{2}{c}{\textbf{M5}} & \multicolumn{2}{c}{\textbf{M6}} & \multicolumn{2}{c}{\textbf{M7}} & \multicolumn{2}{c}{\textbf{M8}} & \multicolumn{2}{c}{\textbf{M9}} & \multicolumn{2}{c}{\textbf{M10}} \\
\midrule
Academic inbreeding & \coef{-0}{0495}{**} & \coef{0}{0676}{**} & \coef{0}{1228}{**} & \coef{0}{1177}{**} & \coef{0}{1218}{**} & \coef{0}{0906}{**} & \coef{0}{0933}{**} & \coef{0}{0917}{**} & \coef{0}{0843}{**} & \coefn{0}{0046} \\
{} & \se{0}{0072} & \se{0}{0075} & \se{0}{0085} & \se{0}{0082} & \se{0}{0085} & \se{0}{0084} & \se{0}{0084} & \se{0}{0083} & \se{0}{0078} & \se{0}{0069} \\[2pt]
Academic age & \coef{0}{0067}{**} & \coef{0}{0008}{*} & \coef{0}{0017}{**} & \coef{0}{0009}{**} & \coef{0}{0021}{**} & \coef{0}{0017}{**} & \coef{0}{0037}{**} & \coef{0}{0029}{**} & \coef{0}{0089}{**} & \coef{0}{0097}{**} \\
{} & \se{0}{0003} & \se{0}{0003} & \se{0}{0003} & \se{0}{0003} & \se{0}{0003} & \se{0}{0003} & \se{0}{0008} & \se{0}{0004} & \se{0}{0005} & \se{0}{0006} \\[2pt]
Academic age$^2$ & \na & \na & \na & \na & \na & \na & \coef{-0}{0000}{*} & \na & \na & \na \\
{} & \na & \na & \na & \na & \na & \na & \se{0}{0000} & \na & \na & \na \\[2pt]
\addlinespace[4pt]
\multicolumn{21}{@{}l}{\textit{Academic title (ref.: Full Prof.)}} \\[1pt]
\quad Ao.\ Prof. & \coef{-0}{0950}{**} & \coef{-0}{0505}{**} & \coef{-0}{0500}{**} & \coef{-0}{0425}{**} & \coef{-0}{0493}{**} & \coef{-0}{0750}{**} & \coef{-0}{0762}{**} & \coef{-0}{0649}{**} & \coef{-0}{0650}{**} & \coef{-0}{0932}{**} \\
{} & \se{0}{0080} & \se{0}{0075} & \se{0}{0073} & \se{0}{0073} & \se{0}{0072} & \se{0}{0071} & \se{0}{0071} & \se{0}{0070} & \se{0}{0070} & \se{0}{0071} \\[2pt]
\quad Ass.\ Prof. & \coef{-0}{0936}{**} & \coef{-0}{0685}{**} & \coef{-0}{0704}{**} & \coef{-0}{0658}{**} & \coef{-0}{0717}{**} & \coef{-0}{1100}{**} & \coef{-0}{1088}{**} & \coef{-0}{1028}{**} & \coef{-0}{1179}{**} & \coef{-0}{1223}{**} \\
{} & \se{0}{0103} & \se{0}{0094} & \se{0}{0094} & \se{0}{0093} & \se{0}{0094} & \se{0}{0096} & \se{0}{0096} & \se{0}{0097} & \se{0}{0099} & \se{0}{0103} \\[2pt]
\quad FH-Ass.\ Prof. & \coef{-0}{1378}{**} & \coef{-0}{1183}{**} & \coef{-0}{0717}{**} & \coef{-0}{0825}{**} & \coef{-0}{0776}{**} & \coef{-0}{1406}{**} & \coef{-0}{1349}{**} & \coef{-0}{1503}{**} & \coef{-0}{1468}{**} & \coef{-0}{2077}{**} \\
{} & \se{0}{0155} & \se{0}{0161} & \se{0}{0178} & \se{0}{0164} & \se{0}{0181} & \se{0}{0193} & \se{0}{0191} & \se{0}{0222} & \se{0}{0244} & \se{0}{0265} \\[2pt]
\quad FH-Prof. & \coef{-0}{1524}{**} & \coef{-0}{1179}{**} & \coef{-0}{0827}{**} & \coef{-0}{0859}{**} & \coef{-0}{0812}{**} & \coef{-0}{1151}{**} & \coef{-0}{1124}{**} & \coef{-0}{1103}{**} & \coef{-0}{1150}{**} & \coef{-0}{1652}{**} \\
{} & \se{0}{0081} & \se{0}{0076} & \se{0}{0081} & \se{0}{0077} & \se{0}{0082} & \se{0}{0086} & \se{0}{0085} & \se{0}{0099} & \se{0}{0101} & \se{0}{0101} \\[2pt]
Total mobility & \na & \coef{0}{0190}{**} & \na & \coef{0}{0094}{**} & \na & \na & \na & \na & \na & \na \\
{} & \na & \se{0}{0007} & \na & \se{0}{0011} & \na & \na & \na & \na & \na & \na \\[2pt]
$\log_{10}[1+\text{Domestic mobility}]$ & \na & \na & \coef{0}{0411}{**} & \na & \coef{0}{0429}{**} & \coefn{-0}{0007} & \coefn{0}{0005} & \coefn{0}{0028} & \na & \na \\
{} & \na & \na & \se{0}{0114} & \na & \se{0}{0113} & \se{0}{0111} & \se{0}{0111} & \se{0}{0122} & \na & \na \\[2pt]
$\log_{10}[1+\text{International mobility}]$ & \na & \na & \coef{0}{3510}{**} & \coef{0}{2279}{**} & \coef{0}{3277}{**} & \coef{0}{2613}{**} & \coef{0}{2620}{**} & \coef{0}{2602}{**} & \na & \na \\
{} & \na & \na & \se{0}{0105} & \se{0}{0150} & \se{0}{0108} & \se{0}{0109} & \se{0}{0109} & \se{0}{0109} & \na & \na \\[2pt]
Domestic mobility share & \na & \na & \na & \na & \na & \na & \na & \na & \coef{0}{2969}{**} & \coef{0}{1729}{**} \\
{} & \na & \na & \na & \na & \na & \na & \na & \na & \se{0}{0231} & \se{0}{0230} \\[2pt]
International mobility share & \na & \na & \na & \na & \na & \na & \na & \na & \coef{0}{3903}{**} & \na \\
{} & \na & \na & \na & \na & \na & \na & \na & \na & \se{0}{0221} & \na \\[2pt]
$\log_{10}[1+\text{Co-affiliation share}]$ & \na & \na & \na & \na & \coef{0}{5188}{**} & \coef{0}{2955}{**} & \coef{0}{2890}{**} & \coef{0}{3389}{**} & \coef{0}{2267}{**} & \coef{0}{6135}{**} \\
{} & \na & \na & \na & \na & \se{0}{0817} & \se{0}{0797} & \se{0}{0799} & \se{0}{0799} & \se{0}{0792} & \se{0}{0796} \\[2pt]
$\log_{10}[1+\text{Median coauthors}]$ & \na & \na & \na & \na & \na & \coef{0}{2626}{**} & \coef{0}{2571}{**} & \coef{0}{3417}{**} & \coef{0}{4576}{**} & \coef{0}{4847}{**} \\
{} & \na & \na & \na & \na & \na & \se{0}{0116} & \se{0}{0117} & \se{0}{0203} & \se{0}{0273} & \se{0}{0285} \\[2pt]
$\log_{10}[1+\text{Coauthor core size ($>50\%$)}]$ & \na & \na & \na & \na & \na & \na & \na & \na & \coef{0}{1372}{**} & \coef{0}{1820}{**} \\
{} & \na & \na & \na & \na & \na & \na & \na & \na & \se{0}{0143} & \se{0}{0150} \\[2pt]
Coauthor majority coverage & \na & \na & \na & \na & \na & \na & \na & \na & \coef{-0}{2232}{**} & \coef{-0}{2526}{**} \\
{} & \na & \na & \na & \na & \na & \na & \na & \na & \se{0}{0161} & \se{0}{0171} \\[2pt]
First publication year & \na & \na & \na & \na & \na & \na & \na & \na & \coef{0}{0049}{**} & \coef{0}{0063}{**} \\
{} & \na & \na & \na & \na & \na & \na & \na & \na & \se{0}{0005} & \se{0}{0005} \\[2pt]
\addlinespace[4pt]
ASJC field shares & \txt{No} & \txt{No} & \txt{No} & \txt{No} & \txt{No} & \txt{No} & \txt{No} & \txt{Yes} & \txt{Yes} & \txt{Yes} \\
\midrule
Adjusted $R^2$ & \txt{0.12} & \txt{0.25} & \txt{0.26} & \txt{0.27} & \txt{0.27} & \txt{0.31} & \txt{0.31} & \txt{0.34} & \txt{0.36} & \txt{0.31} \\
AIC & \fit{3,173} & \fit{1,997} & \fit{1,853} & \fit{1,724} & \fit{1,797} & \fit{1,295} & \fit{1,292} & \fit{1,065} & \fit{848} & \fit{1,343} \\
BIC & \fit{3,229} & \fit{2,059} & \fit{1,923} & \fit{1,794} & \fit{1,873} & \fit{1,379} & \fit{1,382} & \fit{1,328} & \fit{1,133} & \fit{1,620} \\
\bottomrule
\end{tabular}%
}
\vspace{2mm}
\begin{minipage}{\textwidth}
\scriptsize
\textit{Notes.} Reported are regression coefficients (Coef.) from ordinary least squares (OLS). The dependent variable is the fractional count of highly cited publications (P(top 1\%)). Reported effects for log-transformed outcomes are in transformed outcome units (not percentage points or publication counts). HC3 heteroskedasticity-robust standard errors (Robust SE); p-values are from two-sided tests based on the standard normal distribution ($z$-tests). Full Prof. (Full Professor) is the reference category for academic title; all academic-title abbreviations are defined in Table~1. Research-field composition is represented by fractional publication shares across 27 major fields of the All Science Journal Classification (ASJC), with Medicine as the reference field because it has the largest overall publication share. Variables marked $\log_{10}[1+x]$ use the base-10 logarithm of one plus their original values, without rescaling. Significance levels: $^{*}0.005 \leq p < 0.05$ (suggestive evidence), $^{**}p < 0.005$ (statistically significant). Definitions and calculations of the dependent variables and academic inbreeding are provided in Table~3, and those of the additional covariates in Table~4. M1–M10 denote different regression specifications. Dashes indicate terms omitted from a specification. AIC denotes the Akaike information criterion; BIC denotes the Bayesian information criterion. Lower AIC and BIC indicate a preferable balance between model fit and complexity for comparable models fitted to the same outcome and sample.
\end{minipage}
\end{table}

\clearpage
\section{Sensitivity analysis restricting publication history to at least six years}
\label{sec:supp_6_year_filter}

As a sensitivity analysis, we restricted our sample to professors with at least six years of observed publication history, applying the publication-history restriction used by \citet{Machacek2022}. This restriction reduced the analytical sample to 7,014 professors.

The results were broadly consistent with those obtained from the unrestricted sample, although the estimated associations with relative citation impact shifted in a positive direction. In the full specification (Model~9), the estimated coefficient for academic inbreeding was 0.05 percentile points for mwPR ($p=0.8728$), while the coefficients for the log-transformed PP(top 10\%), PP(top 5\%), and PP(top 1\%) were 0.0015 ($p=0.1749$), 0.0022 ($p=0.0062$), and 0.0011 ($p=0.0006$), respectively (Table~\ref{tab:research_performance_m9_6year_filter}). The positive association with PP(top 1\%) was statistically significant, and there was suggestive evidence of a positive association with PP(top 5\%).

For absolute research performance, academic inbreeding remained positively and statistically significantly associated with all four outcomes (Table~\ref{tab:absolute_performance_m9_6year_filter}). Academically inbred professors had, on average, 19.99 more predicted publications than non-inbred professors (AME = 19.99, $p<0.0001$). The coefficients for the log-transformed P(top 10\%), P(top 5\%), and P(top 1\%) were 0.0996, 0.1071, and 0.0824, respectively (all $p<0.0001$).

Excluding international mobility share from the full specification (Model~10) produced more negative estimates for academic inbreeding across all eight outcomes (Table~\ref{tab:without_international_mobility_6year_filter}). The estimated coefficient for mwPR was $-1.84$ percentile points ($p<0.0001$), while the coefficients for the log-transformed PP(top 10\%), PP(top 5\%), and PP(top 1\%) were $-0.0058$ ($p<0.0001$), $-0.0027$ ($p=0.0003$), and $-0.0007$ ($p=0.0230$), respectively. The negative associations were statistically significant for mwPR, PP(top 10\%), and PP(top 5\%), with suggestive evidence of a negative association with PP(top 1\%).

For absolute research performance, excluding international mobility share reversed the direction of the estimated associations with total publication output, P(top 10\%), and P(top 5\%). The AME for total publication output decreased from 19.99 to $-0.62$ ($p=0.6836$). The coefficients for the log-transformed P(top 10\%) and P(top 5\%) decreased from 0.0996 and 0.1071 to $-0.0217$ ($p=0.0232$) and $-0.0064$ ($p=0.4896$), respectively. The coefficient for the log-transformed P(top 1\%) remained positive but decreased from 0.0824 to 0.0041 ($p=0.5757$). None of the four associations was statistically significant, although there was suggestive evidence of a negative association with P(top 10\%).

Overall, the sensitivity analysis supported the main findings obtained from the unrestricted sample. In particular, the positive associations with absolute research performance in the full specification and the shift towards more negative estimates across all eight outcomes after excluding international mobility share were consistent across both samples. However, the magnitude and statistical significance of individual estimates differed between the restricted and unrestricted samples.

\begin{table}[htbp]
\centering
\caption{Association between academic inbreeding and relative citation impact (\(n=7{,}014\))}
\label{tab:research_performance_m9_6year_filter}

\renewcommand{\arraystretch}{1.15}
\setlength{\tabcolsep}{5.5pt}

\resizebox{\textwidth}{!}{%
\begin{tabular}{
@{}
l
S[table-format=-1.2]
S[table-format=1.2]
S[table-format=1.4,table-space-text-post={\textsuperscript{**}}]
S[table-format=-1.4]
S[table-format=1.4]
S[table-format=1.4,table-space-text-post={\textsuperscript{**}}]
S[table-format=-1.4]
S[table-format=1.4]
S[table-format=1.4,table-space-text-post={\textsuperscript{**}}]
S[table-format=-1.4]
S[table-format=1.4]
S[table-format=1.4,table-space-text-post={\textsuperscript{**}}]
@{}
}

\toprule
{}
& \multicolumn{3}{c}{\textbf{mwPR}}
& \multicolumn{3}{c}{\textbf{log\textsubscript{10}[1 + PP(top 10\%)]}}
& \multicolumn{3}{c}{\textbf{log\textsubscript{10}[1 + PP(top 5\%)]}}
& \multicolumn{3}{c}{\textbf{log\textsubscript{10}[1 + PP(top 1\%)]}} \\

\cmidrule(lr){2-4}
\cmidrule(lr){5-7}
\cmidrule(lr){8-10}
\cmidrule(lr){11-13}

\textbf{Variable}
& \multicolumn{1}{c}{\textbf{Coef.}}
& \multicolumn{1}{c}{\shortstack{\textbf{Robust}\\\textbf{SE}}}
& \multicolumn{1}{c}{\textbf{\textit{P}}}
& \multicolumn{1}{c}{\textbf{Coef.}}
& \multicolumn{1}{c}{\shortstack{\textbf{Robust}\\\textbf{SE}}}
& \multicolumn{1}{c}{\textbf{\textit{P}}}
& \multicolumn{1}{c}{\textbf{Coef.}}
& \multicolumn{1}{c}{\shortstack{\textbf{Robust}\\\textbf{SE}}}
& \multicolumn{1}{c}{\textbf{\textit{P}}}
& \multicolumn{1}{c}{\textbf{Coef.}}
& \multicolumn{1}{c}{\shortstack{\textbf{Robust}\\\textbf{SE}}}
& \multicolumn{1}{c}{\textbf{\textit{P}}} \\

\midrule

Academic inbreeding
& 0.05
& 0.31
& 0.8728
& 0.0015
& 0.0011
& 0.1749
& 0.0022
& 0.0008
& 0.0062\textsuperscript{*}
& 0.0011
& 0.0003
& 0.0006\textsuperscript{**} \\

Academic age
& 0.38
& 0.05
& 0.0000\textsuperscript{**}
& 0.0007
& 0.0002
& 0.0000\textsuperscript{**}
& 0.0004
& 0.0001
& 0.0000\textsuperscript{**}
& 0.0001
& 0.0000
& 0.0077\textsuperscript{*} \\

\addlinespace[3pt]

\multicolumn{13}{@{}l}{\textit{Academic title (ref.: Full Prof.)}} \\[2pt]

\quad Ao.\ Prof.
& -0.67
& 0.30
& 0.0247\textsuperscript{*}
& -0.0037
& 0.0011
& 0.0004\textsuperscript{**}
& -0.0035
& 0.0008
& 0.0000\textsuperscript{**}
& -0.0011
& 0.0003
& 0.0006\textsuperscript{**} \\

\quad Ass.\ Prof.
& -1.20
& 0.54
& 0.0266\textsuperscript{*}
& -0.0044
& 0.0019
& 0.0242\textsuperscript{*}
& -0.0026
& 0.0015
& 0.0849
& -0.0011
& 0.0006
& 0.0503 \\

\quad FH-Ass.\ Prof.
& -3.71
& 2.90
& 0.2005
& -0.0128
& 0.0104
& 0.2185
& -0.0071
& 0.0066
& 0.2840
& -0.0031
& 0.0023
& 0.1748 \\

\quad FH-Prof.
& -4.96
& 0.69
& 0.0000\textsuperscript{**}
& -0.0157
& 0.0023
& 0.0000\textsuperscript{**}
& -0.0104
& 0.0017
& 0.0000\textsuperscript{**}
& -0.0021
& 0.0007
& 0.0011\textsuperscript{**} \\

$\log_{10}[1+\text{Co-affiliation share}]$
& 12.61
& 2.79
& 0.0000\textsuperscript{**}
& 0.0538
& 0.0113
& 0.0000\textsuperscript{**}
& 0.0430
& 0.0086
& 0.0000\textsuperscript{**}
& 0.0107
& 0.0037
& 0.0039\textsuperscript{**} \\

$\log_{10}[1+\text{Median coauthors}]$
& 15.20
& 1.27
& 0.0000\textsuperscript{**}
& 0.0504
& 0.0046
& 0.0000\textsuperscript{**}
& 0.0356
& 0.0033
& 0.0000\textsuperscript{**}
& 0.0107
& 0.0011
& 0.0000\textsuperscript{**} \\

$\log_{10}[1+\text{Coauthor core size ($>50\%$)}]$
& 1.19
& 0.57
& 0.0388\textsuperscript{*}
& 0.0056
& 0.0021
& 0.0067\textsuperscript{*}
& 0.0046
& 0.0015
& 0.0028\textsuperscript{**}
& 0.0017
& 0.0006
& 0.0069\textsuperscript{*} \\

Coauthor majority coverage
& 1.73
& 1.13
& 0.1263
& -0.0043
& 0.0036
& 0.2318
& -0.0031
& 0.0025
& 0.2106
& -0.0020
& 0.0010
& 0.0342\textsuperscript{*} \\

Domestic mobility share
& 4.36
& 0.71
& 0.0000\textsuperscript{**}
& 0.0147
& 0.0027
& 0.0000\textsuperscript{**}
& 0.0101
& 0.0020
& 0.0000\textsuperscript{**}
& 0.0036
& 0.0008
& 0.0000\textsuperscript{**} \\

International mobility share
& 9.40
& 0.68
& 0.0000\textsuperscript{**}
& 0.0362
& 0.0028
& 0.0000\textsuperscript{**}
& 0.0244
& 0.0021
& 0.0000\textsuperscript{**}
& 0.0091
& 0.0009
& 0.0000\textsuperscript{**} \\

First publication year
& 0.41
& 0.05
& 0.0000\textsuperscript{**}
& 0.0008
& 0.0002
& 0.0000\textsuperscript{**}
& 0.0004
& 0.0001
& 0.0001\textsuperscript{**}
& 0.0001
& 0.0000
& 0.0053\textsuperscript{*} \\

\addlinespace[3pt]

ASJC field shares
& \multicolumn{12}{c}{27 major fields; Medicine as reference} \\

\midrule

Adjusted $R^2$
& \multicolumn{3}{c}{0.27}
& \multicolumn{3}{c}{0.21}
& \multicolumn{3}{c}{0.19}
& \multicolumn{3}{c}{0.11} \\

\bottomrule
\end{tabular}%
}

\vspace{2mm}

\begin{minipage}{\textwidth}
\footnotesize
\textit{Notes.} Reported are regression coefficients (Coef.) from ordinary least squares (OLS). P denotes p-value. The dependent variables are the mean weighted percentile rank (mwPR) and the proportions of publications in the respective citation-impact percentiles (PP(top 10\%), PP(top 5\%), and PP(top 1\%)). mwPR effects are expressed in percentile points. Reported effects for log-transformed outcomes are in transformed outcome units (not percentage points or publication counts). HC3 heteroskedasticity-robust standard errors (Robust SE); p-values are from two-sided tests based on the standard normal distribution ($z$-tests). Full Prof. (Full Professor) is the reference category for academic title; all academic-title abbreviations are defined in Table~1. Research-field composition is represented by fractional publication shares across 27 major fields of the All Science Journal Classification (ASJC), with Medicine as the reference field because it has the largest overall publication share. Variables marked $\log_{10}[1+x]$ use the base-10 logarithm of one plus their original values, without rescaling. Significance levels: $^{*}0.005 \leq p < 0.05$ (suggestive evidence), $^{**}p < 0.005$ (statistically significant). Definitions and calculations of the dependent variables and academic inbreeding are provided in Table~3, and those of the additional covariates in Table~4.
\end{minipage}

\end{table}

\begin{table}[htbp]
\centering
\caption{Association between academic inbreeding and absolute research performance (\(n=7{,}014\))}
\label{tab:absolute_performance_m9_6year_filter}

\renewcommand{\arraystretch}{1.15}
\setlength{\tabcolsep}{5.5pt}

\resizebox{\textwidth}{!}{%
\begin{tabular}{
@{}
l
S[table-format=-2.2]
S[table-format=2.2]
S[table-format=1.4,table-space-text-post={\textsuperscript{**}}]
S[table-format=-2.4]
S[table-format=2.4]
S[table-format=1.4,table-space-text-post={\textsuperscript{**}}]
S[table-format=-2.4]
S[table-format=2.4]
S[table-format=1.4,table-space-text-post={\textsuperscript{**}}]
S[table-format=-2.4]
S[table-format=2.4]
S[table-format=1.4,table-space-text-post={\textsuperscript{**}}]
@{}
}

\toprule
{}
& \multicolumn{3}{c}{\textbf{Publications}}
& \multicolumn{3}{c}{\textbf{log\textsubscript{10}[1 + P(top 10\%)]}}
& \multicolumn{3}{c}{\textbf{log\textsubscript{10}[1 + P(top 5\%)]}}
& \multicolumn{3}{c}{\textbf{log\textsubscript{10}[1 + P(top 1\%)]}} \\

\cmidrule(lr){2-4}
\cmidrule(lr){5-7}
\cmidrule(lr){8-10}
\cmidrule(lr){11-13}

\textbf{Variable}
& \multicolumn{1}{c}{\textbf{AME}}
& \multicolumn{1}{c}{\shortstack{\textbf{Robust}\\\textbf{SE}}}
& \multicolumn{1}{c}{\textbf{\textit{P}}}
& \multicolumn{1}{c}{\textbf{Coef.}}
& \multicolumn{1}{c}{\shortstack{\textbf{Robust}\\\textbf{SE}}}
& \multicolumn{1}{c}{\textbf{\textit{P}}}
& \multicolumn{1}{c}{\textbf{Coef.}}
& \multicolumn{1}{c}{\shortstack{\textbf{Robust}\\\textbf{SE}}}
& \multicolumn{1}{c}{\textbf{\textit{P}}}
& \multicolumn{1}{c}{\textbf{Coef.}}
& \multicolumn{1}{c}{\shortstack{\textbf{Robust}\\\textbf{SE}}}
& \multicolumn{1}{c}{\textbf{\textit{P}}} \\

\midrule

Academic inbreeding
& 19.99
& 1.74
& 0.0000\textsuperscript{**}
& 0.0996
& 0.0103
& 0.0000\textsuperscript{**}
& 0.1071
& 0.0100
& 0.0000\textsuperscript{**}
& 0.0824
& 0.0081
& 0.0000\textsuperscript{**} \\

Academic age
& 8.14
& 0.25
& 0.0000\textsuperscript{**}
& 0.0369
& 0.0011
& 0.0000\textsuperscript{**}
& 0.0282
& 0.0011
& 0.0000\textsuperscript{**}
& 0.0109
& 0.0007
& 0.0000\textsuperscript{**} \\

\addlinespace[3pt]

\multicolumn{13}{@{}l}{\textit{Academic title (ref.: Full Prof.)}} \\[2pt]

\quad Ao.\ Prof.
& -20.50
& 1.55
& 0.0000\textsuperscript{**}
& -0.1061
& 0.0098
& 0.0000\textsuperscript{**}
& -0.1081
& 0.0096
& 0.0000\textsuperscript{**}
& -0.0678
& 0.0074
& 0.0000\textsuperscript{**} \\

\quad Ass.\ Prof.
& -43.26
& 2.13
& 0.0000\textsuperscript{**}
& -0.2719
& 0.0155
& 0.0000\textsuperscript{**}
& -0.2376
& 0.0150
& 0.0000\textsuperscript{**}
& -0.1255
& 0.0109
& 0.0000\textsuperscript{**} \\

\quad FH-Ass.\ Prof.
& -55.75
& 6.00
& 0.0000\textsuperscript{**}
& -0.4210
& 0.0582
& 0.0000\textsuperscript{**}
& -0.3523
& 0.0480
& 0.0000\textsuperscript{**}
& -0.1592
& 0.0316
& 0.0000\textsuperscript{**} \\

\quad FH-Prof.
& -53.28
& 2.20
& 0.0000\textsuperscript{**}
& -0.3614
& 0.0190
& 0.0000\textsuperscript{**}
& -0.2960
& 0.0174
& 0.0000\textsuperscript{**}
& -0.1191
& 0.0115
& 0.0000\textsuperscript{**} \\

$\log_{10}[1+\text{Co-affiliation share}]$
& 30.11
& 17.23
& 0.0805
& 0.3610
& 0.1019
& 0.0004\textsuperscript{**}
& 0.4025
& 0.1025
& 0.0001\textsuperscript{**}
& 0.2537
& 0.0849
& 0.0028\textsuperscript{**} \\

$\log_{10}[1+\text{Median coauthors}]$
& 107.76
& 6.31
& 0.0000\textsuperscript{**}
& 0.8508
& 0.0413
& 0.0000\textsuperscript{**}
& 0.8044
& 0.0401
& 0.0000\textsuperscript{**}
& 0.5075
& 0.0311
& 0.0000\textsuperscript{**} \\

$\log_{10}[1+\text{Coauthor core size ($>50\%$)}]$
& 28.31
& 3.09
& 0.0000\textsuperscript{**}
& 0.1950
& 0.0202
& 0.0000\textsuperscript{**}
& 0.1992
& 0.0196
& 0.0000\textsuperscript{**}
& 0.1415
& 0.0148
& 0.0000\textsuperscript{**} \\

Coauthor majority coverage
& -27.75
& 5.22
& 0.0000\textsuperscript{**}
& -0.2744
& 0.0292
& 0.0000\textsuperscript{**}
& -0.3092
& 0.0265
& 0.0000\textsuperscript{**}
& -0.2458
& 0.0185
& 0.0000\textsuperscript{**} \\

Domestic mobility share
& 90.88
& 4.25
& 0.0000\textsuperscript{**}
& 0.4964
& 0.0274
& 0.0000\textsuperscript{**}
& 0.4511
& 0.0279
& 0.0000\textsuperscript{**}
& 0.2976
& 0.0241
& 0.0000\textsuperscript{**} \\

International mobility share
& 91.14
& 4.48
& 0.0000\textsuperscript{**}
& 0.6029
& 0.0260
& 0.0000\textsuperscript{**}
& 0.5643
& 0.0263
& 0.0000\textsuperscript{**}
& 0.3895
& 0.0227
& 0.0000\textsuperscript{**} \\

First publication year
& 4.85
& 0.22
& 0.0000\textsuperscript{**}
& 0.0269
& 0.0011
& 0.0000\textsuperscript{**}
& 0.0197
& 0.0010
& 0.0000\textsuperscript{**}
& 0.0064
& 0.0006
& 0.0000\textsuperscript{**} \\

\addlinespace[3pt]

ASJC field shares
& \multicolumn{12}{c}{27 major fields; Medicine as reference} \\

\midrule

Adjusted $R^2$
& \multicolumn{3}{c}{---}
& \multicolumn{3}{c}{0.58}
& \multicolumn{3}{c}{0.52}
& \multicolumn{3}{c}{0.35} \\

\bottomrule
\end{tabular}%
}

\vspace{2mm}

\begin{minipage}{\textwidth}
\footnotesize
\textit{Notes.} Reported are regression coefficients (Coef.) or average marginal effects (AMEs); estimators are negative binomial regression (NB) and ordinary least squares (OLS). AME denotes average marginal effect; P denotes p-value. The dependent variables are the number of publications (Publications) and fractionally counted numbers of highly cited publications (P(top 10\%), P(top 5\%), and P(top 1\%)). Estimator by outcome: Publications uses negative binomial regression (NB) (AMEs); P(top 10\%) uses ordinary least squares (OLS) (coefficients); P(top 5\%) uses ordinary least squares (OLS) (coefficients); P(top 1\%) uses ordinary least squares (OLS) (coefficients). Publications AMEs are expressed in publication-count units. Reported effects for log-transformed outcomes are in transformed outcome units (not percentage points or publication counts). OLS coefficients use HC3 heteroskedasticity-robust standard errors. AME standard errors are calculated using the delta method based on the heteroskedasticity-robust sandwich covariance (HC0-type) matrix. P-values are from two-sided tests based on the standard normal distribution ($z$-tests). AMEs are average derivatives for continuous predictors and average discrete differences for categorical predictors. Full Prof. (Full Professor) is the reference category for academic title; all academic-title abbreviations are defined in Table~1. Research-field composition is represented by fractional publication shares across 27 major fields of the All Science Journal Classification (ASJC), with Medicine as the reference field because it has the largest overall publication share. Variables marked $\log_{10}[1+x]$ use the base-10 logarithm of one plus their original values, without rescaling. Derivatives for log-transformed predictors use the transformed scale. Significance levels: $^{*}0.005 \leq p < 0.05$ (suggestive evidence), $^{**}p < 0.005$ (statistically significant). Definitions and calculations of the dependent variables and academic inbreeding are provided in Table~3, and those of the additional covariates in Table~4.
\end{minipage}

\end{table}

\begin{table}[htbp]
\centering
\caption{Association between academic inbreeding and research performance excluding international mobility (\(n=7{,}014\))}
\label{tab:without_international_mobility_6year_filter}

\renewcommand{\arraystretch}{1.15}
\setlength{\tabcolsep}{3.5pt}

\resizebox{\textwidth}{!}{%
\begin{tabular}{
@{}
l
*{4}{S[
    table-format=-1.4,
    table-space-text-post={\textsuperscript{**}}
]}
@{}p{1.05cm}@{}
*{4}{S[
    table-format=-1.4,
    table-space-text-post={\textsuperscript{**}}
]}
@{}
}

\toprule
{}
& \multicolumn{4}{c}{\textbf{Relative citation impact}}
& \multicolumn{4}{c}{\textbf{Absolute research performance}}
&  \\

\cmidrule(lr){2-5}
\cmidrule(lr){7-10}

{}
& \multicolumn{1}{c}{\textbf{mwPR}}
& \multicolumn{1}{c}{\shortstack[c]{
    \textbf{log\textsubscript{10}[1 +}\\
    \textbf{PP(top 10\%)]}
}}
& \multicolumn{1}{c}{\shortstack[c]{
    \textbf{log\textsubscript{10}[1 +}\\
    \textbf{PP(top 5\%)]}
}}
& \multicolumn{1}{c}{\shortstack[c]{
    \textbf{log\textsubscript{10}[1 +}\\
    \textbf{PP(top 1\%)]}
}}
&
& \multicolumn{1}{c}{\textbf{Publications}}
& \multicolumn{1}{c}{\shortstack[c]{
    \textbf{log\textsubscript{10}[1 +}\\
    \textbf{P(top 10\%)]}
}}
& \multicolumn{1}{c}{\shortstack[c]{
    \textbf{log\textsubscript{10}[1 +}\\
    \textbf{P(top 5\%)]}
}}
& \multicolumn{1}{c}{\shortstack[c]{
    \textbf{log\textsubscript{10}[1 +}\\
    \textbf{P(top 1\%)]}
}} \\

\midrule

Academic inbreeding
& -1.84
& -0.0058
& -0.0027
& -0.0007
&
& -0.62
& -0.0217
& -0.0064
& 0.0041 \\

Robust SE
& 0.28
& 0.0010
& 0.0008
& 0.0003
&
& 1.52
& 0.0095
& 0.0093
& 0.0073 \\

\textit{P}
& 0.0000\textsuperscript{**}
& 0.0000\textsuperscript{**}
& 0.0003\textsuperscript{**}
& 0.0230\textsuperscript{*}
&
& 0.6836
& 0.0232\textsuperscript{*}
& 0.4896
& 0.5757 \\

\midrule

Estimator
& \multicolumn{1}{c}{OLS}
& \multicolumn{1}{c}{OLS}
& \multicolumn{1}{c}{OLS}
& \multicolumn{1}{c}{OLS}
&
& \multicolumn{1}{c}{NB}
& \multicolumn{1}{c}{OLS}
& \multicolumn{1}{c}{OLS}
& \multicolumn{1}{c}{OLS} \\

Effect
& \multicolumn{1}{c}{Coef.}
& \multicolumn{1}{c}{Coef.}
& \multicolumn{1}{c}{Coef.}
& \multicolumn{1}{c}{Coef.}
&
& \multicolumn{1}{c}{AME}
& \multicolumn{1}{c}{Coef.}
& \multicolumn{1}{c}{Coef.}
& \multicolumn{1}{c}{Coef.} \\

\bottomrule
\end{tabular}%
}

\vspace{2mm}

\begin{minipage}{\textwidth}
\footnotesize
\textit{Notes.} Reported are regression coefficients (Coef.) or average marginal effects (AMEs); estimators are ordinary least squares (OLS) and negative binomial regression (NB). AME denotes average marginal effect; P denotes p-value. The dependent variables are the mean weighted percentile rank (mwPR) and the proportions of publications in the respective citation-impact percentiles (PP(top 10\%), PP(top 5\%), and PP(top 1\%)) and the number of publications (Publications) and fractionally counted numbers of highly cited publications (P(top 10\%), P(top 5\%), and P(top 1\%)). mwPR effects are expressed in percentile points. Publications AMEs are expressed in publication-count units. Reported effects for log-transformed outcomes are in transformed outcome units (not percentage points or publication counts). OLS coefficients use HC3 heteroskedasticity-robust standard errors. AME standard errors are calculated using the delta method based on the heteroskedasticity-robust sandwich covariance (HC0-type) matrix. P-values are from two-sided tests based on the standard normal distribution ($z$-tests). AMEs are average derivatives for continuous predictors and average discrete differences for categorical predictors. Full Prof. (Full Professor) is the reference category for academic title; all academic-title abbreviations are defined in Table~1. Research-field composition is represented by fractional publication shares across 27 major fields of the All Science Journal Classification (ASJC), with Medicine as the reference field because it has the largest overall publication share. Variables marked $\log_{10}[1+x]$ use the base-10 logarithm of one plus their original values, without rescaling. Derivatives for log-transformed predictors use the transformed scale. All models include the explanatory variables of the full specification except international mobility. Significance levels: $^{*}0.005 \leq p < 0.05$ (suggestive evidence), $^{**}p < 0.005$ (statistically significant). Definitions and calculations of the dependent variables and academic inbreeding are provided in Table~3, and those of the additional covariates in Table~4.
\end{minipage}

\end{table}

\FloatBarrier
\section{Sensitivity analysis restricting the first impact-observed publication year to 1996 or later}

As a second sensitivity analysis, we restricted the sample to professors whose first impact-observed publication year was 1996 or later. This restriction aligns the beginning of the observed publication history used in the analysis with the 1996--2023 period for which citation-impact indicators are available and reduced the analytical sample to 5,216 professors.

The results were broadly consistent with those obtained from the unrestricted sample. In the full specification (Model~9), the estimated coefficient for academic inbreeding was $-0.60$ percentile points for mwPR ($p=0.1542$), while the coefficients for the log-transformed PP(top 10\%), PP(top 5\%), and PP(top 1\%) were $-0.0005$ ($p=0.7454$), 0.0010 ($p=0.3632$), and 0.0008 ($p=0.0799$), respectively (Table~\ref{tab:research_performance_m9_1996}). None of the four associations was statistically significant or reached the threshold for suggestive evidence.

For absolute research performance, academic inbreeding remained positively and statistically significantly associated with all four outcomes (Table~\ref{tab:absolute_performance_m9_1996}). Academically inbred professors had, on average, 14.81 more predicted publications than non-inbred professors (AME = 14.81, $p<0.0001$). The coefficients for the log-transformed P(top 10\%), P(top 5\%), and P(top 1\%) were 0.1154, 0.1220, and 0.0801, respectively (all $p<0.0001$).

Excluding international mobility share from the full specification (Model~10) produced more negative estimates for academic inbreeding across all eight outcomes (Table~\ref{tab:without_international_mobility_1996}). The estimated coefficient for mwPR was $-2.76$ percentile points ($p<0.0001$), while the coefficients for the log-transformed PP(top 10\%), PP(top 5\%), and PP(top 1\%) were $-0.0092$ ($p<0.0001$), $-0.0048$ ($p<0.0001$), and $-0.0015$ ($p=0.0003$), respectively. All four negative associations were statistically significant.

For absolute research performance, excluding international mobility share reversed the direction of the estimated associations with total publication output, P(top 10\%), and P(top 5\%). The AME for total publication output decreased from 14.81 to $-0.27$ ($p=0.8123$). The coefficients for the log-transformed P(top 10\%) and P(top 5\%) decreased from 0.1154 and 0.1220 to $-0.0233$ ($p=0.0323$) and $-0.0030$ ($p=0.7795$), respectively. The coefficient for the log-transformed P(top 1\%) remained positive but decreased from 0.0801 to 0.0034 ($p=0.6647$). None of the four associations was statistically significant, although there was suggestive evidence of a negative association with P(top 10\%).

Overall, the sensitivity analysis supported the main findings obtained from the unrestricted sample. The direction of the estimated associations with academic inbreeding was consistent across both samples in Models~9 and~10. In particular, excluding international mobility share produced more negative estimates across all eight research-performance outcomes. Although the magnitude and statistical significance of individual estimates differed between the restricted and unrestricted samples, the pronounced sensitivity to adjustment for international mobility remained evident.

\begin{table}[htbp]
\centering
\caption{Association between academic inbreeding and relative citation impact (\(n=5{,}216\))}
\label{tab:research_performance_m9_1996}

\renewcommand{\arraystretch}{1.15}
\setlength{\tabcolsep}{5.5pt}

\resizebox{\textwidth}{!}{%
\begin{tabular}{
@{}
l
S[table-format=-1.2]
S[table-format=1.2]
S[table-format=1.4,table-space-text-post={\textsuperscript{**}}]
S[table-format=-1.4]
S[table-format=1.4]
S[table-format=1.4,table-space-text-post={\textsuperscript{**}}]
S[table-format=-1.4]
S[table-format=1.4]
S[table-format=1.4,table-space-text-post={\textsuperscript{**}}]
S[table-format=-1.4]
S[table-format=1.4]
S[table-format=1.4,table-space-text-post={\textsuperscript{**}}]
@{}
}

\toprule
{}
& \multicolumn{3}{c}{\textbf{mwPR}}
& \multicolumn{3}{c}{\textbf{log\textsubscript{10}[1 + PP(top 10\%)]}}
& \multicolumn{3}{c}{\textbf{log\textsubscript{10}[1 + PP(top 5\%)]}}
& \multicolumn{3}{c}{\textbf{log\textsubscript{10}[1 + PP(top 1\%)]}} \\

\cmidrule(lr){2-4}
\cmidrule(lr){5-7}
\cmidrule(lr){8-10}
\cmidrule(lr){11-13}

\textbf{Variable}
& \multicolumn{1}{c}{\textbf{Coef.}}
& \multicolumn{1}{c}{\shortstack{\textbf{Robust}\\\textbf{SE}}}
& \multicolumn{1}{c}{\textbf{\textit{P}}}
& \multicolumn{1}{c}{\textbf{Coef.}}
& \multicolumn{1}{c}{\shortstack{\textbf{Robust}\\\textbf{SE}}}
& \multicolumn{1}{c}{\textbf{\textit{P}}}
& \multicolumn{1}{c}{\textbf{Coef.}}
& \multicolumn{1}{c}{\shortstack{\textbf{Robust}\\\textbf{SE}}}
& \multicolumn{1}{c}{\textbf{\textit{P}}}
& \multicolumn{1}{c}{\textbf{Coef.}}
& \multicolumn{1}{c}{\shortstack{\textbf{Robust}\\\textbf{SE}}}
& \multicolumn{1}{c}{\textbf{\textit{P}}} \\

\midrule

Academic inbreeding
& -0.60
& 0.42
& 0.1542
& -0.0005
& 0.0015
& 0.7454
& 0.0010
& 0.0011
& 0.3632
& 0.0008
& 0.0004
& 0.0799 \\

Academic age
& 0.84
& 0.08
& 0.0000\textsuperscript{**}
& 0.0016
& 0.0002
& 0.0000\textsuperscript{**}
& 0.0008
& 0.0001
& 0.0000\textsuperscript{**}
& 0.0002
& 0.0000
& 0.0000\textsuperscript{**} \\

\addlinespace[3pt]

\multicolumn{13}{@{}l}{\textit{Academic title (ref.: Full Prof.)}} \\[2pt]

\quad Ao.\ Prof.
& -0.39
& 0.42
& 0.3430
& -0.0018
& 0.0014
& 0.2054
& -0.0024
& 0.0010
& 0.0188\textsuperscript{*}
& -0.0008
& 0.0004
& 0.0303\textsuperscript{*} \\

\quad Ass.\ Prof.
& 0.02
& 0.66
& 0.9744
& 0.0004
& 0.0022
& 0.8636
& -0.0004
& 0.0016
& 0.8117
& -0.0009
& 0.0006
& 0.1460 \\

\quad FH-Ass.\ Prof.
& -0.84
& 2.78
& 0.7612
& -0.0088
& 0.0099
& 0.3745
& -0.0086
& 0.0059
& 0.1424
& -0.0032
& 0.0018
& 0.0728 \\

\quad FH-Prof.
& -4.17
& 0.80
& 0.0000\textsuperscript{**}
& -0.0147
& 0.0026
& 0.0000\textsuperscript{**}
& -0.0107
& 0.0018
& 0.0000\textsuperscript{**}
& -0.0022
& 0.0006
& 0.0003\textsuperscript{**} \\

$\log_{10}[1+\text{Co-affiliation share}]$
& 13.42
& 3.66
& 0.0002\textsuperscript{**}
& 0.0441
& 0.0128
& 0.0006\textsuperscript{**}
& 0.0363
& 0.0096
& 0.0002\textsuperscript{**}
& 0.0069
& 0.0040
& 0.0804 \\

$\log_{10}[1+\text{Median coauthors}]$
& 17.52
& 1.64
& 0.0000\textsuperscript{**}
& 0.0516
& 0.0056
& 0.0000\textsuperscript{**}
& 0.0371
& 0.0039
& 0.0000\textsuperscript{**}
& 0.0114
& 0.0012
& 0.0000\textsuperscript{**} \\

$\log_{10}[1+\text{Coauthor core size ($>50\%$)}]$
& 0.62
& 0.81
& 0.4457
& 0.0042
& 0.0028
& 0.1395
& 0.0040
& 0.0021
& 0.0539
& 0.0013
& 0.0008
& 0.1052 \\

Coauthor majority coverage
& 0.90
& 1.29
& 0.4852
& -0.0046
& 0.0039
& 0.2419
& -0.0040
& 0.0027
& 0.1354
& -0.0022
& 0.0010
& 0.0252\textsuperscript{*} \\

Domestic mobility share
& 4.24
& 1.05
& 0.0000\textsuperscript{**}
& 0.0139
& 0.0038
& 0.0002\textsuperscript{**}
& 0.0099
& 0.0027
& 0.0002\textsuperscript{**}
& 0.0031
& 0.0011
& 0.0033\textsuperscript{**} \\

International mobility share
& 9.00
& 0.90
& 0.0000\textsuperscript{**}
& 0.0362
& 0.0035
& 0.0000\textsuperscript{**}
& 0.0243
& 0.0027
& 0.0000\textsuperscript{**}
& 0.0097
& 0.0012
& 0.0000\textsuperscript{**} \\

First publication year
& 0.71
& 0.08
& 0.0000\textsuperscript{**}
& 0.0012
& 0.0002
& 0.0000\textsuperscript{**}
& 0.0006
& 0.0001
& 0.0001\textsuperscript{**}
& 0.0001
& 0.0000
& 0.0006\textsuperscript{**} \\

\addlinespace[3pt]

ASJC field shares
& \multicolumn{12}{c}{27 major fields; Medicine as reference} \\

\midrule

Adjusted $R^2$
& \multicolumn{3}{c}{0.28}
& \multicolumn{3}{c}{0.21}
& \multicolumn{3}{c}{0.19}
& \multicolumn{3}{c}{0.12} \\

\bottomrule
\end{tabular}%
}

\vspace{2mm}

\begin{minipage}{\textwidth}
\footnotesize
\textit{Notes.} Reported are regression coefficients (Coef.) from ordinary least squares (OLS). P denotes p-value. The dependent variables are the mean weighted percentile rank (mwPR) and the proportions of publications in the respective citation-impact percentiles (PP(top 10\%), PP(top 5\%), and PP(top 1\%)). mwPR effects are expressed in percentile points. Reported effects for log-transformed outcomes are in transformed outcome units (not percentage points or publication counts). HC3 heteroskedasticity-robust standard errors (Robust SE); p-values are from two-sided tests based on the standard normal distribution ($z$-tests). Full Prof. (Full Professor) is the reference category for academic title; all academic-title abbreviations are defined in Table~1. Research-field composition is represented by fractional publication shares across 27 major fields of the All Science Journal Classification (ASJC), with Medicine as the reference field because it has the largest overall publication share. Variables marked $\log_{10}[1+x]$ use the base-10 logarithm of one plus their original values, without rescaling. Significance levels: $^{*}0.005 \leq p < 0.05$ (suggestive evidence), $^{**}p < 0.005$ (statistically significant). Definitions and calculations of the dependent variables and academic inbreeding are provided in Table~3, and those of the additional covariates in Table~4.
\end{minipage}

\end{table}

\begin{table}[htbp]
\centering
\caption{Association between academic inbreeding and absolute research performance (\(n=5{,}216\))}
\label{tab:absolute_performance_m9_1996}

\renewcommand{\arraystretch}{1.15}
\setlength{\tabcolsep}{5.5pt}

\resizebox{\textwidth}{!}{%
\begin{tabular}{
@{}
l
S[table-format=-2.2]
S[table-format=2.2]
S[table-format=1.4,table-space-text-post={\textsuperscript{**}}]
S[table-format=-2.4]
S[table-format=2.4]
S[table-format=1.4,table-space-text-post={\textsuperscript{**}}]
S[table-format=-2.4]
S[table-format=2.4]
S[table-format=1.4,table-space-text-post={\textsuperscript{**}}]
S[table-format=-2.4]
S[table-format=2.4]
S[table-format=1.4,table-space-text-post={\textsuperscript{**}}]
@{}
}

\toprule
{}
& \multicolumn{3}{c}{\textbf{Publications}}
& \multicolumn{3}{c}{\textbf{log\textsubscript{10}[1 + P(top 10\%)]}}
& \multicolumn{3}{c}{\textbf{log\textsubscript{10}[1 + P(top 5\%)]}}
& \multicolumn{3}{c}{\textbf{log\textsubscript{10}[1 + P(top 1\%)]}} \\

\cmidrule(lr){2-4}
\cmidrule(lr){5-7}
\cmidrule(lr){8-10}
\cmidrule(lr){11-13}

\textbf{Variable}
& \multicolumn{1}{c}{\textbf{AME}}
& \multicolumn{1}{c}{\shortstack{\textbf{Robust}\\\textbf{SE}}}
& \multicolumn{1}{c}{\textbf{\textit{P}}}
& \multicolumn{1}{c}{\textbf{Coef.}}
& \multicolumn{1}{c}{\shortstack{\textbf{Robust}\\\textbf{SE}}}
& \multicolumn{1}{c}{\textbf{\textit{P}}}
& \multicolumn{1}{c}{\textbf{Coef.}}
& \multicolumn{1}{c}{\shortstack{\textbf{Robust}\\\textbf{SE}}}
& \multicolumn{1}{c}{\textbf{\textit{P}}}
& \multicolumn{1}{c}{\textbf{Coef.}}
& \multicolumn{1}{c}{\shortstack{\textbf{Robust}\\\textbf{SE}}}
& \multicolumn{1}{c}{\textbf{\textit{P}}} \\

\midrule

Academic inbreeding
& 14.81
& 1.44
& 0.0000\textsuperscript{**}
& 0.1154
& 0.0123
& 0.0000\textsuperscript{**}
& 0.1220
& 0.0120
& 0.0000\textsuperscript{**}
& 0.0801
& 0.0090
& 0.0000\textsuperscript{**} \\

Academic age
& 9.40
& 0.26
& 0.0000\textsuperscript{**}
& 0.0317
& 0.0012
& 0.0000\textsuperscript{**}
& 0.0221
& 0.0010
& 0.0000\textsuperscript{**}
& 0.0075
& 0.0006
& 0.0000\textsuperscript{**} \\

\addlinespace[3pt]

\multicolumn{13}{@{}l}{\textit{Academic title (ref.: Full Prof.)}} \\[2pt]

\quad Ao.\ Prof.
& -9.32
& 1.25
& 0.0000\textsuperscript{**}
& -0.0793
& 0.0110
& 0.0000\textsuperscript{**}
& -0.0857
& 0.0107
& 0.0000\textsuperscript{**}
& -0.0582
& 0.0081
& 0.0000\textsuperscript{**} \\

\quad Ass.\ Prof.
& -19.46
& 1.67
& 0.0000\textsuperscript{**}
& -0.1753
& 0.0153
& 0.0000\textsuperscript{**}
& -0.1617
& 0.0146
& 0.0000\textsuperscript{**}
& -0.0973
& 0.0103
& 0.0000\textsuperscript{**} \\

\quad FH-Ass.\ Prof.
& -27.76
& 4.60
& 0.0000\textsuperscript{**}
& -0.3051
& 0.0470
& 0.0000\textsuperscript{**}
& -0.2675
& 0.0379
& 0.0000\textsuperscript{**}
& -0.1316
& 0.0232
& 0.0000\textsuperscript{**} \\

\quad FH-Prof.
& -30.84
& 1.54
& 0.0000\textsuperscript{**}
& -0.2968
& 0.0172
& 0.0000\textsuperscript{**}
& -0.2493
& 0.0156
& 0.0000\textsuperscript{**}
& -0.1071
& 0.0100
& 0.0000\textsuperscript{**} \\

$\log_{10}[1+\text{Co-affiliation share}]$
& 27.73
& 11.96
& 0.0204\textsuperscript{*}
& 0.3996
& 0.1007
& 0.0001\textsuperscript{**}
& 0.4040
& 0.1010
& 0.0001\textsuperscript{**}
& 0.1811
& 0.0804
& 0.0244\textsuperscript{*} \\

$\log_{10}[1+\text{Median coauthors}]$
& 60.90
& 4.92
& 0.0000\textsuperscript{**}
& 0.6548
& 0.0405
& 0.0000\textsuperscript{**}
& 0.6316
& 0.0380
& 0.0000\textsuperscript{**}
& 0.4118
& 0.0292
& 0.0000\textsuperscript{**} \\

$\log_{10}[1+\text{Coauthor core size ($>50\%$)}]$
& 14.21
& 2.56
& 0.0000\textsuperscript{**}
& 0.1316
& 0.0243
& 0.0000\textsuperscript{**}
& 0.1451
& 0.0236
& 0.0000\textsuperscript{**}
& 0.0954
& 0.0176
& 0.0000\textsuperscript{**} \\

Coauthor majority coverage
& -13.13
& 3.66
& 0.0003\textsuperscript{**}
& -0.1756
& 0.0279
& 0.0000\textsuperscript{**}
& -0.2084
& 0.0254
& 0.0000\textsuperscript{**}
& -0.1656
& 0.0177
& 0.0000\textsuperscript{**} \\

Domestic mobility share
& 60.05
& 3.67
& 0.0000\textsuperscript{**}
& 0.4808
& 0.0333
& 0.0000\textsuperscript{**}
& 0.4374
& 0.0331
& 0.0000\textsuperscript{**}
& 0.2385
& 0.0265
& 0.0000\textsuperscript{**} \\

International mobility share
& 56.33
& 3.27
& 0.0000\textsuperscript{**}
& 0.5788
& 0.0284
& 0.0000\textsuperscript{**}
& 0.5215
& 0.0285
& 0.0000\textsuperscript{**}
& 0.3200
& 0.0233
& 0.0000\textsuperscript{**} \\

First publication year
& 5.45
& 0.25
& 0.0000\textsuperscript{**}
& 0.0093
& 0.0013
& 0.0000\textsuperscript{**}
& 0.0046
& 0.0011
& 0.0000\textsuperscript{**}
& -0.0001
& 0.0007
& 0.8613 \\

\addlinespace[3pt]

ASJC field shares
& \multicolumn{12}{c}{27 major fields; Medicine as reference} \\

\midrule

Adjusted $R^2$
& \multicolumn{3}{c}{---}
& \multicolumn{3}{c}{0.62}
& \multicolumn{3}{c}{0.54}
& \multicolumn{3}{c}{0.34} \\

\bottomrule
\end{tabular}%
}

\vspace{2mm}

\begin{minipage}{\textwidth}
\footnotesize
\textit{Notes.} Reported are regression coefficients (Coef.) or average marginal effects (AMEs); estimators are negative binomial regression (NB) and ordinary least squares (OLS). AME denotes average marginal effect; P denotes p-value. The dependent variables are the number of publications (Publications) and fractionally counted numbers of highly cited publications (P(top 10\%), P(top 5\%), and P(top 1\%)). Estimator by outcome: Publications uses negative binomial regression (NB) (AMEs); P(top 10\%) uses ordinary least squares (OLS) (coefficients); P(top 5\%) uses ordinary least squares (OLS) (coefficients); P(top 1\%) uses ordinary least squares (OLS) (coefficients). Publications AMEs are expressed in publication-count units. Reported effects for log-transformed outcomes are in transformed outcome units (not percentage points or publication counts). OLS coefficients use HC3 heteroskedasticity-robust standard errors. AME standard errors are calculated using the delta method based on the heteroskedasticity-robust sandwich covariance (HC0-type) matrix. P-values are from two-sided tests based on the standard normal distribution ($z$-tests). AMEs are average derivatives for continuous predictors and average discrete differences for categorical predictors. Full Prof. (Full Professor) is the reference category for academic title; all academic-title abbreviations are defined in Table~1. Research-field composition is represented by fractional publication shares across 27 major fields of the All Science Journal Classification (ASJC), with Medicine as the reference field because it has the largest overall publication share. Variables marked $\log_{10}[1+x]$ use the base-10 logarithm of one plus their original values, without rescaling. Derivatives for log-transformed predictors use the transformed scale. Significance levels: $^{*}0.005 \leq p < 0.05$ (suggestive evidence), $^{**}p < 0.005$ (statistically significant). Definitions and calculations of the dependent variables and academic inbreeding are provided in Table~3, and those of the additional covariates in Table~4.
\end{minipage}

\end{table}

\begin{table}[htbp]
\centering
\caption{Association between academic inbreeding and research performance excluding international mobility (\(n=5{,}216\))}
\label{tab:without_international_mobility_1996}

\renewcommand{\arraystretch}{1.15}
\setlength{\tabcolsep}{3.5pt}

\resizebox{\textwidth}{!}{%
\begin{tabular}{
@{}
l
*{4}{S[
    table-format=-1.4,
    table-space-text-post={\textsuperscript{**}}
]}
@{}p{1.05cm}@{}
*{4}{S[
    table-format=-1.4,
    table-space-text-post={\textsuperscript{**}}
]}
@{}
}

\toprule
{}
& \multicolumn{4}{c}{\textbf{Relative citation impact}}
& \multicolumn{4}{c}{\textbf{Absolute research performance}}
&  \\

\cmidrule(lr){2-5}
\cmidrule(lr){7-10}

{}
& \multicolumn{1}{c}{\textbf{mwPR}}
& \multicolumn{1}{c}{\shortstack[c]{
    \textbf{log\textsubscript{10}[1 +}\\
    \textbf{PP(top 10\%)]}
}}
& \multicolumn{1}{c}{\shortstack[c]{
    \textbf{log\textsubscript{10}[1 +}\\
    \textbf{PP(top 5\%)]}
}}
& \multicolumn{1}{c}{\shortstack[c]{
    \textbf{log\textsubscript{10}[1 +}\\
    \textbf{PP(top 1\%)]}
}}
&
& \multicolumn{1}{c}{\textbf{Publications}}
& \multicolumn{1}{c}{\shortstack[c]{
    \textbf{log\textsubscript{10}[1 +}\\
    \textbf{P(top 10\%)]}
}}
& \multicolumn{1}{c}{\shortstack[c]{
    \textbf{log\textsubscript{10}[1 +}\\
    \textbf{P(top 5\%)]}
}}
& \multicolumn{1}{c}{\shortstack[c]{
    \textbf{log\textsubscript{10}[1 +}\\
    \textbf{P(top 1\%)]}
}} \\

\midrule

Academic inbreeding
& -2.76
& -0.0092
& -0.0048
& -0.0015
&
& -0.27
& -0.0233
& -0.0030
& 0.0034 \\

Robust SE
& 0.37
& 0.0014
& 0.0010
& 0.0004
&
& 1.15
& 0.0109
& 0.0106
& 0.0078 \\

\textit{P}
& 0.0000\textsuperscript{**}
& 0.0000\textsuperscript{**}
& 0.0000\textsuperscript{**}
& 0.0003\textsuperscript{**}
&
& 0.8123
& 0.0323\textsuperscript{*}
& 0.7795
& 0.6647 \\

\midrule

Estimator
& \multicolumn{1}{c}{OLS}
& \multicolumn{1}{c}{OLS}
& \multicolumn{1}{c}{OLS}
& \multicolumn{1}{c}{OLS}
&
& \multicolumn{1}{c}{NB}
& \multicolumn{1}{c}{OLS}
& \multicolumn{1}{c}{OLS}
& \multicolumn{1}{c}{OLS} \\

Effect
& \multicolumn{1}{c}{Coef.}
& \multicolumn{1}{c}{Coef.}
& \multicolumn{1}{c}{Coef.}
& \multicolumn{1}{c}{Coef.}
&
& \multicolumn{1}{c}{AME}
& \multicolumn{1}{c}{Coef.}
& \multicolumn{1}{c}{Coef.}
& \multicolumn{1}{c}{Coef.} \\

\bottomrule
\end{tabular}%
}

\vspace{2mm}

\begin{minipage}{\textwidth}
\footnotesize
\textit{Notes.} Reported are regression coefficients (Coef.) or average marginal effects (AMEs); estimators are ordinary least squares (OLS) and negative binomial regression (NB). AME denotes average marginal effect; P denotes p-value. The dependent variables are the mean weighted percentile rank (mwPR) and the proportions of publications in the respective citation-impact percentiles (PP(top 10\%), PP(top 5\%), and PP(top 1\%)) and the number of publications (Publications) and fractionally counted numbers of highly cited publications (P(top 10\%), P(top 5\%), and P(top 1\%)). mwPR effects are expressed in percentile points. Publications AMEs are expressed in publication-count units. Reported effects for log-transformed outcomes are in transformed outcome units (not percentage points or publication counts). OLS coefficients use HC3 heteroskedasticity-robust standard errors. AME standard errors are calculated using the delta method based on the heteroskedasticity-robust sandwich covariance (HC0-type) matrix. P-values are from two-sided tests based on the standard normal distribution ($z$-tests). AMEs are average derivatives for continuous predictors and average discrete differences for categorical predictors. Full Prof. (Full Professor) is the reference category for academic title; all academic-title abbreviations are defined in Table~1. Research-field composition is represented by fractional publication shares across 27 major fields of the All Science Journal Classification (ASJC), with Medicine as the reference field because it has the largest overall publication share. Variables marked $\log_{10}[1+x]$ use the base-10 logarithm of one plus their original values, without rescaling. Derivatives for log-transformed predictors use the transformed scale. All models include the explanatory variables of the full specification except international mobility. Significance levels: $^{*}0.005 \leq p < 0.05$ (suggestive evidence), $^{**}p < 0.005$ (statistically significant). Definitions and calculations of the dependent variables and academic inbreeding are provided in Table~3, and those of the additional covariates in Table~4.
\end{minipage}

\end{table}

\FloatBarrier
\section{Robustness to alternative regression estimators}
\label{sec:alternative_estimators}

We examined the sensitivity of the associations between academic inbreeding and research performance to alternative regression estimators. Using the full specification (Model~9), including all explanatory variables, and the same analytical sample of 7,569 professors, we estimated fractional logit models and Huber robust regressions for the four relative citation-impact indicators and PPML models for the four absolute research-performance indicators. Fractional logit and PPML models were estimated using the original outcome scales, with mwPR divided by 100 for fractional logit, whereas Huber robust regression retained the outcome transformations used in the primary OLS models. The transformations of the explanatory variables were identical across estimators. Model fit was assessed using deviance-based pseudo-$R^2$ for fractional logit and PPML and Huber loss-based pseudo-$R^2$ for Huber robust regression. These measures are not directly comparable across estimation methods or outcome scales.

Fractional logit regression produced results consistent with the primary OLS estimates (Table~\ref{tab:research_performance_m9_frac}). Academic inbreeding was negatively associated with mwPR (AME = $-0.45$ percentile points, $p=0.1511$) and PP(top 10\%) (AME = $-0.19$ percentage points, $p=0.5427$). The estimated associations with PP(top 5\%) and PP(top 1\%) were positive, with AMEs of 0.09 percentage points for both outcomes ($p=0.6855$ and $p=0.2990$, respectively). None of the four associations was statistically significant or reached the threshold for suggestive evidence. The direction of the estimated associations was consistent across fractional logit and OLS for all four relative citation-impact outcomes.

\begin{table}[htbp]
\centering
\caption{Association between academic inbreeding and relative citation impact: fractional logit regression, comprehensive specification (\(n=7{,}569\))}
\label{tab:research_performance_m9_frac}

\renewcommand{\arraystretch}{1.15}
\setlength{\tabcolsep}{5.5pt}

\resizebox{\textwidth}{!}{%
\begin{tabular}{
@{}
l
S[table-format=-1.2]
S[table-format=1.2]
S[table-format=1.4,table-space-text-post={\textsuperscript{**}}]
S[table-format=-1.2]
S[table-format=1.2]
S[table-format=1.4,table-space-text-post={\textsuperscript{**}}]
S[table-format=-1.2]
S[table-format=1.2]
S[table-format=1.4,table-space-text-post={\textsuperscript{**}}]
S[table-format=-1.2]
S[table-format=1.2]
S[table-format=1.4,table-space-text-post={\textsuperscript{**}}]
@{}
}

\toprule
{}
& \multicolumn{3}{c}{\textbf{mwPR}}
& \multicolumn{3}{c}{\textbf{PP(top 10\%)}}
& \multicolumn{3}{c}{\textbf{PP(top 5\%)}}
& \multicolumn{3}{c}{\textbf{PP(top 1\%)}} \\

\cmidrule(lr){2-4}
\cmidrule(lr){5-7}
\cmidrule(lr){8-10}
\cmidrule(lr){11-13}

\textbf{Variable}
& \multicolumn{1}{c}{\textbf{AME}}
& \multicolumn{1}{c}{\shortstack{\textbf{Robust}\\\textbf{SE}}}
& \multicolumn{1}{c}{\textbf{\textit{P}}}
& \multicolumn{1}{c}{\textbf{AME}}
& \multicolumn{1}{c}{\shortstack{\textbf{Robust}\\\textbf{SE}}}
& \multicolumn{1}{c}{\textbf{\textit{P}}}
& \multicolumn{1}{c}{\textbf{AME}}
& \multicolumn{1}{c}{\shortstack{\textbf{Robust}\\\textbf{SE}}}
& \multicolumn{1}{c}{\textbf{\textit{P}}}
& \multicolumn{1}{c}{\textbf{AME}}
& \multicolumn{1}{c}{\shortstack{\textbf{Robust}\\\textbf{SE}}}
& \multicolumn{1}{c}{\textbf{\textit{P}}} \\

\midrule

Academic inbreeding
& -0.45
& 0.32
& 0.1511
& -0.19
& 0.31
& 0.5427
& 0.09
& 0.22
& 0.6855
& 0.09
& 0.08
& 0.2990 \\

Academic age
& 0.54
& 0.05
& 0.0000\textsuperscript{**}
& 0.42
& 0.07
& 0.0000\textsuperscript{**}
& 0.28
& 0.05
& 0.0000\textsuperscript{**}
& 0.11
& 0.02
& 0.0000\textsuperscript{**} \\

\addlinespace[3pt]

\multicolumn{13}{@{}l}{\textit{Academic title (ref.: Full Prof.)}} \\[2pt]

\quad Ao.\ Prof.
& -0.39
& 0.32
& 0.2195
& -0.76
& 0.31
& 0.0151\textsuperscript{*}
& -0.77
& 0.21
& 0.0003\textsuperscript{**}
& -0.23
& 0.07
& 0.0021\textsuperscript{**} \\

\quad Ass.\ Prof.
& -0.43
& 0.58
& 0.4626
& -0.34
& 0.55
& 0.5412
& -0.19
& 0.41
& 0.6320
& -0.17
& 0.12
& 0.1612 \\

\quad FH-Ass.\ Prof.
& -1.44
& 2.64
& 0.5852
& -2.21
& 2.65
& 0.4037
& -2.16
& 1.46
& 0.1375
& -0.84
& 0.45
& 0.0630 \\

\quad FH-Prof.
& -4.76
& 0.72
& 0.0000\textsuperscript{**}
& -4.18
& 0.62
& 0.0000\textsuperscript{**}
& -2.83
& 0.41
& 0.0000\textsuperscript{**}
& -0.63
& 0.15
& 0.0000\textsuperscript{**} \\

$\log_{10}[1+\text{Co-affiliation share}]$
& 13.99
& 3.17
& 0.0000\textsuperscript{**}
& 10.74
& 2.64
& 0.0000\textsuperscript{**}
& 7.73
& 1.75
& 0.0000\textsuperscript{**}
& 1.53
& 0.63
& 0.0149\textsuperscript{*} \\

$\log_{10}[1+\text{Median coauthors}]$
& 15.77
& 1.32
& 0.0000\textsuperscript{**}
& 12.19
& 1.27
& 0.0000\textsuperscript{**}
& 7.56
& 0.81
& 0.0000\textsuperscript{**}
& 1.71
& 0.21
& 0.0000\textsuperscript{**} \\

$\log_{10}[1+\text{Coauthor core size ($>50\%$)}]$
& 1.19
& 0.60
& 0.0492\textsuperscript{*}
& 0.98
& 0.56
& 0.0767
& 0.68
& 0.39
& 0.0769
& 0.23
& 0.14
& 0.0899 \\

Coauthor majority coverage
& 1.54
& 1.08
& 0.1550
& 1.29
& 1.14
& 0.2569
& 1.63
& 0.79
& 0.0380\textsuperscript{*}
& 0.47
& 0.30
& 0.1226 \\

Domestic mobility share
& 4.02
& 0.77
& 0.0000\textsuperscript{**}
& 3.29
& 0.68
& 0.0000\textsuperscript{**}
& 2.06
& 0.44
& 0.0000\textsuperscript{**}
& 0.68
& 0.15
& 0.0000\textsuperscript{**} \\

International mobility share
& 9.48
& 0.73
& 0.0000\textsuperscript{**}
& 7.85
& 0.65
& 0.0000\textsuperscript{**}
& 4.62
& 0.44
& 0.0000\textsuperscript{**}
& 1.50
& 0.16
& 0.0000\textsuperscript{**} \\

First publication year
& 0.51
& 0.05
& 0.0000\textsuperscript{**}
& 0.40
& 0.07
& 0.0000\textsuperscript{**}
& 0.26
& 0.05
& 0.0000\textsuperscript{**}
& 0.11
& 0.02
& 0.0000\textsuperscript{**} \\

\addlinespace[3pt]

ASJC field shares
& \multicolumn{12}{c}{27 major fields; Medicine as reference} \\

\midrule

Deviance-based pseudo-$R^2$
& \multicolumn{3}{c}{0.261}
& \multicolumn{3}{c}{0.189}
& \multicolumn{3}{c}{0.196}
& \multicolumn{3}{c}{0.187} \\
\bottomrule
\end{tabular}%
}

\vspace{2mm}

\begin{minipage}{\textwidth}
\footnotesize
\textit{Notes.} Reported are average marginal effects (AMEs) from fractional logit. AME denotes average marginal effect; P denotes p-value. The dependent variables are the mean weighted percentile rank (mwPR) and the proportions of publications in the respective citation-impact percentiles (PP(top 10\%), PP(top 5\%), and PP(top 1\%)). mwPR effects are expressed in percentile points; PP denotes proportions of publications in the respective citation-impact percentiles; their effects are expressed in percentage points. AME standard errors are calculated using the delta method based on the heteroskedasticity-robust sandwich covariance (HC0-type) matrix. P-values are from two-sided tests based on the standard normal distribution ($z$-tests). AMEs are average derivatives for continuous predictors and average discrete differences for categorical predictors. Full Prof. (Full Professor) is the reference category for academic title; all academic-title abbreviations are defined in Table~1. Research-field composition is represented by fractional publication shares across 27 major fields of the All Science Journal Classification (ASJC), with Medicine as the reference field because it has the largest overall publication share. Variables marked $\log_{10}[1+x]$ use the base-10 logarithm of one plus their original values, without rescaling. Derivatives for log-transformed predictors use the transformed scale. Significance levels: $^{*}0.005 \leq p < 0.05$ (suggestive evidence), $^{**}p < 0.005$ (statistically significant). Definitions and calculations of the dependent variables and academic inbreeding are provided in Table~3, and those of the additional covariates in Table~4. Deviance-based pseudo-$R^2$ is one minus the fitted-to-null deviance ratio. The null model contains only an intercept and uses the same estimation sample.

\end{minipage}

\end{table}

Huber robust regression yielded a negative coefficient for mwPR ($-0.27$ percentile points, $p=0.3934$) and positive coefficients for the log-transformed PP(top 10\%), PP(top 5\%), and PP(top 1\%) of 0.0004 ($p=0.6940$), 0.0017 ($p=0.0038$), and 0.0009 ($p<0.0001$), respectively (Table~\ref{tab:research_performance_m9_huber}). The positive associations with PP(top 5\%) and PP(top 1\%) were statistically significant. Compared with the primary OLS estimates, Huber robust regression yielded more positive estimates across all four relative citation-impact outcomes. Unlike OLS, Huber robust regression reduces the influence of observations with large residuals and does not generally estimate the same conditional mean association. This distinction is particularly relevant for PP(top 1\%), for which the distribution is concentrated near zero. The differences across estimators indicate that the statistical evidence for positive associations at the upper end of the citation-impact distribution is sensitive to estimator choice.

\begin{table}[htbp]
\centering
\caption{Association between academic inbreeding and relative citation impact: Huber robust regression, comprehensive specification (\(n=7{,}569\))}
\label{tab:research_performance_m9_huber}

\renewcommand{\arraystretch}{1.15}
\setlength{\tabcolsep}{5.5pt}

\resizebox{\textwidth}{!}{%
\begin{tabular}{
@{}
l
S[table-format=-1.2]
S[table-format=1.2]
S[table-format=1.4,table-space-text-post={\textsuperscript{**}}]
S[table-format=-1.4]
S[table-format=1.4]
S[table-format=1.4,table-space-text-post={\textsuperscript{**}}]
S[table-format=-1.4]
S[table-format=1.4]
S[table-format=1.4,table-space-text-post={\textsuperscript{**}}]
S[table-format=-1.4]
S[table-format=1.4]
S[table-format=1.4,table-space-text-post={\textsuperscript{**}}]
@{}
}

\toprule
{}
& \multicolumn{3}{c}{\textbf{mwPR}}
& \multicolumn{3}{c}{\textbf{log\textsubscript{10}[1 + PP(top 10\%)]}}
& \multicolumn{3}{c}{\textbf{log\textsubscript{10}[1 + PP(top 5\%)]}}
& \multicolumn{3}{c}{\textbf{log\textsubscript{10}[1 + PP(top 1\%)]}} \\

\cmidrule(lr){2-4}
\cmidrule(lr){5-7}
\cmidrule(lr){8-10}
\cmidrule(lr){11-13}

\textbf{Variable}
& \multicolumn{1}{c}{\textbf{Coef.}}
& \multicolumn{1}{c}{\shortstack{\textbf{Robust}\\\textbf{SE}}}
& \multicolumn{1}{c}{\textbf{\textit{P}}}
& \multicolumn{1}{c}{\textbf{Coef.}}
& \multicolumn{1}{c}{\shortstack{\textbf{Robust}\\\textbf{SE}}}
& \multicolumn{1}{c}{\textbf{\textit{P}}}
& \multicolumn{1}{c}{\textbf{Coef.}}
& \multicolumn{1}{c}{\shortstack{\textbf{Robust}\\\textbf{SE}}}
& \multicolumn{1}{c}{\textbf{\textit{P}}}
& \multicolumn{1}{c}{\textbf{Coef.}}
& \multicolumn{1}{c}{\shortstack{\textbf{Robust}\\\textbf{SE}}}
& \multicolumn{1}{c}{\textbf{\textit{P}}} \\

\midrule

Academic inbreeding
& -0.27
& 0.31
& 0.3934
& 0.0004
& 0.0010
& 0.6940
& 0.0017
& 0.0006
& 0.0038\textsuperscript{**}
& 0.0009
& 0.0001
& 0.0000\textsuperscript{**} \\

Academic age
& 0.57
& 0.03
& 0.0000\textsuperscript{**}
& 0.0013
& 0.0001
& 0.0000\textsuperscript{**}
& 0.0007
& 0.0001
& 0.0000\textsuperscript{**}
& 0.0001
& 0.0000
& 0.0000\textsuperscript{**} \\

\addlinespace[3pt]

\multicolumn{13}{@{}l}{\textit{Academic title (ref.: Full Prof.)}} \\[2pt]

\quad Ao.\ Prof.
& -0.65
& 0.29
& 0.0265\textsuperscript{*}
& -0.0021
& 0.0009
& 0.0225\textsuperscript{*}
& -0.0019
& 0.0006
& 0.0010\textsuperscript{**}
& -0.0005
& 0.0001
& 0.0001\textsuperscript{**} \\

\quad Ass.\ Prof.
& -0.83
& 0.46
& 0.0737
& -0.0026
& 0.0015
& 0.0806
& -0.0021
& 0.0009
& 0.0208\textsuperscript{*}
& -0.0010
& 0.0002
& 0.0000\textsuperscript{**} \\

\quad FH-Ass.\ Prof.
& -3.42
& 1.92
& 0.0752
& -0.0152
& 0.0060
& 0.0120\textsuperscript{*}
& -0.0099
& 0.0037
& 0.0071\textsuperscript{*}
& -0.0022
& 0.0009
& 0.0096\textsuperscript{*} \\

\quad FH-Prof.
& -4.79
& 0.55
& 0.0000\textsuperscript{**}
& -0.0168
& 0.0017
& 0.0000\textsuperscript{**}
& -0.0101
& 0.0011
& 0.0000\textsuperscript{**}
& -0.0015
& 0.0002
& 0.0000\textsuperscript{**} \\

$\log_{10}[1+\text{Co-affiliation share}]$
& 13.99
& 2.81
& 0.0000\textsuperscript{**}
& 0.0552
& 0.0089
& 0.0000\textsuperscript{**}
& 0.0381
& 0.0054
& 0.0000\textsuperscript{**}
& 0.0070
& 0.0013
& 0.0000\textsuperscript{**} \\

$\log_{10}[1+\text{Median coauthors}]$
& 16.10
& 0.93
& 0.0000\textsuperscript{**}
& 0.0480
& 0.0029
& 0.0000\textsuperscript{**}
& 0.0295
& 0.0018
& 0.0000\textsuperscript{**}
& 0.0068
& 0.0004
& 0.0000\textsuperscript{**} \\

$\log_{10}[1+\text{Coauthor core size ($>50\%$)}]$
& 0.93
& 0.57
& 0.1031
& 0.0079
& 0.0018
& 0.0000\textsuperscript{**}
& 0.0061
& 0.0011
& 0.0000\textsuperscript{**}
& 0.0020
& 0.0003
& 0.0000\textsuperscript{**} \\

Coauthor majority coverage
& 3.32
& 0.78
& 0.0000\textsuperscript{**}
& -0.0066
& 0.0024
& 0.0073\textsuperscript{*}
& -0.0072
& 0.0015
& 0.0000\textsuperscript{**}
& -0.0029
& 0.0003
& 0.0000\textsuperscript{**} \\

Domestic mobility share
& 3.75
& 0.80
& 0.0000\textsuperscript{**}
& 0.0143
& 0.0025
& 0.0000\textsuperscript{**}
& 0.0097
& 0.0015
& 0.0000\textsuperscript{**}
& 0.0030
& 0.0004
& 0.0000\textsuperscript{**} \\

International mobility share
& 8.26
& 0.73
& 0.0000\textsuperscript{**}
& 0.0355
& 0.0023
& 0.0000\textsuperscript{**}
& 0.0237
& 0.0014
& 0.0000\textsuperscript{**}
& 0.0060
& 0.0003
& 0.0000\textsuperscript{**} \\

First publication year
& 0.57
& 0.03
& 0.0000\textsuperscript{**}
& 0.0011
& 0.0001
& 0.0000\textsuperscript{**}
& 0.0006
& 0.0001
& 0.0000\textsuperscript{**}
& 0.0001
& 0.0000
& 0.0000\textsuperscript{**} \\

\addlinespace[3pt]

ASJC field shares
& \multicolumn{12}{c}{27 major fields; Medicine as reference} \\

\midrule

Huber loss-based pseudo-$R^2$
& \multicolumn{3}{c}{0.238}
& \multicolumn{3}{c}{0.238}
& \multicolumn{3}{c}{0.203}
& \multicolumn{3}{c}{0.104} \\
\bottomrule
\end{tabular}%
}

\vspace{2mm}

\begin{minipage}{\textwidth}
\footnotesize
\textit{Notes.} Reported are regression coefficients (Coef.) from Huber robust regression. P denotes p-value. The dependent variables are the mean weighted percentile rank (mwPR) and the proportions of publications in the respective citation-impact percentiles (PP(top 10\%), PP(top 5\%), and PP(top 1\%)). mwPR effects are expressed in percentile points. Reported effects for log-transformed outcomes are in transformed outcome units (not percentage points or publication counts). Standard errors are based on the H1 covariance estimator for Huber robust regression; p-values are from two-sided tests based on the standard normal distribution ($z$-tests). Full Prof. (Full Professor) is the reference category for academic title; all academic-title abbreviations are defined in Table~1. Research-field composition is represented by fractional publication shares across 27 major fields of the All Science Journal Classification (ASJC), with Medicine as the reference field because it has the largest overall publication share. Variables marked $\log_{10}[1+x]$ use the base-10 logarithm of one plus their original values, without rescaling. Significance levels: $^{*}0.005 \leq p < 0.05$ (suggestive evidence), $^{**}p < 0.005$ (statistically significant). Definitions and calculations of the dependent variables and academic inbreeding are provided in Table~3, and those of the additional covariates in Table~4. Huber loss-based pseudo-$R^2$ is one minus the fitted-to-null Huber loss ratio, using the fitted residual scale in both losses. The null model contains only an intercept and uses the same estimation sample.
\end{minipage}

\end{table}

For absolute research performance, PPML regression confirmed the positive associations observed in the primary models (Table~\ref{tab:absolute_performance_m9_ppml}). Academically inbred professors had, on average, 19.33 more predicted publications than non-inbred professors (AME = 19.33, $p<0.0001$), compared with an AME of 15.99 publications in the primary negative binomial model. The estimated AMEs for fractionally counted highly cited publications were 3.17 for P(top 10\%), 1.90 for P(top 5\%), and 0.56 for P(top 1\%) (all $p<0.0001$). The positive associations with all four absolute research-performance outcomes were therefore consistent in direction and statistical significance across estimators. However, the PPML AMEs for the highly cited publication counts are not directly comparable in magnitude with the corresponding OLS coefficients because the latter are expressed in log-transformed outcome units.

  \begin{table}[htbp]
\centering
\caption{Association between academic inbreeding and absolute research performance: Poisson pseudo-maximum likelihood (PPML), comprehensive specification (\(n=7{,}569\))}
\label{tab:absolute_performance_m9_ppml}

\renewcommand{\arraystretch}{1.15}
\setlength{\tabcolsep}{5.5pt}

\resizebox{\textwidth}{!}{%
\begin{tabular}{
@{}
l
S[table-format=-2.2]
S[table-format=2.2]
S[table-format=1.4,table-space-text-post={\textsuperscript{**}}]
S[table-format=-2.2]
S[table-format=2.2]
S[table-format=1.4,table-space-text-post={\textsuperscript{**}}]
S[table-format=-2.2]
S[table-format=2.2]
S[table-format=1.4,table-space-text-post={\textsuperscript{**}}]
S[table-format=-2.2]
S[table-format=2.2]
S[table-format=1.4,table-space-text-post={\textsuperscript{**}}]
@{}
}

\toprule
{}
& \multicolumn{3}{c}{\textbf{Publications}}
& \multicolumn{3}{c}{\textbf{P(top 10\%)}}
& \multicolumn{3}{c}{\textbf{P(top 5\%)}}
& \multicolumn{3}{c}{\textbf{P(top 1\%)}} \\

\cmidrule(lr){2-4}
\cmidrule(lr){5-7}
\cmidrule(lr){8-10}
\cmidrule(lr){11-13}

\textbf{Variable}
& \multicolumn{1}{c}{\textbf{AME}}
& \multicolumn{1}{c}{\shortstack{\textbf{Robust}\\\textbf{SE}}}
& \multicolumn{1}{c}{\textbf{\textit{P}}}
& \multicolumn{1}{c}{\textbf{AME}}
& \multicolumn{1}{c}{\shortstack{\textbf{Robust}\\\textbf{SE}}}
& \multicolumn{1}{c}{\textbf{\textit{P}}}
& \multicolumn{1}{c}{\textbf{AME}}
& \multicolumn{1}{c}{\shortstack{\textbf{Robust}\\\textbf{SE}}}
& \multicolumn{1}{c}{\textbf{\textit{P}}}
& \multicolumn{1}{c}{\textbf{AME}}
& \multicolumn{1}{c}{\shortstack{\textbf{Robust}\\\textbf{SE}}}
& \multicolumn{1}{c}{\textbf{\textit{P}}} \\

\midrule

Academic inbreeding
& 19.33
& 1.90
& 0.0000\textsuperscript{**}
& 3.17
& 0.47
& 0.0000\textsuperscript{**}
& 1.90
& 0.30
& 0.0000\textsuperscript{**}
& 0.56
& 0.11
& 0.0000\textsuperscript{**} \\

Academic age
& 8.19
& 0.34
& 0.0000\textsuperscript{**}
& 1.99
& 0.12
& 0.0000\textsuperscript{**}
& 1.13
& 0.08
& 0.0000\textsuperscript{**}
& 0.30
& 0.03
& 0.0000\textsuperscript{**} \\

\addlinespace[3pt]

\multicolumn{13}{@{}l}{\textit{Academic title (ref.: Full Prof.)}} \\[2pt]

\quad Ao.\ Prof.
& -19.86
& 1.71
& 0.0000\textsuperscript{**}
& -3.94
& 0.39
& 0.0000\textsuperscript{**}
& -2.39
& 0.24
& 0.0000\textsuperscript{**}
& -0.65
& 0.08
& 0.0000\textsuperscript{**} \\

\quad Ass.\ Prof.
& -41.04
& 3.82
& 0.0000\textsuperscript{**}
& -7.18
& 0.77
& 0.0000\textsuperscript{**}
& -3.89
& 0.46
& 0.0000\textsuperscript{**}
& -0.93
& 0.13
& 0.0000\textsuperscript{**} \\

\quad FH-Ass.\ Prof.
& -57.19
& 5.13
& 0.0000\textsuperscript{**}
& -10.86
& 0.73
& 0.0000\textsuperscript{**}
& -6.18
& 0.38
& 0.0000\textsuperscript{**}
& -1.60
& 0.11
& 0.0000\textsuperscript{**} \\

\quad FH-Prof.
& -52.88
& 2.35
& 0.0000\textsuperscript{**}
& -9.99
& 0.41
& 0.0000\textsuperscript{**}
& -5.57
& 0.26
& 0.0000\textsuperscript{**}
& -1.37
& 0.09
& 0.0000\textsuperscript{**} \\

$\log_{10}[1+\text{Co-affiliation share}]$
& 22.98
& 23.40
& 0.3262
& 12.77
& 4.69
& 0.0065\textsuperscript{*}
& 7.89
& 2.79
& 0.0047\textsuperscript{**}
& 1.89
& 0.80
& 0.0185\textsuperscript{*} \\

$\log_{10}[1+\text{Median coauthors}]$
& 91.15
& 7.08
& 0.0000\textsuperscript{**}
& 20.29
& 1.58
& 0.0000\textsuperscript{**}
& 11.56
& 0.99
& 0.0000\textsuperscript{**}
& 2.98
& 0.29
& 0.0000\textsuperscript{**} \\

$\log_{10}[1+\text{Coauthor core size ($>50\%$)}]$
& 28.04
& 3.38
& 0.0000\textsuperscript{**}
& 5.56
& 0.74
& 0.0000\textsuperscript{**}
& 3.23
& 0.45
& 0.0000\textsuperscript{**}
& 0.94
& 0.14
& 0.0000\textsuperscript{**} \\

Coauthor majority coverage
& -21.02
& 5.88
& 0.0004\textsuperscript{**}
& -1.03
& 1.51
& 0.4938
& -0.04
& 0.99
& 0.9653
& 0.05
& 0.36
& 0.8961 \\

Domestic mobility share
& 78.31
& 4.09
& 0.0000\textsuperscript{**}
& 13.10
& 0.97
& 0.0000\textsuperscript{**}
& 7.39
& 0.60
& 0.0000\textsuperscript{**}
& 2.00
& 0.20
& 0.0000\textsuperscript{**} \\

International mobility share
& 85.22
& 5.87
& 0.0000\textsuperscript{**}
& 16.29
& 1.20
& 0.0000\textsuperscript{**}
& 9.45
& 0.73
& 0.0000\textsuperscript{**}
& 2.56
& 0.21
& 0.0000\textsuperscript{**} \\

First publication year
& 5.40
& 0.32
& 0.0000\textsuperscript{**}
& 1.62
& 0.11
& 0.0000\textsuperscript{**}
& 0.93
& 0.08
& 0.0000\textsuperscript{**}
& 0.25
& 0.03
& 0.0000\textsuperscript{**} \\

\addlinespace[3pt]

ASJC field shares
& \multicolumn{12}{c}{27 major fields; Medicine as reference} \\

\midrule

Deviance-based pseudo-$R^2$
& \multicolumn{3}{c}{0.717}
& \multicolumn{3}{c}{0.615}
& \multicolumn{3}{c}{0.579}
& \multicolumn{3}{c}{0.492} \\
\bottomrule
\end{tabular}%
}

\vspace{2mm}

\begin{minipage}{\textwidth}
\footnotesize
\textit{Notes.} Reported are average marginal effects (AMEs) from Poisson pseudo-maximum likelihood (PPML). AME denotes average marginal effect; P denotes p-value. The dependent variables are the number of publications (Publications) and fractionally counted numbers of highly cited publications (P(top 10\%), P(top 5\%), and P(top 1\%)). Publications AMEs are expressed in publication-count units; P(top 10\%), P(top 5\%), and P(top 1\%) AMEs in fractional publication-count units. AME standard errors are calculated using the delta method based on the heteroskedasticity-robust sandwich covariance (HC0-type) matrix. P-values are from two-sided tests based on the standard normal distribution ($z$-tests). AMEs are average derivatives for continuous predictors and average discrete differences for categorical predictors. Full Prof. (Full Professor) is the reference category for academic title; all academic-title abbreviations are defined in Table~1. Research-field composition is represented by fractional publication shares across 27 major fields of the All Science Journal Classification (ASJC), with Medicine as the reference field because it has the largest overall publication share. Variables marked $\log_{10}[1+x]$ use the base-10 logarithm of one plus their original values, without rescaling. Derivatives for log-transformed predictors use the transformed scale. Significance levels: $^{*}0.005 \leq p < 0.05$ (suggestive evidence), $^{**}p < 0.005$ (statistically significant). Definitions and calculations of the dependent variables and academic inbreeding are provided in Table~3, and those of the additional covariates in Table~4. Deviance-based pseudo-$R^2$ is one minus the fitted-to-null deviance ratio. The null model contains only an intercept and uses the same estimation sample.
\end{minipage}

\end{table}

We additionally examined whether the sensitivity of the estimated associations to adjustment for international mobility persisted under fractional logit and PPML. Excluding international mobility share from the full specification (Model~10) produced more negative estimates for academic inbreeding across all eight research-performance outcomes (Table~\ref{tab:without_international_mobility_alt}). In the fractional logit models, the estimated AMEs were $-2.38$ percentile points for mwPR and $-1.93$, $-0.96$, and $-0.27$ percentage points for PP(top 10\%), PP(top 5\%), and PP(top 1\%), respectively. All four negative associations were statistically significant (all $p<0.005$).

In the PPML models, excluding international mobility share reversed the direction of the estimated associations with all three highly cited publication counts. The AME for total publication output decreased from 19.33 to 1.18 ($p=0.5189$). The estimated AMEs for P(top 10\%), P(top 5\%), and P(top 1\%) changed from 3.17, 1.90, and 0.56 to $-0.56$ ($p=0.2011$), $-0.30$ ($p=0.2912$), and $-0.05$ ($p=0.6323$), respectively. None of the four associations was statistically significant or reached the threshold for suggestive evidence after excluding international mobility share.

\begin{table}[htbp]
\centering
\caption{Association between academic inbreeding and research performance: fractional logit and PPML regressions excluding international mobility (\(n=7{,}569\))}
\label{tab:without_international_mobility_alt}

\renewcommand{\arraystretch}{1.15}
\setlength{\tabcolsep}{3.5pt}

\resizebox{\textwidth}{!}{%
\begin{tabular}{
@{}
l
*{4}{S[
    table-format=-1.4,
    table-space-text-post={\textsuperscript{**}}
]}
@{}p{1.05cm}@{}
*{4}{S[
    table-format=-1.4,
    table-space-text-post={\textsuperscript{**}}
]}
@{}
}

\toprule
{}
& \multicolumn{4}{c}{\textbf{Relative citation impact}}
& \multicolumn{4}{c}{\textbf{Absolute research performance}}
&  \\

\cmidrule(lr){2-5}
\cmidrule(lr){7-10}

{}
& \multicolumn{1}{c}{\textbf{mwPR}}
& \multicolumn{1}{c}{\textbf{PP(top 10\%)}}
& \multicolumn{1}{c}{\textbf{PP(top 5\%)}}
& \multicolumn{1}{c}{\textbf{PP(top 1\%)}}
&
& \multicolumn{1}{c}{\textbf{Publications}}
& \multicolumn{1}{c}{\textbf{P(top 10\%)}}
& \multicolumn{1}{c}{\textbf{P(top 5\%)}}
& \multicolumn{1}{c}{\textbf{P(top 1\%)}} \\

\midrule

Academic inbreeding
& -2.38
& -1.93
& -0.96
& -0.27
&
& 1.18
& -0.56
& -0.30
& -0.05 \\

Robust SE
& 0.29
& 0.29
& 0.20
& 0.07
&
& 1.83
& 0.44
& 0.28
& 0.09 \\

\textit{P}
& 0.0000\textsuperscript{**}
& 0.0000\textsuperscript{**}
& 0.0000\textsuperscript{**}
& 0.0003\textsuperscript{**}
&
& 0.5189
& 0.2011
& 0.2912
& 0.6323 \\

\midrule

Estimator
& \multicolumn{1}{c}{Fractional logit}
& \multicolumn{1}{c}{Fractional logit}
& \multicolumn{1}{c}{Fractional logit}
& \multicolumn{1}{c}{Fractional logit}
&
& \multicolumn{1}{c}{PPML}
& \multicolumn{1}{c}{PPML}
& \multicolumn{1}{c}{PPML}
& \multicolumn{1}{c}{PPML} \\

Effect
& \multicolumn{1}{c}{AME}
& \multicolumn{1}{c}{AME}
& \multicolumn{1}{c}{AME}
& \multicolumn{1}{c}{AME}
&
& \multicolumn{1}{c}{AME}
& \multicolumn{1}{c}{AME}
& \multicolumn{1}{c}{AME}
& \multicolumn{1}{c}{AME} \\

\bottomrule
\end{tabular}%
}

\vspace{2mm}

\begin{minipage}{\textwidth}
\footnotesize
\textit{Notes.} Reported are average marginal effects (AMEs) from fractional logit and Poisson pseudo-maximum likelihood (PPML). AME denotes average marginal effect; P denotes p-value. The dependent variables are the mean weighted percentile rank (mwPR) and the proportions of publications in the respective citation-impact percentiles (PP(top 10\%), PP(top 5\%), and PP(top 1\%)) and the number of publications (Publications) and fractionally counted numbers of highly cited publications (P(top 10\%), P(top 5\%), and P(top 1\%)). mwPR effects are expressed in percentile points; PP denotes proportions of publications in the respective citation-impact percentiles; their effects are expressed in percentage points. Publications AMEs are expressed in publication-count units; P(top 10\%), P(top 5\%), and P(top 1\%) AMEs in fractional publication-count units. AME standard errors are calculated using the delta method based on the heteroskedasticity-robust sandwich covariance (HC0-type) matrix. P-values are from two-sided tests based on the standard normal distribution ($z$-tests). AMEs are average derivatives for continuous predictors and average discrete differences for categorical predictors. Full Prof. (Full Professor) is the reference category for academic title; all academic-title abbreviations are defined in Table~1. Research-field composition is represented by fractional publication shares across 27 major fields of the All Science Journal Classification (ASJC), with Medicine as the reference field because it has the largest overall publication share. Variables marked $\log_{10}[1+x]$ use the base-10 logarithm of one plus their original values, without rescaling. Derivatives for log-transformed predictors use the transformed scale. All models include the explanatory variables of the full specification except international mobility. Significance levels: $^{*}0.005 \leq p < 0.05$ (suggestive evidence), $^{**}p < 0.005$ (statistically significant). Definitions and calculations of the dependent variables and academic inbreeding are provided in Table~3, and those of the additional covariates in Table~4.
\end{minipage}

\end{table}

Overall, the alternative estimators supported the main findings obtained from the primary regression analyses. In the full specification, the estimated associations with relative citation impact were generally small and sensitive to estimator choice, whereas the positive associations with all four absolute research-performance outcomes were consistent across estimators. Excluding international mobility share produced more negative estimates across all eight outcomes under both the primary and alternative estimators. Although the magnitude, direction, and statistical significance of individual estimates varied across estimators, the pronounced sensitivity of the associations between academic inbreeding and research performance to adjustment for international mobility was a consistent finding.

\FloatBarrier
\section{Alternative operationalization of academic inbreeding}
\label{sec:alternative_inbreeding_classification}

To assess the robustness of our findings to alternative operationalizations of academic inbreeding, we re-estimated the full regression specification (Model~9) using three configurations of the publication-share-based classification (\(n=7{,}569\)). We varied the publication-share threshold (5\%, 10\%, and 20\%) while retaining the requirement of at least two qualifying institutions. Professors were classified as non-inbred if at least two distinct institutions each accounted for strictly more than the specified share of their eligible publications, and as inbred otherwise. All other aspects of the regression specifications remained unchanged.

For relative citation impact, the estimated associations with academic inbreeding varied across the three alternative classifications (Table~\ref{tab:share_m9_relative_indicators}). Under Share$_{5,2}$, academic inbreeding was negatively and statistically significantly associated with mwPR ($-1.91$ percentile points) and the log-transformed PP(top 10\%) ($-0.0037$), whereas the negative associations with PP(top 5\%) and PP(top 1\%) were not statistically significant. Under Share$_{10,2}$, the estimated coefficients for mwPR and the log-transformed PP(top 10\%) were $-1.02$ and $-0.0012$, respectively, with suggestive evidence of a negative association only for mwPR. The estimated associations with PP(top 5\%) and PP(top 1\%) were positive but did not reach the threshold for suggestive evidence. Under Share$_{20,2}$, the estimated coefficient for mwPR was $-0.48$ percentile points, while the coefficients for all three log-transformed PP indicators were positive. None of the four associations reached the threshold for suggestive evidence. Increasing the publication-share threshold generally shifted the estimated associations towards more positive values, with the estimates under Share$_{20,2}$ most closely resembling those obtained using the primary operationalization of academic inbreeding.

\providecommand{\acibShareFitWidth}[1]{%
  \begingroup
  \setbox0=\hbox{#1}%
  \ifdim\wd0>\linewidth
    \resizebox{\linewidth}{!}{\copy0}%
  \else
    \box0%
  \fi
  \endgroup
}
\providecommand{\coef}[3]{#1 & .#2\textsuperscript{#3}}
\providecommand{\coefn}[2]{#1 & .#2}
\providecommand{\se}[2]{(#1 & .#2)}
\providecommand{\na}{\multicolumn{2}{c}{--}}
\providecommand{\txt}[1]{\multicolumn{2}{c}{#1}}
\providecommand{\fit}[1]{\multicolumn{2}{c}{\scriptsize #1}}

\begin{table}[htbp]
\centering
\caption{Associations between academic inbreeding and relative citation-impact indicators across alternative publication-share classifications (\(n=7{,}569\))}
\label{tab:share_m9_relative_indicators}
\scriptsize
\renewcommand{\arraystretch}{1.12}
\setlength{\tabcolsep}{0.75pt}
\acibShareFitWidth{%
\begin{tabular}{@{}p{4.7cm}*{3}{r@{}l}@{\hspace{5pt}}*{3}{r@{}l}@{\hspace{5pt}}*{3}{r@{}l}@{\hspace{5pt}}*{3}{r@{}l}@{}}
\toprule
{} & \multicolumn{6}{c}{\textbf{mwPR}} & \multicolumn{6}{c}{\shortstack[c]{\textbf{log\textsubscript{10}[1 +}\\\textbf{PP(top 10\%)]}}} & \multicolumn{6}{c}{\shortstack[c]{\textbf{log\textsubscript{10}[1 +}\\\textbf{PP(top 5\%)]}}} & \multicolumn{6}{c}{\shortstack[c]{\textbf{log\textsubscript{10}[1 +}\\\textbf{PP(top 1\%)]}}} \\
\cmidrule(lr){2-7}
\cmidrule(lr){8-13}
\cmidrule(lr){14-19}
\cmidrule(lr){20-25}
\textit{Share rule} & \multicolumn{2}{c}{\textbf{5,2}} & \multicolumn{2}{c}{\textbf{10,2}} & \multicolumn{2}{c}{\textbf{20,2}} & \multicolumn{2}{c}{\textbf{5,2}} & \multicolumn{2}{c}{\textbf{10,2}} & \multicolumn{2}{c}{\textbf{20,2}} & \multicolumn{2}{c}{\textbf{5,2}} & \multicolumn{2}{c}{\textbf{10,2}} & \multicolumn{2}{c}{\textbf{20,2}} & \multicolumn{2}{c}{\textbf{5,2}} & \multicolumn{2}{c}{\textbf{10,2}} & \multicolumn{2}{c}{\textbf{20,2}} \\
\midrule
Academic inbreeding & \coef{-1}{91}{**} & \coef{-1}{02}{*} & \coefn{-0}{48} & \coef{-0}{0037}{**} & \coefn{-0}{0012} & \coefn{0}{0004} & \coefn{-0}{0012} & \coefn{0}{0008} & \coefn{0}{0007} & \coefn{-0}{0001} & \coefn{0}{0006} & \coefn{0}{0005} \\
{} & \se{0}{38} & \se{0}{37} & \se{0}{35} & \se{0}{0012} & \se{0}{0012} & \se{0}{0012} & \se{0}{0009} & \se{0}{0009} & \se{0}{0009} & \se{0}{0003} & \se{0}{0003} & \se{0}{0004} \\[2pt]
Academic age & \coef{0}{53}{**} & \coef{0}{55}{**} & \coef{0}{55}{**} & \coef{0}{0010}{**} & \coef{0}{0011}{**} & \coef{0}{0011}{**} & \coef{0}{0006}{**} & \coef{0}{0006}{**} & \coef{0}{0006}{**} & \coef{0}{0001}{**} & \coef{0}{0001}{**} & \coef{0}{0001}{**} \\
{} & \se{0}{05} & \se{0}{05} & \se{0}{05} & \se{0}{0001} & \se{0}{0001} & \se{0}{0001} & \se{0}{0001} & \se{0}{0001} & \se{0}{0001} & \se{0}{0000} & \se{0}{0000} & \se{0}{0000} \\[2pt]
\addlinespace[4pt]
\multicolumn{25}{@{}l}{\textit{Academic title (ref.: Full Prof.)}} \\[1pt]
\quad Ao.\ Prof. & \coefn{-0}{38} & \coefn{-0}{39} & \coefn{-0}{41} & \coef{-0}{0025}{*} & \coef{-0}{0025}{*} & \coef{-0}{0025}{*} & \coef{-0}{0027}{**} & \coef{-0}{0027}{**} & \coef{-0}{0027}{**} & \coef{-0}{0008}{**} & \coef{-0}{0009}{**} & \coef{-0}{0009}{**} \\
{} & \se{0}{32} & \se{0}{32} & \se{0}{32} & \se{0}{0011} & \se{0}{0011} & \se{0}{0011} & \se{0}{0008} & \se{0}{0008} & \se{0}{0008} & \se{0}{0003} & \se{0}{0003} & \se{0}{0003} \\[2pt]
\quad Ass.\ Prof. & \coefn{-0}{49} & \coefn{-0}{50} & \coefn{-0}{48} & \coefn{-0}{0015} & \coefn{-0}{0015} & \coefn{-0}{0014} & \coefn{-0}{0009} & \coefn{-0}{0009} & \coefn{-0}{0009} & \coefn{-0}{0007} & \coefn{-0}{0007} & \coefn{-0}{0007} \\
{} & \se{0}{58} & \se{0}{58} & \se{0}{58} & \se{0}{0020} & \se{0}{0020} & \se{0}{0020} & \se{0}{0015} & \se{0}{0015} & \se{0}{0015} & \se{0}{0005} & \se{0}{0005} & \se{0}{0005} \\[2pt]
\quad FH-Ass.\ Prof. & \coefn{-1}{95} & \coefn{-1}{66} & \coefn{-1}{48} & \coefn{-0}{0115} & \coefn{-0}{0107} & \coefn{-0}{0104} & \coefn{-0}{0098} & \coefn{-0}{0093} & \coefn{-0}{0094} & \coefn{-0}{0034} & \coefn{-0}{0032} & \coefn{-0}{0033} \\
{} & \se{2}{73} & \se{2}{76} & \se{2}{75} & \se{0}{0097} & \se{0}{0098} & \se{0}{0098} & \se{0}{0058} & \se{0}{0058} & \se{0}{0058} & \se{0}{0018} & \se{0}{0018} & \se{0}{0018} \\[2pt]
\quad FH-Prof. & \coef{-5}{04}{**} & \coef{-4}{94}{**} & \coef{-4}{82}{**} & \coef{-0}{0166}{**} & \coef{-0}{0163}{**} & \coef{-0}{0160}{**} & \coef{-0}{0114}{**} & \coef{-0}{0111}{**} & \coef{-0}{0112}{**} & \coef{-0}{0025}{**} & \coef{-0}{0024}{**} & \coef{-0}{0024}{**} \\
{} & \se{0}{73} & \se{0}{73} & \se{0}{73} & \se{0}{0023} & \se{0}{0023} & \se{0}{0023} & \se{0}{0016} & \se{0}{0016} & \se{0}{0016} & \se{0}{0006} & \se{0}{0006} & \se{0}{0006} \\[2pt]
Domestic mobility share & \coef{2}{92}{**} & \coef{3}{53}{**} & \coef{4}{09}{**} & \coef{0}{0104}{**} & \coef{0}{0123}{**} & \coef{0}{0136}{**} & \coef{0}{0069}{**} & \coef{0}{0086}{**} & \coef{0}{0084}{**} & \coef{0}{0025}{**} & \coef{0}{0031}{**} & \coef{0}{0029}{**} \\
{} & \se{0}{78} & \se{0}{80} & \se{0}{78} & \se{0}{0027} & \se{0}{0028} & \se{0}{0027} & \se{0}{0020} & \se{0}{0020} & \se{0}{0020} & \se{0}{0008} & \se{0}{0008} & \se{0}{0008} \\[2pt]
International mobility share & \coef{8}{40}{**} & \coef{8}{95}{**} & \coef{9}{47}{**} & \coef{0}{0333}{**} & \coef{0}{0351}{**} & \coef{0}{0364}{**} & \coef{0}{0219}{**} & \coef{0}{0234}{**} & \coef{0}{0233}{**} & \coef{0}{0082}{**} & \coef{0}{0088}{**} & \coef{0}{0086}{**} \\
{} & \se{0}{69} & \se{0}{71} & \se{0}{70} & \se{0}{0027} & \se{0}{0028} & \se{0}{0027} & \se{0}{0020} & \se{0}{0021} & \se{0}{0021} & \se{0}{0009} & \se{0}{0009} & \se{0}{0009} \\[2pt]
$\log_{10}[1+\text{Co-affiliation share}]$ & \coef{9}{50}{**} & \coef{10}{81}{**} & \coef{12}{00}{**} & \coef{0}{0441}{**} & \coef{0}{0488}{**} & \coef{0}{0533}{**} & \coef{0}{0399}{**} & \coef{0}{0444}{**} & \coef{0}{0445}{**} & \coef{0}{0108}{**} & \coef{0}{0126}{**} & \coef{0}{0125}{**} \\
{} & \se{3}{21} & \se{3}{29} & \se{3}{37} & \se{0}{0116} & \se{0}{0118} & \se{0}{0121} & \se{0}{0086} & \se{0}{0088} & \se{0}{0090} & \se{0}{0036} & \se{0}{0037} & \se{0}{0038} \\[2pt]
$\log_{10}[1+\text{Median coauthors}]$ & \coef{15}{86}{**} & \coef{15}{79}{**} & \coef{15}{65}{**} & \coef{0}{0486}{**} & \coef{0}{0482}{**} & \coef{0}{0478}{**} & \coef{0}{0339}{**} & \coef{0}{0335}{**} & \coef{0}{0335}{**} & \coef{0}{0096}{**} & \coef{0}{0094}{**} & \coef{0}{0094}{**} \\
{} & \se{1}{31} & \se{1}{32} & \se{1}{32} & \se{0}{0045} & \se{0}{0045} & \se{0}{0045} & \se{0}{0032} & \se{0}{0032} & \se{0}{0032} & \se{0}{0010} & \se{0}{0010} & \se{0}{0010} \\[2pt]
$\log_{10}[1+\text{Coauthor core size ($>50\%$)}]$ & \coefn{1}{17} & \coefn{1}{17} & \coef{1}{21}{*} & \coef{0}{0052}{*} & \coef{0}{0052}{*} & \coef{0}{0051}{*} & \coef{0}{0042}{*} & \coef{0}{0042}{*} & \coef{0}{0042}{*} & \coef{0}{0016}{*} & \coef{0}{0016}{*} & \coef{0}{0015}{*} \\
{} & \se{0}{61} & \se{0}{61} & \se{0}{61} & \se{0}{0021} & \se{0}{0021} & \se{0}{0021} & \se{0}{0015} & \se{0}{0015} & \se{0}{0015} & \se{0}{0006} & \se{0}{0006} & \se{0}{0006} \\[2pt]
Coauthor majority coverage & \coefn{1}{64} & \coefn{1}{68} & \coefn{1}{73} & \coefn{-0}{0039} & \coefn{-0}{0037} & \coefn{-0}{0035} & \coefn{-0}{0032} & \coefn{-0}{0030} & \coefn{-0}{0030} & \coef{-0}{0020}{*} & \coef{-0}{0019}{*} & \coef{-0}{0019}{*} \\
{} & \se{1}{09} & \se{1}{10} & \se{1}{10} & \se{0}{0033} & \se{0}{0033} & \se{0}{0033} & \se{0}{0022} & \se{0}{0023} & \se{0}{0023} & \se{0}{0008} & \se{0}{0008} & \se{0}{0008} \\[2pt]
First publication year & \coef{0}{51}{**} & \coef{0}{52}{**} & \coef{0}{52}{**} & \coef{0}{0010}{**} & \coef{0}{0010}{**} & \coef{0}{0010}{**} & \coef{0}{0005}{**} & \coef{0}{0005}{**} & \coef{0}{0005}{**} & \coef{0}{0001}{**} & \coef{0}{0001}{**} & \coef{0}{0001}{**} \\
{} & \se{0}{05} & \se{0}{05} & \se{0}{05} & \se{0}{0001} & \se{0}{0001} & \se{0}{0001} & \se{0}{0001} & \se{0}{0001} & \se{0}{0001} & \se{0}{0000} & \se{0}{0000} & \se{0}{0000} \\[2pt]
\addlinespace[4pt]
ASJC field shares & \txt{Yes} & \txt{Yes} & \txt{Yes} & \txt{Yes} & \txt{Yes} & \txt{Yes} & \txt{Yes} & \txt{Yes} & \txt{Yes} & \txt{Yes} & \txt{Yes} & \txt{Yes} \\
\midrule
Adjusted $R^2$ & \txt{0.27} & \txt{0.27} & \txt{0.27} & \txt{0.21} & \txt{0.21} & \txt{0.21} & \txt{0.18} & \txt{0.18} & \txt{0.18} & \txt{0.12} & \txt{0.12} & \txt{0.12} \\
AIC & \fit{59,065} & \fit{59,084} & \fit{59,090} & \fit{-26,998} & \fit{-26,990} & \fit{-26,990} & \fit{-31,958} & \fit{-31,957} & \fit{-31,957} & \fit{-46,436} & \fit{-46,439} & \fit{-46,438} \\
BIC & \fit{59,350} & \fit{59,368} & \fit{59,374} & \fit{-26,714} & \fit{-26,706} & \fit{-26,705} & \fit{-31,673} & \fit{-31,672} & \fit{-31,672} & \fit{-46,152} & \fit{-46,155} & \fit{-46,154} \\
\bottomrule
\end{tabular}%
}
\par\vspace{2mm}
\begin{minipage}{\linewidth}
\scriptsize
\textit{Notes.} $N=7{,}569$. OLS coefficients use HC3 heteroskedasticity-robust standard errors in parentheses and two-sided $z$-tests. mwPR coefficients are in percentile points; effects for $\log_{10}[1+\text{PP(top 10\%)}]$ are on the transformed outcome scale; effects for $\log_{10}[1+\text{PP(top 5\%)}]$ are on the transformed outcome scale; effects for $\log_{10}[1+\text{PP(top 1\%)}]$ are on the transformed outcome scale. PP indicators enter the transformation as proportions between zero and one. Full Professor (Full Prof.) is the reference category for academic title; academic-title abbreviations are defined in Table~1. Research-field composition is represented by fractional publication shares across 27 major fields of the All Science Journal Classification (ASJC), with Medicine as the reference field because it has the largest overall publication share. Domestic and international mobility are based on author affiliations. Definitions and calculations of the dependent variables and academic inbreeding are provided in Table~3, and those of the additional covariates in Table~4. All models use regression specification M9; within each outcome, only the classification of academic inbreeding varies. Share$_{a,b}$ denotes a publication-share threshold strictly greater than $a\%$ and a minimum of $b$ qualifying institutions. For example, under Share$_{10,2}$, a professor is classified as non-inbred if at least two distinct institutions each appear in more than 10\% of the professor's eligible publications; otherwise, the professor is classified as inbred. Institutional affiliations are harmonized at the parent-organization level. Publications with two distinct institutional affiliations contribute once to the denominator and once to the numerator of each institution. Publications without an identifiable institution or with more than two distinct institutions are excluded from the classification. Significance levels: $^{*}0.005 \leq p < 0.05$ (suggestive evidence), $^{**}p < 0.005$ (statistically significant). AIC denotes the Akaike information criterion; BIC denotes the Bayesian information criterion. Lower AIC and BIC indicate a preferable balance between model fit and complexity for comparable models fitted to the same outcome and sample. Variables marked $\log_{10}[1+x]$ use the base-10 logarithm of one plus their original values, without rescaling.
\end{minipage}
\end{table}

For absolute research performance, academic inbreeding was positively and statistically significantly associated with all four outcomes across all three alternative classifications (Table~\ref{tab:share_m9_absolute_indicators}). The estimated AMEs for total publication output were 17.34, 26.77, and 24.63 under Share$_{5,2}$, Share$_{10,2}$, and Share$_{20,2}$, respectively. For the log-transformed P(top 10\%), the corresponding coefficients were 0.1046, 0.1354, and 0.1374; for P(top 5\%), they were 0.1122, 0.1377, and 0.1339; and for P(top 1\%), they were 0.0820, 0.1046, and 0.0982, respectively. The estimated associations were consistently smallest under Share$_{5,2}$ and generally largest under Share$_{10,2}$, except for P(top 10\%), for which Share$_{20,2}$ yielded the largest coefficient.

Standard errors were generally similar across the three classifications. For relative citation impact, increasing the publication-share threshold generally shifted the estimated associations in a positive direction without a systematic increase in standard errors. Overall, the positive associations between academic inbreeding and absolute research performance were consistent across all three alternative classifications and the primary operationalization of academic inbreeding. The estimated associations with relative citation impact were more sensitive to the operationalization of academic inbreeding, particularly to the choice of publication-share threshold.

\providecommand{\acibShareFitWidth}[1]{%
  \begingroup
  \setbox0=\hbox{#1}%
  \ifdim\wd0>\linewidth
    \resizebox{\linewidth}{!}{\copy0}%
  \else
    \box0%
  \fi
  \endgroup
}
\providecommand{\coef}[3]{#1 & .#2\textsuperscript{#3}}
\providecommand{\coefn}[2]{#1 & .#2}
\providecommand{\se}[2]{(#1 & .#2)}
\providecommand{\na}{\multicolumn{2}{c}{--}}
\providecommand{\txt}[1]{\multicolumn{2}{c}{#1}}
\providecommand{\fit}[1]{\multicolumn{2}{c}{\scriptsize #1}}

\begin{table}[htbp]
\centering
\caption{Associations between academic inbreeding and absolute research-performance indicators across alternative publication-share classifications (\(n=7{,}569\))}
\label{tab:share_m9_absolute_indicators}
\scriptsize
\renewcommand{\arraystretch}{1.12}
\setlength{\tabcolsep}{0.75pt}
\acibShareFitWidth{%
\begin{tabular}{@{}p{4.7cm}*{3}{r@{}l}@{\hspace{5pt}}*{3}{r@{}l}@{\hspace{5pt}}*{3}{r@{}l}@{\hspace{5pt}}*{3}{r@{}l}@{}}
\toprule
{} & \multicolumn{6}{c}{\textbf{Publications}} & \multicolumn{6}{c}{\shortstack[c]{\textbf{log\textsubscript{10}[1 +}\\\textbf{P(top 10\%)]}}} & \multicolumn{6}{c}{\shortstack[c]{\textbf{log\textsubscript{10}[1 +}\\\textbf{P(top 5\%)]}}} & \multicolumn{6}{c}{\shortstack[c]{\textbf{log\textsubscript{10}[1 +}\\\textbf{P(top 1\%)]}}} \\
\cmidrule(lr){2-7}
\cmidrule(lr){8-13}
\cmidrule(lr){14-19}
\cmidrule(lr){20-25}
\textit{Share rule} & \multicolumn{2}{c}{\textbf{5,2}} & \multicolumn{2}{c}{\textbf{10,2}} & \multicolumn{2}{c}{\textbf{20,2}} & \multicolumn{2}{c}{\textbf{5,2}} & \multicolumn{2}{c}{\textbf{10,2}} & \multicolumn{2}{c}{\textbf{20,2}} & \multicolumn{2}{c}{\textbf{5,2}} & \multicolumn{2}{c}{\textbf{10,2}} & \multicolumn{2}{c}{\textbf{20,2}} & \multicolumn{2}{c}{\textbf{5,2}} & \multicolumn{2}{c}{\textbf{10,2}} & \multicolumn{2}{c}{\textbf{20,2}} \\
\midrule
Academic inbreeding & \coef{17}{34}{**} & \coef{26}{77}{**} & \coef{24}{63}{**} & \coef{0}{1046}{**} & \coef{0}{1354}{**} & \coef{0}{1374}{**} & \coef{0}{1122}{**} & \coef{0}{1377}{**} & \coef{0}{1339}{**} & \coef{0}{0820}{**} & \coef{0}{1046}{**} & \coef{0}{0982}{**} \\
{} & \se{2}{06} & \se{2}{01} & \se{1}{69} & \se{0}{0110} & \se{0}{0110} & \se{0}{0107} & \se{0}{0104} & \se{0}{0106} & \se{0}{0104} & \se{0}{0079} & \se{0}{0083} & \se{0}{0083} \\[2pt]
Academic age & \coef{8}{85}{**} & \coef{8}{83}{**} & \coef{8}{76}{**} & \coef{0}{0338}{**} & \coef{0}{0334}{**} & \coef{0}{0327}{**} & \coef{0}{0249}{**} & \coef{0}{0245}{**} & \coef{0}{0237}{**} & \coef{0}{0091}{**} & \coef{0}{0088}{**} & \coef{0}{0082}{**} \\
{} & \se{0}{24} & \se{0}{23} & \se{0}{23} & \se{0}{0010} & \se{0}{0009} & \se{0}{0009} & \se{0}{0008} & \se{0}{0008} & \se{0}{0008} & \se{0}{0005} & \se{0}{0005} & \se{0}{0005} \\[2pt]
\addlinespace[4pt]
\multicolumn{25}{@{}l}{\textit{Academic title (ref.: Full Prof.)}} \\[1pt]
\quad Ao.\ Prof. & \coef{-16}{17}{**} & \coef{-16}{34}{**} & \coef{-16}{33}{**} & \coef{-0}{0912}{**} & \coef{-0}{0925}{**} & \coef{-0}{0915}{**} & \coef{-0}{0962}{**} & \coef{-0}{0974}{**} & \coef{-0}{0963}{**} & \coef{-0}{0616}{**} & \coef{-0}{0627}{**} & \coef{-0}{0617}{**} \\
{} & \se{1}{48} & \se{1}{46} & \se{1}{48} & \se{0}{0094} & \se{0}{0093} & \se{0}{0093} & \se{0}{0091} & \se{0}{0090} & \se{0}{0090} & \se{0}{0069} & \se{0}{0069} & \se{0}{0069} \\[2pt]
\quad Ass.\ Prof. & \coef{-36}{35}{**} & \coef{-35}{96}{**} & \coef{-35}{95}{**} & \coef{-0}{2419}{**} & \coef{-0}{2395}{**} & \coef{-0}{2381}{**} & \coef{-0}{2140}{**} & \coef{-0}{2116}{**} & \coef{-0}{2105}{**} & \coef{-0}{1139}{**} & \coef{-0}{1120}{**} & \coef{-0}{1113}{**} \\
{} & \se{1}{97} & \se{1}{95} & \se{1}{97} & \se{0}{0144} & \se{0}{0144} & \se{0}{0143} & \se{0}{0138} & \se{0}{0138} & \se{0}{0138} & \se{0}{0100} & \se{0}{0099} & \se{0}{0100} \\[2pt]
\quad FH-Ass.\ Prof. & \coef{-47}{75}{**} & \coef{-46}{96}{**} & \coef{-49}{93}{**} & \coef{-0}{3741}{**} & \coef{-0}{3713}{**} & \coef{-0}{3880}{**} & \coef{-0}{3069}{**} & \coef{-0}{3057}{**} & \coef{-0}{3233}{**} & \coef{-0}{1250}{**} & \coef{-0}{1232}{**} & \coef{-0}{1370}{**} \\
{} & \se{6}{31} & \se{6}{45} & \se{5}{56} & \se{0}{0519} & \se{0}{0499} & \se{0}{0521} & \se{0}{0414} & \se{0}{0396} & \se{0}{0416} & \se{0}{0267} & \se{0}{0265} & \se{0}{0275} \\[2pt]
\quad FH-Prof. & \coef{-50}{45}{**} & \coef{-49}{22}{**} & \coef{-49}{96}{**} & \coef{-0}{3444}{**} & \coef{-0}{3345}{**} & \coef{-0}{3401}{**} & \coef{-0}{2810}{**} & \coef{-0}{2719}{**} & \coef{-0}{2784}{**} & \coef{-0}{1136}{**} & \coef{-0}{1062}{**} & \coef{-0}{1116}{**} \\
{} & \se{1}{90} & \se{1}{92} & \se{1}{91} & \se{0}{0171} & \se{0}{0171} & \se{0}{0172} & \se{0}{0155} & \se{0}{0156} & \se{0}{0155} & \se{0}{0102} & \se{0}{0103} & \se{0}{0101} \\[2pt]
Domestic mobility share & \coef{86}{05}{**} & \coef{95}{64}{**} & \coef{91}{03}{**} & \coef{0}{4975}{**} & \coef{0}{5344}{**} & \coef{0}{5140}{**} & \coef{0}{4486}{**} & \coef{0}{4815}{**} & \coef{0}{4565}{**} & \coef{0}{2882}{**} & \coef{0}{3157}{**} & \coef{0}{2942}{**} \\
{} & \se{4}{23} & \se{4}{33} & \se{4}{23} & \se{0}{0270} & \se{0}{0281} & \se{0}{0272} & \se{0}{0272} & \se{0}{0281} & \se{0}{0274} & \se{0}{0231} & \se{0}{0236} & \se{0}{0230} \\[2pt]
International mobility share & \coef{82}{82}{**} & \coef{91}{91}{**} & \coef{89}{65}{**} & \coef{0}{5839}{**} & \coef{0}{6225}{**} & \coef{0}{6091}{**} & \coef{0}{5342}{**} & \coef{0}{5691}{**} & \coef{0}{5511}{**} & \coef{0}{3569}{**} & \coef{0}{3858}{**} & \coef{0}{3696}{**} \\
{} & \se{4}{01} & \se{4}{12} & \se{4}{13} & \se{0}{0248} & \se{0}{0255} & \se{0}{0251} & \se{0}{0250} & \se{0}{0257} & \se{0}{0252} & \se{0}{0211} & \se{0}{0218} & \se{0}{0213} \\[2pt]
$\log_{10}[1+\text{Co-affiliation share}]$ & \coef{80}{71}{**} & \coef{117}{46}{**} & \coef{125}{85}{**} & \coef{0}{5864}{**} & \coef{0}{7244}{**} & \coef{0}{7947}{**} & \coef{0}{6284}{**} & \coef{0}{7563}{**} & \coef{0}{8098}{**} & \coef{0}{4099}{**} & \coef{0}{5138}{**} & \coef{0}{5438}{**} \\
{} & \se{16}{62} & \se{16}{75} & \se{17}{13} & \se{0}{1000} & \se{0}{1013} & \se{0}{1024} & \se{0}{1000} & \se{0}{1011} & \se{0}{1022} & \se{0}{0816} & \se{0}{0820} & \se{0}{0828} \\[2pt]
$\log_{10}[1+\text{Median coauthors}]$ & \coef{93}{57}{**} & \coef{88}{37}{**} & \coef{88}{92}{**} & \coef{0}{7834}{**} & \coef{0}{7668}{**} & \coef{0}{7660}{**} & \coef{0}{7360}{**} & \coef{0}{7201}{**} & \coef{0}{7208}{**} & \coef{0}{4609}{**} & \coef{0}{4483}{**} & \coef{0}{4497}{**} \\
{} & \se{5}{96} & \se{5}{84} & \se{5}{87} & \se{0}{0377} & \se{0}{0373} & \se{0}{0370} & \se{0}{0361} & \se{0}{0355} & \se{0}{0353} & \se{0}{0275} & \se{0}{0270} & \se{0}{0269} \\[2pt]
$\log_{10}[1+\text{Coauthor core size ($>50\%$)}]$ & \coef{25}{96}{**} & \coef{25}{93}{**} & \coef{24}{16}{**} & \coef{0}{1986}{**} & \coef{0}{1988}{**} & \coef{0}{1875}{**} & \coef{0}{2009}{**} & \coef{0}{2010}{**} & \coef{0}{1901}{**} & \coef{0}{1400}{**} & \coef{0}{1401}{**} & \coef{0}{1320}{**} \\
{} & \se{2}{93} & \se{2}{91} & \se{2}{97} & \se{0}{0199} & \se{0}{0198} & \se{0}{0199} & \se{0}{0192} & \se{0}{0191} & \se{0}{0192} & \se{0}{0144} & \se{0}{0143} & \se{0}{0144} \\[2pt]
Coauthor majority coverage & \coef{-23}{02}{**} & \coef{-20}{45}{**} & \coef{-19}{85}{**} & \coef{-0}{2616}{**} & \coef{-0}{2548}{**} & \coef{-0}{2505}{**} & \coef{-0}{2893}{**} & \coef{-0}{2829}{**} & \coef{-0}{2793}{**} & \coef{-0}{2251}{**} & \coef{-0}{2200}{**} & \coef{-0}{2178}{**} \\
{} & \se{4}{68} & \se{4}{64} & \se{4}{70} & \se{0}{0255} & \se{0}{0252} & \se{0}{0253} & \se{0}{0232} & \se{0}{0229} & \se{0}{0230} & \se{0}{0162} & \se{0}{0160} & \se{0}{0160} \\[2pt]
First publication year & \coef{5}{19}{**} & \coef{5}{20}{**} & \coef{5}{14}{**} & \coef{0}{0232}{**} & \coef{0}{0230}{**} & \coef{0}{0225}{**} & \coef{0}{0165}{**} & \coef{0}{0162}{**} & \coef{0}{0157}{**} & \coef{0}{0049}{**} & \coef{0}{0047}{**} & \coef{0}{0043}{**} \\
{} & \se{0}{21} & \se{0}{20} & \se{0}{20} & \se{0}{0009} & \se{0}{0009} & \se{0}{0009} & \se{0}{0008} & \se{0}{0008} & \se{0}{0008} & \se{0}{0005} & \se{0}{0005} & \se{0}{0005} \\[2pt]
\addlinespace[4pt]
ASJC field shares & \txt{Yes} & \txt{Yes} & \txt{Yes} & \txt{Yes} & \txt{Yes} & \txt{Yes} & \txt{Yes} & \txt{Yes} & \txt{Yes} & \txt{Yes} & \txt{Yes} & \txt{Yes} \\
\midrule
Adjusted $R^2$ & \na & \na & \na & \txt{0.61} & \txt{0.61} & \txt{0.61} & \txt{0.54} & \txt{0.54} & \txt{0.54} & \txt{0.35} & \txt{0.36} & \txt{0.36} \\
Deviance-based pseudo-$R^2$ & \txt{0.74} & \txt{0.75} & \txt{0.75} & \na & \na & \na & \na & \na & \na & \na & \na & \na \\
AIC & \fit{70,268} & \fit{70,104} & \fit{70,115} & \fit{5,401} & \fit{5,327} & \fit{5,315} & \fit{4,868} & \fit{4,799} & \fit{4,802} & \fit{874} & \fit{797} & \fit{812} \\
BIC & \fit{70,552} & \fit{70,389} & \fit{70,399} & \fit{5,685} & \fit{5,611} & \fit{5,599} & \fit{5,152} & \fit{5,083} & \fit{5,086} & \fit{1,158} & \fit{1,081} & \fit{1,096} \\
\bottomrule
\end{tabular}%
}
\par\vspace{2mm}
\begin{minipage}{\linewidth}
\scriptsize
\textit{Notes.} $N=7{,}569$. OLS coefficients use HC3 heteroskedasticity-robust standard errors in parentheses and two-sided $z$-tests. Publications use negative binomial AMEs and two-sided $z$-tests. AME standard errors are calculated using the delta method based on the heteroskedasticity-robust sandwich covariance (HC0-type) matrix. Derivatives for log-transformed predictors use the transformed scale. Publications AMEs are in expected publication-count units; effects for $\log_{10}[1+\text{P(top 10\%)}]$ are on the transformed outcome scale; effects for $\log_{10}[1+\text{P(top 5\%)}]$ are on the transformed outcome scale; effects for $\log_{10}[1+\text{P(top 1\%)}]$ are on the transformed outcome scale. Full Professor (Full Prof.) is the reference category for academic title; academic-title abbreviations are defined in Table~1. Research-field composition is represented by fractional publication shares across 27 major fields of the All Science Journal Classification (ASJC), with Medicine as the reference field because it has the largest overall publication share. Domestic and international mobility are based on author affiliations. Definitions and calculations of the dependent variables and academic inbreeding are provided in Table~3, and those of the additional covariates in Table~4. All models use regression specification M9; within each outcome, only the classification of academic inbreeding varies. Share$_{a,b}$ denotes a publication-share threshold strictly greater than $a\%$ and a minimum of $b$ qualifying institutions. For example, under Share$_{10,2}$, a professor is classified as non-inbred if at least two distinct institutions each appear in more than 10\% of the professor's eligible publications; otherwise, the professor is classified as inbred. Institutional affiliations are harmonized at the parent-organization level. Publications with two distinct institutional affiliations contribute once to the denominator and once to the numerator of each institution. Publications without an identifiable institution or with more than two distinct institutions are excluded from the classification. Significance levels: $^{*}0.005 \leq p < 0.05$ (suggestive evidence), $^{**}p < 0.005$ (statistically significant). AIC denotes the Akaike information criterion; BIC denotes the Bayesian information criterion. Lower AIC and BIC indicate a preferable balance between model fit and complexity for comparable models fitted to the same outcome and sample. Variables marked $\log_{10}[1+x]$ use the base-10 logarithm of one plus their original values, without rescaling. For Publications, deviance-based pseudo-$R^2$ is one minus the fitted-to-null deviance ratio. Both models use the same sample and the fitted negative binomial dispersion; the null model has only an intercept.
\end{minipage}
\end{table}

Agreement with the manually coded CV-based classification varied across the three configurations (Table~\ref{tab:manual-auto-inbreeding-share-comparison}). Among the 256 manually classified professors, Share$_{5,2}$ achieved the highest agreement (77.3\%), whereas Share$_{10,2}$ achieved the highest F1 score (0.718), with an agreement of 77.0\%. Increasing the publication-share threshold resulted in more professors being classified as inbred, increasing sensitivity from 54.7\% under Share$_{5,2}$ to 70.8\% under Share$_{10,2}$ and 83.0\% under Share$_{20,2}$. Conversely, specificity decreased from 93.3\% to 81.3\% and 56.7\%, respectively. Share$_{20,2}$ yielded the lowest overall agreement (67.6\%). Among the three configurations, Share$_{10,2}$ provided the highest F1 score and a more balanced combination of sensitivity and specificity.

The comparison with the manually coded CV-based classification highlighted several limitations of the publication-share-based approach. First, professors classified as inbred on the basis of their career histories, including silver-corded and mobile inbreds, may be classified as non-inbred if a sufficient share of their publications is associated with other institutions. Second, co-affiliations may affect classification because publications with two distinct institutional affiliations contribute to the publication shares of both institutions. Institutional publication shares may therefore sum to more than 100\%, allowing multiple institutions to exceed the specified threshold even in the absence of institutional mobility. Third, the classification may be sensitive to the number of eligible publications, particularly for professors with few publications, for whom a single publication may determine whether an institution exceeds the threshold. More fundamentally, the publication-share-based approach captures the distribution of institutional affiliations across publications rather than their temporal sequence or their relationship to doctoral training. It may therefore yield classifications that differ from those based on academic career histories.

\begin{table}[htbp]
\centering
\caption{Agreement between the alternative publication-share-based classifications and the manually coded CV-based classification of academic inbreeding}
\label{tab:manual-auto-inbreeding-share-comparison}
\scriptsize
\renewcommand{\arraystretch}{1.12}
\setlength{\tabcolsep}{2pt}
\begin{tabular*}{\linewidth}{@{\extracolsep{\fill}}lrrrrrrrr@{}}
\toprule
& \multicolumn{2}{c}{\shortstack{CV-based: inbred \\ ($n=106$)}}
& \multicolumn{2}{c}{\shortstack{CV-based: non-inbred \\ ($n=150$)}}
& \multicolumn{4}{c}{Classification metrics} \\
\cmidrule(lr){2-3}
\cmidrule(lr){4-5}
\cmidrule(lr){6-9}
Share rule & Inbred & Non-inbred & Inbred & Non-inbred
& \shortstack{Agreement\\(\%)}
& \shortstack{Sensitivity\\(\%)}
& \shortstack{Specificity\\(\%)}
& $F_1$ \\
\midrule
Share$_{5,2}$ & 58 & 48 & 10 & 140 & 77.3 & 54.7 & 93.3 & 0.667 \\
Share$_{10,2}$ & 75 & 31 & 28 & 122 & 77.0 & 70.8 & 81.3 & 0.718 \\
Share$_{20,2}$ & 88 & 18 & 65 & 85 & 67.6 & 83.0 & 56.7 & 0.680 \\
\bottomrule
\end{tabular*}

\par\vspace{2mm}
\begin{minipage}{\linewidth}
\scriptsize
\textit{Notes.}
The manually coded CV-based classification served as the reference for the same
256 professors in all rows. Within each reference category, counts show the
automated classifications. Agreement is the percentage classified identically by both
approaches. Inbred is the positive class. Sensitivity and specificity are the percentages
of CV-based inbred and non-inbred professors, respectively, classified correctly.
Precision is 85.3\%, 72.8\%, 57.5\%, in table order; $F_1$ is the harmonic mean of precision and
sensitivity. Under Share$_{a,b}$, professors are classified as non-inbred if at least
\(b\) institutions each account for strictly more than \(a\)\% of their eligible
publications, and as inbred otherwise.
\end{minipage}
\end{table}

\FloatBarrier
\section{Sensitivity analysis by authorship position}
\label{sec:authorship_position_sensitivity}

To assess the sensitivity of the results to publication attribution, we recalculated all eight research-performance indicators using only publications on which the professor was listed as the sole, first, or last author. Academic-inbreeding status and all other explanatory variables remained unchanged. For the 79 professors without qualifying publications, all four absolute research-performance indicators were set to zero, whereas the relative citation-impact indicators were treated as missing. For a further 48 professors with qualifying publications but no available citation-impact indicators for any of these publications, the three highly cited publication counts and the four relative citation-impact indicators were treated as missing. The resulting analytical samples comprised 7,442 professors for the relative citation-impact indicators, 7,569 for the total number of publications, and 7,521 for the three highly cited publication counts.

The estimated associations between academic inbreeding and relative citation impact were broadly consistent with those obtained in the main analysis (Table~\ref{tab:research_performance_m9_author_position}). In the full specification, the estimated coefficient for academic inbreeding was $-0.07$ percentile points for mwPR ($p=0.8531$), while the coefficients for the log-transformed PP(top 10\%), PP(top 5\%), and PP(top 1\%) were 0.0004 ($p=0.7264$), 0.0013 ($p=0.1386$), and 0.0007 ($p=0.0993$), respectively. None of the four associations was statistically significant or reached the threshold for suggestive evidence. Compared with the main analysis, the negative association with mwPR was attenuated, while the coefficient for PP(top 10\%) changed from slightly negative to slightly positive.

For absolute research performance, academic inbreeding remained positively and statistically significantly associated with all four outcomes, although the estimated magnitudes were smaller than in the main analysis (Table~\ref{tab:absolute_performance_m9_author_position}). Academically inbred professors had, on average, 8.31 more predicted publications than non-inbred professors (AME = 8.31, $p<0.0001$), compared with 15.99 in the main analysis. The coefficients for the log-transformed P(top 10\%), P(top 5\%), and P(top 1\%) were 0.0855, 0.0843, and 0.0480, respectively (all $p<0.0001$). Notably, the average marginal effect of the log-transformed median number of coauthors on publication output changed from positive in the main analysis (93.84) to negative in this sensitivity analysis ($-12.71$). This reversal may partly reflect the lower likelihood of occupying a first or last authorship position in larger author teams.

Overall, restricting publication attribution to sole, first, or last authorship supported the main findings obtained using the full specification. The estimated associations with relative citation impact remained small, whereas the positive and statistically significant associations with all four absolute research-performance outcomes persisted, albeit with smaller estimated magnitudes.

\begin{table}[htbp]
\centering
\caption{Association between academic inbreeding and relative citation impact (\(n=7{,}442\))}
\label{tab:research_performance_m9_author_position}

\renewcommand{\arraystretch}{1.15}
\setlength{\tabcolsep}{5.5pt}

\resizebox{\textwidth}{!}{%
\begin{tabular}{
@{}
l
S[table-format=-1.2]
S[table-format=1.2]
S[table-format=1.4,table-space-text-post={\textsuperscript{**}}]
S[table-format=-1.4]
S[table-format=1.4]
S[table-format=1.4,table-space-text-post={\textsuperscript{**}}]
S[table-format=-1.4]
S[table-format=1.4]
S[table-format=1.4,table-space-text-post={\textsuperscript{**}}]
S[table-format=-1.4]
S[table-format=1.4]
S[table-format=1.4,table-space-text-post={\textsuperscript{**}}]
@{}
}

\toprule
{}
& \multicolumn{3}{c}{\textbf{mwPR}}
& \multicolumn{3}{c}{\textbf{log\textsubscript{10}[1 + PP(top 10\%)]}}
& \multicolumn{3}{c}{\textbf{log\textsubscript{10}[1 + PP(top 5\%)]}}
& \multicolumn{3}{c}{\textbf{log\textsubscript{10}[1 + PP(top 1\%)]}} \\

\cmidrule(lr){2-4}
\cmidrule(lr){5-7}
\cmidrule(lr){8-10}
\cmidrule(lr){11-13}

\textbf{Variable}
& \multicolumn{1}{c}{\textbf{Coef.}}
& \multicolumn{1}{c}{\shortstack{\textbf{Robust}\\\textbf{SE}}}
& \multicolumn{1}{c}{\textbf{\textit{P}}}
& \multicolumn{1}{c}{\textbf{Coef.}}
& \multicolumn{1}{c}{\shortstack{\textbf{Robust}\\\textbf{SE}}}
& \multicolumn{1}{c}{\textbf{\textit{P}}}
& \multicolumn{1}{c}{\textbf{Coef.}}
& \multicolumn{1}{c}{\shortstack{\textbf{Robust}\\\textbf{SE}}}
& \multicolumn{1}{c}{\textbf{\textit{P}}}
& \multicolumn{1}{c}{\textbf{Coef.}}
& \multicolumn{1}{c}{\shortstack{\textbf{Robust}\\\textbf{SE}}}
& \multicolumn{1}{c}{\textbf{\textit{P}}} \\

\midrule

Academic inbreeding
& -0.07
& 0.37
& 0.8531
& 0.0004
& 0.0013
& 0.7264
& 0.0013
& 0.0009
& 0.1386
& 0.0007
& 0.0004
& 0.0993 \\

Academic age
& 0.58
& 0.05
& 0.0000\textsuperscript{**}
& 0.0011
& 0.0001
& 0.0000\textsuperscript{**}
& 0.0006
& 0.0001
& 0.0000\textsuperscript{**}
& 0.0001
& 0.0000
& 0.0026\textsuperscript{**} \\

\addlinespace[3pt]

\multicolumn{13}{@{}l}{\textit{Academic title (ref.: Full Prof.)}} \\[2pt]

\quad Ao.\ Prof.
& -0.68
& 0.35
& 0.0551
& -0.0035
& 0.0012
& 0.0029\textsuperscript{**}
& -0.0036
& 0.0008
& 0.0000\textsuperscript{**}
& -0.0011
& 0.0003
& 0.0011\textsuperscript{**} \\

\quad Ass.\ Prof.
& -1.36
& 0.65
& 0.0374\textsuperscript{*}
& -0.0037
& 0.0022
& 0.0941
& -0.0027
& 0.0016
& 0.0963
& -0.0014
& 0.0006
& 0.0271\textsuperscript{*} \\

\quad FH-Ass.\ Prof.
& -2.20
& 3.27
& 0.5024
& -0.0087
& 0.0116
& 0.4542
& -0.0069
& 0.0073
& 0.3402
& -0.0009
& 0.0035
& 0.8009 \\

\quad FH-Prof.
& -5.49
& 0.79
& 0.0000\textsuperscript{**}
& -0.0175
& 0.0025
& 0.0000\textsuperscript{**}
& -0.0115
& 0.0018
& 0.0000\textsuperscript{**}
& -0.0021
& 0.0007
& 0.0038\textsuperscript{**} \\

$\log_{10}[1+\text{Co-affiliation share}]$
& 19.45
& 3.46
& 0.0000\textsuperscript{**}
& 0.0690
& 0.0125
& 0.0000\textsuperscript{**}
& 0.0440
& 0.0093
& 0.0000\textsuperscript{**}
& 0.0135
& 0.0038
& 0.0004\textsuperscript{**} \\

$\log_{10}[1+\text{Median coauthors}]$
& 8.96
& 1.58
& 0.0000\textsuperscript{**}
& 0.0292
& 0.0044
& 0.0000\textsuperscript{**}
& 0.0205
& 0.0032
& 0.0000\textsuperscript{**}
& 0.0061
& 0.0011
& 0.0000\textsuperscript{**} \\

$\log_{10}[1+\text{Coauthor core size ($>50\%$)}]$
& -0.25
& 0.68
& 0.7158
& 0.0004
& 0.0023
& 0.8622
& 0.0022
& 0.0017
& 0.1937
& 0.0006
& 0.0007
& 0.3542 \\

Coauthor majority coverage
& 4.97
& 1.21
& 0.0000\textsuperscript{**}
& 0.0053
& 0.0035
& 0.1229
& 0.0024
& 0.0024
& 0.3156
& 0.0000
& 0.0008
& 0.9727 \\

Domestic mobility share
& 4.58
& 0.89
& 0.0000\textsuperscript{**}
& 0.0143
& 0.0031
& 0.0000\textsuperscript{**}
& 0.0093
& 0.0023
& 0.0000\textsuperscript{**}
& 0.0016
& 0.0010
& 0.1033 \\

International mobility share
& 10.35
& 0.81
& 0.0000\textsuperscript{**}
& 0.0369
& 0.0031
& 0.0000\textsuperscript{**}
& 0.0234
& 0.0023
& 0.0000\textsuperscript{**}
& 0.0075
& 0.0010
& 0.0000\textsuperscript{**} \\

First publication year
& 0.59
& 0.05
& 0.0000\textsuperscript{**}
& 0.0011
& 0.0001
& 0.0000\textsuperscript{**}
& 0.0006
& 0.0001
& 0.0000\textsuperscript{**}
& 0.0001
& 0.0000
& 0.0275\textsuperscript{*} \\

\addlinespace[3pt]

ASJC field shares
& \multicolumn{12}{c}{27 major fields; Medicine as reference} \\

\midrule

Adjusted $R^2$
& \multicolumn{3}{c}{0.22}
& \multicolumn{3}{c}{0.15}
& \multicolumn{3}{c}{0.12}
& \multicolumn{3}{c}{0.06} \\

\bottomrule
\end{tabular}%
}

\vspace{2mm}

\begin{minipage}{\textwidth}
\footnotesize
\textit{Notes.} Reported are regression coefficients (Coef.) from ordinary least squares (OLS). P denotes p-value. The dependent variables are the mean weighted percentile rank (mwPR) and the proportions of publications in the respective citation-impact percentiles (PP(top 10\%), PP(top 5\%), and PP(top 1\%)). mwPR effects are expressed in percentile points. Reported effects for log-transformed outcomes are in transformed outcome units (not percentage points or publication counts). HC3 heteroskedasticity-robust standard errors (Robust SE); p-values are from two-sided tests based on the standard normal distribution ($z$-tests). Full Prof. (Full Professor) is the reference category for academic title; all academic-title abbreviations are defined in Table~1. Research-field composition is represented by fractional publication shares across 27 major fields of the All Science Journal Classification (ASJC), with Medicine as the reference field because it has the largest overall publication share. Variables marked $\log_{10}[1+x]$ use the base-10 logarithm of one plus their original values, without rescaling. Significance levels: $^{*}0.005 \leq p < 0.05$ (suggestive evidence), $^{**}p < 0.005$ (statistically significant). Definitions and calculations of the dependent variables and academic inbreeding are provided in Table~3, and those of the additional covariates in Table~4.
\end{minipage}

\end{table}

\begin{table}[htbp]
\centering
\caption{Association between academic inbreeding and absolute research performance}
\label{tab:absolute_performance_m9_author_position}

\renewcommand{\arraystretch}{1.15}
\setlength{\tabcolsep}{5.5pt}

\resizebox{\textwidth}{!}{%
\begin{tabular}{
@{}
l
S[table-format=-2.2]
S[table-format=2.2]
S[table-format=1.4,table-space-text-post={\textsuperscript{**}}]
S[table-format=-2.4]
S[table-format=2.4]
S[table-format=1.4,table-space-text-post={\textsuperscript{**}}]
S[table-format=-2.4]
S[table-format=2.4]
S[table-format=1.4,table-space-text-post={\textsuperscript{**}}]
S[table-format=-2.4]
S[table-format=2.4]
S[table-format=1.4,table-space-text-post={\textsuperscript{**}}]
@{}
}

\toprule
{}
& \multicolumn{3}{c}{\textbf{Publications}}
& \multicolumn{3}{c}{\textbf{log\textsubscript{10}[1 + P(top 10\%)]}}
& \multicolumn{3}{c}{\textbf{log\textsubscript{10}[1 + P(top 5\%)]}}
& \multicolumn{3}{c}{\textbf{log\textsubscript{10}[1 + P(top 1\%)]}} \\

\cmidrule(lr){2-4}
\cmidrule(lr){5-7}
\cmidrule(lr){8-10}
\cmidrule(lr){11-13}

\textbf{Variable}
& \multicolumn{1}{c}{\textbf{AME}}
& \multicolumn{1}{c}{\shortstack{\textbf{Robust}\\\textbf{SE}}}
& \multicolumn{1}{c}{\textbf{\textit{P}}}
& \multicolumn{1}{c}{\textbf{Coef.}}
& \multicolumn{1}{c}{\shortstack{\textbf{Robust}\\\textbf{SE}}}
& \multicolumn{1}{c}{\textbf{\textit{P}}}
& \multicolumn{1}{c}{\textbf{Coef.}}
& \multicolumn{1}{c}{\shortstack{\textbf{Robust}\\\textbf{SE}}}
& \multicolumn{1}{c}{\textbf{\textit{P}}}
& \multicolumn{1}{c}{\textbf{Coef.}}
& \multicolumn{1}{c}{\shortstack{\textbf{Robust}\\\textbf{SE}}}
& \multicolumn{1}{c}{\textbf{\textit{P}}} \\

\midrule

Academic inbreeding
& 8.31
& 0.97
& 0.0000\textsuperscript{**}
& 0.0855
& 0.0100
& 0.0000\textsuperscript{**}
& 0.0843
& 0.0090
& 0.0000\textsuperscript{**}
& 0.0480
& 0.0060
& 0.0000\textsuperscript{**} \\

Academic age
& 4.60
& 0.14
& 0.0000\textsuperscript{**}
& 0.0262
& 0.0009
& 0.0000\textsuperscript{**}
& 0.0174
& 0.0007
& 0.0000\textsuperscript{**}
& 0.0055
& 0.0004
& 0.0000\textsuperscript{**} \\

\addlinespace[3pt]

\multicolumn{13}{@{}l}{\textit{Academic title (ref.: Full Prof.)}} \\[2pt]

\quad Ao.\ Prof.
& -11.52
& 0.85
& 0.0000\textsuperscript{**}
& -0.1194
& 0.0093
& 0.0000\textsuperscript{**}
& -0.1110
& 0.0083
& 0.0000\textsuperscript{**}
& -0.0518
& 0.0051
& 0.0000\textsuperscript{**} \\

\quad Ass.\ Prof.
& -24.19
& 1.05
& 0.0000\textsuperscript{**}
& -0.2576
& 0.0134
& 0.0000\textsuperscript{**}
& -0.1985
& 0.0116
& 0.0000\textsuperscript{**}
& -0.0805
& 0.0068
& 0.0000\textsuperscript{**} \\

\quad FH-Ass.\ Prof.
& -30.58
& 3.07
& 0.0000\textsuperscript{**}
& -0.3373
& 0.0479
& 0.0000\textsuperscript{**}
& -0.2529
& 0.0352
& 0.0000\textsuperscript{**}
& -0.0764
& 0.0175
& 0.0000\textsuperscript{**} \\

\quad FH-Prof.
& -28.08
& 1.09
& 0.0000\textsuperscript{**}
& -0.3042
& 0.0150
& 0.0000\textsuperscript{**}
& -0.2297
& 0.0130
& 0.0000\textsuperscript{**}
& -0.0712
& 0.0074
& 0.0000\textsuperscript{**} \\

$\log_{10}[1+\text{Co-affiliation share}]$
& 44.38
& 8.83
& 0.0000\textsuperscript{**}
& 0.5455
& 0.0964
& 0.0000\textsuperscript{**}
& 0.4800
& 0.0916
& 0.0000\textsuperscript{**}
& 0.2701
& 0.0632
& 0.0000\textsuperscript{**} \\

$\log_{10}[1+\text{Median coauthors}]$
& -12.71
& 3.19
& 0.0001\textsuperscript{**}
& 0.2156
& 0.0329
& 0.0000\textsuperscript{**}
& 0.2094
& 0.0304
& 0.0000\textsuperscript{**}
& 0.1119
& 0.0168
& 0.0000\textsuperscript{**} \\

$\log_{10}[1+\text{Coauthor core size ($>50\%$)}]$
& 17.07
& 1.74
& 0.0000\textsuperscript{**}
& 0.1816
& 0.0191
& 0.0000\textsuperscript{**}
& 0.1700
& 0.0173
& 0.0000\textsuperscript{**}
& 0.0837
& 0.0110
& 0.0000\textsuperscript{**} \\

Coauthor majority coverage
& -0.10
& 2.50
& 0.9676
& -0.0908
& 0.0232
& 0.0001\textsuperscript{**}
& -0.1067
& 0.0199
& 0.0000\textsuperscript{**}
& -0.0661
& 0.0114
& 0.0000\textsuperscript{**} \\

Domestic mobility share
& 43.26
& 2.42
& 0.0000\textsuperscript{**}
& 0.3874
& 0.0266
& 0.0000\textsuperscript{**}
& 0.3213
& 0.0249
& 0.0000\textsuperscript{**}
& 0.1386
& 0.0179
& 0.0000\textsuperscript{**} \\

International mobility share
& 47.05
& 2.39
& 0.0000\textsuperscript{**}
& 0.5435
& 0.0257
& 0.0000\textsuperscript{**}
& 0.4544
& 0.0245
& 0.0000\textsuperscript{**}
& 0.2311
& 0.0176
& 0.0000\textsuperscript{**} \\

First publication year
& 2.68
& 0.12
& 0.0000\textsuperscript{**}
& 0.0187
& 0.0008
& 0.0000\textsuperscript{**}
& 0.0119
& 0.0007
& 0.0000\textsuperscript{**}
& 0.0029
& 0.0004
& 0.0000\textsuperscript{**} \\

\addlinespace[3pt]

ASJC field shares
& \multicolumn{12}{c}{27 major fields; Medicine as reference} \\

\midrule

Observations
& \multicolumn{3}{c}{7{,}569}
& \multicolumn{3}{c}{7{,}521}
& \multicolumn{3}{c}{7{,}521}
& \multicolumn{3}{c}{7{,}521} \\

Adjusted $R^2$
& \multicolumn{3}{c}{---}
& \multicolumn{3}{c}{0.44}
& \multicolumn{3}{c}{0.37}
& \multicolumn{3}{c}{0.20} \\

Deviance-based pseudo-$R^2$
& \multicolumn{3}{c}{0.66}
& \multicolumn{3}{c}{---}
& \multicolumn{3}{c}{---}
& \multicolumn{3}{c}{---} \\

\bottomrule
\end{tabular}%
}

\vspace{2mm}

\begin{minipage}{\textwidth}
\footnotesize
\textit{Notes.} Reported are regression coefficients (Coef.) or average marginal effects (AMEs); estimators are negative binomial regression (NB) and ordinary least squares (OLS). AME denotes average marginal effect; P denotes p-value. The dependent variables are the number of publications (Publications) and fractionally counted numbers of highly cited publications (P(top 10\%), P(top 5\%), and P(top 1\%)). Estimator by outcome: Publications uses negative binomial regression (NB) (AMEs); P(top 10\%) uses ordinary least squares (OLS) (coefficients); P(top 5\%) uses ordinary least squares (OLS) (coefficients); P(top 1\%) uses ordinary least squares (OLS) (coefficients). Publications AMEs are expressed in publication-count units. Reported effects for log-transformed outcomes are in transformed outcome units (not percentage points or publication counts). OLS coefficients use HC3 heteroskedasticity-robust standard errors. AME standard errors are calculated using the delta method based on the heteroskedasticity-robust sandwich covariance (HC0-type) matrix. P-values are from two-sided tests based on the standard normal distribution ($z$-tests). AMEs are average derivatives for continuous predictors and average discrete differences for categorical predictors. Full Prof. (Full Professor) is the reference category for academic title; all academic-title abbreviations are defined in Table~1. Research-field composition is represented by fractional publication shares across 27 major fields of the All Science Journal Classification (ASJC), with Medicine as the reference field because it has the largest overall publication share. Variables marked $\log_{10}[1+x]$ use the base-10 logarithm of one plus their original values, without rescaling. Derivatives for log-transformed predictors use the transformed scale. Significance levels: $^{*}0.005 \leq p < 0.05$ (suggestive evidence), $^{**}p < 0.005$ (statistically significant). Definitions and calculations of the dependent variables and academic inbreeding are provided in Table~3, and those of the additional covariates in Table~4. For Publications, deviance-based pseudo-$R^2$ is one minus the fitted-to-null deviance ratio. Both models use the same sample and fitted negative binomial dispersion; the null model has only an intercept.
\end{minipage}

\end{table}

\FloatBarrier
\section{Sensitivity analysis excluding professors at universities of applied sciences}
\label{sec:uas_exclusion_sensitivity}

Given the differences in institutional missions, academic career structures, and doctoral degree-awarding authority between universities and UASs, we re-estimated the fully adjusted regression models and the corresponding models excluding international mobility share after excluding professors classified as FH-Prof. or FH-Ass. Prof., as well as professors whose representative staff record was associated with a UAS. This resulted in the exclusion of 584 professors based on their academic title and 10 additional professors based on their institutional affiliation, leaving 6,975 professors in the analytical sample.

The results were broadly consistent with those obtained in the main analysis. In the full specification (Model~9), the estimated coefficient for academic inbreeding was $-0.35$ percentile points for mwPR ($p=0.2783$), while the coefficients for the log-transformed PP(top 10\%), PP(top 5\%), and PP(top 1\%) were 0.0007 ($p=0.5142$), 0.0016 ($p=0.0549$), and 0.0010 ($p=0.0022$), respectively (Table~\ref{tab:research_performance_m9_uni}). Only the positive association with PP(top 1\%) was statistically significant. Compared with the main analysis, the estimated associations with all four relative citation-impact outcomes shifted slightly in a positive direction.

For absolute research performance, academic inbreeding remained positively and statistically significantly associated with all four outcomes (Table~\ref{tab:absolute_performance_m9_uni}). Academically inbred professors had, on average, 17.94 more predicted publications than non-inbred professors (AME = 17.94, $p<0.0001$), compared with 15.99 in the main analysis. The coefficients for the log-transformed P(top 10\%), P(top 5\%), and P(top 1\%) were 0.1026, 0.1114, and 0.0860, respectively (all $p<0.0001$). The estimated associations were slightly larger than those obtained in the main analysis across all four absolute research-performance outcomes.

\begin{table}[htbp]
\centering
\caption{Association between academic inbreeding and relative citation impact (\(n=6{,}975\))}
\label{tab:research_performance_m9_uni}

\renewcommand{\arraystretch}{1.15}
\setlength{\tabcolsep}{5.5pt}

\resizebox{\textwidth}{!}{%
\begin{tabular}{
@{}
l
S[table-format=-1.2]
S[table-format=1.2]
S[table-format=1.4,table-space-text-post={\textsuperscript{**}}]
S[table-format=-1.4]
S[table-format=1.4]
S[table-format=1.4,table-space-text-post={\textsuperscript{**}}]
S[table-format=-1.4]
S[table-format=1.4]
S[table-format=1.4,table-space-text-post={\textsuperscript{**}}]
S[table-format=-1.4]
S[table-format=1.4]
S[table-format=1.4,table-space-text-post={\textsuperscript{**}}]
@{}
}

\toprule
{}
& \multicolumn{3}{c}{\textbf{mwPR}}
& \multicolumn{3}{c}{\textbf{log\textsubscript{10}[1 + PP(top 10\%)]}}
& \multicolumn{3}{c}{\textbf{log\textsubscript{10}[1 + PP(top 5\%)]}}
& \multicolumn{3}{c}{\textbf{log\textsubscript{10}[1 + PP(top 1\%)]}} \\

\cmidrule(lr){2-4}
\cmidrule(lr){5-7}
\cmidrule(lr){8-10}
\cmidrule(lr){11-13}

\textbf{Variable}
& \multicolumn{1}{c}{\textbf{Coef.}}
& \multicolumn{1}{c}{\shortstack{\textbf{Robust}\\\textbf{SE}}}
& \multicolumn{1}{c}{\textbf{\textit{P}}}
& \multicolumn{1}{c}{\textbf{Coef.}}
& \multicolumn{1}{c}{\shortstack{\textbf{Robust}\\\textbf{SE}}}
& \multicolumn{1}{c}{\textbf{\textit{P}}}
& \multicolumn{1}{c}{\textbf{Coef.}}
& \multicolumn{1}{c}{\shortstack{\textbf{Robust}\\\textbf{SE}}}
& \multicolumn{1}{c}{\textbf{\textit{P}}}
& \multicolumn{1}{c}{\textbf{Coef.}}
& \multicolumn{1}{c}{\shortstack{\textbf{Robust}\\\textbf{SE}}}
& \multicolumn{1}{c}{\textbf{\textit{P}}} \\

\midrule

Academic inbreeding
& -0.35
& 0.32
& 0.2783
& 0.0007
& 0.0011
& 0.5142
& 0.0016
& 0.0008
& 0.0549
& 0.0010
& 0.0003
& 0.0022\textsuperscript{**} \\

Academic age
& 0.54
& 0.05
& 0.0000\textsuperscript{**}
& 0.0011
& 0.0001
& 0.0000\textsuperscript{**}
& 0.0006
& 0.0001
& 0.0000\textsuperscript{**}
& 0.0001
& 0.0000
& 0.0000\textsuperscript{**} \\

\addlinespace[3pt]

\multicolumn{13}{@{}l}{\textit{Academic title (ref.: Full Prof.)}} \\[2pt]

\quad Ao.\ Prof.
& -0.41
& 0.32
& 0.1960
& -0.0025
& 0.0011
& 0.0197\textsuperscript{*}
& -0.0027
& 0.0008
& 0.0004\textsuperscript{**}
& -0.0009
& 0.0003
& 0.0024\textsuperscript{**} \\

\quad Ass.\ Prof.
& -0.49
& 0.58
& 0.3982
& -0.0015
& 0.0020
& 0.4353
& -0.0010
& 0.0015
& 0.5056
& -0.0008
& 0.0005
& 0.1361 \\

$\log_{10}[1+\text{Co-affiliation share}]$
& 12.64
& 3.18
& 0.0001\textsuperscript{**}
& 0.0548
& 0.0116
& 0.0000\textsuperscript{**}
& 0.0432
& 0.0089
& 0.0000\textsuperscript{**}
& 0.0124
& 0.0037
& 0.0007\textsuperscript{**} \\

$\log_{10}[1+\text{Median coauthors}]$
& 15.10
& 1.37
& 0.0000\textsuperscript{**}
& 0.0483
& 0.0048
& 0.0000\textsuperscript{**}
& 0.0346
& 0.0034
& 0.0000\textsuperscript{**}
& 0.0099
& 0.0011
& 0.0000\textsuperscript{**} \\

$\log_{10}[1+\text{Coauthor core size ($>50\%$)}]$
& 1.53
& 0.61
& 0.0121\textsuperscript{*}
& 0.0054
& 0.0021
& 0.0118\textsuperscript{*}
& 0.0042
& 0.0016
& 0.0079\textsuperscript{*}
& 0.0013
& 0.0006
& 0.0433\textsuperscript{*} \\

Coauthor majority coverage
& 2.01
& 1.13
& 0.0754
& -0.0033
& 0.0034
& 0.3210
& -0.0038
& 0.0023
& 0.1090
& -0.0019
& 0.0008
& 0.0240\textsuperscript{*} \\

Domestic mobility share
& 3.45
& 0.76
& 0.0000\textsuperscript{**}
& 0.0136
& 0.0028
& 0.0000\textsuperscript{**}
& 0.0089
& 0.0020
& 0.0000\textsuperscript{**}
& 0.0032
& 0.0008
& 0.0001\textsuperscript{**} \\

International mobility share
& 9.36
& 0.73
& 0.0000\textsuperscript{**}
& 0.0367
& 0.0029
& 0.0000\textsuperscript{**}
& 0.0246
& 0.0022
& 0.0000\textsuperscript{**}
& 0.0093
& 0.0010
& 0.0000\textsuperscript{**} \\

First publication year
& 0.52
& 0.05
& 0.0000\textsuperscript{**}
& 0.0010
& 0.0001
& 0.0000\textsuperscript{**}
& 0.0005
& 0.0001
& 0.0000\textsuperscript{**}
& 0.0001
& 0.0000
& 0.0000\textsuperscript{**} \\

\addlinespace[3pt]

ASJC field shares
& \multicolumn{12}{c}{27 major fields; Medicine as reference} \\

\midrule

Adjusted $R^2$
& \multicolumn{3}{c}{0.28}
& \multicolumn{3}{c}{0.22}
& \multicolumn{3}{c}{0.19}
& \multicolumn{3}{c}{0.13} \\

\bottomrule
\end{tabular}%
}

\vspace{2mm}

\begin{minipage}{\textwidth}
\footnotesize
\textit{Notes.} Reported are regression coefficients (Coef.) from ordinary least squares (OLS). P denotes p-value. The dependent variables are the mean weighted percentile rank (mwPR) and the proportions of publications in the respective citation-impact percentiles (PP(top 10\%), PP(top 5\%), and PP(top 1\%)). mwPR effects are expressed in percentile points. Reported effects for log-transformed outcomes are in transformed outcome units (not percentage points or publication counts). HC3 heteroskedasticity-robust standard errors (Robust SE); p-values are from two-sided tests based on the standard normal distribution ($z$-tests). Full Prof. (Full Professor) is the reference category for academic title; all academic-title abbreviations are defined in Table~1. Research-field composition is represented by fractional publication shares across 27 major fields of the All Science Journal Classification (ASJC), with Medicine as the reference field because it has the largest overall publication share. Variables marked $\log_{10}[1+x]$ use the base-10 logarithm of one plus their original values, without rescaling. Significance levels: $^{*}0.005 \leq p < 0.05$ (suggestive evidence), $^{**}p < 0.005$ (statistically significant). Definitions and calculations of the dependent variables and academic inbreeding are provided in Table~3, and those of the additional covariates in Table~4.
\end{minipage}

\end{table}

\begin{table}[htbp]
\centering
\caption{Association between academic inbreeding and absolute research performance (\(n=6{,}975\))}
\label{tab:absolute_performance_m9_uni}

\renewcommand{\arraystretch}{1.15}
\setlength{\tabcolsep}{5.5pt}

\resizebox{\textwidth}{!}{%
\begin{tabular}{
@{}
l
S[table-format=-2.2]
S[table-format=2.2]
S[table-format=1.4,table-space-text-post={\textsuperscript{**}}]
S[table-format=-2.4]
S[table-format=2.4]
S[table-format=1.4,table-space-text-post={\textsuperscript{**}}]
S[table-format=-2.4]
S[table-format=2.4]
S[table-format=1.4,table-space-text-post={\textsuperscript{**}}]
S[table-format=-2.4]
S[table-format=2.4]
S[table-format=1.4,table-space-text-post={\textsuperscript{**}}]
@{}
}

\toprule
{}
& \multicolumn{3}{c}{\textbf{Publications}}
& \multicolumn{3}{c}{\textbf{log\textsubscript{10}[1 + P(top 10\%)]}}
& \multicolumn{3}{c}{\textbf{log\textsubscript{10}[1 + P(top 5\%)]}}
& \multicolumn{3}{c}{\textbf{log\textsubscript{10}[1 + P(top 1\%)]}} \\

\cmidrule(lr){2-4}
\cmidrule(lr){5-7}
\cmidrule(lr){8-10}
\cmidrule(lr){11-13}

\textbf{Variable}
& \multicolumn{1}{c}{\textbf{AME}}
& \multicolumn{1}{c}{\shortstack{\textbf{Robust}\\\textbf{SE}}}
& \multicolumn{1}{c}{\textbf{\textit{P}}}
& \multicolumn{1}{c}{\textbf{Coef.}}
& \multicolumn{1}{c}{\shortstack{\textbf{Robust}\\\textbf{SE}}}
& \multicolumn{1}{c}{\textbf{\textit{P}}}
& \multicolumn{1}{c}{\textbf{Coef.}}
& \multicolumn{1}{c}{\shortstack{\textbf{Robust}\\\textbf{SE}}}
& \multicolumn{1}{c}{\textbf{\textit{P}}}
& \multicolumn{1}{c}{\textbf{Coef.}}
& \multicolumn{1}{c}{\shortstack{\textbf{Robust}\\\textbf{SE}}}
& \multicolumn{1}{c}{\textbf{\textit{P}}} \\

\midrule

Academic inbreeding
& 17.94
& 1.78
& 0.0000\textsuperscript{**}
& 0.1026
& 0.0105
& 0.0000\textsuperscript{**}
& 0.1114
& 0.0103
& 0.0000\textsuperscript{**}
& 0.0860
& 0.0083
& 0.0000\textsuperscript{**} \\

Academic age
& 8.98
& 0.25
& 0.0000\textsuperscript{**}
& 0.0334
& 0.0010
& 0.0000\textsuperscript{**}
& 0.0248
& 0.0009
& 0.0000\textsuperscript{**}
& 0.0090
& 0.0006
& 0.0000\textsuperscript{**} \\

\addlinespace[3pt]

\multicolumn{13}{@{}l}{\textit{Academic title (ref.: Full Prof.)}} \\[2pt]

\quad Ao.\ Prof.
& -18.10
& 1.53
& 0.0000\textsuperscript{**}
& -0.0955
& 0.0094
& 0.0000\textsuperscript{**}
& -0.0997
& 0.0091
& 0.0000\textsuperscript{**}
& -0.0635
& 0.0070
& 0.0000\textsuperscript{**} \\

\quad Ass.\ Prof.
& -39.62
& 2.04
& 0.0000\textsuperscript{**}
& -0.2515
& 0.0146
& 0.0000\textsuperscript{**}
& -0.2220
& 0.0140
& 0.0000\textsuperscript{**}
& -0.1181
& 0.0101
& 0.0000\textsuperscript{**} \\

$\log_{10}[1+\text{Co-affiliation share}]$
& 26.78
& 17.37
& 0.1232
& 0.3291
& 0.1034
& 0.0015\textsuperscript{**}
& 0.3641
& 0.1042
& 0.0005\textsuperscript{**}
& 0.2342
& 0.0863
& 0.0066\textsuperscript{*} \\

$\log_{10}[1+\text{Median coauthors}]$
& 101.83
& 6.50
& 0.0000\textsuperscript{**}
& 0.8299
& 0.0411
& 0.0000\textsuperscript{**}
& 0.7868
& 0.0393
& 0.0000\textsuperscript{**}
& 0.4993
& 0.0294
& 0.0000\textsuperscript{**} \\

$\log_{10}[1+\text{Coauthor core size ($>50\%$)}]$
& 28.46
& 3.16
& 0.0000\textsuperscript{**}
& 0.2094
& 0.0208
& 0.0000\textsuperscript{**}
& 0.2081
& 0.0202
& 0.0000\textsuperscript{**}
& 0.1411
& 0.0152
& 0.0000\textsuperscript{**} \\

Coauthor majority coverage
& -25.89
& 5.08
& 0.0000\textsuperscript{**}
& -0.2895
& 0.0270
& 0.0000\textsuperscript{**}
& -0.3190
& 0.0246
& 0.0000\textsuperscript{**}
& -0.2434
& 0.0173
& 0.0000\textsuperscript{**} \\

Domestic mobility share
& 89.54
& 4.49
& 0.0000\textsuperscript{**}
& 0.5069
& 0.0281
& 0.0000\textsuperscript{**}
& 0.4635
& 0.0289
& 0.0000\textsuperscript{**}
& 0.3142
& 0.0253
& 0.0000\textsuperscript{**} \\

International mobility share
& 94.39
& 4.52
& 0.0000\textsuperscript{**}
& 0.6170
& 0.0267
& 0.0000\textsuperscript{**}
& 0.5762
& 0.0270
& 0.0000\textsuperscript{**}
& 0.3962
& 0.0230
& 0.0000\textsuperscript{**} \\

First publication year
& 5.31
& 0.22
& 0.0000\textsuperscript{**}
& 0.0234
& 0.0010
& 0.0000\textsuperscript{**}
& 0.0167
& 0.0009
& 0.0000\textsuperscript{**}
& 0.0048
& 0.0005
& 0.0000\textsuperscript{**} \\

\addlinespace[3pt]

ASJC field shares
& \multicolumn{12}{c}{27 major fields; Medicine as reference} \\

\midrule

Adjusted $R^2$
& \multicolumn{3}{c}{---}
& \multicolumn{3}{c}{0.60}
& \multicolumn{3}{c}{0.53}
& \multicolumn{3}{c}{0.35} \\
Deviance-based pseudo-$R^2$
& \multicolumn{3}{c}{0.74}
& \multicolumn{3}{c}{---}
& \multicolumn{3}{c}{---}
& \multicolumn{3}{c}{---} \\

\bottomrule
\end{tabular}%
}

\vspace{2mm}

\begin{minipage}{\textwidth}
\footnotesize
\textit{Notes.} Reported are regression coefficients (Coef.) or average marginal effects (AMEs); estimators are negative binomial regression (NB) and ordinary least squares (OLS). AME denotes average marginal effect; P denotes p-value. The dependent variables are the number of publications (Publications) and fractionally counted numbers of highly cited publications (P(top 10\%), P(top 5\%), and P(top 1\%)). Estimator by outcome: Publications uses negative binomial regression (NB) (AMEs); P(top 10\%) uses ordinary least squares (OLS) (coefficients); P(top 5\%) uses ordinary least squares (OLS) (coefficients); P(top 1\%) uses ordinary least squares (OLS) (coefficients). Publications AMEs are expressed in publication-count units. Reported effects for log-transformed outcomes are in transformed outcome units (not percentage points or publication counts). OLS coefficients use HC3 heteroskedasticity-robust standard errors. AME standard errors are calculated using the delta method based on the heteroskedasticity-robust sandwich covariance (HC0-type) matrix. P-values are from two-sided tests based on the standard normal distribution ($z$-tests). AMEs are average derivatives for continuous predictors and average discrete differences for categorical predictors. Full Prof. (Full Professor) is the reference category for academic title; all academic-title abbreviations are defined in Table~1. Research-field composition is represented by fractional publication shares across 27 major fields of the All Science Journal Classification (ASJC), with Medicine as the reference field because it has the largest overall publication share. Variables marked $\log_{10}[1+x]$ use the base-10 logarithm of one plus their original values, without rescaling. Derivatives for log-transformed predictors use the transformed scale. Significance levels: $^{*}0.005 \leq p < 0.05$ (suggestive evidence), $^{**}p < 0.005$ (statistically significant). Definitions and calculations of the dependent variables and academic inbreeding are provided in Table~3, and those of the additional covariates in Table~4. Deviance-based pseudo-$R^2$ is one minus the fitted-to-null deviance ratio. The null model contains only an intercept and uses the same estimation sample. For Publications, both deviances use the fitted negative binomial dispersion.
\end{minipage}

\end{table}

Excluding international mobility share from the full specification (Model~10) again produced more negative estimates for academic inbreeding across all eight outcomes (Table~\ref{tab:without_international_mobility_uni}). The estimated coefficient for mwPR was $-2.29$ percentile points ($p<0.0001$), while the coefficients for the log-transformed PP(top 10\%), PP(top 5\%), and PP(top 1\%) were $-0.0069$ ($p<0.0001$), $-0.0035$ ($p<0.0001$), and $-0.0010$ ($p=0.0021$), respectively. All four negative associations were statistically significant.

For absolute research performance, excluding international mobility share reversed the direction of the estimated associations with total publication output, P(top 10\%), and P(top 5\%). The AME for total publication output decreased from 17.94 to $-3.69$ ($p=0.0176$). The coefficients for the log-transformed P(top 10\%) and P(top 5\%) decreased from 0.1026 and 0.1114 to $-0.0256$ ($p=0.0082$) and $-0.0083$ ($p=0.3782$), respectively. The coefficient for the log-transformed P(top 1\%) remained positive but decreased from 0.0860 to 0.0037 ($p=0.6199$). None of the four associations was statistically significant, although there was suggestive evidence of negative associations with total publication output and P(top 10\%).

Overall, excluding professors at UASs supported the main findings obtained from the full analytical sample. In particular, the positive associations with all four absolute research-performance outcomes in the full specification and the shift towards more negative estimates across all eight outcomes after excluding international mobility share were consistent across both samples. These findings indicate that the main results were not driven by the inclusion of professors at UASs.

\begin{table}[htbp]
\centering
\caption{Association between academic inbreeding and research performance excluding international mobility (\(n=6{,}975\))}
\label{tab:without_international_mobility_uni}

\renewcommand{\arraystretch}{1.15}
\setlength{\tabcolsep}{3.5pt}

\resizebox{\textwidth}{!}{%
\begin{tabular}{
@{}
l
*{4}{S[
    table-format=-1.4,
    table-space-text-post={\textsuperscript{**}}
]}
@{}p{1.05cm}@{}
*{4}{S[
    table-format=-1.4,
    table-space-text-post={\textsuperscript{**}}
]}
@{}
}

\toprule
{}
& \multicolumn{4}{c}{\textbf{Relative citation impact}}
& \multicolumn{4}{c}{\textbf{Absolute research performance}}
&  \\

\cmidrule(lr){2-5}
\cmidrule(lr){7-10}

{}
& \multicolumn{1}{c}{\textbf{mwPR}}
& \multicolumn{1}{c}{\shortstack[c]{
    \textbf{log\textsubscript{10}[1 +}\\
    \textbf{PP(top 10\%)]}
}}
& \multicolumn{1}{c}{\shortstack[c]{
    \textbf{log\textsubscript{10}[1 +}\\
    \textbf{PP(top 5\%)]}
}}
& \multicolumn{1}{c}{\shortstack[c]{
    \textbf{log\textsubscript{10}[1 +}\\
    \textbf{PP(top 1\%)]}
}}
&
& \multicolumn{1}{c}{\textbf{Publications}}
& \multicolumn{1}{c}{\shortstack[c]{
    \textbf{log\textsubscript{10}[1 +}\\
    \textbf{P(top 10\%)]}
}}
& \multicolumn{1}{c}{\shortstack[c]{
    \textbf{log\textsubscript{10}[1 +}\\
    \textbf{P(top 5\%)]}
}}
& \multicolumn{1}{c}{\shortstack[c]{
    \textbf{log\textsubscript{10}[1 +}\\
    \textbf{P(top 1\%)]}
}} \\

\midrule

Academic inbreeding
& -2.29
& -0.0069
& -0.0035
& -0.0010
&
& -3.69
& -0.0256
& -0.0083
& 0.0037 \\

Robust SE
& 0.30
& 0.0011
& 0.0008
& 0.0003
&
& 1.55
& 0.0097
& 0.0094
& 0.0074 \\

\textit{P}
& 0.0000\textsuperscript{**}
& 0.0000\textsuperscript{**}
& 0.0000\textsuperscript{**}
& 0.0021\textsuperscript{**}
&
& 0.0176\textsuperscript{*}
& 0.0082\textsuperscript{*}
& 0.3782
& 0.6199 \\

\midrule

Estimator
& \multicolumn{1}{c}{OLS}
& \multicolumn{1}{c}{OLS}
& \multicolumn{1}{c}{OLS}
& \multicolumn{1}{c}{OLS}
&
& \multicolumn{1}{c}{NB}
& \multicolumn{1}{c}{OLS}
& \multicolumn{1}{c}{OLS}
& \multicolumn{1}{c}{OLS} \\

Effect
& \multicolumn{1}{c}{Coef.}
& \multicolumn{1}{c}{Coef.}
& \multicolumn{1}{c}{Coef.}
& \multicolumn{1}{c}{Coef.}
&
& \multicolumn{1}{c}{AME}
& \multicolumn{1}{c}{Coef.}
& \multicolumn{1}{c}{Coef.}
& \multicolumn{1}{c}{Coef.} \\

\bottomrule
\end{tabular}%
}

\vspace{2mm}

\begin{minipage}{\textwidth}
\footnotesize
\textit{Notes.} Reported are regression coefficients (Coef.) or average marginal effects (AMEs); estimators are ordinary least squares (OLS) and negative binomial regression (NB). AME denotes average marginal effect; P denotes p-value. The dependent variables are the mean weighted percentile rank (mwPR) and the proportions of publications in the respective citation-impact percentiles (PP(top 10\%), PP(top 5\%), and PP(top 1\%)) and the number of publications (Publications) and fractionally counted numbers of highly cited publications (P(top 10\%), P(top 5\%), and P(top 1\%)). mwPR effects are expressed in percentile points. Publications AMEs are expressed in publication-count units. Reported effects for log-transformed outcomes are in transformed outcome units (not percentage points or publication counts). OLS coefficients use HC3 heteroskedasticity-robust standard errors. AME standard errors are calculated using the delta method based on the heteroskedasticity-robust sandwich covariance (HC0-type) matrix. P-values are from two-sided tests based on the standard normal distribution ($z$-tests). AMEs are average derivatives for continuous predictors and average discrete differences for categorical predictors. Full Prof. (Full Professor) is the reference category for academic title; all academic-title abbreviations are defined in Table~1. Research-field composition is represented by fractional publication shares across 27 major fields of the All Science Journal Classification (ASJC), with Medicine as the reference field because it has the largest overall publication share. Variables marked $\log_{10}[1+x]$ use the base-10 logarithm of one plus their original values, without rescaling. Derivatives for log-transformed predictors use the transformed scale. All models include the explanatory variables of the full specification except international mobility. Significance levels: $^{*}0.005 \leq p < 0.05$ (suggestive evidence), $^{**}p < 0.005$ (statistically significant). Definitions and calculations of the dependent variables and academic inbreeding are provided in Table~3, and those of the additional covariates in Table~4.
\end{minipage}

\end{table}

\FloatBarrier

\clearpage
\bibliography{references}